\RequirePackage{fix-cm}
\documentclass[12pt,a4paper]{article}
\usepackage[a4paper,margin=1.25in]{geometry}
\usepackage[T1]{fontenc}
\usepackage[utf8]{inputenc}
\usepackage{setspace,needspace}
\usepackage{amsmath,amssymb,amsthm,mathtools,enumerate}
\usepackage{utopia}
\IfFileExists{lmodern.sty}
  {\usepackage{lmodern}}
  {}
\usepackage{bm,mathrsfs}
\usepackage{booktabs,graphicx,microtype,placeins}
\usepackage[round,authoryear,sort]{natbib}
\setcitestyle{aysep={,},yysep={,},notesep={, }}
\makeatletter
\DeclareRobustCommand{\ETand}{\ifNAT@swa\&\else and\fi}
\makeatother
\usepackage{xr-hyper}
\usepackage[colorlinks=true,linkcolor=blue,citecolor=blue,urlcolor=blue,
  filecolor=red,hypertexnames=false]{hyperref}
\makeatletter

\renewcommand{\footnotesize}{\@setfontsize\footnotesize{11pt}{13.6pt}}
\makeatother
\renewcommand{\arraystretch}{1.01}
\allowdisplaybreaks[2]
\newtheoremstyle{ETstatement}{5pt plus 1pt}{5pt plus 1pt}{\itshape}{}{\bfseries}{.}{.5em}{}
\newcommand{\resultlabel}[1]{\label{#1}}

\newcommand{\statementHaarMain}{%
Let $f_\varepsilon$ be a bounded density with supremum $M_f$, and let
$T\geq2$.

\noindent (a) For every $y\in\R^T$ and $b\in\R$,
\begin{gather*}
 \ell_H(y+b\ind_T)=\ell_H(y),\qquad 0\leq\ell_H(y)\leq M_f^{T-1}.
\end{gather*}

\noindent (b) The density of the orthonormal contrasts
$Q_T\varepsilon_i$ at $z=Q_T(y-\mu_i)$ is
\begin{equation}\resultlabel{eq:haar}
 p_{Q_T}(z;u,v)=\sqrt T\int_{\R}\prod_{t=1}^T
 f_\varepsilon\bigl((Q_T^\top z)_t+m\bigr)\,dm=\sqrt T\,\ell_H(y).
\end{equation}

\noindent (c) Let $C$ be any $(T-1)\times T$ matrix of full row rank
with $C\ind_T=0$. The density of $C\varepsilon_i$ at $C(y-\mu_i)$ is
\[
 \sqrt T\det(CC^\top)^{-1/2}\ell_H(y).
\]

\noindent (d) Let $S$ be a statistic of the panel that is unchanged
when each $y_i$ is replaced by $y_i+a_i\ind_T$, for all real
$a_1,\ldots,a_N$. Given the inputs, the distribution of $S$ does not
depend on $\alpha_1,\ldots,\alpha_N$.%
}

\newcommand{\statementHaarPosterior}{%
Suppose Assumptions~\ref{ass:model} and~\ref{ass:space} hold with
half-normal \(F\), and take a proper prior on
\(\theta=(\delta,\beta,u,v)\) supported on the parameter space of
Assumption~\ref{ass:space}. For every finite contrast sample, the
normalizing constant in \eqref{eq:haar-posterior} is finite and
strictly positive. If \(\widetilde Q=AQ\) for an orthogonal
\(2\times2\) matrix \(A\), and the data, period contrasts, and their
prior are transformed consistently, the posterior distributions of
\((\beta,u,v)\) and of the gap pair are unchanged.%
}

\newcommand{\statementGap}{%
Suppose Assumptions~\ref{ass:model} and~\ref{ass:space} hold with
half-normal $F$. The map $h\mapsto T(h;u,v)$ is continuous and strictly decreasing for $u>0$.
At $u=0$ it equals one. Thus
$d_1,d_2\geq0$ and $d_1+d_2\leq1$. As $u$ approaches zero,
\begin{equation}
 d(\beta,u,v)=\frac{2c_2}{3v^2}u^2(h_-,h_+)^\top+O(u^3)
 \resultlabel{eq:gap-expansion}
\end{equation}
uniformly over the parameter space of Assumption~\ref{ass:space}.%
}

\newcommand{\statementUnifiedPanel}{%
Suppose Assumptions~\ref{ass:model}--\ref{ass:local} hold.
The local experiment treats the frontier, period effects, and \(\omega_0\)
as known. Let the number of independent units tend to infinity with
\(\overline T\) fixed, conditioning on the input and observation
design at each \(N\).
For each fixed \(c\geq0\), let \(P_{c,N}\) be the invariant experiment
with \(s=cr_N\), \(\omega=\omega_0\), and hence
\begin{gather*}
 u_N(c)=\frac{\omega_0cr_N}{\sigma_F},\qquad v_N(c)=\omega_0\sqrt{1-c^2r_N^2}.
\end{gather*}
These paths belong to the scale class for all sufficiently large \(N\).
Then the following hold.

{\bf Local experiment.} Under \(P_{0,N}\),
\[
 \log\frac{dP_{c,N}}{dP_{0,N}}
 =a_Nc^3Z_{3,N}+b_Nc^4Z_{4,N}
 -\tfrac12\{a_N^2c^6+b_N^2c^8\}+o_p(1).
\]
Along any subsequence with \((a_N,b_N)\to(a,b)\), the scores with
positive limiting weights have independent standard normal limits.
Under \(P_{c,N}\) the limiting variances and independence are unchanged,
and the corresponding means are \(ac^3\) and \(bc^4\).

{\bf Efficiency gaps and confidence regions.} For the three-period
benchmark in \eqref{eq:gaps},
\[
 d_F(\beta,u,v)
 =\tfrac23s^2(h_-,h_+)^\top+O(s^3).
\]
Fix \(0<\alpha<1/2\). Let \(\mathcal C_N\) be invariant gap regions with measurable
membership events and diameter.
Suppose, for every fixed \(c>0\),
\[
 \liminf_{N\to\infty}P_{c,N}\{d_F(\beta,u_N(c),v_N(c))
                 \in\mathcal C_N\}\geq1-\alpha .
\]
Then for every fixed \(c>0\) and every \(\epsilon>0\)
there is a constant \(k(c,\epsilon)>0\) such that
\[
 \liminf_{N\to\infty}P_{c,N}
 \{\operatorname{diam}(\mathcal C_N)\geq k(c,\epsilon)r_N^2\}
 \geq1-2\alpha-\epsilon .
\]
The probability also averages over independent simulation draws
whose law is the same on all comparison paths.

{\bf Panel-length transition.} If both groups are present,
\[
 r_N^2\asymp\min(C_N^{-1/3},K_N^{-1/4}).
\]
The two terms
contribute on the same order when
\[
 C_N\asymp K_N^{3/4}.
\]%
}

\newcommand{\statementLevels}{%
Suppose Assumptions~\ref{ass:model}--\ref{ass:local} hold. Let
\(\mathcal D_N\) be any measurable confidence region based on the
original observations and, optionally, independent randomization.
For \(0<\alpha<1/2\), suppose that for every fixed \(c>0\),
\[
 \liminf_{N\to\infty}\inf_{\boldsymbol\alpha\in\R^N}
 P^Y_{c,\boldsymbol\alpha,N}\{d_N(c)\in\mathcal D_N\}\ge 1-\alpha.
\]
For every fixed \(c>0\) and every \(\epsilon>0\) there is a
constant \(k(c,\epsilon)>0\) such that
\[
 \liminf_{N\to\infty}\sup_{\boldsymbol\alpha\in\R^N}
 P^Y_{c,\boldsymbol\alpha,N}\{\operatorname{diam}(\mathcal D_N)
                    \ge k(c,\epsilon)r_N^2\}
 \ge 1-2\alpha-\epsilon .
\]%
}

\newcommand{\statementAttain}{%
Suppose Assumptions~\ref{ass:model}--\ref{ass:design} hold with
half-normal $F$, and write $\beta_0$ for the frontier of
Assumption~\ref{ass:local}. At each sample size the exact region has
coverage at least $1-\alpha$.
Along $s=c_0r_N$ and $(a_N,b_N)\to(a,b)$, write
$D(c)=a^2c^3+b^2c^4$. Then $S_N\Rightarrow N(D(c_0),1)$ and the
diameter is $O_p(r_N^2)$, counting an empty set as having zero diameter.%
}

\newcommand{\statementRank}{%
Fix a full-rank input design with positive residual degrees of freedom
and fix the independent training simulations. Conditional on inclusion
and the design, require the observed pivot under the true candidate
to have the simulation law, as it does under
Assumptions~\ref{ass:model} and~\ref{ass:space} when the simulation law
is the law of the errors. Generate independent reference panels
independently of the observations. Choose the reference rank
\[
 k=\lceil(1-\alpha)(B+1)\rceil\le B.
\]
At each candidate, score the normalized pivots of the $B+1$ panels
by a rule fixed given the design and independent training draws.
The rule may use the pooled sample, provided that permuting the
panels permutes the vector of scores in the same way. Assume joint measurability in the
candidate and the panel and simulation inputs, and measurable membership
in the projected set as in Section~\ref{sec:inference}. The projection
of the accepted feasible parameters onto \eqref{eq:gaps} covers the
generating gap pair with probability at least $k/(B+1)$ over the panel
outcomes and independent reference simulations. The result holds for
unrestricted period and unit effects and throughout the stated scale
bounds and frontier simplex. Every measurable outer enclosure inherits the bound.%
}

\newcommand{\statementLawUnion}{%
Fix a finite, design-independent set \(\mathcal F\) of candidate
simulation laws for inefficiency or noise. At the fixed input design
\(x\), suppose the rank-accepted set \(\mathcal C_F\) for each law satisfies
\[
 \Pr_{F,\theta}\{\theta\in\mathcal C_F\mid x\}\ge 1-\alpha
 \qquad(F\in\mathcal F,\ \theta\in\Theta_F).
\]
Use the gap map \(d_F\) of each law and form the union of the images
\(d_F(\mathcal C_F)\), with measurable membership events. If the generating
law is \(F_0\in\mathcal F\) and its parameter \(\theta_0\) belongs to
\(\Theta_{F_0}\), the union has conditional coverage at least
\(1-\alpha\). The probability averages over the data and the
reference draws. Every measurable outer enclosure of the union inherits the
coverage bound.%
}

\newcommand{\statementTwoLaws}{%
Suppose Assumption~\ref{ass:model} holds. First let every producer be
observed twice. Take $u=v=1$ in a scale class
containing this point. Set $(a_1,a_2)=(0.35,3)$, $\beta=(0.40,0.35)^\top$
and $(x_-,x_0,x_+)=(0.2,0.5,0.8)$. Let $F_p$ put probability $p$ on
one and $1-p$ on zero. At $p=1/4$ and $p=3/4$ the contrast laws
coincide for every $N$, yet the three-period gap vectors $d_p$ satisfy
$\|d_{1/4}-d_{3/4}\|_\infty>0.0009$. Any invariant region with
coverage at least $1-\alpha$ under each law has diameter greater
than $0.0009$ in the maximum norm with probability at least
$1-2\alpha$ under their common contrast law. Independent
randomization is allowed if its law is the same in both experiments.
For regions based on levels with this coverage uniformly over the
intercepts under both laws, the same lower bound on the probability
holds for its supremum over intercepts under either law.

Now allow three periods. Suppose the mean contrasts are identified,
the independent Gaussian noise has unknown variance and the iid
shortfall $U=uw$ has lower support endpoint zero with
$\E\exp(\lambda U^2)<\infty$ for some $\lambda>0$.
The population law of three-period contrasts identifies the noise
variance, the distribution of $U$ and the benchmark gaps.%
}

\newcommand{\statementQuasiCalibration}{%
Fix a full-rank design with positive residual degrees of freedom,
the positive definite weights from the independent training sample,
and a proper prior for the selected posterior \eqref{eq:haar-posterior} or
quasi-posterior \eqref{eq:qposterior}. Simulate the reference panels
at the full candidate, including the period contrasts. Suppose \(k=\lceil(1-\alpha)(B+1)\rceil
\le B\). At the generating parameter, the candidate-specific test
based on \eqref{eq:posterior-rank-score} accepts with probability at
least \(k/(B+1)\), conditional on the design and training weights and
over the data and reference simulations. A measurable projection of
the full accepted set onto \(d\), and every measurable outer enclosure,
inherit this bound. The result holds when the identical deterministic
numerical rule is used for each panel. A grid of candidate parameters
alone need not be an outer enclosure.

For a separate oracle illustration, consider balanced panels with
\(T=2\) or \(3\), and the known frontier, period effects, composed
variance \(\omega_0^2\), and inefficiency law of
Theorem~\ref{thm:unified-panel}, under
Assumptions~\ref{ass:model}--\ref{ass:local}. Put
\(m=4\) and \(\mathcal I=\mathcal I_2\) for \(T=2\),
and \(m=3\), \(\mathcal I=\mathcal I_3\) for \(T=3\). Let
\[
 Z_N=(N\mathcal I)^{-1/2}\sum_iP_T(z_i)
\]
and consider the scalar
Gaussian-score quasi-likelihood
\[
 L_N(s)=\exp\!\left[-\tfrac12\{Z_N-\sqrt{N\mathcal I}\,s^m\}^2\right],
 \quad 0\le s\le s_{\max},
\]
with a proper prior proportional to \(s^a\), \(a>-1\), and a fixed
positive \(s_{\max}\) chosen inside the feasible scale class. Along
\[
 s_N=(q_0/\sqrt{N\mathcal I})^{1/m},
\]
where \(q_0>0\) is fixed,
the induced quasi-posterior for
\[
 q=\sqrt{N\mathcal I}\,s^m
\]
converges in distribution to the random law with density
\begin{equation}\resultlabel{eq:oracle-q-limit}
\begin{gathered}
 p_b(q\mid Z)=\frac{q^{b-1}\exp\{-(Z-q)^2/2\}}
 {\int_0^\infty t^{b-1}\exp\{-(Z-t)^2/2\}\,dt},
 \quad q>0,\qquad Z\sim N(q_0,1),
\end{gathered}
\end{equation}
where \(b=(a+1)/m\).
Fix \(0<\alpha<1\) and let \(q_\gamma(Z)\) denote the \(\gamma\)-quantile
of \eqref{eq:oracle-q-limit}.
\begin{enumerate}
\item[(a)] For every \(b>0\), the limiting frequentist coverage of the
equal-tailed interval
\[
 [q_{\alpha/2}(Z),\,q_{1-\alpha/2}(Z)]
\]
tends to zero as \(q_0\downarrow0\) through positive values.
\item[(b)] If \(b\ge1\), that is, \(a\ge m-1\), the upper credible bound
\([0,q_{1-\alpha}(Z)]\) has limiting coverage at least \(1-\alpha\) at
every \(q_0>0\).
\end{enumerate}
These paths have \(u_N>0\) and are feasible for all sufficiently large \(N\). The same statements apply
to the monotone leading scalar gap approximation when its frontier
increment is strictly positive. Parts~(a) and~(b) concern the scalar experiment with known nuisance
parameters. Theorem~\ref{thm:exact-posterior-limit} below treats the
exact likelihood with estimated nuisance parameters.%
}

\newcommand{\statementExactPosteriorLimit}{%
Let \(T\ge2\) be fixed and suppose \(\mathcal I>0\). Suppose
Assumption~\ref{ass:model} holds with \(T_i=T\), the moment condition
of Assumption~\ref{ass:law} holds, and Assumption~\ref{ass:prior} holds.

Suppose the data are generated at fixed local coordinates
\begin{gather*}
 h_0=\sqrt N(\vartheta-\vartheta_0),\qquad q_0=\sqrt{N\mathcal I}\,s^m\ge0.
\end{gather*}
Then, conditional on the design,
\[
 \widehat Z_N\ \xrightarrow{d}\ N(q_0,1).
\]
The posterior of \(\big(\sqrt N(\vartheta-\widehat\vartheta),q\big)\)
from the exact invariant likelihood converges in total variation, in
sampling probability, to the product of \(N(0,J_\vartheta^{-1})\) and
\(p_b(q\mid\widehat Z_N)\) in \eqref{eq:oracle-q-limit}.
The information matrix and the prior exponent are
\begin{gather*}
 J_\vartheta=\operatorname{diag}\{G/\omega_0^2,\,2(T-1)\},\qquad b=(a+1)/m .
\end{gather*}
For \(q_0>0\), the limiting frequentist coverage of equal-tailed
credible intervals and one-sided credible bounds for \(q\) is the coverage in
\eqref{eq:oracle-q-limit}. The same coverage limit holds for \(u\)
and for a scalar benchmark gap with a strictly positive leading
coefficient in the expansion of Theorem~\ref{thm:unified-panel}, using the corresponding
posterior marginals. This includes either coordinate or their sum with positive
leading coefficient at the three-period benchmark, even if the
estimation histories have a different length. Coverage is marginal.%
}

\newcommand{\statementProjected}{%
Fix $m$ and a deterministic $m\times m$ residual projector
$H=H^\top=H^2$ with $H\mathbf 1=0$. Let $G$ be standard Gaussian in
$\mathbb R^m$, independent of the iid standardized draws
$W_j=(w_j-\mu_F)/\sigma_F$ of Section~\ref{sec:panel-information},
under the moment condition of Assumption~\ref{ass:law}.
At fixed composed scale, let $P_s^H$ be the law of
$r=H(\sqrt{1-s^2}G-sW)$. As $s\downarrow0$,
\[
 \frac{dP_s^H}{dP_0^H}(r)=1+s^3 S_H(r)+O_{L^2(P_0^H)}(s^4),
 \qquad S_H(r)=-\frac{\kappa_3}{6}\sum_{j=1}^m(r_j^3-3H_{jj}r_j).
\]
The information in this cubic coefficient is
$\mathcal I_H=\E_0 S_H^2=(\kappa_3^2/6)\sum_{j,k} H_{jk}^3$,
where the powers are entrywise. In a balanced panel, removing
household and group-by-period effects alone gives
\[
 \sum_{j,k}H_{jk}^3=\frac{(T-1)(T-2)}{T}
   \sum_g\frac{(n_g-1)(n_g-2)}{n_g}
\]
for fixed groups of sizes $n_g$. Two-household groups contribute
zero even after further least squares projection on common regressors.}

\newcommand{\statementQuartic}{%
Under Proposition~\ref{prop:projected}, write $h_j=H_{jj}$. Then
\[
 \frac{dP_s^H}{dP_0^H}=1+s^3S_H+s^4U_H+O_{L^2(P_0^H)}(s^5),
 \qquad U_H=\frac{\kappa_4}{24}\sum_{j=1}^m(r_j^4-6h_jr_j^2+3h_j^2).
\]
If $\mathcal I_H=0$, $H\ne0$ and $\kappa_4\ne0$, the leading
coefficient is quartic and
$\E_0 U_H^2=(\kappa_4^2/24)\sum_{j,k}H_{jk}^4>0$.}

\makeatletter
\newcommand{\localproofanchor}{\phantomsection\protected@edef\@currentlabel{\thesubsection}}
\makeatother
\newcommand{\proofrow}[3]{#1 & #2 & \ref{#3} & \pageref{#3}\\}
\newcommand{\articleDisplaySpacing}{%
  \setlength{\abovedisplayskip}{1.25pt plus 1pt minus 0.5pt}%
  \setlength{\belowdisplayskip}{1.25pt plus 1pt minus 0.5pt}%
  \setlength{\abovedisplayshortskip}{1pt plus 1pt minus 0.5pt}%
  \setlength{\belowdisplayshortskip}{1pt plus 1pt minus 0.5pt}}
\makeatletter
\g@addto@macro\normalsize{\articleDisplaySpacing}
\makeatother
\AtBeginDocument{%
  \lefthyphenmin=3 \righthyphenmin=3
  \hyphenpenalty=50 \exhyphenpenalty=75
  \finalhyphendemerits=10000
  \articleDisplaySpacing

}
\makeatletter
\@ifpackagelater{xr-hyper}{2024/11/04}
  {}
  {}
\renewcommand\section{\@startsection{section}{1}{\z@}%
  {-2.2ex \@plus -.2ex \@minus -.1ex}{1ex \@plus .2ex}{\normalfont\Large\bfseries}}
\renewcommand\subsection{\@startsection{subsection}{2}{\z@}%
  {-1.8ex \@plus -.15ex \@minus -.1ex}{.6ex \@plus .1ex}{\normalfont\large\bfseries}}
\renewcommand\subsubsection{\@startsection{subsubsection}{3}{\z@}%
  {-1.6ex \@plus -.4ex \@minus -.2ex}{.4ex \@plus .1ex}{\normalfont\normalsize\bfseries}}
\makeatother
\newif\ifpreprinttitle
\preprinttitlefalse
\ifpreprinttitle
\newcommand{\paperTitle}{How much can a short panel reveal about inefficiency? Inference in stochastic frontier models with fixed effects}
\newcommand{\paperHeading}{How much can a short panel reveal about inefficiency?\\Inference in stochastic frontier models\\with fixed effects}
\else
\newcommand{\paperTitle}{Incidental Parameters and Singular Information in Panel Stochastic Frontier Models}
\newcommand{\paperHeading}{Incidental Parameters and Singular Information in\\ Panel Stochastic Frontier Models\footnote{\hspace{.01em}An earlier version was available on arXiv under the title ``How much can a short panel reveal about inefficiency? Inference in stochastic frontier models with fixed effects'' (arXiv.2612.20451).}}
\fi
\newcommand{\byline}{%
  \begingroup
  \renewcommand{\thefootnote}{\fnsymbol{footnote}}%
  {\large Xibin Zhang \footnote{\onehalfspacing\footnotesize\hspace{.01em}
    Email: \href{mailto:xibin.zhang@monash.edu}{xibin.zhang@monash.edu}. Address: 900 Dandenong Road, Caulfield East, Victoria 3145, Australia. Telephone: +61 3 99032130.}}\\[2pt]
  Department of Econometrics and Business Statistics, Monash University, Australia%
  \endgroup
  \setcounter{footnote}{0}}

\theoremstyle{ETstatement}
\newtheorem{proposition}{Proposition}
\newtheorem{corollary}{Corollary}
\newtheorem{theorem}{Theorem}
\newtheorem{lemma}{Lemma}[section]
\newtheorem{assumption}{Assumption}
\newcommand{\E}{\mathbb E}
\newcommand{\R}{\mathbb R}
\newcommand{\Var}{\operatorname{Var}}
\newcommand{\Cov}{\operatorname{Cov}}
\newcommand{\TV}{\operatorname{TV}}
\newcommand{\ind}{\mathbf 1}



\hypersetup{pdfauthor={Xibin Zhang},pdftitle={\paperTitle}}

\begin{document}
\begin{center}
{\Large\bfseries \paperHeading\par}
\medskip
\medskip 
\byline\\[2pt]

\medskip 
\today
\end{center}

\medskip
\onehalfspacing
\baselineskip 0.75cm

\noindent\textbf{Abstract.}
Stochastic frontier models measure how far producers fall short of
best practice. In panel data, each producer also has an unobserved
permanent component that must not be mistaken for inefficiency. We
consider a panel data model with $N$ units and $T$ periods, in which
unrestricted unit effects absorb this component. When $T$ is small,
removing these incidental parameters also removes much of the evidence
on inefficiency. This paper derives how much evidence survives and
develops inference that remains valid when little does. We integrate
out the unit effects with respect to Haar measure and obtain the exact
likelihood of the within-unit contrasts. The paper makes three
contributions. First, with Gaussian noise, no confidence region for differences
in efficiency can be guaranteed to shrink faster than $N^{-1/4}$ with
two periods or $N^{-1/3}$ with three or more, even if the original
observations are used. Second, it constructs simulation-based confidence regions that
have finite-sample coverage and attain these rates under half-normal
inefficiency. Third, it shows that the posterior has a non-Gaussian
large-sample limit that depends on the prior. For 171 rice
farms in West Java, zero inefficiency is not rejected, and mean
transitory efficiency is bounded below by 0.79 with three periods and
0.75 with five.

\medskip
\noindent\textbf{Keywords.} Haar measure, invariant likelihood, Monte Carlo tests,
posterior coverage, short panels, weak identification.

\smallskip
\noindent\textbf{JEL classification.} C11, C12, C23, D24.\par

\clearpage
\baselineskip 0.75cm

\section{Introduction}

How precisely can a short panel measure differences in transitory
efficiency? Even a survey of thousands of producers can yield
imprecise comparisons. Each producer brings an unrestricted intercept
that absorbs persistent productivity differences. With two observations,
removing it leaves a single difference. Independent and identically
distributed shocks give that difference a symmetric distribution,
however skewed the shocks themselves may be. A third observation
allows skewness to survive, but additional local period effects can
erase it again. This paper derives the
information left after removing the intercepts and constructs confidence
regions that remain valid when evidence of inefficiency is weak.

Consider a panel data model with \(N\) individuals (or units) and
\(T\) periods. Two problems interact. The first is the incidental
parameter problem of \citet{NeymanScott1948}. As \(N\) grows with
\(T\) fixed, each intercept still rests on only \(T\) observations.
Profiling out the intercepts can distort the score for a common
parameter. Even in a Gaussian model, the profile variance estimator
converges to \((T-1)/T\) times the true variance. More units cannot
remove this discrepancy. The second problem is singular information.
A stochastic frontier combines a one-sided shortfall with symmetric
noise \citep{AignerLovellSchmidt1977,MeeusenVanDenBroeck1977}.
Near full efficiency, noise variance can offset a change in shortfall
variance. Identification then depends on which features of the error
distribution survive elimination of the intercepts.

Research on incidental parameters has examined both the bias
from estimating individual effects and the information available
about common parameters.
\citet{HahnNewey2004} study analytical and jackknife bias
corrections for nonlinear panel models, and \citet{DhaeneJochmans2015}
develop a split-panel jackknife.
\citet{HahnKuersteiner2011} derive a correction for dynamic
nonlinear panels as both dimensions grow, and \citet{KimSun2016}
develop bootstrap corrections for nonlinear fixed effects estimators.
\citet{DhaeneJochmans2016} show that centering the profile score
can leave a global maximization problem. In their autoregression,
the adjusted score is unbiased, yet the adjusted likelihood attains
its supremum only at infinity. \citet{Lancaster2000} and
\citet{FernandezValWeidner2018} review this literature.
At fixed \(T\), \citet{Hahn2001} studies the information bound
for dynamic panel logit with individual effects (see the correction by \citealt{GuHahnKim2023}).
For stochastic frontiers, \citet{Lee1993} derives the nonstandard
likelihood behavior at full efficiency.

\citet{HallinLey2014} obtain sixth- and eighth-root rates for
skewness in singular families. Here the same frontier produces
both rates. Differencing can eliminate an odd moment altogether.
Centering the variance score cannot recover it. The contribution is
to determine which order survives, how the two signals combine on a
mixed calendar, and what this implies for the attainable precision of
an efficiency comparison.

Some models permit exact elimination by conditioning
\citep{Andersen1970} or by invariance
\citep{ChamberlainMoreira2009,Moreira2009}. In more general models,
the weighting measure used to integrate out the effects matters for
inference \citep{Lancaster2002,ArellanoBonhomme2009,SchumannSeveriniTripathi2021}.
For additive intercepts, Lebesgue measure is the Haar measure of
the group of shifts. Haar integration is the foundation of this paper.
Integrating out each intercept gives exactly the joint likelihood of
a complete set of within-unit contrasts, and the result does not
depend on which contrasts are used (Proposition~\ref{prop:haar-main}).
Invariance determines the integrating measure up to a constant.
The incidental parameters are thereby removed without estimating
them. What remains is an invariant experiment with a fixed-dimensional
common parameter at fixed $T$, even if the intercepts depend
arbitrarily on the input histories. We use this experiment to
derive the information bounds and as a benchmark for levels-based
procedures.

The frontier literature provides several ways to construct this
experiment. Early panel models interpreted permanent productivity
differences as inefficiency \citep{SchmidtSickles1984}. With unrestricted
unit effects, persistent inefficiency cannot be separated from other
persistent heterogeneity \citep{Greene2005}. \citet{WangHo2010}
eliminate intercepts under a scaling specification.
\citet{ChenSchmidtWang2014} derive a within likelihood for the
normal--half-normal model, \citet{BelottiIlardi2018} develop estimators
based on first differences, and \citet{BellioGrassetti2024} study
integrated likelihood estimation. \citet{HongKingZhang2026} aggregate Fourier scores to test whether
observed variables shift inefficiency. With two periods, reversing
the sign of the one-sided disturbance leaves the distribution of
the difference unchanged. Its shape can still reveal the magnitude
of inefficiency. How precisely can a short panel distinguish small
efficiency gaps from zero? For interactive effects the
space of shifts must itself be estimated \citep{Zhang2026Invariant}.
In the additive model that space is known. This makes it possible to
derive the information retained by the entire vector of contrasts and
to compare it with what any procedure using the levels can guarantee
uniformly over the intercepts.

The main result links the incidental parameter problem to
survey design. It gives a bound on precision even for procedures
that retain the original observations. Let $s$ denote the ratio of the standard deviations of
inefficiency and composed error. With Gaussian noise, fix the
composed variance and a shortfall law with a finite exponential
moment of its square and nonzero third and fourth cumulants.
The leading likelihood coordinate is $s^4$ for two periods and $s^3$
for longer histories. If most producers appear twice, order
$N^{3/4}$ longer histories can contribute as much local information
as all the two-period histories (Theorem~\ref{thm:unified-panel}).

Additional local period effects can erase that gain. In a two-producer group,
residuals at every period occur in opposite pairs. Their cubic
contributions cancel, whereas fourth powers still add on a nonzero
residual space (Proposition~\ref{prop:projected}).

The target is a pair of differences in expected transitory efficiency
across input histories at the same period-adjusted output contrasts.
The common first-order efficiency loss cancels, leaving differences of
order \(s^2\) at a nonflat frontier. In a balanced panel, the local
scales \(N^{-1/8}\) and \(N^{-1/6}\) for \(s\) thus imply diameter lower
bounds of orders \(N^{-1/4}\) and \(N^{-1/3}\) for confidence regions
for the gaps. The comparison starts at any fixed positive local amplitude
and uses a nearby positive alternative.
Corollary~\ref{cor:levels} extends the bounds to regions based on the
original observations if coverage is uniform over the unrestricted
intercepts. This extension addresses a possible objection to using
contrasts. A procedure can exploit levels at particular intercept
values, but it cannot guarantee a faster rate across all such values.

The distinction between estimation and identification is important.
With the law fixed, refitting every simulated panel and using common
draws over the entire parameter space attains the diameter rate
under half-normality (Theorem~\ref{thm:attain}). If the law can vary,
two shortfalls with the same support and variance can generate
identical two-period contrasts and different three-period gaps
(Proposition~\ref{prop:two-laws}). No increase in the number of
two-period histories resolves this ambiguity. A third period restores
population identification under the endpoint and tail conditions
in that proposition.

The second result concerns the posterior. Singular likelihoods and
weak identification can invalidate Gaussian approximations
\citep{RotnitzkyEtAl2000,AndrewsCheng2012,HoeschLeeMesters2024}.
In frontier models these difficulties are closely related to
stationary points and residual skewness of the wrong sign
\citep{OlsonSchmidtWaldman1980,Waldman1982,HorraceWright2020}.
Bayesian analyses specify priors on the distribution of inefficiency
\citep{VanDenBroeckEtAl1994,KoopOsiewalskiSteel1997,GriffinSteel2004,
TsionasKumbhakar2014,NieParmeterZelenyukZhang2026}.
Results on weak identification and nonregular posteriors
\citep{MoonSchorfheide2012,BochkinaGreen2014,AndrewsMikusheva2022}
suggest that the choice of prior can matter even in large samples.
Theorem~\ref{thm:exact-posterior-limit} shows precisely how a prior
enters the local limit when the frontier, period effects, and composed
scale are estimated. The shape score is orthogonal to the location and
scale scores. The posterior factors asymptotically into a Gaussian law
for the regular parameters and a prior-dependent law for the signal.
The data inform the posterior only through a standardized signal,
which is the leading power of $s$ scaled by its information. A prior
that is flat in $s$ is not flat in this signal. It puts more weight
near zero, and that weight does not vanish as $N$ grows. With three
periods, a prior uniform in \(s\) gives limiting coverage of about
88.2\% for a nominal 95\% upper credible bound at a standardized
signal of two. A prior uniform in the signal itself gives at least
nominal limiting coverage for one-sided upper bounds. For both priors the
coverage of equal-tailed intervals tends to zero as the local signal
approaches zero.

The third set of results gives a frequentist alternative. Simulating contrasts
requires no unit intercept estimates. Applying the same fitting and
scoring rule to each observed and simulated panel yields exchangeable
scores at the generating parameter \citep{Dufour2006}. Inverting these
tests and projecting onto the gaps gives joint finite-sample coverage
conditional on the design under the specified law, even at full
efficiency. A union over a prespecified finite family retains coverage
if it includes the generating law. Each law requires its own gap map
(Theorem~\ref{thm:rank}).

Under heavy tails \citep{WheatSteadGreene2019,SteadWheatGreene2023},
the second-order cancellation that holds for Gaussian noise can
fail (Section~\ref{sec:panel-information}).
The application shows what a short panel of modest size can
deliver. We study 171 rice farms in six villages of West Java
over six periods. The sample, the frontier and two checks
of the model were fixed before any test was computed. With three
and with five periods the fitted model passes a lag test, maximized
over the relative scale and seven noise laws, and a test of the
conditional mean against all third-order input terms. With six
periods the lag test rejects independent noise, and we report that
window as a failure. In the windows that pass, the sine tests
retain zero inefficiency and bound mean transitory efficiency from
below by 0.79 and 0.75.

The remainder of the paper is organized as follows.
Section~\ref{sec:model-and-gaps} presents the model, the Haar-integrated
likelihood and the efficiency gaps. Section~\ref{sec:panel-information}
derives the information orders and the diameter bounds.
Section~\ref{sec:rank-methods} develops rank inference and the posterior
limit. Section~\ref{sec:time-student} examines local period effects.
Sections~\ref{sec:simulation-evidence} and~\ref{sec:applications}
report the simulations and the application, and the last section
concludes. The supplement contains the proofs, derives the Haar
integral for general contrasts with worked examples for two and three
periods, and reports numerical checks and additional simulations for
joint regions and unbalanced panels.

\section{Incidental parameters in a stochastic frontier}\label{sec:model-and-gaps}

Consider a panel data model with $N$ individuals (or units) and
$T$ periods, where the units are independent and $T\ge2$ is fixed.
For unit $i=1,\ldots,N$ in period $t=1,\ldots,T$, let $y_{it}$
denote log output and $x_{it}\in[0,1]$ a continuous input. Conditional
on the input histories, the stochastic production frontier is
\begin{equation}\label{eq:dgp}
 y_{it}=\alpha_i+\gamma_t+g_\beta(x_{it})+\varepsilon_{it},\qquad g_\beta(x)=\log f_\beta(x),\qquad
 \varepsilon_{it}=v_{it}-u_{it}.
\end{equation}
The unit effects $\alpha_i$ are unrestricted and may be related to
the input histories. The common period effects $\gamma_t$ are normalized
by $\gamma_T=0$. The pairs $(v_{it},u_{it})$ are independent across
units and periods and independent of the full input histories. In the
baseline specification the disturbances satisfy
\begin{gather*}
 v_{it}\sim N(0,v^2),\qquad u_{it}=u|z_{it}|,\qquad z_{it}\sim N(0,1),\qquad z_{it}\perp v_{it}.
\end{gather*}
The scales satisfy
\begin{gather*}
 0\leq u\leq\overline u,\qquad 0<\underline v\leq v\leq\overline v.
\end{gather*}
For all comparisons along positive local paths, assume
$\overline u>0$ and $\underline v<\overline v$.
Here $u$ and $v$ denote scales, whereas $u_{it}$ and $v_{it}$
denote disturbances. Since $\alpha_i$ absorbs permanent additive
inefficiency, the targets concern transitory inefficiency $u_{it}$.

\begin{assumption}[Sampling and errors]\label{ass:model}
(i) The units are independent, and unit $i$ is observed at $T_i$
periods with $2\le T_i\le\overline T$ and $\overline T$ fixed. In a balanced
panel $T_i=T$.
(ii) The pairs $(v_{it},u_{it})$ are independent across units and periods
and independent of the full input histories and of the observation pattern.
(iii) $v_{it}\sim N(0,v^2)$.
(iv) $u_{it}=uw_{it}$, where the $w_{it}\ge0$ are draws from a fixed law
$F$ with variance $\sigma_F^2>0$, independent of $v_{it}$. In the baseline
specification $F$ is the standard half-normal law, $w_{it}=|z_{it}|$.
(v) The unit effects $\alpha_i$ are unrestricted and may depend on the
input histories.
\end{assumption}

\subsection{Frontier and within-unit contrasts}\label{sec:model}

For distinct fixed slopes $a_1,a_2>0$, use the output-level frontier
\begin{equation}\label{eq:frontier}
\begin{gathered}
 f_\beta(x)=(1+a_1x)^{\beta_1}(1+a_2x)^{\beta_2},\qquad
 \beta\in\mathcal B=\{(b_1,b_2): b_1,b_2\geq0,\ b_1+b_2\leq1\}.
\end{gathered}
\end{equation}
The baseline level $f_\beta(0)$ is one. Define the logarithmic
derivative of each factor by $s_j(x)=a_j/(1+a_jx)$. Differentiation
and the Cauchy--Schwarz inequality give
\begin{align*}
 f_\beta'/f_\beta&=\sum_j\beta_j s_j\geq0,\\
 f_\beta''/f_\beta&=\bigl(\textstyle\sum_j\beta_j s_j\bigr)^2-\sum_j\beta_j s_j^2
 \leq\bigl(\textstyle\sum_j\beta_j-1\bigr)\sum_j\beta_j s_j^2\leq0 .
\end{align*}
The simplex gives a flat frontier at $\beta=0$, affine frontiers
at the other vertices, and strict concavity in the interior. The two
coefficients vary curvature while preserving monotonicity and concavity
throughout the input interval.

\begin{assumption}[Parameter space]\label{ass:space}
The scales satisfy $0\le u\le\overline u$ and
$\underline v\le v\le\overline v$, with $\overline u>0$ and
$0<\underline v<\overline v$. The frontier is \eqref{eq:frontier} with
distinct fixed slopes $a_1,a_2>0$ and $\beta\in\mathcal B$. The period
effects are unrestricted apart from $\gamma_T=0$.
\end{assumption}

A full set of within-unit contrasts removes the unit effect for
any $T$. Let $Q_T$ be a $(T-1)\times T$ matrix satisfying
\begin{gather*}
 Q_T\ind_T=0,\qquad Q_TQ_T^\top=I_{T-1}.
\end{gather*}
Its null space is
exactly $\operatorname{span}(\ind_T)$, so two histories give
the same contrasts precisely when they differ by a common shift.
Stack $y_{it}$,
$\gamma_t$, and $\varepsilon_{it}$ into the period vectors $y_i$, $\gamma$,
and $\varepsilon_i$. Write $\delta_T=Q_T\gamma$ and let $B_{i,T}$ be the
matrix obtained by applying $Q_T$ to the two columns
$\log(1+a_jx_{it})$. The model for the contrasts is
\[
 Q_Ty_i=\delta_T+B_{i,T}\beta+Q_T\varepsilon_i.
\]
The contrast errors have mean zero because the level errors have
a common mean. When the stacked design with blocks
$(I_{T-1},B_{i,T})$ has full column rank, the mean identifies
$\delta_T$ and $\beta$. The normalization $\gamma_T=0$ then
determines the period effects from $\delta_T$.

\subsection{Haar integration of the incidental parameters}\label{sec:haar-integration}

Each unit has its own intercept, so the dimension of the nuisance
vector $(\alpha_1,\ldots,\alpha_N)$ grows with $N$. Each of its
coordinates shifts just one unit's output history.
Write
\[
 \mu_{it}=\gamma_t+g_\beta(x_{it})
\]
and let
$\mu_i$ be the vector of the $\mu_{it}$ over the periods of unit $i$,
so that
\[
 y_i=\alpha_i\ind_T+\mu_i+\varepsilon_i.
\]
Let $f_\varepsilon$
denote the density of $\varepsilon_{it}$. Given the inputs, the
density of $y_i$ at $y\in\R^T$ is
\begin{equation}
 p(y\mid\alpha_i)=\prod_{t=1}^T
 f_\varepsilon(y_t-\mu_{it}-\alpha_i).
 \label{eq:full-density}
\end{equation}
A change from $\alpha_i$ to $\alpha_i+a$ is the same as the shift
$y\mapsto y+a\ind_T$ of the data, and it leaves the structural
parameters $(\gamma,\beta,u,v)$ unchanged. The shifts form the
additive group of real numbers. On a locally compact Hausdorff group,
a left Haar measure is a nonzero regular Borel measure, finite on
compact sets and invariant under left translation. It is unique
up to a positive constant. On the additive real line this measure
is Lebesgue measure $da$ \citep{Haar1933,Eaton1989}.
Integrating \eqref{eq:full-density} against this Haar measure gives the
unit's contribution to the integrated likelihood,
\begin{equation}
 \ell_H(y)=\int_{\R}\prod_{t=1}^T
 f_\varepsilon(y_t-\mu_{it}-a)\,da ,
 \label{eq:haar-integrated-main}
\end{equation}
and the Haar-integrated likelihood of the panel is the product of
$\ell_H(y_i)$ over the units.

\begingroup\widowpenalty=10000
\begin{proposition}[Haar integration removes the incidental parameters]
\label{prop:haar-main}
\statementHaarMain
\end{proposition}
\endgroup
\nopagebreak[4]
\begingroup\interlinepenalty=10000
\noindent{\em Proof.} Put $e=y-\mu_i$, $z=Q_Te$ and $\bar e=T^{-1}\ind_T^\top e$. Translation of $y$ is
absorbed by a change of the integration variable; bounding $T-1$
factors by $M_f$ and integrating the remaining density proves
part~(a). The orthogonal map $e\mapsto(z,\sqrt T\bar e)$ has unit
Jacobian. Integrating its last coordinate and setting
$m=\bar e-a$ yields $p_{Q_T}(z)=\sqrt T\ell_H(y)$. For any
full-rank contrast $C$, $C=(CQ_T^\top)Q_T$ and
$|\det(CQ_T^\top)|=\sqrt{\det(CC^\top)}$, proving part~(c).
Finally, histories have identical contrasts exactly when they lie
on the same shift orbit. Every invariant statistic therefore
depends only on the contrasts, whose conditional law is free of
the intercepts.
See~Appendix~\hyperref[proofstart:haar-main]{\ref*{app:proof:haar-main}}.\par
\endgroup

Note that Lemma~\ref{lem:haar-weight} in Appendix~\ref{app:haar-weight}
shows that invariance determines the integrating measure up to a
positive constant. Even a single Gaussian error law suffices.

The product of the integrals is $T^{-N/2}$ times the joint
contrast density. Each integral is constant along a line. The
probability model is on the maximal invariant
\citep[Chap.~6]{LehmannRomano2005}. The contrast score is centered
when differentiation under the integral is valid.

\medskip
\noindent\textbf{The incidental parameter bias in a submodel.}
At $u=0$, hold $\mu_i$ fixed and write
\begin{gather*}
 \lambda_v=v^2,\qquad W_i=\|Q_T(y_i-\mu_i)\|^2.
\end{gather*}
Maximizing over $\alpha_i$ and using
the contrast density give the following log likelihoods, up to
constants independent of $\lambda_v$,
\begin{equation}\label{eq:profile-vs-haar}
 \ell_{p,i}=-\tfrac{T}{2}\log\lambda_v-W_i/(2\lambda_v),\qquad
 \ell_{c,i}=-\tfrac{T-1}{2}\log\lambda_v-W_i/(2\lambda_v).
\end{equation}
Both use the same residual sum of squares. Since
$W_i/\lambda_v\sim\chi^2_{T-1}$, the expected profile score for
$\lambda_v$ is $-1/(2\lambda_v)$ per unit, whereas the contrast
score has mean zero. The unrestricted profile variance estimator
$\sum_i W_i/(NT)$ converges to $(1-1/T)\lambda_v$.
The contrast estimator divides by $N(T-1)$ and is unbiased when
$\mu_i$ is known.
This is the Neyman--Scott calculation in the frontier model
\citep{NeymanScott1948}. It also clarifies the relation to
profile likelihood corrections. In nonlinear panels,
\citet{Schumann2023} uses expected quantities to derive first-
and second-order corrections as both dimensions grow. In this
Gaussian submodel, adding $\tfrac12\log\lambda_v$ per unit
to the profile log likelihood gives the contrast log likelihood
exactly at every $T$. That adjustment accounts for the lost
degree of freedom. The information about the one-sided component
still depends on the shape of the contrast distribution.

Appendix~\ref{app:haar} derives the Haar integral and Jacobian
for general contrasts. First and successive differences both
give $\det(CC^\top)=T$, and deleting one deviation from the unit
mean gives $1/T$. Thus under the same error law the within
likelihood of \citet{ChenSchmidtWang2014} is proportional to the
integrated likelihoods of \citet{BellioGrassetti2024} and
\citet{HongKingZhang2026}. Multiplying overlapping marginal
densities can destroy this equivalence. Reference simulations
can always set the intercepts to zero by part (d).

In the normal--half-normal model, let
\begin{gather*}
 \lambda=(u^2+v^2)^{1/2},\qquad k=u/(v\lambda),
\end{gather*}
and write $\phi$ and $\Phi$ for the standard
normal density and distribution function. The composed error has
density
\[
 f_\varepsilon(e)=2\phi(e/\lambda)\Phi(-ke)/\lambda,
\]
which
is bounded by $2/(\lambda\sqrt{2\pi})$, and \eqref{eq:haar} reduces
to a one-dimensional Gaussian integral for every $T$
(Appendix~\ref{app:haar:explicit}).

An intercept absorbs permanent inefficiency and any other fixed
additive component (Appendix~\ref{app:haar:price}). Contrasts also
remove the common error mean. In the half-normal model this mean
can still be inferred if the shape identifies $u$. A contrast
$q^\top\varepsilon_i$ has third cumulant
$(\sum_tq_t^3)\kappa_3(\varepsilon_{it})$.
Appendix~\ref{app:haar:worked} evaluates the two- and three-period
integrals. With two periods the sole contrast is proportional to
$\varepsilon_{i1}-\varepsilon_{i2}$, symmetric by independence and
identical distributions. Its third cumulant vanishes. With Gaussian
noise and fixed composed variance the first possible shape signal
is fourth order in the inefficiency scale. Three zero-sum weights
can have a nonzero sum of cubes and thus retain skewness. Appending
zeros extends this contrast to any longer panel.

The simulation argument also applies to other error laws and
unbalanced panels under the conditions in Appendix~\ref{app:haar:general}.

In the following basis, the first row compares periods 2 and 3. The
second compares their average with period 1 after rescaling and
retains skewness when the level errors are skewed.
\[
 Q=\begin{pmatrix}
 0&1/\sqrt2&-1/\sqrt2\\
 -2/\sqrt6&1/\sqrt6&1/\sqrt6
 \end{pmatrix}.
\]
The rows sum to zero and are orthonormal. With this basis, write
\begin{gather*}
 Q\ind_3=0,\qquad QQ^\top=I_2,\qquad \delta=Q\gamma,\qquad B_i=B_{i,3}.
\end{gather*}
The three-period model is
\begin{equation}
 Qy_i=\delta+B_i\beta+Q\varepsilon_i. \label{eq:contrast}
\end{equation}
Assume that the stacked design $D$ with row blocks $(I_2,B_i)$ has full
column rank. This requires variation in the within-unit basis functions after
accounting for the period effects.

The first three cumulants of a standard half-normal draw are
\begin{gather*}
 c_1=\sqrt{2/\pi},\qquad c_2=1-2/\pi,\qquad c_3=c_1(4/\pi-1).
\end{gather*}
The second component $R_i$ of $Q\varepsilon_i$ satisfies
\begin{equation}\label{eq:scale-id}
\begin{gathered}
 \Var(R_i)=v^2+c_2u^2,\qquad \E R_i^3=c_3u^3/\sqrt6.
\end{gathered}
\end{equation}
Indeed, it is a unit-norm contrast of independent errors with variance
$v^2+c_2u^2$ and third cumulant $-c_3u^3$. The cubes of its weights
sum to $-1/\sqrt6$. Thus the invariant distribution identifies both scales,
including the boundary value $u=0$.

\subsection{Haar-integrated Bayesian posterior}\label{sec:haar-posterior}

For three periods, independence across units turns the density in \eqref{eq:haar} with $Q_3=Q$
into a product likelihood. The unknown parameter
$\theta=(\delta,\beta,u,v)$ includes the two period contrasts
$\delta$. Write
\begin{equation}\label{eq:haar-likelihood}
 L_H(\theta)=\prod_{i=1}^N p_Q(Qy_i-\delta-B_i\beta;u,v).
\end{equation}
Let $Qy=(Qy_i)_{i=1}^N$ denote the contrast sample and let $x$
collect the input histories. Given a proper prior $\pi_H$ on
$\theta$, the invariant posterior is
\begin{equation}\label{eq:haar-posterior}
 \Pi_H(d\theta\mid Qy,x)=
 \frac{L_H(\theta)\pi_H(d\theta)}{\int L_H(t)\pi_H(dt)}.
\end{equation}
Appendix~\ref{app:haar:bayes} obtains the same posterior by integrating
out the intercepts under flat measures. A common shift leaves each
unit's contrasts unchanged. Permanent inefficiency is therefore
inseparable from the intercept, and \eqref{eq:gaps} concerns
transitory inefficiency. Appendix~\ref{app:haar:use} explains
how these identities enter the information bound, posterior limit,
and simulation tests.

For example, let $\beta$ be uniform on $\mathcal B$ and the entries
of $\delta$ be $N(0,\tau_\delta^2)$. Take uniform priors on
$(0,\overline u)$ and $(\underline v,\overline v)$ for $u$ and
$v$, respectively. Take these priors to be mutually independent
with positive finite hyperparameters. Neither
$u=0$ nor the flat frontier has prior mass. Since the likelihood
is positive, both gaps are positive with posterior probability one.
This alone cannot distinguish a small gap from zero. The distribution
of $d(\beta,u,v)$ and the repeated-sampling coverage of its credible
regions address precision.

\begin{proposition}[Haar-invariant posterior]
\label{prop:haar-posterior}
\statementHaarPosterior
\end{proposition}
\nopagebreak[4]
\begingroup\interlinepenalty=10000
\noindent{\em Proof.} Conditional on $w_i=(|z_{it}|)_{t=1}^3$, the contrast
error is $N(-uQw_i,v^2I_2)$. Its mixed density satisfies
$0<p_Q(z;u,v)\le(2\pi\underline v^2)^{-1}$, so
$0<\int L_H\,d\pi_H\le(2\pi\underline v^2)^{-N}$ for any proper
prior on the stated space, including one with mass at zero.
For $\widetilde Q=AQ$, orthogonality gives
$p_{\widetilde Q}(Az;u,v)=p_Q(z;u,v)$.
Pushing the prior forward under $(\delta,\beta,u,v)\mapsto
(A\delta,\beta,u,v)$ therefore preserves both the normalizer
and the marginal posterior of $(\beta,u,v)$. Its gap image is
unchanged as well.
See~Appendix~\hyperref[proofstart:haar-posterior]{\ref*{app:proof:haar-posterior}}.\par
\endgroup

Thus the integrated and within likelihoods give the same posterior
efficiency comparisons for the same contrast sample once the prior on
period effects is transformed with the coordinates
\citep{ChenSchmidtWang2014,BellioGrassetti2024,HongKingZhang2026}.

For computation, put
\begin{gather*}
 z=Qy_i-\delta-B_i\beta,\qquad \lambda=(u^2+v^2)^{1/2},\qquad k=u/(v\lambda).
\end{gather*}
Completing the
square in \eqref{eq:haar} gives
\begin{equation}\label{eq:haar-quadrature}
\begin{gathered}
 p_Q(z;u,v)=\frac{8e^{-\|z\|^2/(2\lambda^2)}}{2\pi\lambda^2}
 \E_{A}\!\left[\prod_{t=1}^3
 \Phi\{-k((Q^\top z)_t+A)\}\right],\\
 A\sim N(0,\lambda^2/3).
\end{gathered}
\end{equation}
The identity
\[
 \sum_t((Q^\top z)_t+m)^2=\|z\|^2+3m^2
\]
explains why
only one Gaussian integral remains. Numerical quadrature evaluates this expectation separately for each unit.
A sampler then draws only the common parameters. The fitted example in
Appendix~\ref{app:further-monte-carlo} checks quadrature accuracy
where the posterior places appreciable mass.

\subsection{Benchmark efficiency gaps}\label{sec:targets}

To compare panels of different lengths, the analysis fixes the same
three-period benchmark throughout. Consider three input histories
$(x,x_0,x_0)$ with $x\in\{x_-,x_0,x_+\}$ and $x_-<x_0<x_+$.
The histories differ only at the first period. The comparison holds
$Q(y_i-\gamma)$ fixed at zero, so period-adjusted output is constant across the
three periods. Let $e_1$ select the first period. The frontier increment
and the corresponding restriction on the errors are
\[
 h=g_\beta(x)-g_\beta(x_0),\qquad Q\varepsilon_i=-hQe_1.
\]
Write
\[
 T(h;u,v) = \E\bigl[e^{-u_{i1}}\mid \varepsilon_{i2}-\varepsilon_{i1}=h,\
                  \varepsilon_{i3}-\varepsilon_{i1}=h\bigr].
\]
This expectation predicts period-1 transitory efficiency from the
invariant data at the benchmark. The period effects determine the
adjustment in \eqref{eq:contrast}. Once the adjusted output contrasts
are fixed, the target depends on the frontier increment and the two
error scales.
Let
\begin{gather*}
 b(x)=(\log(1+a_jx))_{j=1}^2,\quad h_-=\{b(x_0)-b(x_-)\}^\top\beta,\quad
 h_+=\{b(x_+)-b(x_0)\}^\top\beta.
\end{gather*}
The target pair is
\begin{equation}
 d(\beta,u,v)=
 \bigl(T(-h_-;u,v)-T(0;u,v),\
       T(0;u,v)-T(h_+;u,v)\bigr)^\top .\label{eq:gaps}
\end{equation}

\Needspace{9\baselineskip}
\begin{proposition}[Ordering and local expansion of the gaps]
\label{prop:gap}
\statementGap
\end{proposition}
\nopagebreak[4]
\begingroup\interlinepenalty=10000
\noindent{\em Proof.} Given the two differences $(h,h)$, the first error has
density $g_h(e)\propto f_\varepsilon(e)f_\varepsilon(e+h)^2$.
Strict log concavity makes $g_{h'}(e)/g_h(e)$ strictly decreasing
in $e$ for $h'>h$. Meanwhile, the conditional density of
inefficiency at $e'>e$ relative to that at $e$ is proportional to
$\exp\{-(e'-e)u_{i1}/v^2\}$. Thus expected efficiency increases
with $e$ and decreases with $h$. Dominated convergence gives
continuity; at $u=0$ efficiency is one. Monotonicity and
$0<T(h;u,v)\le1$ give the stated gap bounds.
For the expansion, condition on $Q\varepsilon_i=r=-hQe_1$
and reweight the half-normal draws by their Gaussian contrast
density. Taylor expansion of the numerator and denominator gives
\[
 T(h;u,v)=1-c_1u+u^2/2-2c_2u^2h/(3v^2)+O(u^3).
\]
The covariance driving the last term is
$\Cov(w_1,r^\top Qw)=c_2(Q^\top r)_1=-2c_2h/3$.
Gaussian tails, bounded increments and $v\ge\underline v$
make the remainder uniform. Subtracting the benchmark values
cancels the common terms.
See~Appendix~\hyperref[proofstart:gap]{\ref*{app:proof:gap}}.\par
\endgroup

The first-order loss in conditional efficiency is common to all three
histories. It cancels in both comparisons, leaving gaps of order
$u^2$ at a nonflat frontier. In particular, the sum $d_1+d_2$
compares the low and high input histories directly. Monotonicity
allows the endpoints of an interval of frontier increments to
determine the extreme values of each gap at fixed scales.

Let $\ell(e)=\E[\exp(-u_{i1})\mid\varepsilon_{i1}=e]$.
Given the two error differences, the density of the first error is
proportional to $f_\varepsilon(e)f_\varepsilon(e+h)^2$.
Averaging $\ell(e)$ against this density gives
\begin{equation}
 T(h;u,v)=
 \frac{\int_{\R} \ell(e) f_\varepsilon(e) f_\varepsilon(e+h)^2\,de}
      {\int_{\R} f_\varepsilon(e) f_\varepsilon(e+h)^2\,de}.
 \label{eq:ratio}
\end{equation}
Writing the integrands as products of normal densities and distribution
functions yields a uniform quadrature bound for the simulated designs.
Appendix~\ref{sec:projectionproof} derives this bound and shows how
it enters the projection.

The benchmark always involves three draws. When only two periods are
observed, the third draw is hypothetical and follows the same law.
The comparison across panel lengths therefore changes the information
available to estimate a fixed target.

\section{Information and panel length}\label{sec:panel-information}

Varying inefficiency at fixed noise variance changes both the variance
and shape of the composed error. Fixing the composed variance isolates
shape. The local experiment treats the composed scale, frontier, and
period effects as known. Its lower bound carries over when they must be
estimated if coverage holds along the same paths.

The model and benchmark histories are those of
Section~\ref{sec:model-and-gaps}, with $u_{it}=uw_{it}$.
The variables $w_{it}\geq0$ are independent draws from a fixed
law $F$, independent of the Gaussian $v_{it}$ and the input design.
Write
\begin{gather*}
 \mu_F=\E w,\qquad \sigma_F^2=\Var(w)>0,
\end{gather*}
and let
$\kappa_3,\kappa_4$ be the third and fourth cumulants of
$(w-\mu_F)/\sigma_F$. 
\begin{assumption}[Shortfall law]\label{ass:law}
The law $F$ is known and satisfies $\E\exp(aw^2)<\infty$ for some
$a>0$. Its standardized cumulants satisfy $\kappa_3\ne0$ and
$\kappa_4\ne0$.
\end{assumption}

\noindent The moment condition includes bounded and half-normal laws. The analysis conditions on input histories and an observation pattern
that leave this error law unchanged.

For a history of length $T_i\in\{2,\ldots,\overline T\}$, let
$Q_i$ be an orthonormal within-unit contrast matrix. Set
\begin{gather*}
 \omega^2=v^2+u^2\sigma_F^2,\qquad s=u\sigma_F/\omega .
\end{gather*}
At fixed $\omega$, let $d_F$ denote the gap pair in
Section~\ref{sec:targets} with $w$ replacing the half-normal variable.
The three-period benchmark is held fixed across panel lengths.

For independent units observed at two or more periods, write
\begin{gather*}
 n_2=\#\{i:T_i=2\},\qquad n_+=\#\{i:T_i\geq3\}.
\end{gather*}
Define the information per unit and the group totals by
\begin{equation}\label{eq:general-information}
\begin{gathered}
 \mathcal I_2=\frac{\kappa_4^2}{96},\qquad \mathcal I_T=\frac{\kappa_3^2}{6}\frac{(T-1)(T-2)}{T}\quad(T\geq3),\\
 C_N=\sum_{T_i\geq3}\mathcal I_{T_i},\qquad K_N=n_2\mathcal I_2.
\end{gathered}
\end{equation}
With both cumulants nonzero, the null mean squared deviation of the
likelihood ratio from one is of order $s^6$ for histories with at
least three periods and $s^8$ for two periods. Combining these terms
defines the local scale $r_N>0$ by
\[
 C_Nr_N^6+K_Nr_N^8=1.
\]
The corresponding weights are
\begin{gather*}
 a_N=C_N^{1/2}r_N^3,\qquad b_N=K_N^{1/2}r_N^4.
\end{gather*}
If a group is absent, its contribution is zero.
At a fixed composed scale $\omega_0$, write
\begin{gather*}
 q_{it}=Q_ie_t,\qquad z_i=Q_i\varepsilon_i/\omega_0,
\end{gather*}
where
$e_t$ selects the corresponding period in the observed history.
Define the leading shape scores by
\begin{gather*}
 P_2(z)=\frac{\kappa_4}{48}(z^4-6z^2+3),\qquad P_{T_i}(z)=-\frac{\kappa_3}{6}
             \sum_{t=1}^{T_i}(q_{it}^{\top}z)^3,\quad T_i\geq3.
\end{gather*}
The standardized group scores are
\begin{gather*}
 Z_{3,N}=C_N^{-1/2}\sum_{T_i\geq3}P_{T_i}(z_i),\qquad Z_{4,N}=K_N^{-1/2}\sum_{T_i=2}P_2(z_i).
\end{gather*}
Set a score to zero when its group is absent.

\begin{assumption}[Local paths]\label{ass:local}
The frontier is nonflat, $\beta\ne0$, so that $(h_-,h_+)\ne0$. Along the
local paths the frontier, the period effects and the composed scale
$\omega_0\in(\underline v,\overline v)$ are held fixed.
\end{assumption}

\begin{theorem}[Information and gap separation across panel lengths]
\label{thm:unified-panel}
\statementUnifiedPanel
\end{theorem}


\noindent{\em Proof.} Write the standardized errors as
$\sqrt{1-s^2}G_i+sA_i$, where $\E A_i=0$ and $\Cov(A_i)=I$.
The exponential moment and fixed maximum history length justify
the Hermite expansions in $L^2$; degrees one and two vanish,
and symmetry removes all odd degrees for $T_i=2$.
The leading coefficients are $s^3P_{T_i}$ and $s^4P_2$,
with squared norms $\mathcal I_{T_i}$ and $\mathcal I_2$.
At $s=cr_N$ the total squared remainder is
$O(n_+r_N^8+n_2r_N^{12})=o(1)$.
Independence and the quadratic expansion of the log ratio
give the displayed local experiment. Lyapunov's theorem and
Le~Cam's third lemma establish the Gaussian limits and mean shifts for
scores with positive limiting weights.
For any fixed $c>0$ compare $c$ with $c'=c+\delta$.
The product second-moment bound makes both likelihood ratios
uniformly integrable. Their joint limit gives the total variation
distance $2\Phi(\|\mu(c')-\mu(c)\|/2)-1$ along each convergent
weight subsequence, where $\mu(x)=(ax^3,bx^4)^\top$.
A small fixed $\delta>0$ makes this less than $\epsilon$
uniformly in the limiting weights. The gaps differ in norm by
$\tfrac23(c'^2-c^2)\|(h_-,h_+)\|r_N^2+O(r_N^3)$.
Coverage transfer and the union bound yield the diameter
probability. The defining equation for $r_N$ gives the transition at
$C_N\asymp K_N^{3/4}$.
See~Appendix~\hyperref[proofstart:unified-panel]{\ref*{app:proof:unified-panel}}.\par


For a balanced two-period panel the likelihood first changes at
order $s^4$, so a change of order $N^{-1/8}$ in $s$ produces
a gap of order $N^{-1/4}$. With a fixed positive fraction of longer
histories the corresponding orders are $N^{-1/6}$ and $N^{-1/3}$.
The distinction persists when the proportion of longer histories
vanishes. For example, if $n_2$ is of order $N$, the two groups
contribute at the same order when $n_+$ is of order $N^{3/4}$.

The comparison starts at any fixed positive amplitude and uses
a nearby positive alternative. It requires no coverage at zero.
The constant may depend on the amplitude and the tolerance.
The interior condition on $\omega_0$ ensures that the compensating
change in the noise variance remains feasible along both paths.
In the half-normal model, exact inversion of the two-sided
shape tests attains these local orders under the design and simulation
conditions of Theorem~\ref{thm:attain}. With mixed
histories the corresponding rate depends on the relative sizes of
the two groups. Rank calibration alone does not guarantee that the diameter shrinks. For example, a constant score accepts
the entire parameter space for every sample size.

\subsection{Can the original observations improve the rate?}\label{sec:levels}

Theorem~\ref{thm:unified-panel} restricts the region to be invariant.
An investigator who uses the unit means as well as the contrasts
might hope to obtain a smaller region. The next result specifies
the sense in which the unrestricted intercepts preclude a uniform
improvement. Write $P^Y_{c,\boldsymbol\alpha,N}$ for the law of all observations
on the same path, with intercept vector
$\boldsymbol\alpha=(\alpha_1,\ldots,\alpha_N)^\top$, and let $d_N(c)$
denote the corresponding gap pair.

\begin{corollary}[Uniform coverage over the incidental parameters]
\label{cor:levels}
\statementLevels
\end{corollary}
\nopagebreak[4]
\begingroup\interlinepenalty=10000
\noindent{\em Proof.} Use the invertible coordinates consisting of each unit's
contrasts and mean $m_i=\alpha_i+\bar\varepsilon_i$.
Mix the fixed intercepts independently and uniformly on
$[-M_N,M_N]$, with $M_N/N\to\infty$. Given the errors, replacing the translated
uniform means by independent uniforms costs at most
$\sum_i|\bar\varepsilon_i|/(2M_N)$ in total variation.
Averaging gives $O(N/M_N)$ even if means and contrasts are dependent.
The mixtures on the two positive paths are therefore within
$\epsilon+o(1)$ by Theorem~\ref{thm:unified-panel}.
Uniform coverage transfers to the mixtures. The same two-gap
event then has probability at least $1-2\alpha-\epsilon-o(1)$.
The supremum over fixed intercept vectors is at least this
mixture probability, giving the worst-case bound.
See~Appendix~\hyperref[proofstart:levels]{\ref*{app:proof:levels}}.\par
\endgroup

Coverage must hold for every intercept vector along each positive path.
The diameter bound concerns the worst case, allowing greater precision
at particular intercepts or under distributional restrictions. The
averaging argument imposes no such restriction.

\subsection{When a leading cumulant vanishes}

Nonnegativity of $w$ does not ensure either nonzero cumulant.
For $w\sim\operatorname{Unif}(0,1)$, $\kappa_3=0$ and the
first non-Gaussian signal at three periods is fourth order.
For a second example, let $w=1+B$, where $B$ is Bernoulli
with success probability
\[
 \Pr(B=1)=(1-1/\sqrt3)/2.
\]
The fourth cumulant then vanishes, and the two-period signal begins
at sixth order. Both examples satisfy
the exponential-moment condition. In these cases the
corresponding local gap separations are $N^{-1/4}$ and
$N^{-1/6}$, respectively.

The finite-sample procedure below can be calibrated for any fixed
simulation law. Its computed implementation and the
application use half-normal inefficiency. A union over a fixed
set of candidate laws gives a confidence set under the condition
that the generating law belongs to that set. Uniform rates over
a class whose cumulants approach zero require additional analysis.

\medskip
\noindent{\bf Why Gaussian noise matters.} For independent centered unit-variance contrasts $V,A$, let
$Y_s=\sqrt{1-s^2}V+sA$ and $\phi$ be the characteristic function of
$V$. Expanding the product of the two characteristic functions at
fixed $t$ gives
\[
 \phi_{Y_s}(t)-\phi(t)=-\tfrac12s^2\{t\phi'(t)+t^2\phi(t)\}+o(s^2).
\]
The coefficient vanishes for Gaussian noise. For the standardized
difference of two variance-one $t_3$ draws, let $z=|t|/\sqrt2$.
Then $\phi(t)=(1+z)^2e^{-2z}$, so the coefficient equals
$-t^2\phi(t)z/\{2(1+z)\}$. Its ratio to the log-scale derivative
$t\phi'(t)$ is $z/2$ for $t\ne0$. A single change of scale cannot
cancel this term at all frequencies. The characteristic function, a
bounded statistic, therefore changes at second order. This does not
imply an efficiency bound for Student noise. Appendix~\ref{app:tail-case} explains the separate
role of the inefficiency tail.

\subsection{The half-normal case and a matching region}
With three periods and half-normal shortfalls, $C_N=N\mathcal I_3$ and
$K_N=0$, so $r_N=(N\mathcal I_3)^{-1/6}$. Substituting
$s=\sqrt{c_2}u/\omega_0$ in Theorem~\ref{thm:unified-panel} gives
shortfall scales of order $N^{-1/6}$ and a diameter bound of order
$N^{-1/3}$ for the gap pair.

A construction for arbitrary fixed observation calendars shows that
the diameter rate is attainable. Fit the stacked contrast regression
by least squares. Write $R_\beta$ for the triangular factor of the
frontier regressors after removing the period regressors, $\widehat q$
for residual sum of squares per residual degree of freedom, and
$\widehat Z_{j,N}$ for the group scores evaluated at fitted residuals
divided by $\sqrt{\widehat q}$. Set
\[
 S_N=a_N\widehat Z_{3,N}+b_N\widehat Z_{4,N},\qquad
 L_N=\|R_\beta(\widehat\beta-\beta)/\omega\|^2+
          N\log^2(\widehat q/\omega^2).
\]
Simulate and refit $B_N$ independent panels using the same innovations
across candidates. Keep candidates passing an upper-tail rank test of
$L_N$ at $\eta_N$ and both tails of $S_N$ at $(\alpha-\eta_N)/2$
each. Count ties in the tail. A component with allocation below
$1/(B_N+1)$ never rejects. Project survivors onto the gap pair.

\begin{assumption}[Design and reference simulations]\label{ass:design}
(i) The rows of the contrast design are uniformly bounded, the
normalized period block has fixed dimension and full rank, and at each
sample size the stacked contrast regression has full column rank and
positive residual degrees of freedom.
(ii) $\liminf_N\lambda_{\min}(R_\beta^\top R_\beta/N)>0$.
(iii) The $B_N$ reference panels are independent of the data and use
the same innovations at every candidate, with $0<\eta_N<\alpha$,
$\eta_N\to0$, $\sqrt N\eta_N\to\infty$ and $B_N\eta_N\to\infty$.
\end{assumption}

\begin{theorem}[Attainable local width]\label{thm:attain}
\statementAttain
\end{theorem}
\nopagebreak[4]
\begingroup\interlinepenalty=10000
\noindent{\em Proof.} At the generating parameter, refitting data and reference
panels makes each inclusive rank valid. The three tail allocations
sum to $\alpha$. For the width, common innovations express every
unfitted reference score as a polynomial in
$(s,\sqrt{1-s^2})$ with drift
$D_N^*(s/r_N)=a_N^2(s/r_N)^3+b_N^2(s/r_N)^4$.
Bounded coefficient moments, the fixed-rank fit and scale
standardization give
\[
 \sup_s|S_N^*(s)-D_N^*(s/r_N)|=O_p(1).
\]
Locally the fitting error is $o_p(1)$, so
Theorem~\ref{thm:unified-panel} gives the stated normal limit.
Markov's inequality controls the fraction of reference paths
with large uniform errors; hence acceptance forces the drift
to be tight. Since $D_N^*(c)\ge c^3$ for $c\ge1$,
every survivor has $s=O_p(r_N)$ uniformly.
The compact simplex bounds the increments and
Proposition~\ref{prop:gap} gives $\|d\|\le Cs^2$ uniformly near
zero. Twice the largest surviving norm bounds the diameter.
The location rank separately localizes the nuisance parameters.
See~Appendix~\hyperref[proofstart:attain]{\ref*{app:proof:attain}}.\par
\endgroup

The weights use the likelihood direction at unit amplitude. For two
amplitudes the direction is proportional to
$(a(c_1^3-c_0^3),b(c_1^4-c_0^4))$. Rate attainment gives no common
power envelope across these comparisons.

\section{Rank inference and posterior coverage}\label{sec:rank-methods}

At the generating parameter, observed and simulated contrasts have
the same conditional law. Even with a nearly flat likelihood, ranks
can thus use residuals, coefficient estimates, or posterior summaries
if every panel is scored alike. The confidence region must include
the gaps for every accepted parameter, including values between grid
points. The argument also covers two-sided joint regions and different
panel lengths. When units leave after two periods, the appropriate
reference distribution depends on the retention mechanism.

\subsection{Joint rank calibration and projection}\label{sec:inference}

Stack the observed three-period contrasts in $y^c$ and let $D=AR$
be the thin QR factorization of the design, with the two period columns
ordered first. Assume $2N>4$ so that the residual variance has positive
degrees of freedom. Let $R_\beta$ be the lower-right $2\times2$
block of $R$. Define
\begin{gather*}
 \widehat z=A^\top y^c,\qquad e=y^c-A\widehat z,\qquad \widehat q=\frac{\|e\|^2}{2N-4},\qquad \widehat s=\frac{N^{-1}\sum_i e_{i,2}^3}{\widehat q^{3/2}},
\end{gather*}
where $e_{i,2}$ is the second residual contrast for unit $i$. Here
$\widehat q$ estimates the composed variance and $\widehat s$ denotes
residual skewness. Neither estimates the local signal $q$ or the relative
scale $s$ directly. The scale
parameters are
\begin{gather*}
 \omega=(v^2+c_2u^2)^{1/2},\quad \psi=\arctan(\sqrt{c_2}u/v),\quad u=\omega\sin\psi/\sqrt{c_2},\quad v=\omega\cos\psi.
\end{gather*}

For $\theta=(\delta,\beta,u,v)$, use
\begin{equation}
 W(\theta)=
 \left(
 \frac{\{\widehat z-R(\delta^\top,\beta^\top)^\top\}^\top}{\omega},\
 \sqrt N\log(\widehat q/\omega^2),\
 \sqrt N\,\widehat s
 \right)^\top . \label{eq:auxiliary}
\end{equation}
The first two coordinates depend on the period effects. The next two use
only $\widehat z_\beta-R_\beta\beta$ because $R$ is upper triangular.
The primary score uses the last four entries of \eqref{eq:auxiliary}.
The full score uses all six entries. Both scores remove the period regressors
when forming $e$. By \eqref{eq:gaps}, the period coefficients are excluded from
the target at the specified period-adjusted benchmark.

Under a candidate, the law of \eqref{eq:auxiliary} given the input paths
depends only on $\psi$. To simulate it, draw independent standard normal
period vectors $G_i,H_i$ and form
\[
 Q\{\cos\psi\,G_i-(\sin\psi/\sqrt{c_2})|H_i|\}
\]
for each unit. Apply the same factorization and residual operations as in
the sample. Generate $B$ independent arrays of innovations independently
of the observed panel. In a continuous search, reuse each array at
every candidate angle, transforming its innovations and repeating the
fit at that angle.

For each angle bin $I$, use a separate training sample of at least two
panels at its midpoint to obtain a mean $m_I$ and sample covariance
$\widehat\Sigma_I$ of the $p$ selected coordinates. The training draws
are independent of the observations and reference draws. Full rank of
the regression does not ensure that $\widehat\Sigma_I$ is invertible.
Use $\Sigma_I=\widehat\Sigma_I$ when it is positive definite. Otherwise set
\[
 \Sigma_I=\widehat\Sigma_I+\lambda_{\rm r} I_p,\qquad \lambda_{\rm r}>0,
\]
where $I_p$ is the identity and $\lambda_{\rm r}$ is fixed before
training. Use the same $m_I$ and $\Sigma_I$ throughout $I$ for all
panels, assigning a shared endpoint to a single bin in advance.
The score is
\[
 S(\theta)=[W(\theta)-m_I]^\top\Sigma_I^{-1}[W(\theta)-m_I]
\]
on the selected coordinates. Exponentiating $-S/2$ gives a Gaussian
quasi-likelihood kernel. The confidence set below obtains its coverage guarantee by inverting
the ranks of this score. The inversion can be computed without a prior.
The critical value is the $k$th order statistic
$c(\psi)$ of the scores of $B$ independent reference panels at
the candidate angle. If the scoring rule pools the observed and simulated panels, their scores may be dependent.
The required rank satisfies
\[
 k=\lceil(1-\alpha)(B+1)\rceil\leq B.
\]
A candidate is accepted when
\[
 S(\theta)\leq c(\psi).
\]

\medskip
\noindent{\bf Measurability.} Throughout the rank procedures, the
pivots, simulation rules and scores are jointly measurable in the
candidate, observations and random draws. We take probabilities
on the completed probability space and require membership events
for projected sets and reported enclosures to be measurable.
The distinction matters when a gap can arise from a continuum of
candidate parameters. A sufficient condition is a Borel graph for
the accepted set and a Borel gap map on Euclidean spaces. For any
fixed gap, impose equality to that gap on the graph and project out
the candidate. The resulting event is analytic and hence measurable
under the completion of each probability law. For a measurable
outer enclosure, coverage also follows directly from acceptance
at the generating parameter.

\noindent Lemma~\ref{lem:mc-rank} in Appendix~\ref{app:rank-lemma}
gives the rank inequality behind this rule. Accepting ties preserves
the coverage bound. The same appendix derives bounds on the
critical value over each angular cell.

\begin{theorem}[Finite-sample joint coverage]
\label{thm:rank}
\statementRank
\end{theorem}
\nopagebreak[4]
\begingroup\interlinepenalty=10000
\noindent{\em Proof.} At $\theta_0$, write $\xi_0=(\delta_0^\top,\beta_0^\top)^\top$
and $V=\varepsilon^c/\omega_0$, where $\varepsilon^c$ stacks the
contrast errors. The QR fit gives
$(\widehat z-R\xi_0)/\omega_0=A^\top V$ and
$e/\omega_0=(I-AA^\top)V$. Thus the normalized pivot depends
only on $V$, whose law is exactly the simulated law.
Conditional on the design and training draws, the $B+1$ pivots
are independent and identically distributed. Any permutation-equivariant scoring rule gives
exchangeable scores, even if pooled scores are dependent.
Random tie breaking gives a uniform rank; accepting ties gives
probability at least $k/(B+1)$. Whenever $\theta_0$ survives,
it witnesses membership of its gap pair in the projected set
and in any measurable outer enclosure.
See~Appendix~\hyperref[proofstart:rank]{\ref*{app:proof:rank}}.\par
\endgroup

The guarantee conditions on the input design and independent training
information and averages over outcomes and references. Fix the statistic,
frequency and tail rule before seeing the observations, or repeat any
selection symmetrically on the pooled panels so that permuting panels
permutes the scores. Selecting a rule on the observed panel alone can
destroy exchangeability. Misspecifying
the conditional error law can break exchangeability. A union of
projections protects against prespecified alternatives.

\begin{proposition}[Union over candidate simulation laws]
\label{prop:law-union}
\statementLawUnion
\end{proposition}
\nopagebreak[4]
\begingroup\interlinepenalty=10000
\noindent{\em Proof.} Fix the design and a generating pair $(F_0,\theta_0)$
with $F_0\in\mathcal F$ and $\theta_0\in\Theta_{F_0}$.
If $\theta_0\in\mathcal C_{F_0}$, its own gap image lies in
$\bigcup_{F\in\mathcal F}d_F(\mathcal C_F)$.
Failure of coverage by this union is therefore contained in
$\{\theta_0\notin\mathcal C_{F_0}\}$, which has conditional
probability at most $\alpha$ by hypothesis. No simultaneous
size correction across laws is needed; enlarging the union
can only preserve coverage.
See~Appendix~\hyperref[proofstart:law-union]{\ref*{app:proof:law-union}}.\par
\endgroup

The distinction between coverage and identification matters even
if the origin of the shortfall is known. Adding a constant $k>0$ to
$W$ preserves all contrasts and multiplies both gaps by $e^{-uk}$.
Requiring the lower endpoint to be zero eliminates this particular
ambiguity. Two periods leave another one.

\begin{proposition}[Identification with two and three periods]
\label{prop:two-laws}
\statementTwoLaws
\end{proposition}
\nopagebreak[4]
\noindent{\em Proof.} For independent Bernoulli shortfalls the difference
$W_2-W_1$ has probabilities $p(1-p)$ at each of $\pm1$
and $1-2p(1-p)$ at zero. Adding independent $N(0,2)$ noise
therefore gives the same two-period contrast law at $p$ and $1-p$.
For the three-period target, conditional on
$w\in\{0,1\}^3$, the two differences have covariance
$\left(\begin{smallmatrix}2&1\\1&2\end{smallmatrix}\right)$.
Weight each of the eight histories by its Bernoulli probability
times the Gaussian density at $(h,h)$, and average $e^{-w_1}$.
The first gap lies in $(0.01258335,0.01258337)$ at $p=1/4$
and $(0.01350398,0.01350400)$ at $p=3/4$, using the outward
bounds in the supplement. The difference exceeds $0.0009$.
Under the common law the union bound puts both gaps in the
region with probability at least $1-2\alpha$. Mixing the intercepts
as in Corollary~\ref{cor:levels} and letting the mixing interval
expand at fixed $N$ gives the worst-case bound for levels.
With three periods, $-2\varepsilon_1+\varepsilon_2+\varepsilon_3$
recovers every cumulant of order $j\ge2$ by division by $(-2)^j+2$.
The centered law follows by moment determinacy. In its log moment
generating function, quadratic growth identifies the Gaussian
variance and linear growth identifies $\E U$ because the lower
endpoint is zero. Removing both terms recovers the Laplace
transform of $U$.
See~Appendix~\hyperref[proofstart:two-laws]{\ref*{app:proof:two-laws}}.

The three-period argument is related to identification from repeated
measurements \citep{LiZheng2020}. Here identical marginals allow
one contrast to recover the centered law. Population identification
supplies no uniform estimation rate over laws.
The two Bernoulli laws have the same support and variance. The ambiguity arises at
fixed positive scales across laws. The local comparison in
Theorem~\ref{thm:unified-panel} holds the shortfall law fixed.
In the application we keep the half-normal shortfall and vary
the noise law. Each law requires its own simulations and gap map.

\medskip
\noindent{\bf Noise laws and quantile statistics.} The same union applies to a
fixed set of noise laws. In the application, the noise is Gaussian or a scaled Student-$t$ variable, and the
candidate is the pair of noise law and relative inefficiency scale.
Heavy tails can make residual moments variable and reduce the
power of moment-based tests. At the generating candidate, exchangeability still controls rejection
probabilities for any well-defined statistic. The procedure for heavy-tailed noise also uses quantile measures of
skewness and tail weight
\citep{Hinkley1975,GroeneveldMeeden1984}, computed from the empirical
quantiles $\widehat q_p$ of the fitted residuals:
\begin{equation}\label{eq:quantile-stats}
\begin{gathered}
 \widehat b_p=-\frac{\widehat q_{1-p}+\widehat q_p-2\widehat q_{1/2}}
                   {\widehat q_{1-p}-\widehat q_p},\quad p\in\{0.05,0.25\},\qquad \widehat k=\frac{\widehat q_{0.975}-\widehat q_{0.025}}
                 {\widehat q_{0.75}-\widehat q_{0.25}} .
\end{gathered}
\end{equation}
Skewness is positive for a longer lower tail at the chosen quantiles.
The tail ratio compares outer spread with the interquartile range.
Assign zero to any undefined ratio, identically across panels.
The resulting statistics are scale invariant and require no third
or fourth population moment.
Only the five-statistic comparator uses a pooled minimum tail
rank. The signed sine test ranks a single score
(Section~\ref{sec:quantile-power}).
The interquartile range replaces $\widehat q^{1/2}$ as the pivot for the composed
scale. Theorem~\ref{thm:attain} concerns the cubic and quartic scores
under Gaussian noise and does not extend to these statistics.

\medskip
\noindent{\bf Continuous projection.} For the Gaussian quadratic score, each angular cell lies inside one training bin, so the weights
remain fixed throughout the interval. For any reference draw the
regression coordinates are linear in $\cos\psi$ and $\sin\psi$.
The second and third residual moments are homogeneous polynomials
of degrees two and three in these variables. Interval bounds on
these functions give an upper bound for each quadratic score.
The $k$th smallest of the upper bounds dominates $c(\psi)$ throughout
the interval because an order statistic is nondecreasing in every
argument.

Write $W-m_I=(a^\top,b^\top)^\top$, with the two residual statistics in
$b$. The score decomposes as
\begin{equation}\label{eq:profile}
\begin{gathered}
 b^\top\Sigma_{I,bb}^{-1}b+(a-Kb)^\top S_a^{-1}(a-Kb),\qquad K=\Sigma_{I,ab}\Sigma_{I,bb}^{-1},\\
 S_a=\Sigma_{I,aa}-K\Sigma_{I,ba}.
\end{gathered}
\end{equation}
With $w=\log\omega$, the first term is quadratic in $w$. It gives an
interval containing all accepted log scales at each angular cell. On a
log-scale subinterval, the second term bounds each linear support of
$\beta$ by the maximum conditional radius and the range of its conditional
center. With the full score, the period-effect coordinates are profiled out using
the frontier block of $S_a$. Intersect the resulting strips with
$\mathcal B$ and bound $h_-,h_+$ over this polygon.

By Proposition~\ref{prop:gap}, the extremes of each gap at fixed scales
are at the corresponding increment endpoints. The calculation bounds efficiency at those endpoints and at zero
across the scale cell. This gives one gap
rectangle per cell. The convex hull of the rectangles intersected with
$\{d_1,d_2\geq0,\ d_1+d_2\leq1\}$ is the reported region.
The enclosure is justified in exact arithmetic. The implementation
uses floating-point padding and checks inclusion of accepted candidates.
Such checks are diagnostic. Certification requires bounds that include
both quadrature and rounding errors.
Appendices~\ref{sec:projectionproof} and~\ref{sec:refinement} give
the projection bounds and their refinements. Exact two-sided
inversion uses common draws across angles
(Appendices~\ref{sec:two-sided-regions}--\ref{sec:mixed-dates}).

\subsection{Posterior scores and credible bounds}
\label{sec:quasi-posterior}

A posterior summary can serve two distinct purposes. Its quantiles
describe uncertainty under the prior and the model. Its rank among
summaries computed on simulated panels provides a test of a
candidate value. The latter use permits either the exact contrast
likelihood or a criterion based on four statistics.

Let $\vartheta=(\beta,u,v)$, and let $S_y(\vartheta)$ be the
primary score for the observed panel. The score uses residuals and slope coordinates after fitting the period
regressors, as described above. Take a uniform prior on the frontier
simplex $\mathcal B$, independently of uniform priors on
$[0,\overline u]$ and $[\underline v,\overline v]$. Thus, with
respect to Lebesgue measure on the four coordinates,
\[
 \pi(\vartheta)=\frac{2}{\overline u(\overline v-\underline v)}
 \ind\{\vartheta\in\mathcal B\times[0,\overline u]
                   \times[\underline v,\overline v]\}.
\]
Assume $\overline u>0$, $\underline v<\overline v$, and positive
residual degrees of freedom. For fixed training weights, define
\begin{equation}\label{eq:qposterior}
 \Pi_y(d\vartheta)=
 \frac{\exp\{-S_y(\vartheta)/2\}\pi(\vartheta)\,d\vartheta}
 {\int\exp\{-S_y(t)/2\}\pi(t)\,dt}.
\end{equation}
Under the maintained Gaussian noise and full-rank design, the
normalizing constant is positive almost surely. This prior assigns
probability one to $u>0$, but permits arbitrarily small positive
inefficiency. The exponential weight in
\eqref{eq:qposterior} comes from a quadratic criterion. Its
normalization defines a probability distribution, but by itself
places no restriction on the sampling coverage of a credible set.
Related work on weak identification and quasi-Bayesian inference includes \citet{ChernozhukovHong2003},
\citet{MoonSchorfheide2012}, \citet{ChenChristensenTamer2018}, and
\citet{AndrewsMikusheva2022}. \citet{BochkinaGreen2014} obtain
non-Gaussian posterior limits when the parameter is on a boundary.

Let $\mathcal P_y$ denote either the invariant posterior
\eqref{eq:haar-posterior}, marginalized to $\vartheta=(\beta,u,v)$,
or the score-based quasi-posterior \eqref{eq:qposterior}. For $j=1,2$,
write
\[
 H_{j,y}(t)=\mathcal P_y\{d_j(\widetilde\vartheta)\le t\}.
\]
For the full candidate $\theta=(\delta,\beta,u,v)$, one score is
\begin{equation}\label{eq:posterior-rank-score}
 A_y(\theta)=\left(\max_{j=1,2}
 \left|2H_{j,y}\{d_j(\vartheta)\}-1\right|,
 S_y(\vartheta)\right).
\end{equation}
The first coordinate records how far the more extreme of the two
posterior probabilities lies from one half, on a scale from zero
to one. The second breaks ties. For example, under the continuous
prior a candidate with two zero gaps can have first coordinate one
on every panel. In that case the quadratic score alone determines
the ordering.

At each candidate the simulation includes its period contrasts and
recomputes both coordinates for every reference panel. The test
accepts when the observed pair precedes or ties the $k$th
reference pair in lexicographic order. A fixed quadrature rule
preserves the rank argument if it is identical across panels.
Coverage attaches to the region obtained by inverting these tests.

\begin{proposition}[Posterior-score calibration and a weak-signal limit]
\label{prop:quasi-calibration}
\statementQuasiCalibration
\end{proposition}
\nopagebreak[4]
\begingroup\interlinepenalty=10000
\noindent{\em Proof.} Both posteriors are proper under the stated conditions.
Simulating at the full generating candidate and recomputing
the same lexicographic score make the observed and reference
pairs exchangeable. The rank lemma and projection give the
finite-sample bound, including with a common deterministic
numerical rule. Separately, the substitution
$q=\sqrt{N\mathcal I}\,s^m$ sends $s^a\,ds$ to a constant
times $q^{b-1}\,dq$. The truncation point tends to infinity
and $Z_N\Rightarrow N(q_0,1)$, giving the scalar limit.
With $Z=q_0+G$ for $G\sim N(0,1)$, the limiting cdf at
$q_0$ tends to zero as $q_0\downarrow0$ for every fixed $G$,
so equal-tailed coverage vanishes. For $b\ge1$, likelihood-ratio
ordering and the truncated normal cdf give
$F_b(q_0\mid Z)\le F_1(q_0\mid Z)\le\Phi(q_0-Z)$.
The upper bound consequently covers with probability at least
$1-\alpha$.
See~Appendix~\hyperref[proofstart:quasi-calibration]{\ref*{app:proof:quasi-calibration}}.\par
\endgroup

Equal-tailed intervals have a strictly positive lower endpoint, so
their coverage tends to zero as the true signal approaches the
boundary. For a prior uniform in $s$, this boundary shortfall occurs
at very small signals in the numerical calculation, below about
$5\times10^{-4}$ with three periods and $2\times10^{-5}$ with
two. A separate shortfall occurs at moderate signals. A uniform prior
on $s$ induces a density proportional to $q^{1/m-1}$, which
puts more weight near zero. Numerical integration of
\eqref{eq:oracle-q-limit} over $0.25\le q_0\le10$ gives minimum
coverage of 90.5\% and 92.2\% for nominal 95\% equal-tailed intervals
with two and three periods, respectively. The corresponding minima
for 95\% upper credible bounds are 85.1\% and 88.2\%, near
$q_0=1.9$ and $2.1$. At smaller positive signals, upper bounds
and equal-tailed intervals can instead overcover before the
equal-tailed coverage drops at the boundary.

Part~(b) gives at least nominal coverage for an upper bound under the
prior density proportional to $s^{m-1}$, which is uniform in
$q$. For every $b>0$, a lower credible bound of the form
$[q_\alpha(Z),\infty)$ has coverage tending to zero as
$q_0\downarrow0$. Section~\ref{sec:exact-haar-coverage} examines
these coverage differences under the exact contrast likelihood.

\subsubsection{The invariant posterior with estimated nuisance parameters}

The scalar calculation leaves open whether fitting the frontier
and period effects changes the limiting coverage. For the exact
likelihood the natural scale parameter is the standard deviation
of a contrast, $\omega$. Holding $\omega$ fixed separates changes
in distributional shape from the variance change that a different
choice of $v$ could reproduce.

Write the balanced contrast model as
\begin{gather*}
 Q_Ty_i=D_i\xi+\omega z_i,\qquad z_i\sim p_{T,s},\qquad \vartheta=(\xi^\top,\log\omega)^\top.
\end{gather*}
Here $p_{T,s}$ is the density of the standardized contrast
$Q_T\varepsilon_i/\omega$. In this expansion $\vartheta$ denotes
the regular location and log-scale parameters. The matrix $D_i$ contains the period
contrasts and the transformed frontier
regressors. For example, $D_i=(I_2,B_i)$ in \eqref{eq:contrast}.
The order and information constant are $(m,\mathcal I)=(4,\mathcal I_2)$
for $T=2$ and $(3,\mathcal I_T)$ for $T\ge3$. Only the
corresponding leading cumulant needs to be nonzero. The signal
coordinate is
\[
 q=\sqrt{N\mathcal I}\,s^m.
\]
At the mixed transition of Theorem~\ref{thm:unified-panel}, the
limiting mean $(ac^3,bc^4)$ changes direction with $c$ when $ab>0$.
A fixed scalar projection then loses likelihood information. Here
$(a,b)$ are the limit weights of Theorem~\ref{thm:unified-panel}. In
the rest of this subsection $a$ is the prior exponent and $b=(a+1)/m$.
For example, a density proportional near zero to $s^\gamma$,
$\gamma>-1$, suggests the following kernel in the known-nuisance
limit experiment for $c=s/r_N>0$.
\[
 c^\gamma\exp\{ac^3Z_3+bc^4Z_4-(a^2c^6+b^2c^8)/2\}.
\]
Here $Z_3$ and $Z_4$ are the two limiting scores. Passing from a
pointwise likelihood expansion to a posterior limit would require
uniform control and a tail bound. We establish the posterior result
below for balanced panels.

Let $\widehat\xi$ be the least-squares estimate and set
\[
 \widehat\omega^2=\sum_i\|Q_Ty_i-D_i\widehat\xi\|^2/\{N(T-1)\}
\]
before clipping $\widehat\omega$ to a fixed compact subinterval
of $(0,\infty)$ containing the admissible scales in its interior.
Write
\[
 \widehat\vartheta=(\widehat\xi^\top,\log\widehat\omega)^\top.
\]
Define the fitted signal score
\begin{equation}\label{eq:fitted-posterior-score}
 \widehat Z_N=\frac{1}{\sqrt{N\mathcal I}}\sum_i
 P_T\!\left(\frac{Q_Ty_i-D_i\widehat\xi}{\widehat\omega}\right).
\end{equation}

\begin{assumption}[Design limit and prior]\label{ass:prior}
(i) The matrices $D_i$ are uniformly bounded and
$N^{-1}\sum_i D_i^\top D_i\to G\succ0$.
(ii) $\vartheta_0=(\xi_0^\top,\log\omega_0)^\top$ is an interior
nuisance parameter at $s=0$.
(iii) The fixed proper prior has Lebesgue density $s^a\ell(s,\vartheta)$
in $(s,\xi,\log\omega)$, with $a>-1$, on a support with
$0\le s\le s_{\max}<1$ and $\omega$ bounded and bounded away from
zero. The function $\ell$ is bounded and is continuous at
$(0,\vartheta_0)$ with $\ell(0,\vartheta_0)>0$, and the prior support
contains a neighborhood of that point relative to $s\ge0$.
\end{assumption}

\begin{theorem}[Weak-signal posterior with estimated frontier, period effects, and scale]
\label{thm:exact-posterior-limit}
\statementExactPosteriorLimit
\end{theorem}
\nopagebreak[4]
\begingroup\interlinepenalty=10000
\noindent{\em Proof.} Let $h=\sqrt N(\vartheta-\vartheta_0)$.
Hermite orthogonality to the linear and quadratic Gaussian
scores removes the nuisance cross terms. The integrable
remainder bounds yield, uniformly on bounded $(h,q)$,
\[
 h^\top\Delta_{\vartheta,N}-\tfrac12h^\top J_\vartheta h
      +qZ_N^0-\tfrac12q^2+o_p(1)
\]
for the log likelihood ratio relative to the null, where
$\Delta_{\vartheta,N}$ and $Z_N^0$ are the Gaussian nuisance
score and the oracle shape score. The fitted score is
$Z_N^0+o_p(1)$ and contiguity transfers the expansion
to fixed local truths. For $r=\dim\vartheta$ set
$c_N=N^{-r/2}(N\mathcal I)^{-b/2}/m$.
The transformed prior has density $c_Nq^{b-1}\ell$, and the
local likelihood integral divided by $c_N$ is bounded away
from zero in probability. The uniform moments of the fitted
statistics give a test of the complement of a local ball of
radius $M$ with integrated miss probability bounded by
$O(c_N M^{r+b-k})$ for $k>r+b$.
This proves posterior tightness; the local relative-error
approximation then gives the product limit in total variation
after recentering at $\widehat\vartheta$.
For $q_0>0$ the rescaled $u$ and any positive-coefficient
scalar gap have strictly increasing limiting transforms of $q$.
The cdf comparison at their true values yields the marginal
coverage limits.
See~Appendix~\hyperref[proofstart:exact-posterior-limit]{\ref*{app:proof:exact-posterior-limit}}.\par
\endgroup

The Jacobian explains the effect of placing a prior on the original
scales. The inverse transformation is
\begin{gather*}
 u=\omega s/\sigma_F,\qquad v=\omega\sqrt{1-s^2}.
\end{gather*}
Taking the absolute determinant gives
\[
 \left|\frac{\partial(u,v)}{\partial(s,\log\omega)}\right|
 =\frac{\omega^2}{\sigma_F\sqrt{1-s^2}}.
\]
At an interior $\omega_0$ this determinant has a positive finite
limit as $s\downarrow0$. A prior uniform in $(u,v)$ therefore
has a positive continuous density in $(s,\log\omega)$ at the boundary.
It gives $a=0$, so the factor $q^{1/m-1}$ also appears in
the limiting posterior when the frontier is estimated. A prior proportional to
$u^{m-1}$ near zero gives $b=1$, so that the upper credible
bound has at least nominal limiting coverage. For every prior in the theorem, equal-tailed coverage tends to zero as
$q_0\downarrow0$ after taking $N\to\infty$. The posterior
probability of strictly positive inefficiency under these priors
gives no measure of the evidence against $s=0$.

In the limit experiment, the posterior cdf at any fixed $q_0>0$
is strictly decreasing in the signal score. Ranking that cdf therefore
reverses the score ranking, so the corresponding opposite tails give
the same test. At $q_0=0$ the cdf is identically zero and all such
ranks tie. A prior with an atom at zero can yield a proper posterior
by Proposition~\ref{prop:haar-posterior}, but falls outside the density
assumption of Theorem~\ref{thm:exact-posterior-limit}. Finite-sample rank inference in the full model
uses the common scoring rule of
Proposition~\ref{prop:quasi-calibration} and requires a valid
projection for coverage of the gaps.

Theorem~\ref{thm:exact-posterior-limit} concerns a marginal target
under the exact invariant likelihood with a continuous regular prior
factor at an interior nuisance value. A prior atom, a binding frontier
restriction, or mixing over noise laws requires a separate argument.
The scalar illustration in Proposition~\ref{prop:quasi-calibration}
does not supply the general rank guarantee of Theorem~\ref{thm:rank}.

\section{What survives local period effects?}\label{sec:time-student}\label{sec:projected}
A third period need not preserve a cubic signal once further effects
are removed. The following calculation keeps the design fixed and
measures information in the residuals alone.

\begin{proposition}[Cubic information after projection]\label{prop:projected}
\statementProjected
\end{proposition}
\nopagebreak[4]
\begingroup\interlinepenalty=10000
\noindent{\em Proof.} First expand the independent level likelihood ratio:
the third coefficient is $-(\kappa_3/6)\sum_j H_3(G_j)$,
with an $L^2$ remainder of order $s^4$. Here $H_3$ denotes
the third Hermite polynomial. The induced ratio on the range
of the projector is its conditional expectation given $r=HG$.
Writing $G=r+(I-H)G$ with independent Gaussian components
gives $\E[H_3(G_j)\mid r]=r_j^3-3H_{jj}r_j$.
Gaussian generating functions give cross moments $6H_{jk}^3$
and hence $\mathcal I_H$. For each group the projector is
$P_{n_g}\otimes P_T$, where $P_d=I_d-\ind_d\ind_d^\top/d$;
the entrywise cube sums factor. In a pair, opposite rows of
the initial projector remain opposite after further least
squares fitting, so their cubic contributions cancel.
See~Appendix~\hyperref[proofstart:projected]{\ref*{app:proof:projected}}.\par
\endgroup

\begin{corollary}[Quartic information after cubic cancellation]\label{cor:quartic}
\statementQuartic
\end{corollary}
\nopagebreak[4]
\begingroup\interlinepenalty=10000
\noindent{\em Proof.} One further Hermite order in the level ratio is
$(\kappa_4/24)\sum_j H_4(G_j)$, with an $L^2$ remainder of
order $s^5$. Conditioning on $r=HG$ gives
$\E[H_4(G_j)\mid r]=r_j^4-6h_jr_j^2+3h_j^2$.
The Gaussian generating function gives cross moments
$24H_{jk}^4$ and zero cubic--quartic cross moments.
If $\mathcal I_H=0$, the centered cubic coefficient is zero
almost surely. Since a nonzero projector has a positive
diagonal entry, $\sum_{j,k}H_{jk}^4>0$.
Thus $\kappa_4\ne0$ makes the quartic term nonzero and the
leading squared likelihood distance of order $s^8$.
See~Appendix~\hyperref[proofstart:quartic]{\ref*{app:proof:quartic}}.\par
\endgroup

If every group is a pair and residual variation remains, even
five periods can give a quartic signal.

These are fixed-design statements. Even before fitting slopes, one
three-period group of size 30 contributes $18.04$ to the entrywise
cube sum, compared with $4/9$ for a group of three. Counting groups
alone cannot measure information. A growing fit requires separate
control of the remainder and the projected scores.

\section{Monte Carlo evidence}\label{sec:simulation-evidence}

\subsection{The full confidence region at the crossover}\label{sec:full-cross}

At the crossover, does the shape signal still give informative
bounds after fitting the frontier and allowing for an unknown
variance? We give $\operatorname{round}(N^{3/4}/4)$ producers a
third period and observe everyone else twice. The two groups contribute
about 57\% and 43\% of the local information at unit amplitude.
Set $\beta=(0.40,0.35)^\top$, $\omega=0.45$ and $s=c_0r_N$. Each
simulation uses the same independent innovations at every candidate,
refits the four regression coefficients and inverts all three tails
in Theorem~\ref{thm:attain}. The location budget is
$\eta_N=0.04N^{-1/4}$ and $B_N=16\sqrt N-1$. We project over the
simplex and both scales, retaining the common parameter restriction
when checking the gap pair.

\begin{table}[!htbp]\centering\onehalfspacing
\caption{Complete rank inversion at the mixed-calendar crossover.}
\label{tab:full-cross}
\setlength{\tabcolsep}{3pt}
\begin{tabular*}{0.9\linewidth}{@{\extracolsep{\fill}}rrrrrrrr@{}}
\toprule
$N$&$c_0$&Accept&Cover&Empty&$W^-$&$W^+$&$W^+_{\rm ne}$\\
\midrule
1,024 & 0 & 94.99 & 95.77 & 1.56 & 0.1236 & 0.1238 & 0.1258\\
 &  & (0.31) & (0.28) & (0.36) & (0.0010) & (0.0010) & (0.0008)\\
1,024 & 1 & 96.35 & 99.02 & 0.33 & 0.1338 & 0.1342 & 0.1346\\
 &  & (0.43) & (0.17) & (0.15) & (0.0009) & (0.0009) & (0.0009)\\
4,096 & 0 & 94.73 & 95.44 & 2.08 & 0.1209 & 0.1210 & 0.1236\\
 &  & (0.53) & (0.52) & (0.36) & (0.0006) & (0.0006) & (0.0009)\\
4,096 & 1 & 94.92 & 97.53 & 0.13 & 0.1430 & 0.1432 & 0.1434\\
 &  & (0.73) & (0.46) & (0.09) & (0.0005) & (0.0005) & (0.0004)\\
16,384 & 0 & 95.18 & 95.64 & 1.82 & 0.1194 & 0.1195 & 0.1217\\
 &  & (0.45) & (0.46) & (0.41) & (0.0014) & (0.0014) & (0.0010)\\
16,384 & 1 & 95.77 & 97.40 & 0.07 & 0.1418 & 0.1419 & 0.1420\\
 &  & (0.61) & (0.34) & (0.07) & (0.0010) & (0.0010) & (0.0010)\\
 
\bottomrule
\end{tabular*}
\par\smallskip\parbox{0.9\linewidth}{\footnotesize Note: Accept, Cover and Empty are percentages
for the parameter, gap pair and empty region. $W^-$ and $W^+$ bracket
the mean maximum-norm diameter divided by $r_N^2$ numerically.
Empty sets have diameter zero. The last column conditions on a nonempty
set. Parentheses give standard errors across 12 independent banks of
128 panels each.}
\end{table}

Table~\ref{tab:full-cross} shows why parameter acceptance and
coverage differ. At $N=1{,}024$ and $c_0=1$, the generating parameter
passes in 1,480 panels. Another 41 admit the same gap pair through
a different parameter. At zero the scaled upper diameter falls
from 0.1238 to 0.1195 as $N$ increases sixteenfold. At unit amplitude
it rises to 0.1432 and then falls to 0.1419. These patterns are
consistent with the rate bound. At $c_0=1$ the exact first gap is
only 55\%, 59\% and 63\% of its quadratic approximation. Higher-order
terms remain substantial even at $N=16{,}384$. Appendix~\ref{app:complete-cross} gives both endpoint
bounds and the refinement check. Table~\ref{tab:student-crossover}
isolates the shape stage. The calculations use floating-point
enclosures, whereas the theorem concerns exact inversion.

\subsection{Panel length and precision}\label{sec:length-precision}

A paired experiment compares panels of two, three, four, and six periods
on the same simulated histories. At zero inefficiency, the mean width
for two periods is 2.17 and 2.36 times the three-period width at
$N=960$ and $3840$, respectively. The ratios of four-period to three-period widths are
0.767 and 0.763. These comparisons use 120 projections per design.
In nested unbalanced panels the combined cubic and quartic score
produces mean widths 3--10\% below the two-period-only region at
the crossover. The comparisons use the two-sided regions of
Appendix~\ref{sec:two-sided-regions}. Appendices~\ref{sec:fixed-date-results}
and~\ref{app:unbalanced-simulations} report the coverage counts
and sensitivity to numerical refinement.

\subsection{Credible-interval coverage under the exact Haar likelihood}
\label{sec:exact-haar-coverage}

With the frontier, period effects and scale estimated, a 95\% upper
bound at $q_0=2$ covers in 88.50\% of panels under a uniform prior
on $s$ and 97.25\% under a uniform prior on $q$. The corresponding
limits in Theorem~\ref{thm:exact-posterior-limit} are 88.23\% and
97.38\%. The latter prior still gives only 87.50\% equal-tailed
coverage at $q_0=0.1$, against an 85.25\% limit. Each comparison
uses 400 panels (Table~\ref{tab:full-posterior-coverage}).

For a known frontier and known period contrasts,
Table~\ref{tab:exact-haar} compares simulated coverage of 95\% equal-tailed
intervals and upper credible bounds with the limiting coverage
computed by integrating \eqref{eq:oracle-q-limit}. Panel~A takes the composed scale as known
and estimates $s\in(0,0.99)$. Panels~B and~C estimate both scales
and target the gap sum $d_1+d_2$ at the generating frontier and
the scale $u_0$, respectively. The gap calculation uses the two
logarithmic basis functions with slopes $0.35$ and $3$, coefficients
$0.40$ and $0.35$, and benchmark inputs $0.2,0.5,0.8$.
Panel A uses 132 cells for $s$. Panels B and C use 60 cells
and nine equally spaced values of $\omega$ on $[0.924,1.076]$.
The two priors on the same samples have densities proportional
to 1 and $s^2$ in A, and 1 and $u^2$ in $(u,v)$ in B and C.

\begin{table}[!htbp]
\onehalfspacing
\centering
\caption{Coverage of 95\% credible sets under the Haar likelihood (\%).}
\label{tab:exact-haar}
\begin{tabular}{@{}rrrrrrrrrr@{}}
\toprule
& & \multicolumn{4}{c}{Prior uniform in $s$ or $(u,v)$} & \multicolumn{4}{c}{Signal prior, $\propto s^2$ or $u^2$}\\
\cmidrule(lr){3-6}\cmidrule(l){7-10}
& & \multicolumn{2}{c}{Equal-tailed} & \multicolumn{2}{c}{Upper bound} & \multicolumn{2}{c}{Equal-tailed} & \multicolumn{2}{c}{Upper bound}\\
\cmidrule(lr){3-4}\cmidrule(lr){5-6}\cmidrule(lr){7-8}\cmidrule(l){9-10}
$q_0$ & $s_0$ & Panels & Limit & Panels & Limit & Panels & Limit & Panels & Limit\\
\midrule
\multicolumn{10}{@{}l}{\underline{A. Known composed scale, target $s_0$, 1,000 panels per row}}\\
0.1 & 0.220 & 99.3 & 99.6 & 100.0 & 100.0 & 83.5 & 85.2 & 100.0 & 100.0\\
1.0 & 0.474 & 98.4 & 97.9 & 93.8 & 94.7 & 97.9 & 97.3 & 100.0 & 99.9\\
2.0 & 0.597 & 93.3 & 92.6 & 88.7 & 88.2 & 96.9 & 96.6 & 97.3 & 97.4\\
4.0 & 0.753 & 93.7 & 93.6 & 92.0 & 91.8 & 95.9 & 95.1 & 95.2 & 95.0\\
\addlinespace
\multicolumn{10}{@{}l}{\underline{B. Both scales unknown, target $d_1+d_2$, 300 panels per row}}\\
0.1 & 0.220 & 99.7 & 99.6 & 100.0 & 100.0 & 85.3 & 85.2 & 100.0 & 100.0\\
1.0 & 0.474 & 98.0 & 97.9 & 94.3 & 94.7 & 97.0 & 97.3 & 99.7 & 99.9\\
2.0 & 0.597 & 91.7 & 92.6 & 90.0 & 88.2 & 95.7 & 96.6 & 99.0 & 97.4\\
4.0 & 0.753 & 94.3 & 93.6 & 93.7 & 91.8 & 94.3 & 95.1 & 97.0 & 95.0\\
\addlinespace
\multicolumn{10}{@{}l}{\underline{C. Both scales unknown, target $u_0$, 300 panels per row}}\\
0.1 & 0.220 & 99.7 & 99.6 & 100.0 & 100.0 & 85.0 & 85.2 & 100.0 & 100.0\\
1.0 & 0.474 & 98.0 & 97.9 & 94.7 & 94.7 & 97.0 & 97.3 & 99.7 & 99.9\\
2.0 & 0.597 & 94.0 & 92.6 & 90.3 & 88.2 & 96.0 & 96.6 & 98.7 & 97.4\\
4.0 & 0.753 & 92.3 & 93.6 & 94.0 & 91.8 & 92.3 & 95.1 & 95.3 & 95.0\\
\bottomrule
\end{tabular}

\par\smallskip
\parbox{0.8\linewidth}{\footnotesize Note: Three periods, $N=800$, known
frontier and period contrasts. Each row is one design. The true signal
$q_0=\sqrt{N\mathcal I_3}\,s_0^3$ is the relative inefficiency scale
$s_0$ in standard error units, from very weak ($q_0=0.1$) to strong
($q_0=4$). ``Limit'' is the coverage in the scalar
Gaussian limit \eqref{eq:oracle-q-limit} with $b=1/3$ for the uniform
prior and $b=1$ for the signal prior. The
Monte Carlo standard error of a coverage near 90\% is 0.9 points with
1,000 panels and 1.7 points with 300.}
\end{table}

\subsection{Power under uncertainty about the noise law}\label{sec:quantile-power}

How much of a loss in power comes from the choice of test? Fix the
input histories of 689 rice-farming households in the Viet Nam
Access to Resources Household Survey \citep{VARHS}, a design with
five periods, one every two years, and 168 communes
(Appendix~\ref{app:rice-method}). In each
panel refit the household and commune-by-period effects and all 28 input
terms. Let $r$ stack the fitted residuals in the original period
coordinates and let $I(r)$ be their interquartile range. Consider three tests of $s=0$ and a two-tail diagnostic. The first ranks the three quantile statistics
in \eqref{eq:quantile-stats} and the standardized third and fourth
sample moments. Use the smallest of the ten inclusive tail ranks as
the score. Small values count against the null. The other tests use
large values of $A$ or $|A|$, where
\[
 A(r)=\sum_j\sin\{2r_j/I(r)\}.
\]
Set $A=0$ if $I=0$. The statistic evaluates an empirical
characteristic function \citep{KMR1996Sine} at one frequency.
\citet{MP2022} integrate discrepancies to test goodness of fit.
We fixed frequency two after exploration, before the reported runs.
For a fixed Gaussian design, the cubic term in rejection probability
is $s^3\E_0(\varphi S_H)$ for a test $\varphi$. Reflection makes it
zero for $|A|$, even with the estimated denominator. The signed rule
can retain this term (Appendix~\ref{app:parity}). Opposite residuals
cancel in the sum but still affect $I$.

For each law, rank the test panel with 1,999 independent reference
panels. Include the test panel and all ties in the adverse tail.
The known-law test uses the shape allocation of 0.03 from
Section~\ref{sec:fitted-coverage} as its cutoff for the generating law.
The union rejects when every law rejects. The seven laws are Gaussian
and variance-standardized $t_\nu$ for $\nu=15,8,6,5,4,3$.
Table~\ref{tab:quantile-power} uses identical draws across the tests.
We used ChatGPT to help write and run the simulation, survey and
plotting programs. The replication archive supplies the code and seeds.

\begin{table}[!htbp]\centering\onehalfspacing
\caption{Rejection of zero inefficiency under $t_3$ noise (\%).}
\label{tab:quantile-power}
\setlength{\tabcolsep}{3pt}
\begin{tabular*}{0.85\linewidth}{@{\extracolsep{\fill}}clrrrrrr@{}}
\toprule
&&\multicolumn{2}{c}{$s=0$}&\multicolumn{2}{c}{$s=0.5$}&\multicolumn{2}{c}{Union gain}\\
\cmidrule(lr){3-4}\cmidrule(lr){5-6}\cmidrule(lr){7-8}
$T$&Score&Known&Union&Known&Union&Points&SE\\
\midrule
3 & Five & 2.10 & 1.56 & 20.75 & 2.25 & --- & ---\\
3 & Absolute & 2.73 & 2.34 & 8.15 & 7.57 & 5.32 & 0.49\\
3 & Central & 2.54 & 2.20 & 8.06 & 7.13 & 4.88 & 0.52\\
3 & Signed & 3.17 & 2.69 & 13.48 & 12.89 & 10.64 & 0.67\\
5 & Five & 3.32 & 2.69 & 45.70 & 8.40 & --- & ---\\
5 & Absolute & 2.98 & 2.98 & 27.44 & 27.44 & 19.04 & 1.22\\
5 & Central & 3.03 & 2.93 & 27.39 & 26.86 & 18.46 & 1.15\\
5 & Signed & 2.98 & 2.93 & 38.23 & 37.89 & 29.49 & 1.44\\
 
\bottomrule
\end{tabular*}
\par\smallskip\parbox{0.85\linewidth}{\footnotesize Note: Each row uses 32 independent banks of
64 test panels. Central doubles the smaller tail of $A$, capped at one.
Gain compares each sine rule with the five-statistic
rule at $0.5$. Standard errors use paired bank differences.}
\end{table}

The ranking reverses with uncertainty about the noise law.
At five periods with known $t_3$ noise and $s=0.50$, the five-statistic
test rejects in 45.70\% of panels and the signed sine test in
38.23\%. With seven candidate laws the rates are 8.40\% and
37.89\%. Moving to the two tails of $A$ adds 18.46 percentage
points (paired standard error 1.15). Choosing the upper tail adds
11.04 points (0.83). The combined gain before rounding is 29.49
points (1.44). Subtracting the difference in null rates leaves
29.25 points (1.48). With known Gaussian
noise the fitted cubic wins at five periods (Appendix~\ref{app:frequency}).

The Gaussian argument need not explain the entire comparison,
because Student noise allows a second-order change in the contrast
law (Section~\ref{sec:panel-information}).

\subsection{Inversion and coverage}\label{sec:fitted-coverage}

For each sine rule retain the upper tail at zero. At positive
candidates either too little or too much asymmetry can be evidence
against the candidate. Use twice the smaller inclusive tail
probability of the same score, capped at one. Allocate 0.03 to
shape, 0.01 to the interquartile range and 0.01 to the joint
increment error. The change of tails can exclude zero while accepting all
sufficiently small positive scales, or the reverse. An interval
hull alone can hide this difference (Appendix~\ref{app:edge}).
Each procedure separately controls rejection by
Theorem~\ref{thm:rank} and the union bound. We neither select a rule
from its realized width nor intersect its region with another.

Table~\ref{tab:fitted-coverage} uses 199 references per law at
$s=0,0.08,\ldots,0.96$, with composed scale $0.2$ at truth. Across
the Gaussian and $t_5$ designs and both windows the projected interval for $s$ covers in
98.05--99.48\% of panels. A flat benchmark can also produce
the origin, so rejection of $s=0$ alone cannot establish exclusion
of zero gaps. Appendix~\ref{app:sine-experiments} reports a separate
continuous check with a positive gap pair at $s=0.53$.
At that scale, new $t_3$ runs with 24,576 panels per window
give 94.89--95.11\% joint acceptance under the generating law.
In 32 selected panels all three refinement passes retained the
generating gaps under both rules (Appendix~\ref{app:contain}).
With 199 references only two ranks can reject at 1\% and three in
each 1.5\% tail. The 32 selected examples condition on acceptance.
Neither check estimates repeated-sample coverage of the continuous
seven-law numerical region.

\begin{table}[!htbp]\centering\onehalfspacing
\caption{Sine inversion on the seven-law grid under $t_5$ noise (\%).}
\label{tab:fitted-coverage}
\begin{tabular*}{0.85\linewidth}{@{\extracolsep{\fill}}clrrrrr@{}}
\toprule
$T$&Score&$s$&Joint&Scale&Mean&Excl.\ zero\\
\midrule
3 & Absolute & 0.00 & 95.18 & 99.09 & 99.09 & 0.91\\
3 & Signed & 0.00 & 94.92 & 98.83 & 98.83 & 1.17\\
3 & Absolute & 0.56 & 94.66 & 98.96 & 99.22 & 6.64\\
3 & Signed & 0.56 & 93.75 & 98.70 & 98.96 & 10.94\\
5 & Absolute & 0.00 & 94.27 & 98.96 & 98.96 & 1.04\\
5 & Signed & 0.00 & 94.66 & 98.57 & 98.57 & 1.43\\
5 & Absolute & 0.56 & 95.96 & 99.35 & 99.48 & 23.57\\
5 & Signed & 0.56 & 95.96 & 99.48 & 99.48 & 31.64\\
 
\bottomrule
\end{tabular*}
\par\smallskip\parbox{0.85\linewidth}{\footnotesize Note: Joint is acceptance of the generating
parameter. Scale and mean give interval coverage of $s$ and mean
transitory efficiency. The last column measures exclusion of $s=0$.
Each row uses 24 banks of 32 panels.}
\end{table}

Appendix~\ref{app:further-monte-carlo} reports posterior
quadrature, prior sensitivity, rank calibration and designs
with a vanishing leading cumulant.

\FloatBarrier
\section{Rice farms in West Java}\label{sec:applications}

We apply the procedures to a panel of 171 rice farms in six villages
of West Java, observed over six periods. The panel is short
in every direction. It has few farms, few periods and six groups to
carry the period effects. Table~\ref{tab:indonesia-panel} describes
the design. Each farm has at most five periods in the two windows that
we use, so the orders of Section~\ref{sec:panel-information} apply.

We ask two questions. First, does the model that generates the
reference panels reproduce features of the residuals that the sine
tests do not target? We examine the serial pattern and the
third-order terms in the regressors. Second, what do the sine
inversions deliver when the model is imposed?

The sample, the frontier, the period effects, the benchmark and the
rules for the two checks were written down before any residual or
test statistic was computed (Appendix~\ref{app:indonesia-design}).
The windows were not. The first design used the last three periods
and all six. The six-period window fails the lag check below, and
the model of Section~\ref{sec:model-and-gaps} has no serially
dependent noise. We therefore report the last three and the last
five periods, and we report the six-period failure with them.

\begin{table}[!htbp]\centering\onehalfspacing
\caption{The rice panel.}
\label{tab:indonesia-panel}
\begin{tabular*}{0.8\linewidth}{@{\extracolsep{\fill}}ll@{}}
\toprule
Units & 171 farms, none excluded\\
Periods & six, three wet and three dry\\
Survey years & 1977--1983\\
Windows & periods 4--6 and periods 2--6\\
Records & 513 and 855\\
Groups & six villages\\
Group size & 19 to 37 farms\\
Dependent variable & log output of rough rice\\
Slopes & 24\\
Degrees of freedom & 306 and 636\\
Cubic information kept & 72.42\% and 80.83\%\\
\bottomrule
\end{tabular*}
\par\smallskip\parbox{0.85\linewidth}{\footnotesize Note: Both windows use the same farms.
The villages carry the period effects. Paired entries refer to the
three-period and the five-period window, in that order. The last row is
the variance share of Proposition~\ref{prop:projected}, relative to
farm demeaning alone.}
\end{table}

\subsection{Model, tests and diagnostics}\label{sec:app-setup}

\noindent{\bf Model.} Let $g(i)$ be the village of farm $i$. For the outcome $y_{it}$,
centered regressors $x_{it}$ and indicators $D_{it}$ we fit
\begin{equation}\label{eq:app-model}
 y_{it}=\alpha_i+\gamma_{g(i),t}+f(x_{it},D_{it})+v_{it}-u|z_{it}|,
 \qquad z_{it}\sim N(0,1),
\end{equation}
where $f$ is a quadratic in the regressors and linear in the
indicators. Inefficiency lowers the outcome. The farm effects
$\alpha_i$ are unrestricted. Integration over Haar measure replaces
the $T$ observations of a farm by $T-1$ orthonormal contrasts
(Section~\ref{sec:model-and-gaps}), and the choice of basis does
not matter. The intercepts absorb permanent inefficiency, so the
target is its transitory part. The village-by-period effects
$\gamma_{g,t}$ are removed by demeaning each contrast within the
village. Least squares on the demeaned contrasts gives the slopes.
The noise $v_{it}$ is independent across farms and periods. Its law
is Gaussian or Student with 15, 8, 6, 5, 4 or 3 degrees of freedom,
scaled to unit variance. The relative scale $s\in[0,1)$ measures
inefficiency within the composed error, and $s=0$ means none.

\medskip
\noindent{\bf Sine inversions.} We apply the two sine rules of Section~\ref{sec:quantile-power}
with the allocation of Section~\ref{sec:fitted-coverage}. The
signed rule ranks the sine sum of the fitted residuals. The absolute
rule ranks its absolute value. Each reference panel repeats the
whole fit, with 1,999 reference panels for each of the seven laws
and each window. The 5\% allocation gives 0.03 to shape, 0.01 to the
interquartile range and 0.01 to the joint error of the benchmark
increments. Each inversion is run twice with independent sets of
reference panels. Run~A is the reporting run and run~B is a recheck.

\medskip
\noindent{\bf Benchmark and gaps.} The accepted parameters are mapped to the conditional efficiency
gaps $d_1$ and $d_2$ of \eqref{eq:gaps}. The benchmark fixes the
adjusted outcome contrasts at zero. At period one it moves the
continuous regressors by $-\delta$ or $\delta$ from the common
center, where $\delta=\log(1.25)$. The two successive increments of
the fitted frontier are $h_-$ and $h_+$. For each law we simulate
the joint error of these increments and use that law's conditional
efficiency function. The sum $d_1+d_2$ compares the two extreme
positions and is reported in percentage points.

\medskip
\noindent{\bf A composite lag test.} For fitted residuals $e_{it}$ in period coordinates, use
\[
 R(e)=\frac{T}{T-1}\frac{\sum_i\sum_{t=2}^T e_{it}e_{i,t-1}}
                            {\sum_i\sum_{t=1}^T e_{it}^2}.
\]
Demeaning alone gives the population reference $-1/(T-1)$
under iid errors. We refit the regression on 4,999 panels per
law. For each relative scale $s$, double the smaller inclusive
tail rank and cap it at one. Maximize over $s$ and laws
(Appendix~\ref{app:lag-composite}). The model passes if this
composite rank exceeds 0.01.

\medskip
\noindent{\bf A check on the conditional mean.} Add all third-order terms in the continuous regressors to the
quadratic fit and record the share of residual variation that they
explain. Rank this share among reference panels generated under the
quadratic model, and maximize the upper rank over $s$ and laws. A
small rank says that the quadratic is not the conditional mean, or
that selection, measurement error or the disturbances are
misspecified. The model passes if the rank exceeds 0.01. Related
distribution tests allow for uncertainty in frontier shape and
variance \citep{CWXZ2024Distribution}.

\medskip
\noindent{\bf Sign changes.} Suppose only that each farm's noise vector is symmetric about zero,
with any dependence across its periods and any farm-specific scale.
Under zero inefficiency, changing the sign of a farm's whole
residual vector and refitting leaves the law of a statistic
approximately unchanged. We use 1,999 sets of signs. The refit
makes this check approximate.

Throughout this section, paired figures refer to the three-period
window and to the five-period window, in that order.

\subsection{Data}\label{sec:rice-application}

\noindent{\bf Data source.} The data were collected by the Agro Economic Survey as part of the
Rural Dynamics Study in the Cimanuk River basin of West Java
\citep{Erwidodo1990,HorraceSchmidt1996}. The survey ran from 1977
to 1983 \citep{DruskaHorrace2004}. The panel follows 171 rice
farms in six villages over six periods. Each period is one growing
season, and three of the six are wet and three are dry. It has been used to study technical efficiency by
\citet{Erwidodo1990}, \citet{LeeSchmidt1993},
\citet{HorraceSchmidt1996,HorraceSchmidt2000},
\citet{DruskaHorrace2004} and \citet{FengHorrace2012}. We use the
public copy distributed with the R package plm
\citep{CroissantMillo2008}, which cites the replication archive of
\citet{FengHorrace2012}. As a check on the file, the within
regression of \citet[Table~3]{HorraceSchmidt1996} is reproduced to
four decimals in all nine coefficients
(Appendix~\ref{app:indonesia-data}).

\medskip
\noindent{\bf Sample.} The panel is balanced, and output, land, seed, urea and labor are
positive in every record. No farm and no record is dropped, and
there is no trimming. The two windows are the last three periods
and the last five. Every village has at least 19 farms, so no farm
is lost when the village-by-period effects are removed.

\medskip
\noindent{\bf Variables.} Table~\ref{tab:indonesia-variables} defines the variables. The
typical farm is very small, with a median of 0.29 hectares and a
median harvest of 840 kilograms. Inputs are physical quantities, so
prices do not enter the regressors. Phosphate is zero in 116 of the
855 records. It enters as the log of one plus kilograms, with an
indicator of zero. Pesticide is recorded as spending and is zero
in 603 records, so it enters through an indicator of use. Two
further indicators mark high-yielding and mixed varieties, with
traditional varieties as the base. These are the regressors of
\citet{HorraceSchmidt1996}.

\begin{table}[!htbp]\centering\onehalfspacing
\caption{Variables of the rice panel.}
\label{tab:indonesia-variables}
\hyphenpenalty=10000\tolerance=9000\emergencystretch=3em
\begin{tabular*}{0.85\linewidth}{@{\extracolsep{\fill}}lp{6.3cm}rrr@{}}
\toprule
Variable & Definition & 25\% & Median & 75\%\\
\midrule
Output & Gross output of rough rice, kilograms & 388 & 840 & 1,600\\
Land & Area cultivated with rice, hectares & 0.143 & 0.286 & 0.500\\
Seed & Seed, kilograms & 5 & 10 & 20\\
Urea & Urea, kilograms & 25 & 60 & 107\\
Phosphate & Phosphate, kilograms & 8 & 20 & 50\\
Labor & Hired and family labor excluding harvest, hours & 139 & 247 & 430\\
Yield & Output per hectare, metric tons & 2.33 & 3.15 & 4.06\\
\bottomrule
\end{tabular*}
\par\smallskip\parbox{0.85\linewidth}{\footnotesize Note: Quartiles over the 855 farm-period records
of periods 2--6. Pesticide is used in 252 records. High-yielding
varieties are planted in 262 records and mixed varieties in 42.
Yield is descriptive only.}
\end{table}

\medskip
\noindent{\bf Model setup.} The outcome $y_{it}$ is the log of gross output. Let $x$ contain
the logs of land, seed, urea and labor and the log of one plus
phosphate, centered at their medians over all 1,026 records. Let
$D$ contain the four indicators. In \eqref{eq:app-model},
\[
 f(x,D)=x^\top\beta+D^\top\lambda+\sum_{j\le k}\theta_{jk}x_jx_k .
\]
The 24 unrestricted terms are five linear terms, four indicators
and 15 products. The village-by-period effects absorb wet and dry
conditions, village weather and local prices. They nest the wet-period and
village indicators of \citet{HorraceSchmidt1996}. The cube sum
$\sum_{j,k}H_{jk}^3$ of Proposition~\ref{prop:projected} is 114.0
and 410.4 after farm demeaning alone. After the village-by-period
effects and the 24 slopes it is 82.6 and 331.7. The residual
Gaussian cubic coefficient therefore retains 72.42\% and 80.83\% of
its variance. These finite-sample shares describe the design. They
do not measure the power of the sine tests.

\begin{table}[!htbp]\centering\onehalfspacing
\caption{The fitted rice frontier.}
\label{tab:indonesia-fit}
\begin{tabular*}{0.8\linewidth}{@{\extracolsep{\fill}}lrr@{}}
\toprule
 & Periods 4--6 & Periods 2--6\\
\midrule
Output elasticity at the center: land & 0.565 & 0.489\\
\quad seed & 0.126 & 0.124\\
\quad urea & 0.034 & 0.126\\
\quad labor & 0.223 & 0.182\\
\quad phosphate (one plus kilograms) & 0.100 & 0.058\\
Indicator: high-yielding varieties & 0.168 & 0.126\\
\quad mixed varieties & 0.062 & 0.126\\
\quad pesticide used & $-0.039$ & $-0.049$\\
\quad no phosphate & $-0.104$ & 0.118\\
Benchmark increment $h_-$ & 0.2370 & 0.2187\\
\quad $h_+$ & 0.2312 & 0.2186\\
Residual interquartile range & 0.241 & 0.303\\
Residual kurtosis & 3.29 & 3.77\\
Residual variation explained by 35 cubic terms & 14.94\% & 8.30\%\\
Composite upper rank for the cubic terms & 0.1426 & 0.0572\\
Lag statistic $R(e)$ & $-0.3939$ & $-0.1453$\\
Composite lag rank & 0.0900 & 0.0180\\
\bottomrule
\end{tabular*}
\par\smallskip\parbox{0.8\linewidth}{\footnotesize Note: The effects are for farms and for
village by period. The two composite ranks use 4,999 reference
panels per law.}
\end{table}

\medskip
\noindent{\bf The fitted surface.} Table~\ref{tab:indonesia-fit} reports the fit. Land dominates, with
an elasticity near one half at the center. The five elasticities
sum to 1.049 and 0.980, close to constant returns. High-yielding
varieties raise output by 13 to 17 log points. The residuals are
close to symmetric and their kurtosis, 3.29 and 3.77, is close to
the Gaussian value.

\medskip
\noindent{\bf The benchmark.} Start at the common input center with positive phosphate. At period
one shift all five continuous coordinates by $-\delta$ or $\delta$
and hold the indicators fixed. The phosphate multiplier applies to
one plus kilograms. The two successive increments are
\[
 h_-=\delta\sum_j\beta_j-\delta^2\sum_{j\le k}\theta_{jk},\qquad
 h_+=\delta\sum_j\beta_j+\delta^2\sum_{j\le k}\theta_{jk}.
\]
The estimates are $(0.2370,0.2312)$ and $(0.2187,0.2186)$.

\subsection{Does the model fit?}\label{sec:indonesia-fit}

\noindent{\bf The two checks.} The lag statistic is $-0.3939$ and $-0.1453$, against references of
$-0.5$ and $-0.25$. The composite lag ranks are 0.0900 and 0.0180.
The 35 third-order terms in the five continuous regressors explain
14.94\% and 8.30\% of residual variation after the quadratic fit,
and their composite upper ranks are 0.1426 and 0.0572. Both windows
pass both checks. Two independent runs with 1,999 panels per law on
a grid of 25 scales agree: the lag ranks are 0.102 and 0.099 at three
periods and 0.018 and 0.026 at five, and the cubic ranks are 0.138 and
0.132, then 0.064 and 0.071 (Appendix~\ref{app:lag-composite}).

\medskip
\noindent{\bf How narrow is the pass?} The lag check passes through the heavy-tailed laws. At three periods
the rank exceeds 0.01 under $t_6$, $t_5$, $t_4$ and $t_3$ noise. At
five periods it does so under $t_3$ noise alone, and the other six
laws give ranks between 0.0036 and 0.0052. The residuals are
somewhat more positively dependent than independence implies. The
cubic check passes under every law at three periods (ranks of at
least 0.0934) and at five (at least 0.0260).

\medskip
\noindent{\bf Six periods.} With all six periods the lag statistic is $-0.0777$ against a
reference of $-0.2$, and the composite lag rank is 0.0032. The cubic
rank is 0.0368. The independent model is rejected for that window.
The dependence is mild and of low order. Half the mean squared
change of the six-period residuals over two, three, four and five
periods is 1.16, 1.11, 1.14 and 1.02 times its one-period value.
Independent noise and first-order moving-average noise both make
this ratio constant beyond one period. In an exploratory
calculation, Gaussian reference noise with a lag-one correlation
of 0.15 to 0.20 reproduces the first two lags
(Appendix~\ref{app:indonesia-serial}). The theory of this paper
does not cover such noise, so we do not pursue it.

\medskip
\noindent{\bf A further statistic.} The design declared one statistic as supplementary. Divide each
farm's vector of changes by its length, so that every farm has the
same weight, and correlate adjacent changes. The observed values
are $-0.220$ and $-0.293$, against reference means near $-0.278$ and
$-0.384$. The largest two-sided ranks over the grid and the laws
are 0.333 and 0.329 at three periods and 0.009 and 0.008 at five. The
five-period value is marginally below 0.01. This statistic was outside
the pass rule fixed in advance, and we report it for completeness.

\medskip
\noindent{\bf Sign changes.} For the share explained by the third-order terms, the upper ranks
under sign changes are 0.282 and 0.058. The conditional mean is
therefore not rejected when each farm keeps its own scale and its
own dependence across periods. For the sine sum the upper ranks are
0.902 and 0.270. Zero inefficiency is not rejected without a model
of the noise law.

\subsection{What the regions show}\label{sec:indonesia-regions}

Table~\ref{tab:indonesia-main} reports the inversions. The observed
sine sums are $-12.91$ and $10.43$. Zero passes under every law,
with both rules, in both windows and in both runs. The signed rule
bounds the relative scale $s$ by 0.665 and 0.770 and mean transitory
efficiency from below by 0.792 and 0.751. Its outer intervals for
$d_1+d_2$ are $[-1.46,18.67]$ and $[-1.51,19.67]$ percentage
points. The largest accepted examples found are 13.37 and 14.32
points, both under $t_3$ noise. They pass 5 and 9 of 10 fresh
checks with 1,999 panels each, and every failure comes from the
shape rank. Neither outer endpoint need be attainable. The
independent second run gives upper endpoints of 19.95 and 19.17
points.

At three periods the absolute rule accepts every relative scale. It
therefore gives no upper bound on the gaps in that window. At five
periods the two rules agree. Appendix~\ref{app:indonesia-sine}
reports both runs, the results by law and the rechecks.

\begin{table}[!htbp]\centering\onehalfspacing
\caption{Sine tests and outer intervals for the rice frontier.}
\label{tab:indonesia-main}
\setlength{\tabcolsep}{3pt}
\begin{tabular*}{0.9\linewidth}{@{\extracolsep{\fill}}clrrrrr@{}}
\toprule
$T$&Score&Sine sum&Max.\ $p(0)$&$s$&Mean eff.&$d_1+d_2$\\
\midrule
3 & Signed & $-12.91$ & 0.8980 & $[0.000,0.665]$ & $[0.792,1.000]$ & $[-1.46,18.67]$\\
3 & Absolute & $-12.91$ & 0.2315 & $[0.000,1.000]$ & $[0.706,1.000]$ & ---\\
5 & Signed & $10.43$ & 0.2935 & $[0.000,0.770]$ & $[0.751,1.000]$ & $[-1.51,19.67]$\\
5 & Absolute & $10.43$ & 0.5675 & $[0.000,0.770]$ & $[0.752,1.000]$ & $[-1.51,19.67]$\\
 
\bottomrule
\end{tabular*}
\par\smallskip\parbox{0.9\linewidth}{\footnotesize Note: Reporting run with 171 farms.
The $p$-value at zero is the largest over the seven laws. The
intervals are outer enclosures over all laws and round outward,
with $d_1+d_2$ in percentage points. A negative lower endpoint
reflects the enclosure and need not be attained. A dash marks a
rule that accepts every relative scale.}
\end{table}

\subsection{What the application shows}\label{sec:two-panels}

The model passes its two checks in both windows. The third-order
terms are not rejected under any law, and the sign changes agree.
The lag check is passed narrowly at five periods and rejected at
six. The three-period window is the cleaner of the two.

The inference is weak. The panel has 171 farms, and a short panel
of this size cannot separate a small transitory inefficiency from
none. The sets retain zero and bound mean transitory efficiency
from below by about 0.75 to 0.79. A move of all five inputs by the
factor 1.25 in either direction changes conditional efficiency by
at most about 20 percentage points in total.

The 95\% guarantee requires a fixed procedure and a correct
conditional innovation law given the design and inclusion. The
sample, the frontier and the pass rules were fixed in advance,
but the windows were chosen after the six-period lag test. The
guarantee therefore does not extend over that choice. The sets
support neither a ranking of the overlapping windows nor a
conclusion of full efficiency.

\FloatBarrier
\section{Conclusion}\label{sec:conclusion}
Removing an unrestricted intercept changes which features of the
composed error identify transitory inefficiency. At fixed composed
variance, two periods eliminate odd terms. A third period can restore
a cubic signal. With Gaussian noise and the stated cumulant
conditions, order $N^{3/4}$ longer histories balance order $N$
two-period histories. This transition determines the attainable
rate for a common efficiency comparison. Using levels cannot
improve the worst-case rate under uniform coverage over intercepts.
For a fixed residual projector, further group effects can cancel
the cubic coefficient. A quartic term survives on a nonzero
residual space when the fourth cumulant is nonzero.

Under half-normality, exact inversion of the polynomial scores
attains the diameter rate. The mixed-calendar simulations show
roughly stable scaled widths despite sizable higher-order terms.
With an unknown shortfall law, two periods can leave the target
unidentified even with a known lower endpoint and variance.
The population contrast law at three periods resolves this ambiguity
under the stated restrictions. The balanced posterior remains
sensitive to the prior near full efficiency.

In a panel of 171 rice farms the model passes its lag and
conditional-mean checks with three and with five periods,
and fails the lag check with six. The sine tests retain zero and
bound mean transitory efficiency from below by about 0.75 to 0.79.
A panel of this size cannot separate a small transitory
inefficiency from none.
Retention of zero by the sine tests does not establish full efficiency.



\FloatBarrier

\bibliographystyle{etapa}
\bibliography{references}

\clearpage
\renewcommand{\theequation}{S.\arabic{equation}}
\renewcommand{\thetable}{S.\arabic{table}}
\renewcommand{\thefigure}{S.\arabic{figure}}
\counterwithout{lemma}{section}
\renewcommand{\thelemma}{S.\arabic{lemma}}
\renewcommand{\thetheorem}{S.\arabic{theorem}}
\renewcommand{\thecorollary}{S.\arabic{corollary}}
\renewcommand{\theproposition}{S.\arabic{proposition}}

\setlength{\jot}{4pt}
\renewcommand{\articleDisplaySpacing}{%
  \setlength{\abovedisplayskip}{3pt plus 1pt minus 1pt}%
  \setlength{\belowdisplayskip}{3pt plus 1pt minus 1pt}%
  \setlength{\abovedisplayshortskip}{2pt plus 1pt minus 1pt}%
  \setlength{\belowdisplayshortskip}{2pt plus 1pt minus 1pt}}

\setcounter{equation}{0}
\setcounter{table}{0}
\setcounter{figure}{0}
\setcounter{lemma}{0}
\setcounter{theorem}{0}
\setcounter{corollary}{0}
\setcounter{proposition}{0}
\setcounter{footnote}{0}
\normalsize

\setcounter{page}{1}

\begin{center}
{\large\bfseries Supplementary Material\par}
\medskip
{\Large\bfseries \paperTitle\par}
\end{center}

\noindent\textbf{Proof index.} The prefix S denotes a supplementary result.\par
\smallskip
\begingroup\normalsize\onehalfspacing\renewcommand{\arraystretch}{0.98}\noindent\begin{tabular*}{\linewidth}{@{\extracolsep{\fill}}llrr@{}}
\toprule
Result & Topic & Appendix & Page\\
\midrule
\proofrow{Proposition~\ref{prop:haar-main}}{Haar integration and invariance}{app:proof:haar-main}
\proofrow{Lemma~\ref{lem:haar-weight}}{Uniqueness of the integrating measure}{app:haar-weight}
\proofrow{Derivations}{Haar integration and worked examples}{app:haar}
\proofrow{Proposition~\ref{prop:haar-posterior}}{Existence and invariance of the posterior}{app:proof:haar-posterior}
\proofrow{Proposition~\ref{prop:gap}}{Ordering and expansion of the gaps}{app:proof:gap}
\proofrow{Theorem~\ref{thm:unified-panel}}{Information and the diameter bound}{app:proof:unified-panel}
\proofrow{Corollary~\ref{cor:levels}}{Uniform coverage using levels}{app:proof:levels}
\proofrow{Lemma~\ref{lem:mc-rank}}{Monte Carlo ranks and critical values}{app:rank-lemma}
\proofrow{Theorem~\ref{thm:attain}}{Attainable local width}{app:proof:attain}
\proofrow{Theorem~\ref{thm:rank}}{Rank inversion and projection}{app:proof:rank}
\proofrow{Proposition~\ref{prop:law-union}}{Union over simulation laws}{app:proof:law-union}
\proofrow{Proposition~\ref{prop:two-laws}}{Identification with two and three periods}{app:proof:two-laws}
\proofrow{Proposition~\ref{prop:quasi-calibration}}{Posterior scores and calibration}{app:proof:quasi-calibration}
\proofrow{Theorem~\ref{thm:exact-posterior-limit}}{Posterior with estimated parameters}{app:proof:exact-posterior-limit}
\proofrow{Proposition~\ref{prop:projected}}{Cubic information after projection}{app:proof:projected}
\proofrow{Corollary~\ref{cor:quartic}}{Fourth-order information}{app:proof:quartic}
\proofrow{Remark}{Reflection and power at the boundary}{app:parity}
\bottomrule
\end{tabular*}\par\endgroup
\clearpage
\section*{Guide to the supplement}
\noindent The section and page numbers link to each entry. Appendix~\ref{app:proofs}
gives the detailed proofs in article order. The results are stated in the article.

\bigskip
\newcommand{\guide}[2]{\noindent\makebox[3.4em][l]{\ref{#1}}#2\dotfill\pageref{#1}\par}
\guide{app:proofs}{Proofs of the main results}
\guide{app:haar}{Haar integration and worked examples}
\guide{app:proof:attain}{Attainable width under a common simulation bank}

\guide{app:technical}{Computational bounds}
\guide{app:refinements}{Refinement of the continuous projection}
\guide{app:additional-results}{Joint regions and panel length}
\guide{sec:mixed-dates}{Mixed calendars}
\guide{app:complete-cross}{Full rank inversion and endpoint accuracy}
\guide{app:simulation-detail}{Additional simulation evidence}
\guide{app:unbalanced-simulations}{Unbalanced panels}
\guide{app:revision-numerics}{Posterior coverage and joint testing}
\guide{app:further-monte-carlo}{Further Monte Carlo evidence}
\guide{app:sine-experiments}{Sine tests on the simulation design}
\guide{app:sine-off}{On-grid and off-grid checks}
\guide{app:frequency}{Frequency and the cubic power term}
\guide{app:edge}{Endpoint decisions and empty regions}
\guide{app:contain}{Acceptance and numerical containment}
\guide{app:rice-method}{Simulation design and continuous inversion}
\guide{app:flex-method}{Joint calibration of scale and increments}
\guide{app:rice-continuous}{Enclosing the conditional efficiency loss}
\guide{app:sine-rice}{Continuous inversion of the two sine tests}
\guide{app:indonesia}{Rice farms in West Java}
\guide{app:lag-composite}{Composite lag and conditional-mean tests}
\guide{app:indonesia-sine}{Sine inversions for the rice farms}
\guide{app:access}{Replication and data access}

\medskip\noindent The replication archive contains the earlier log-linear
fits, selection screens, bank example and historical simulations in
\texttt{results/Earlier\_Designs.pdf}.\par
\medskip\noindent Appendix~\ref{app:proof:attain} proves Theorem~\ref{thm:attain}.
Appendices~\ref{app:sine-experiments} and~\ref{app:rice-method}
share the input design of the simulations.
Appendix~\ref{app:indonesia} supports the application in the
article.
\clearpage
\appendix
\section{Proofs and supporting results}\label{app:proofs}

The results appear in the order in which the article uses them.
Each article result retains its number, which links back to the
statement in the article. All probabilities condition on the input
design unless otherwise specified.

In this appendix, $\phi$ and $\Phi$ are the standard normal
density and distribution function, $\phi_d$ is the standard normal
density on $\R^d$, and $\phi_d(\cdot\,;\Sigma)$ is the centered
normal density with covariance $\Sigma$.

For laws $P$ and $P_0$ with $P\ll P_0$
and densities $p,p_0$, respectively, write
\[
 \chi^2(p,p_0)=\int(p-p_0)^2/p_0
\]
and recall that
\[
 \TV(P,P_0)\le\tfrac12\chi^2(p,p_0)^{1/2}
\]
by the Cauchy--Schwarz
inequality.

\Needspace{6\baselineskip}
\subsection{Proof of Proposition~\ref{prop:haar-main}}
\label{app:proof:haar-main}
\localproofanchor\label{proofstart:haar-main}\nopagebreak[4]
\noindent{\bf Ideas of proof.} Shifting a unit's history by a constant moves it along the line
spanned by $\ind_T$. An orthogonal change of variables splits each
history into its mean and its $T-1$ contrasts. Integrating the
intercept over the whole line is the same as integrating out the mean
coordinate, and what remains is the density of the contrasts up to
the constant $\sqrt T$. Another choice of contrasts changes this
density only by a Jacobian that involves no parameter. The argument
uses independence across periods and a bounded error density, as in
Assumption~\ref{ass:model}. Nothing is assumed about the $\alpha_i$.

Fix the inputs and the structural parameters. For one unit write
$e=y-\mu_i$, $\bar e=T^{-1}\ind_T^\top e$, and $z=Q_T e$.
The matrix $Q_T$ has orthonormal rows spanning the subspace
orthogonal to $\ind_T$. Thus
\[
 Q_T^\top Q_T=I_T-T^{-1}\ind_T\ind_T^\top,
 \qquad e=Q_T^\top z+\bar e\,\ind_T.
\]

\par\Needspace{3.5\baselineskip}\medskip
\noindent{\bfseries Step 1 (invariance and finiteness).}
Substitute $a'=a-b$ in \eqref{eq:haar-integrated-main}.
Lebesgue measure is translation invariant, so
\[
 \ell_H(y+b\ind_T)
 =\int_{\R}\prod_{t=1}^T f_\varepsilon(e_t-a')\,da'
 =\ell_H(y).
\]
The integrand is nonnegative. Bounding factors $2,\ldots,T$
by $M_f$ and setting $x=e_1-a$ in the remaining integral gives
\[
 0\le\ell_H(y)\le M_f^{T-1}\int_{\R}f_\varepsilon(e_1-a)\,da
 = M_f^{T-1}\int_{\R}f_\varepsilon(x)\,dx=M_f^{T-1}.
\]
This proves part (a).

\par\Needspace{3.5\baselineskip}\medskip
\noindent{\bfseries Step 2 (the orthogonal change of variables).}
Complete $Q_T$ to the square matrix $U$ by adjoining the row
$\ind_T^\top/\sqrt T$. The rows are orthonormal, so
$U^{-1}=U^\top$ and $|\det U|=1$. For a generic error vector
$x$, write $Ux=(z^\top,r)^\top$. The inverse map is
$x=Q_T^\top z+(r/\sqrt T)\ind_T$. Independence across periods
and the unit Jacobian give the joint density of the new coordinates,
\[
 p_{Z,R}(z,r)=\prod_{t=1}^T
 f_\varepsilon\bigl((Q_T^\top z)_t+r/\sqrt T\bigr).
\]
Integrate out $r$, putting $m=r/\sqrt T$. Since
$dr=\sqrt T\,dm$,
\[
 p_{Q_T}(z;u,v)=\sqrt T\int_{\R}\prod_{t=1}^T
 f_\varepsilon\bigl((Q_T^\top z)_t+m\bigr)\,dm.
\]
The factor $\sqrt T$ comes from the last coordinate alone.
Tonelli's theorem and the orthogonal transformation give
$\int_{\R^{T-1}}p_{Q_T}(z;u,v)\,dz=1$.

\par\Needspace{3.5\baselineskip}\medskip
\noindent{\bfseries Step 3 (identification of the integrated likelihood).}
At $z=Q_Te$, set $m=\bar e-a$. Then
$(Q_T^\top z)_t+m=e_t-a$. Reversing the limits cancels the
minus sign in $dm=-da$, so the integral in Step~2 equals
$\ell_H(y)$. This proves part (b). Independence across units
then gives the panel factor $T^{-N/2}$ when the integrated
likelihood is expressed in terms of the joint contrast density.

\par\Needspace{3.5\baselineskip}\medskip
\noindent{\bfseries Step 4 (arbitrary full-rank contrasts).}
Set $A=CQ_T^\top$. Since $C\ind_T=0$,
\[
 AQ_T=C(I_T-T^{-1}\ind_T\ind_T^\top)=C,
 \qquad AA^\top=CC^\top.
\]
Full row rank makes $CC^\top$ positive definite. Hence $A$
is invertible and $|\det A|=\det(CC^\top)^{1/2}$.
Now $C\varepsilon_i=A(Q_T\varepsilon_i)$. Evaluating the density
transformation at $Ce=Az$ yields
\[
 p_C(Ce;u,v)=\frac{p_{Q_T}(z;u,v)}{|\det A|}
 =\frac{\sqrt T}{\det(CC^\top)^{1/2}}\ell_H(y).
\]
This is part (c).

\par\Needspace{3.5\baselineskip}\medskip
\noindent{\bfseries Step 5 (invariant statistics).}
Two histories have the same contrasts exactly when their difference
lies in $\ker Q_T=\operatorname{span}(\ind_T)$. Thus each orbit
has a unique centered representative $Q_T^\top Q_Ty_i$.
The assumed invariance allows these representatives to be
substituted simultaneously for the original histories. In the model,
\[
 Q_T^\top Q_T y_i=Q_T^\top Q_T(\mu_i+\varepsilon_i)
\]
because $Q_T\ind_T=0$. Conditional on the inputs, the joint law
of the right-hand sides is free of every $\alpha_i$.
The same holds for their measurable image under $S$, proving (d). \qed

\subsection{Which measures remove the unit effects?}\label{app:haar-weight}
A proper mixing distribution can depend on the inputs and describes
the level of a unit's output. The following result identifies the
fixed measures that eliminate that level. It also covers the case
in which only one Gaussian error law is under consideration.

\begin{lemma}[Uniqueness of the integrating measure]\label{lem:haar-weight}
Fix the inputs and a nonzero locally finite Borel measure $\nu$
on $\R$. Replace $da$ by $\nu(da)$ in
\eqref{eq:haar-integrated-main}. The integral is finite and
invariant under every common shift of $y$ for every bounded error
density if and only if $\nu(da)=c\,da$ for some $c>0$.
The same conclusion holds if finiteness and invariance are required
only for a single centered Gaussian error density of fixed positive
variance.
\end{lemma}
\nopagebreak[4]
\noindent{\em Proof.} Lebesgue measure works by
Proposition~\ref{prop:haar-main}(a). For the converse, the requirement
is turned into an equation for the measure. With uniform densities,
the measure of an interval can depend on its length alone, which
forces a multiple of Lebesgue measure (Step~1). With one Gaussian
density, the requirement says that a Gaussian convolution of the
measure is constant, and a moment generating function identifies the
measure (Step~2).

By part (a) of Proposition~\ref{prop:haar-main},
any positive multiple of Lebesgue measure satisfies both requirements.
We give separate necessity arguments for the two specifications.

\par\Needspace{3.5\baselineskip}\medskip
\noindent{\bfseries Step 1 (a common measure for all bounded densities).}
Take the error density to be uniform
on $[0,L)$, for any $L>0$, and set all coordinates of
$y-\mu_i$ equal to $x$. The integral reduces to
\[
 L^{-T}\nu((x-L,x]).
\]
Invariance makes the interval mass independent of $x$. Denote it
by $m(L)$. Additivity on adjacent intervals gives
$m(L+K)=m(L)+m(K)$. For positive integers $p,q$, partitioning the unit interval
into $q$ equal parts gives $m(1/q)=m(1)/q$. Adding $p$
such intervals gives $m(p/q)=(p/q)m(1)$. Approximate each
$L>0$ from above and below by positive rationals. Monotonicity
and local finiteness then give $m(L)=Lm(1)$.
Since bounded half-open intervals determine a locally finite Borel
measure, $\nu(da)=m(1)\,da$. If $m(1)=0$, countably many unit
intervals would cover $\R$ with zero total mass, contrary to
$\nu\ne0$.

\par\Needspace{3.5\baselineskip}\medskip
\noindent{\bfseries Step 2 (one Gaussian density).}
Now take only the Gaussian error density with variance $\sigma^2>0$.
Write $x$ for the mean of the coordinates of $y-\mu_i$
and set $r=\sigma^2/T$. With $e_t=y_t-\mu_{it}$, the identity
\[
 \sum_{t=1}^T(e_t-a)^2=\sum_{t=1}^T(e_t-x)^2+T(a-x)^2
\]
follows from $\sum_t(e_t-x)=0$. A common shift changes $x$
by the size of the shift and leaves the first sum unchanged. Thus finiteness and invariance of the
integral imply, for some $0<K<\infty$,
\[
 \int_{\mathbb R}\exp\{-(a-x)^2/(2r)\}\,\nu(da)=K
 \qquad(x\in\mathbb R).
\]
At $x=0$ the integrand normalizes a probability measure
\[
 P(da)=K^{-1}\exp\{-a^2/(2r)\}\,\nu(da).
\]
Evaluate the preceding identity at $x=rt$. For every real $t$,
\begin{gather*}
 \int e^{ta}P(da)
 =K^{-1}e^{rt^2/2}\int e^{-(a-rt)^2/(2r)}\,\nu(da) =e^{rt^2/2}.
\end{gather*}
Uniqueness of the moment generating function identifies $P$ as
the centered normal law with variance $r$. Undoing the weighting
therefore gives
\[
 \nu(da)=\frac{K}{\sqrt{2\pi r}}\,da.
\]
This argument does not assume that $\nu$ has a density or finite
total mass. In particular, no proper mixing distribution can have
the required invariance in this Gaussian experiment. \qed

\Needspace{6\baselineskip}
\subsection{Haar integration of the unit effects}\label{app:haar}

The shift group acts separately on each of the \(N\) units. The direction
of each shift is known here. An interactive effects model must
also identify the space of shifts \citep{Zhang2026Invariant}.
In the additive model the maximal invariant consists of \(T-1\) contrasts per unit. The calculations below
give the density of the contrasts, the Jacobian for arbitrary
full-rank coordinates, and the explicit two- and three-period formulas.
Here \(Q\) denotes the orthonormal contrast matrix
written \(Q_T\) in Section~\ref{sec:model}. The following calculations
elaborate on Proposition~\ref{prop:haar-main}.
Appendix~\ref{app:haar:explicit} evaluates the density in the
normal--half-normal model.

\subsubsection{The model as a location family}\label{app:haar:group}

For unit \(i\), collect the \(T\) observations in the vector
\[
 y_i=(y_{i1},\dots,y_{iT})^\top.
\]
Model \eqref{eq:dgp} is
\begin{equation}\label{eq:haar-vector-model}
\begin{gathered}
 y_i=\alpha_i\ind_T+\mu_i(\vartheta)+\varepsilon_i,\qquad \mu_{it}(\vartheta)=\gamma_t+g_\beta(x_{it}),
\end{gathered}
\end{equation}
where \(\ind_T\) is the vector of ones,
\[
 \vartheta=(\gamma,\beta)
\]
collects the period effects and the frontier parameters, and the errors
\(\varepsilon_{i1},\dots,\varepsilon_{iT}\) are independent with a common density \(f_\varepsilon\).
The density \(f_\varepsilon\) depends on the scale parameters \((u,v)\) and on
the noise distribution. The density calculation requires only a bounded density. Write
\[
 M_f=\sup_{e\in\R}f_\varepsilon(e)<\infty .
\]
For the normal--half-normal model,
\begin{gather*}
 f_\varepsilon(e)=2\phi(e/\lambda)\Phi(-ke)/\lambda,\qquad M_f\le 2/(\lambda\sqrt{2\pi}).
\end{gather*}

\medskip
\noindent{\bf The group.} The unit effect \(\alpha_i\) is an unknown
real number, and it moves all \(T\) observations of unit \(i\) by the
same amount. Let \(G=(\R,+)\) be the additive group of real numbers.
An element \(a\in G\) acts on the sample space \(\R^T\) by
\[
 y\longmapsto y+a\ind_T .
\]
Given the inputs, the density of \(y_i\) at \(y\) is
\begin{equation}
 p(y\mid\alpha_i,\vartheta,u,v)
 =\prod_{t=1}^T f_\varepsilon\bigl(y_t-\mu_{it}(\vartheta)-\alpha_i\bigr).
 \label{eq:haar-full-density}
\end{equation}
For fixed \((\vartheta,u,v)\), the family of densities indexed by
\(\alpha_i\in\R\) is therefore a location family in the direction
\(\ind_T\). Changing \(\alpha_i\) to \(\alpha_i+a\) is the same as
shifting the data by \(a\ind_T\). This shift leaves the structural parameters \((\vartheta,u,v)\) unchanged.

\medskip
\noindent{\bf Orbits and the maximal invariant.} The orbit of a point
\(y\) is the line \(\{y+a\ind_T:a\in\R\}\). A function \(\psi(y)\) is
invariant if it is constant on every orbit, and it is a maximal
invariant if in addition \(\psi(y)=\psi(y')\) holds only when \(y\) and
\(y'\) are on the same orbit \citep[Chapter~6]{LehmannRomano2005}. Let
\(C\) be any \((T-1)\times T\) matrix of full row rank with
\(C\ind_T=0\). Then \(Cy\) is a maximal invariant. Indeed,
\(C(y+a\ind_T)=Cy\), and \(Cy=Cy'\) implies that \(y-y'\) is in the
null space of \(C\), which is spanned by \(\ind_T\). The entries of \(Cy\) are contrasts. A measurable invariant statistic
\(S\) factors measurably through \(Cy\) because
\[
 S(y)=S\{C^\top(CC^\top)^{-1}Cy\}.
\]

\subsubsection{Haar measure and the contrast density}
\label{app:haar:measure}

A left Haar measure on a locally compact Hausdorff group is a nonzero
regular Borel measure that is finite on compact sets and invariant under
left translation. It exists and is unique up to a positive factor
\citep{Haar1933,Eaton1989}. On \(G=(\R,+)\) invariance means
\[
 \int_{\R}h(a+b)\,\nu(da)=\int_{\R}h(a)\,\nu(da)
\]
for every \(b\in\R\) and every integrable \(h\). The Lebesgue measure
\(da\) has this property, so the Haar measures of \(G\) are
\(\nu(da)=c\,da\) with \(c>0\). The group is commutative, so there is
no difference between left and right Haar measures. The Haar measure of
\(G\) has infinite total mass. As a prior for \(\alpha_i\) it is
therefore improper.

\medskip
\noindent{\bf Definition.} The integrated likelihood contribution of unit \(i\) is
the integral of \eqref{eq:haar-full-density} over the unit effect with
respect to the Haar measure with \(c=1\):
\begin{equation}
 \ell_H(y;\vartheta,u,v)
 =\int_{\R}\prod_{t=1}^T
   f_\varepsilon\bigl(y_t-\mu_{it}(\vartheta)-a\bigr)\,da .
 \label{eq:haar-integrated-density}
\end{equation}
The Haar-integrated likelihood of the panel is the product of
\(\ell_H(y_i;\vartheta,u,v)\) over \(i=1,\dots,N\).

Let \(f_\varepsilon\) be a bounded density and \(T\ge2\). Let \(Q\) be a
\((T-1)\times T\) matrix with \(QQ^\top=I_{T-1}\) and \(Q\ind_T=0\), and let
\[
 z=Q\{y-\mu_i(\vartheta)\}.
\]
By Proposition~\ref{prop:haar-main}(b), the density of \(Q\varepsilon_i\) at \(z\) is
\begin{equation}\label{eq:haar-general-T}
 p_Q(z;u,v)=\sqrt T\int_{\R}\prod_{t=1}^T
 f_\varepsilon\bigl((Q^\top z)_t+m\bigr)\,dm
 =\sqrt T\,\ell_H(y;\vartheta,u,v).
\end{equation}
Let \(C\) be any \((T-1)\times T\) matrix of full row
rank with \(C\ind_T=0\). By Proposition~\ref{prop:haar-main}(c), the
density of \(C\varepsilon_i\) at \(C\{y-\mu_i(\vartheta)\}\) is
\begin{equation}
 p_C\bigl(C\{y-\mu_i(\vartheta)\};u,v\bigr)
 =\frac{\sqrt T}{\det(CC^\top)^{1/2}}\,
  \ell_H(y;\vartheta,u,v).
 \label{eq:haar-any-contrast}
\end{equation}

\medskip
Equation \eqref{eq:haar-general-T} is equation \eqref{eq:haar} of the
main text. The two identities have three consequences.

\medskip
\noindent{\bf An exact likelihood.} The identity \eqref{eq:haar-general-T}
normalizes the integral on the space of contrasts. Its integral on
the original sample space is infinite because it is constant in
the direction of \(\ind_T\). At interior parameter values, if the
contrast density is positive with common support and differentiation
under its integral is justified, the contrast score has expectation
zero. With two such derivatives the usual information identity follows.
To make the distinction explicit, let \(p_\theta\) denote the
contrast density, \(S_\theta\) its score, and \(H_\theta\) the
Hessian of its log density. Differentiating the normalization once
and twice gives
\begin{gather*}
 \E_\theta S_\theta
 =\int \partial_\theta p_\theta(z)\,dz=0,\qquad \E_\theta[H_\theta+S_\theta S_\theta^\top]
 =\int \partial_{\theta\theta^\top}^2p_\theta(z)\,dz=0.
\end{gather*}
The equalities hold for a single unit and hence for every fixed
sample size by independence. They leave open whether the expected
outer product of the score has full rank. In the Gaussian submodel,
the residual sum of squares satisfies
\[
 \E W_i=(T-1)\lambda_v .
\]
Consequently the expected derivatives of the two log likelihoods are
\begin{align*}
 \E\partial_{\lambda_v}\ell_{p,i}
 &=-T/(2\lambda_v)+(T-1)/(2\lambda_v)=-1/(2\lambda_v),\\
 \E\partial_{\lambda_v}\ell_{c,i}
 &=-(T-1)/(2\lambda_v)+(T-1)/(2\lambda_v)=0.
\end{align*}
The profile distortion per unit persists as the number of units grows.
Equation~\eqref{eq:profile-vs-haar} illustrates the difference from
profiling in the Gaussian submodel \citep{NeymanScott1948}.

\medskip
\noindent{\bf Invariance to the transformation.} By \eqref{eq:haar-any-contrast}, two
different sets of contrasts give likelihoods that differ only by a
constant factor that does not involve any parameter. Thus the sets of maximizers and the likelihood ratios agree.
Posteriors also agree if priors are carried through the coordinate change. Three cases are of
interest.
\begin{enumerate}
\item Orthonormal contrasts, \(C=Q\). Here \(\det(CC^\top)=1\) and the
density is \(\sqrt T\,\ell_H\). If \(\widetilde Q=AQ\) with \(A\)
orthogonal, then
\[
 p_{\widetilde Q}(Az;u,v)=p_Q(z;u,v).
\]
\item Differences from the first period, \(\varepsilon_{it}-\varepsilon_{i1}\) for
\(t=2,\dots,T\). Here
\begin{gather*}
 CC^\top=I_{T-1}+\ind_{T-1}\ind_{T-1}^\top,\qquad \det(CC^\top)=T,
\end{gather*}
so the density of these differences is exactly
\(\ell_H\). The same holds for successive first differences
\(\varepsilon_{it}-\varepsilon_{i,t-1}\), because they are obtained from the differences
from the first period by a matrix with determinant one.
\item Deviations from the unit mean, \(\varepsilon_{it}-\bar\varepsilon_i\) for
\(t=1,\dots,T-1\), which is the within transformation. Here
\begin{gather*}
 CC^\top=I_{T-1}-\ind_{T-1}\ind_{T-1}^\top/T,\qquad \det(CC^\top)=1/T,
\end{gather*}
so the density is \(T\,\ell_H\).
\end{enumerate}
The within likelihood of \citet{ChenSchmidtWang2014}, a likelihood
based on the full set of first differences, the integrated likelihood
of \citet{BellioGrassetti2024}, and the Haar likelihood of
\citet{HongKingZhang2026} are therefore proportional in the common parameters under the same model. An estimator that uses only some pairs of differences, or
the marginal density of each difference, is not covered by this
statement, because it is not based on the joint density of all
contrasts.

\subsubsection{Explicit form in the normal--half-normal model}
\label{app:haar:explicit}

The composed error density and its parameters satisfy
\begin{gather*}
 \lambda=(u^2+v^2)^{1/2},\qquad k=u/(v\lambda),\qquad f_\varepsilon(e)=2\phi(e/\lambda)\Phi(-ke)/\lambda.
\end{gather*}
Let \(r=Q^\top z\). The
entries of \(r\) sum to zero and \(\|r\|=\|z\|\).

\noindent For \(T\ge2\) and \(z\in\R^{T-1}\),
\begin{equation}
\begin{gathered}
 p_Q(z;u,v)
 =\frac{2^T}{(2\pi\lambda^2)^{(T-1)/2}}
  \exp\Bigl(-\frac{\|z\|^2}{2\lambda^2}\Bigr)\,
  \E_A\Bigl[\prod_{t=1}^T\Phi\{-k(r_t+A)\}\Bigr],\\
 A\sim N(0,\lambda^2/T).
\end{gathered}
 \label{eq:haar-explicit-T}
\end{equation}
Moreover, if \(w_i\) is a vector of \(T\) independent standard
half-normal variables,
\begin{equation}
 p_Q(z;u,v)=\E_{w_i}\bigl\{\phi_{T-1}(z+uQw_i;v^2I_{T-1})\bigr\},
 \label{eq:haar-mixture-T}
\end{equation}
where \(\phi_{T-1}(\cdot\,;\Sigma)\) is the centered normal density with
covariance \(\Sigma\).

\medskip
\noindent To derive these formulas, substitute the normal--half-normal density into the contrast
integral. The Gaussian factors separate, leaving a one-dimensional
expectation for the remaining distribution functions.

\par\Needspace{3.5\baselineskip}\medskip
\noindent{\bfseries Step 1 (the normal factors).} Since \(\sum_tr_t=0\),
\[
 \sum_{t=1}^T(r_t+m)^2=\|z\|^2+Tm^2 .
\]
The product of the Gaussian factors therefore separates as
\[
 \prod_{t=1}^T\frac1\lambda\phi\Bigl(\frac{r_t+m}{\lambda}\Bigr)
 =\frac{1}{(2\pi\lambda^2)^{T/2}}
  \exp\Bigl(-\frac{\|z\|^2}{2\lambda^2}\Bigr)
  \exp\Bigl(-\frac{Tm^2}{2\lambda^2}\Bigr).
\]

\par\Needspace{3.5\baselineskip}\medskip
\noindent{\bfseries Step 2 (the integral over the shift).} The last factor of
Step~1 is \((2\pi\lambda^2/T)^{1/2}\) times the density of
\[
 A\sim N(0,\lambda^2/T)
\]
at \(m\). Therefore
\[
 \int_{\R}\prod_{t=1}^Tf_\varepsilon(r_t+m)\,dm
 =\frac{2^T}{(2\pi\lambda^2)^{T/2}}
  \Bigl(\frac{2\pi\lambda^2}{T}\Bigr)^{1/2}
  \exp\Bigl(-\frac{\|z\|^2}{2\lambda^2}\Bigr)
  \E_A\Bigl[\prod_{t=1}^T\Phi\{-k(r_t+A)\}\Bigr].
\]
Multiplying by \(\sqrt T\), as in \eqref{eq:haar-general-T}, gives
\eqref{eq:haar-explicit-T}.

\par\Needspace{3.5\baselineskip}\medskip
\noindent{\bfseries Step 3 (the mixture form).} Write
\begin{gather*}
 \varepsilon_i=v_i-uw_i,\qquad v_i\sim N(0,v^2I_T),\qquad v_i\perp w_i.
\end{gather*}
Given \(w_i\), the
vector \(Q\varepsilon_i\) is normal with mean \(-uQw_i\) and covariance
\[
 v^2QQ^\top=v^2I_{T-1}.
\]
Taking the expectation over \(w_i\) gives
\eqref{eq:haar-mixture-T}.

\medskip
With \(T=3\), \eqref{eq:haar-explicit-T} is equation
\eqref{eq:haar-quadrature} of the main text. Two checks are useful. At
\(u=0\), \(k=0\) and every \(\Phi\) equals \(1/2\), so
\eqref{eq:haar-explicit-T} reduces to the \(N(0,v^2I_{T-1})\) density,
which is the Gaussian within likelihood. For \(u>0\) the density is
positive and bounded by \((2\pi v^2)^{-(T-1)/2}\), by
\eqref{eq:haar-mixture-T}.

\medskip
\noindent{\bf Computation.} The expectation in
\eqref{eq:haar-explicit-T} is one-dimensional for every \(T\). Let
\(x_j\) and \(w_j\), \(j=1,\dots,J\), be the nodes and weights of the
Gauss--Hermite rule for the weight function \(e^{-x^2}\). Then
\[
 \E_A\Bigl[\prod_{t=1}^T\Phi\{-k(r_t+A)\}\Bigr]
 \approx\frac{1}{\sqrt\pi}\sum_{j=1}^Jw_j
 \prod_{t=1}^T\Phi\Bigl\{-k\Bigl(r_t+\frac{\sqrt2\,\lambda}{\sqrt T}
 x_j\Bigr)\Bigr\}.
\]
The integrand is a product of normal distribution functions, which is
smooth and bounded by one. The cost of one likelihood evaluation is of
order \(NTJ\). The number of nodes should be increased until the
log-likelihood is stable over the region of the parameter space that is
visited, because the integrand becomes steep when \(u/v\) is large.

\subsubsection{Identified components and panel length}
\label{app:haar:price}

For fixed \(T\), the \(T-1\) normalized period effects are common to
all units. The contrast regression
\[
 Qy_i=Q\gamma+Q\,g_\beta(x_i)+Q\varepsilon_i
\]
retains them. A simultaneous shift of all period effects is absorbed
by the intercepts, so \(\gamma_T=0\) fixes the origin of the period effects. The same
argument rules out separate identification of a frontier intercept,
the coefficients of inputs that are constant over periods, and permanent inefficiency.
The mean of the error in levels drops out of the contrast mean.
Under a specified law, other features of the contrast distribution
may nevertheless identify the parameter that determines this mean.
For example, in the half-normal model the mean error in levels is
\[
 \E\varepsilon_{it}=-u\sqrt{2/\pi}.
\]
A change in this mean alone is observationally equivalent to a
common change in the intercepts. When the scale is identified by
a higher cumulant of the contrasts, the model also determines the
mean indirectly. This distinction is essential for interpreting
a posterior for transitory inefficiency.

A contrast
\(q^\top \varepsilon_i\) with weights \(q=(q_1,\dots,q_T)^\top\) has third
cumulant
\[
 \kappa_3(q^\top \varepsilon_i)=\Bigl(\sum_{t=1}^T q_t^3\Bigr)\kappa_3(\varepsilon_{it}).
\]
With \(T=2\) the only contrast has weights proportional to \((1,-1)\),
so \(\sum_tq_t^3=0\). The contrast is the difference of two independent
variables with the same distribution, and its distribution is
symmetric. Reversing the sign of the shortfall interchanges two
identically distributed draws in their difference. Production and
cost frontiers therefore give the same contrast law, and only
even powers of the shortfall scale enter its expansion. With \(T\ge3\) there are contrasts with
\(\sum_tq_t^3\ne0\). The second row of the three-period basis in the main text has
\[
 \sum_tq_t^3=-1/\sqrt6,
\]
which gives \eqref{eq:scale-id}.
Theorem~\ref{thm:unified-panel} turns this observation into the orders
\(s^4\) and \(s^3\) and into the information as a function of \(T\).

\subsubsection{Worked examples for two and three periods}
\label{app:haar:worked}

This subsection carries out the integral
\eqref{eq:haar-integrated-density} in full for \(T=2\) and \(T=3\),
the two cases that determine the results of the paper. Write
\[
 e_t=y_t-\mu_{it}(\vartheta)
\]
for the residual at period \(t\) before subtracting the unit intercept. For independent, identically distributed errors with the required
moments and Gaussian noise, the cumulant of order
\(j\) is
\begin{equation}\label{eq:haar-contrast-cumulant}
\begin{gathered}
 \kappa_j(q^\top\varepsilon_i)
 =\Bigl(\sum_{t=1}^Tq_t^j\Bigr)\kappa_j(\varepsilon_{it}),\qquad \kappa_j(\varepsilon_{it})=(-u)^j\kappa_j(w_{it})\quad(j\ge3),\\
 \varepsilon_{it}=v_{it}-uw_{it}.
\end{gathered}
\end{equation}
The second equality holds
because the Gaussian noise has no cumulants of order three or higher.

\medskip
\noindent{\bf Two periods.}

\par\Needspace{3.5\baselineskip}\medskip
\noindent{\bfseries Step 1 (the integral).} With \(T=2\),
\[
 \ell_H(y;\vartheta,u,v)
 =\int_{\R}f_\varepsilon(e_1-a)\,f_\varepsilon(e_2-a)\,da .
\]

\par\Needspace{3.5\baselineskip}\medskip
\noindent{\bfseries Step 2 (substitution).} Let \(d=e_1-e_2\) and substitute
\(m=e_2-a\), so that \(e_1-a=m+d\) and \(dm=-da\). Then
\[
 \ell_H(y;\vartheta,u,v)
 =\int_{\R}f_\varepsilon(m+d)\,f_\varepsilon(m)\,dm .
\]
The right-hand side is the convolution formula for the density of
\(\varepsilon_{i1}-\varepsilon_{i2}\) at \(d\). The integrated likelihood therefore equals the density of this difference.

\par\Needspace{3.5\baselineskip}\medskip
\noindent{\bfseries Step 3 (the orthonormal contrast).} The orthonormal
contrast is
\[
 z=(e_1-e_2)/\sqrt2=d/\sqrt2.
\]
A change of scale gives
its density,
\[
 p_Q(z;u,v)=\sqrt2\,\ell_H(y;\vartheta,u,v),
\]
which is \eqref{eq:haar-general-T} with \(T=2\).

\par\Needspace{3.5\baselineskip}\medskip
\noindent{\bfseries Step 4 (symmetry).} Denote the integral in Step~2 by
\(g(d)\). The substitution \(m'=m-d\) gives
\begin{gather*}
 g(-d)=\int_{\R}f_\varepsilon(m-d)\,f_\varepsilon(m)\,dm =\int_{\R}f_\varepsilon(m')\,f_\varepsilon(m'+d)\,dm' =g(d).
\end{gather*}
The density is symmetric for every error density \(f_\varepsilon\),
however skewed. Every odd cumulant that exists is zero.

\par\Needspace{3.5\baselineskip}\medskip
\noindent{\bfseries Step 5 (what remains).} The weights are
\[
 q=(1,-1)^\top/\sqrt2,
\]
so \(\sum_tq_t^3=0\) and
\(\sum_tq_t^4=1/2\). By \eqref{eq:haar-contrast-cumulant},
\begin{gather*}
 \kappa_3(z)=0,\qquad \kappa_4(z)=\tfrac12u^4\kappa_4(w_{it}).
\end{gather*}
At a fixed composed variance and with nonzero fourth cumulant, the
first shape signal is of order \(u^4\). This is the source of the coordinate \(s^4\) in
Theorem~\ref{thm:unified-panel}.

\par\Needspace{3.5\baselineskip}\medskip
\noindent{\bfseries Step 6 (normal--half-normal form).} Here
\[
 r=Q^\top z=(z,-z)^\top/\sqrt2,
\]
and
\eqref{eq:haar-explicit-T} with \(T=2\) gives
\begin{gather*}
 p_Q(z;u,v)=\frac{4}{(2\pi\lambda^2)^{1/2}}
 \exp\Bigl(-\frac{z^2}{2\lambda^2}\Bigr)
 \E_A\Bigl[\Phi\{-k(z/\sqrt2+A)\}\,\Phi\{-k(-z/\sqrt2+A)\}\Bigr],\\
 A\sim N(0,\lambda^2/2).
\end{gather*}

\medskip
\noindent{\bf Three periods.}

\par\Needspace{3.5\baselineskip}\medskip
\noindent{\bfseries Step 1 (the integral).} With \(T=3\),
\[
 \ell_H(y;\vartheta,u,v)
 =\int_{\R}f_\varepsilon(e_1-a)\,f_\varepsilon(e_2-a)\,
  f_\varepsilon(e_3-a)\,da .
\]

\par\Needspace{3.5\baselineskip}\medskip
\noindent{\bfseries Step 2 (differences from the first period).} Let
\(d_2=e_2-e_1\) and \(d_3=e_3-e_1\), and substitute \(m=e_1-a\). Then
\begin{equation}
 \ell_H(y;\vartheta,u,v)
 =\int_{\R}f_\varepsilon(m)\,f_\varepsilon(m+d_2)\,
  f_\varepsilon(m+d_3)\,dm .
 \label{eq:haar-three-differences}
\end{equation}
The map
\[
 (\varepsilon_{i1},\varepsilon_{i2},\varepsilon_{i3})\mapsto (\varepsilon_{i1},\varepsilon_{i2}-\varepsilon_{i1}, \varepsilon_{i3}-\varepsilon_{i1})
\]
has Jacobian determinant one, so
the integrand is the joint density of these three variables at
\((m,d_2,d_3)\). Integrating over \(m\) gives the joint density of the
two differences at \((d_2,d_3)\). With \(d_2=d_3=h\),
\eqref{eq:haar-three-differences} is the denominator of
\eqref{eq:ratio} in the main text.

\par\Needspace{3.5\baselineskip}\medskip
\noindent{\bfseries Step 3 (the orthonormal contrasts).} For the basis \(Q\)
of Section~\ref{sec:haar-integration},
\begin{gather*}
 z_1=\frac{e_2-e_3}{\sqrt2}=\frac{d_2-d_3}{\sqrt2},\qquad z_2=\frac{-2e_1+e_2+e_3}{\sqrt6}=\frac{d_2+d_3}{\sqrt6}.
\end{gather*}
The linear map
\[
 (d_2,d_3)\mapsto(z_1,z_2)
\]
has determinant
\[
 \frac{1}{\sqrt2}\cdot\frac{1}{\sqrt6}
 +\frac{1}{\sqrt2}\cdot\frac{1}{\sqrt6}=\frac{1}{\sqrt3}.
\]
The density of \((z_1,z_2)\) is the density of \((d_2,d_3)\) divided
by this determinant,
\[
 p_Q(z;u,v)=\sqrt3\,\ell_H(y;\vartheta,u,v),
\]
which is \eqref{eq:haar-general-T} with \(T=3\).

\par\Needspace{3.5\baselineskip}\medskip
\noindent{\bfseries Step 4 (centering at the unit mean).} Substitute instead
\(m=\bar e-a\), where
\[
 \bar e=(e_1+e_2+e_3)/3.
\]
The deviations
\(e_t-\bar e\) are the entries of \(r=Q^\top z\),
\begin{gather*}
 r_1=-\frac{2z_2}{\sqrt6},\qquad r_2=\frac{z_1}{\sqrt2}+\frac{z_2}{\sqrt6},\qquad r_3=-\frac{z_1}{\sqrt2}+\frac{z_2}{\sqrt6},\\
 \ell_H(y;\vartheta,u,v)
 =\int_{\R}f_\varepsilon(r_1+m)\,f_\varepsilon(r_2+m)\,
  f_\varepsilon(r_3+m)\,dm .
\end{gather*}
This is the form used in \eqref{eq:haar}. Steps~2 and~4 give the same
value, because they differ only by a shift of the integration variable.

\par\Needspace{3.5\baselineskip}\medskip
\noindent{\bfseries Step 5 (skewness survives).} The weights of \(z_1\) are
\((0,1,-1)/\sqrt2\), with \(\sum_tq_t^3=0\). The weights of \(z_2\)
are \((-2,1,1)/\sqrt6\), with
\[
 \sum_{t=1}^3q_t^3=\frac{-8+1+1}{6\sqrt6}=-\frac{1}{\sqrt6}.
\]
By \eqref{eq:haar-contrast-cumulant} with \(j=3\),
\begin{gather*}
 \kappa_3(z_1)=0,\qquad \kappa_3(z_2)=\frac{u^3\kappa_3(w_{it})}{\sqrt6}.
\end{gather*}
For half-normal \(w_{it}\),
\[
 \kappa_3(w_{it})=c_3,
\]
which gives
\eqref{eq:scale-id}. The joint third cumulants follow in the same
way from the products of the weights:
\begin{gather*}
 \kappa(z_1,z_1,z_2)=-u^3\kappa_3(w_{it})
 \sum_{t=1}^3q_{1t}^2q_{2t}=-\frac{u^3\kappa_3(w_{it})}{\sqrt6},\qquad \kappa(z_1,z_2,z_2)=0 .
\end{gather*}
When \(\kappa_3(w_{it})\ne0\) and the composed variance is fixed,
the first shape signal has order \(u^3\). It appears in both \(z_2^3\) and \(z_1^2z_2\) with opposite
signs. This is the source of the coordinate \(s^3\) in
Theorem~\ref{thm:unified-panel} and of the two-contrast cubic
\(z_2^3-3z_1^2z_2\) in Appendix~\ref{sec:two-sided-regions}.

\par\Needspace{3.5\baselineskip}\medskip
\noindent{\bfseries Step 6 (normal--half-normal form).} With the \(r_t\) of
Step~4, \eqref{eq:haar-explicit-T} with \(T=3\) is
\eqref{eq:haar-quadrature} of the main text.

\subsubsection{Other error distributions, simulation, and unbalanced
panels}\label{app:haar:general}

The density identity and the invariance argument in
Appendix~\ref{app:haar:measure} require no Gaussian assumption. For another noise distribution, such as
the scaled Student-\(t\) noise of
Section~\ref{sec:app-setup}, the density \(f_\varepsilon\) is itself a
one-dimensional integral, and \eqref{eq:haar-integrated-density} is
still well defined and invariant.

The rank procedure does not need the integrated density in closed
form. It needs only Proposition~\ref{prop:haar-main}(d): given the
inputs, the distribution of a statistic that is unchanged by
unit-specific shifts depends on \((\vartheta,u,v)\) and on the error
distribution, and it does not depend on \(\alpha_1,\dots,\alpha_N\).

\medskip
The residuals of the within regression are functions of the contrasts,
and so are the moment statistics and the quantile statistics
\eqref{eq:quantile-stats}. Proposition~\ref{prop:haar-main}(d)
therefore allows the reference panels of Theorem~\ref{thm:rank} to be
simulated with all unit effects set to zero, for any error
distribution from which one can draw. The unit effects may be
correlated with the inputs in an arbitrary way, because they never
enter the distribution of the statistic.

\medskip
\noindent{\bf Unbalanced panels.} The integration is done unit by unit,
so units may have different numbers of periods. If unit \(i\) is
observed at \(T_i\) periods, \eqref{eq:haar-integrated-density} is
taken over its \(T_i\) observations, and
Proposition~\ref{prop:haar-main} holds with \(T\) replaced by
\(T_i\). A unit with \(T_i=1\) has
\[
 \ell_H=\int f_\varepsilon(y_1-\mu_{i1}-a)\,da=1
\]
and supplies no information. Appendix~\ref{sec:mixed-dates} treats unbalanced panels.

The calculation conditions on the observation pattern when doing so
preserves the stipulated error law.

\medskip
\noindent\textbf{Haar measure and Haar wavelets.}
Haar measure specifies how to integrate over translations. A Haar
wavelet transform is a choice of coordinates. For instance, with
\(T=2^j\) periods the first row of the orthonormal discrete Haar
transform averages all periods with weight \(1/\sqrt T\). Its remaining
\(T-1\) rows are orthogonal to the constant vector. Keeping these
detail coefficients gives one admissible choice of \(Q\). By
Proposition~\ref{prop:haar-main}(c), any other complete orthonormal
contrast basis gives the same likelihood. The integration argument
places no dyadic restriction on \(T\).

\subsubsection{Bayesian interpretation}\label{app:haar:bayes}

Let \(\theta\) denote all structural parameters, and let
\(\pi_H(d\theta)\) be a proper prior for them. Consider the joint prior
\[
 \pi_H(d\theta)\prod_{i=1}^N d\alpha_i ,
\]
in which every unit effect has the Haar measure as its prior,
independently of \(\theta\) and of the inputs. The joint posterior of
\((\theta,\alpha_1,\dots,\alpha_N)\) is proportional to
\[
 \pi_H(d\theta)\prod_{i=1}^N
 p(y_i\mid\alpha_i,\theta)\,d\alpha_i .
\]
Integrating over \(\alpha_1,\dots,\alpha_N\) gives, by the definition
\eqref{eq:haar-integrated-density},
\[
 \Pi_H(d\theta\mid Qy,x)\ \propto\
 \pi_H(d\theta)\prod_{i=1}^N\ell_H(y_i;\theta).
\]
By \eqref{eq:haar-general-T} this is the posterior
\eqref{eq:haar-posterior} of the main text when \(T=3\). Four remarks follow.

First, in the normal--half-normal model with
\[
 v\ge\underline v>0,
\]
Proposition~\ref{prop:haar-posterior} ensures a finite, positive
normalizing constant. For a general density, the pointwise bound in
Proposition~\ref{prop:haar-main}(a) alone need not give a uniform
bound over a prior's support.

Second, integrating separately for each unit leaves a posterior over
a fixed number of common parameters. The unit integrals can be
evaluated by one-dimensional quadrature.

Third, this marginal posterior is exactly the posterior for the
contrast experiment. Its weak-signal limit follows from
Theorem~\ref{thm:exact-posterior-limit} under the conditions stated
there.

Fourth, whenever the unit integral is finite and positive, dividing
\eqref{eq:haar-full-density} by that integral gives the conditional
posterior density of \(\alpha_i\) given the common parameters and the
observations. In detail, conditional on \(\theta\), the joint
posterior of the intercepts is the product of the densities
\[
 \pi_i(a\mid y_i,x_i,\theta)
 =\frac{p(y_i\mid a,\theta)}{\ell_H(y_i;\theta)}.
\]
Each integrates to one by \eqref{eq:haar-integrated-density}.
A shift of the entire history by \(b\) shifts this conditional
density by the same amount,
\[
 \pi_i(a+b\mid y_i+b\ind_T,x_i,\theta)
 =\pi_i(a\mid y_i,x_i,\theta).
\]
The structural posterior is unchanged. There is no need to sample
the \(N\) intercepts to obtain it. The conditional density describes
the combined intercept, so it cannot distinguish permanent
inefficiency from the other components of that intercept. A proper
prior for the unit levels would supply additional information about
their distribution and generally change the structural posterior.

\subsubsection{Where each property is used}\label{app:haar:use}

\noindent\textbf{Elimination at fixed panel length.}
Proposition~\ref{prop:haar-main}(a)--(b) bounds the integral,
removes each unit intercept, and supplies the factor \(\sqrt T\)
that normalizes the contrast density. Multiplication across units
gives \eqref{eq:haar-likelihood} at three periods and the posterior
of Proposition~\ref{prop:haar-posterior}. The same construction
works at any fixed \(T\ge2\).

\medskip
\noindent\textbf{Information and posterior limits.}
Proposition~\ref{prop:haar-main}(b)--(c) identifies the Jacobian
of a change of contrast coordinates. This determinant cancels in
the likelihood ratio between any two parameter values. Thus the
expansions in Theorems~\ref{thm:unified-panel} and
\ref{thm:exact-posterior-limit} concern the whole contrast
experiment. Using only one coordinate of a longer history may lose
information.

\medskip
\noindent\textbf{Simulation and inference.}
Proposition~\ref{prop:haar-main}(d) justifies simulating the
contrast statistics with all unit effects set to zero.
Theorem~\ref{thm:rank} uses this fact at each candidate parameter.
Proposition~\ref{prop:law-union} applies the same argument separately
under each specified error law. Corollary~\ref{cor:levels} addresses
the complementary question of what the levels can add when coverage
must hold uniformly over the incidental parameters.

\Needspace{6\baselineskip}
\subsection{Proof of Proposition~\ref{prop:haar-posterior}}
\label{app:proof:haar-posterior}
\localproofanchor\label{proofstart:haar-posterior}\nopagebreak[4]
\noindent{\bf Ideas of proof.} Conditional on the half-normal draws, the contrasts of a unit are
Gaussian with variance $v^2$. Each unit's contrast density is
therefore positive and at most $(2\pi\underline v^2)^{-1}$. The
likelihood is bounded and positive, so integrating it against a
proper prior gives a finite, positive constant. A rotation of the
contrast basis is an orthogonal change of variables. It leaves the
likelihood, and hence the posterior, unchanged. Step~1 uses
Assumption~\ref{ass:model} with half-normal $F$. Steps~2 and~3 use
the bound $\underline v>0$ of Assumption~\ref{ass:space}.

Conditioning on the latent half-normal variables gives a bound
that holds for every admissible parameter. We then compare the
two posterior measures under a rotation of the contrast coordinates.

\par\Needspace{3.5\baselineskip}\medskip
\noindent{\bfseries Step 1 (a conditional Gaussian representation).}
Write
\begin{gather*}
 \varepsilon_i=v_i-uw_i,\qquad v_i\sim N(0,v^2I_3),\qquad w_i=(|z_{i1}|,|z_{i2}|,|z_{i3}|)^\top,\qquad w_i\perp v_i.
\end{gather*}
Since $v^2QQ^\top=v^2I_2$, the conditional contrast density is
Gaussian with mean $-uQw_i$ and covariance $v^2I_2$. Thus
\[
 p_Q(z;u,v)=\E_{w_i}\{\phi_2(z+uQw_i;v^2I_2)\}.
\]
To relate this expression to \eqref{eq:haar}, complete $Q$ with
the row $\ind_3^\top/\sqrt3$. Conditional on $w_i$, the two
blocks of the rotated errors are independent Gaussians, so integrating
the last coordinate removes its Gaussian density factor. Tonelli's
theorem permits this integration before or after averaging over $w_i$.

\par\Needspace{3.5\baselineskip}\medskip
\noindent{\bfseries Step 2 (pointwise bounds on the unit density).} A Gaussian
density with covariance $v^2I_2$ is strictly positive and
at most $(2\pi v^2)^{-1}$. The expectation of a strictly positive
function is strictly positive, and
\[
 v\ge\underline v>0
\]
on the scale
class. Therefore, for every finite $z$,
\[
 0<p_Q(z;u,v)\le(2\pi\underline v^2)^{-1}.
\]

\par\Needspace{3.5\baselineskip}\medskip
\noindent{\bfseries Step 3 (the normalizing constant).} By Step~2 the likelihood
\eqref{eq:haar-likelihood} satisfies
\[
 0<L_H(\theta)\le(2\pi\underline v^2)^{-N}
\]
for every $\theta$ in
the support of the prior. Each Gaussian density in Step~1 is
continuous in the candidate residual and scales and bounded by the
constant in Step~2. Dominated convergence gives continuity of the
likelihood, including at $u=0$. Integrating against the proper prior gives
\[
 \int L_H\,d\pi_H\le(2\pi\underline v^2)^{-N}<\infty.
\]
Strict positivity holds at every parameter in the support,
including $u=0$. A proper prior with an atom at zero therefore
poses no problem for normalization.

\par\Needspace{3.5\baselineskip}\medskip
\noindent{\bfseries Step 4 (a change of basis leaves the likelihood unchanged).} Let
$\widetilde Q=AQ$ with $AA^\top=I_2$. The data, period contrasts, and regressors transform jointly as
\[
 \widetilde Qy_i=AQy_i,\qquad
 \widetilde\delta=A\delta,\qquad \widetilde B_i=AB_i.
\]
The candidate residual becomes
\begin{gather*}
 \widetilde Qy_i-\widetilde\delta-\widetilde B_i\beta=A(Qy_i-\delta-B_i\beta) =Az .
\end{gather*}
The transformed error is
\[
 \widetilde Q\varepsilon_i=A(Q\varepsilon_i).
\]
The map
$z\mapsto Az$ is linear with Jacobian of absolute determinant one, so
the density of $\widetilde Q\varepsilon_i$ at $Az$ equals the density of
$Q\varepsilon_i$ at $z$:
\[
 p_{\widetilde Q}(Az;u,v)=p_Q(z;u,v).
\]
Taking the product over units,
\[
 \widetilde L_H(A\delta,\beta,u,v)=L_H(\delta,\beta,u,v).
\]

\par\Needspace{3.5\baselineskip}\medskip
\noindent{\bfseries Step 5 (the posterior of $(\beta,u,v)$ and of the gap).} Let
the prior in the new basis be the image of $\pi_H$ under
\[
 (\delta,\beta,u,v)\mapsto(A\delta,\beta,u,v).
\]
For a measurable set
$C$ of values of $(\beta,u,v)$, the change of variables
\[
 \widetilde\delta=A\delta
\]
and Step~4 give
\[
 \int\ind\{(\beta,u,v)\in C\}\,\widetilde L_H\,d\widetilde\pi_H
 =\int\ind\{(\beta,u,v)\in C\}\,L_H\,d\pi_H .
\]
The same identity with $C$ equal to the whole space equates the
normalizing constants.

Division by this common constant establishes equality of the
marginal posterior measures. The gap map in \eqref{eq:gaps} is a function of
$(\beta,u,v)$ at fixed benchmarks. Pushing the equal marginal
posteriors through this map gives equal posteriors for the gaps. \qed

\Needspace{6\baselineskip}
\subsection{Proof of Proposition~\ref{prop:gap}}
\label{app:proof:gap}
\localproofanchor\label{proofstart:gap}\nopagebreak[4]
\noindent{\bf Ideas of proof.} $T(h)$ is the expected first-period efficiency given that the other
two errors exceed the first by $h$. Two monotonicity facts drive the
proof. A larger $h$ makes a low first-period error more likely
(Steps~1 and~2), and a lower error means lower expected efficiency
(Step~3). Hence $T$ decreases in $h$ and both gaps are nonnegative
(Step~4). For small $u$, expand the conditional expectation to
second order. The first-order loss is the same for the three
histories and cancels in each gap. The surviving term is a covariance,
equal to $2c_2u^2h/(3v^2)$ (Steps~5 to~7). The proof uses
Assumption~\ref{ass:model} with half-normal $F$. Compactness of the
parameter space in Assumption~\ref{ass:space} gives uniformity.

We separate two effects of increasing the frontier
increment. A larger increment shifts the conditional first-period
error downward. Conditional on that error, expected efficiency is
strictly increasing in the error. Together these statements establish
the required ordering. The expansion then determines how quickly
the gaps disappear as $u$ approaches zero.

Throughout,
\[
 f_\varepsilon(e)=2\phi(e/\lambda)\Phi(-ke)/\lambda
\]
is the density
of one composed error and
\[
 \ell(e)=\E[e^{-u_{i1}}\mid \varepsilon_{i1}=e].
\]

\par\Needspace{3.5\baselineskip}\medskip
\noindent{\bfseries Step 1 (the conditional density of the first-period error).}
Transform the errors to $(e,h_2,h_3)$, where
\begin{gather*}
 e=\varepsilon_{i1},\qquad h_t=\varepsilon_{it}-\varepsilon_{i1}
\end{gather*}
for $t=2,3$.
The inverse map is
\[
 (e,h_2,h_3)\mapsto(e,e+h_2,e+h_3)
\]
and has
determinant one. Independence gives joint density
$f_\varepsilon(e)f_\varepsilon(e+h_2)f_\varepsilon(e+h_3)$.
The marginal density of the differences is strictly positive, so
evaluating the conditional density at $h_2=h_3=h$ gives
\[
 g_h(e)=
 \frac{f_\varepsilon(e)f_\varepsilon(e+h)^2}
      {\int f_\varepsilon(a)f_\varepsilon(a+h)^2\,da}.
\]
By independence of the pairs $(v_{it},u_{it})$ across periods,
the conditional distribution of $u_{i1}$ given the three errors
depends only on $\varepsilon_{i1}$. The conditional mean in \eqref{eq:ratio} is consequently
$\int\ell(e)g_h(e)\,de$. Strict positivity of the marginal density
makes the ratio well defined at every benchmark, including points
on the diagonal $h_2=h_3$.

\par\Needspace{3.5\baselineskip}\medskip
\noindent{\bfseries Step 2 (ordering the conditional errors).}
The log density, up to a constant, is
\[
 \log f_\varepsilon(e)=-e^2/(2\lambda^2)+\log\Phi(-ke).
\]
The Gaussian term is strictly concave. To verify concavity of the
other term, write
\[
 m(a)=\phi(a)/\Phi(a).
\]
The integral below is positive because $a-b>0$ throughout
the interior of its integration range. Differentiating the ratio
therefore gives
\begin{gather*}
 a\Phi(a)+\phi(a)=\int_{-\infty}^a(a-b)\phi(b)\,db>0,\qquad m'(a)=-m(a)\{a+m(a)\}<0.
\end{gather*}
Since $m$ is the derivative of $\log\Phi$, the latter function
is concave. The strictly concave Gaussian term makes
$(\log f_\varepsilon)'$ strictly decreasing. For $h'>h$,
define the density ratio by
\[
 r(e)=g_{h'}(e)/g_h(e).
\]
Up to a constant independent of $e$, its logarithm is
\[
 \log r(e)=2\int_h^{h'}(\log f_\varepsilon)'(e+t)\,dt+\text{constant}.
\]
The integrand decreases strictly in $e$ at every $t$. The
integral and hence $r$ are strictly decreasing.
For any bounded strictly increasing function $\zeta$, the difference
$\int\zeta g_{h'}-\int\zeta g_h$ equals
$\Cov_{g_h}(\zeta,r)$, because $\E_{g_h} r=1$.
For independent $E,E'$ with density $g_h$,
\[
 2\Cov_{g_h}(\zeta,r)=
 \E[(\zeta(E)-\zeta(E'))(r(E)-r(E'))]<0 .
\]
The strict inequality follows because $E\ne E'$ almost surely
and the two differences have opposite signs. This also identifies
the direction of the shift without any differentiability assumption
on $\zeta$.

\par\Needspace{3.5\baselineskip}\medskip
\noindent{\bfseries Step 3 (monotonicity of $\ell$ and of $T$).}
Fix $u>0$. The density of $u_{i1}$ conditional on
\[
 \varepsilon_{i1}=e
\]
is proportional to
$f_{u_{i1}}(a)\phi\{(e+a)/v\}$ on $a\ge0$, where
$f_{u_{i1}}$ is the half-normal density at scale $u$.
For $e'>e$, the ratio of the conditional density at $e'$ to that
at $e$ is proportional to
\[
 \exp\!\left\{-\frac{(e'+a)^2-(e+a)^2}{2v^2}\right\}
 \propto\exp\!\left\{-\frac{(e'-e)a}{v^2}\right\}.
\]
Both this ratio and the function $a\mapsto e^{-a}$ strictly decrease.
The covariance argument in Step~2, now under the conditional law
at $e$, gives $\ell(e')>\ell(e)$. Since $0<\ell\le1$,
Step~2 applied with $\zeta=\ell$ then gives
\[
 T(h';u,v)<T(h;u,v).
\]

\par\Needspace{3.5\baselineskip}\medskip
\noindent{\bfseries Step 4 (continuity and gap bounds).}
Writing $w_1=|z_{i1}|$, the tilted density is
\[
 \ell(e)f_\varepsilon(e)
   =\E_{w_1}\!\left[e^{-uw_1}\phi\{(e+uw_1)/v\}/v\right].
\]
It is continuous in $(e,u,v)$, including at $u=0$, by
dominated convergence and $v\ge\underline v$, and is bounded
above by $f_\varepsilon(e)$.
With
\[
 \overline\lambda^2=\overline u^2+\overline v^2,
\]
the
density formula gives the uniform bound
\[
 f_\varepsilon(e)
 \le \frac{2}{\sqrt{2\pi}\underline v}
       \exp\{-e^2/(2\overline\lambda^2)\}.
\]
Both integrands in \eqref{eq:ratio} are bounded by a fixed
multiple of this envelope, using the boundedness of
$f_\varepsilon(e+h)^2$. The numerator and denominator are
therefore jointly continuous in the two scales and $h$. The
denominator is positive and $0<T\le1$.

At $u=0$, the inefficiency draw is zero almost surely, giving
$T=1$. The frontier is nondecreasing, so $h_-,h_+\ge0$.
The ordering in Step~3 gives $d_1,d_2\ge0$, and
\[
 d_1+d_2=T(-h_-)-T(h_+)\le1.
\]

\par\Needspace{3.5\baselineskip}\medskip
\noindent{\bfseries Step 5 (the conditional law of the half-normal vector).}
Let $w=w_i$ be the vector in the proof of
Proposition~\ref{prop:haar-posterior}. Conditional on $w$,
$Q\varepsilon_i$ has mean $-uQw$ and covariance $v^2I_2$.
At $Q\varepsilon_i=r$, the conditional law of $w$ is its
original law reweighted by the Gaussian contrast density at $r$.
Removing the common factor $\exp\{-\|r\|^2/(2v^2)\}$ gives
\begin{gather*}
 L_u(w)=\exp\{-u\,a(w)-u^2\|Qw\|^2/(2v^2)\},\qquad a(w)=r^\top Qw/v^2 .
\end{gather*}
The efficiency expectation is the ratio
$\E[e^{-uw_1}L_u(w)]/\E[L_u(w)]$ under the original law of $w$.

\par\Needspace{3.5\baselineskip}\medskip
\noindent{\bfseries Step 6 (second-order expansion with a uniform remainder).}
Expanding the exponentials to second order in $u$,
\begin{align*}
 \E[L_u]&=1-u\,\E a+u^2\{\tfrac12\E a^2-m_0\}+O(u^3),\\
 \E[e^{-uw_1}L_u]&=1-u\,\E(w_1+a)
   +u^2\{\tfrac12\E(w_1+a)^2-m_0\}+O(u^3),\\
 m_0&=\E\|Qw\|^2/(2v^2).
\end{align*}
Because $\E w=c_1\ind_3$ and
$Q\ind_3=0$, $\E a=0$. With $\E w_1=c_1$ and $\E w_1^2=1$, the
common second-order terms cancel on division. The ratio is
\[
 1-c_1u+u^2\{\tfrac12+\E(w_1a)\}+O(u^3)
 =1-c_1u+\frac{u^2}{2}+\frac{u^2}{v^2}\Cov(w_1,r^\top Qw)+O(u^3).
\]
The coordinates of $w$ are independent with variance $c_2$, so
\[
 \Cov(w_1,r^\top Qw)=c_2(Q^\top r)_1.
\]

On the parameter space of Assumption~\ref{ass:space}, $\|r\|$ is bounded because the increments are
bounded on the compact simplex, $v\ge\underline v$, and
$u\le\overline u$. The third derivatives in $u$ of the two
expectations are bounded by expectations of polynomials in $\|w\|$
times $\exp\{u\|r\|\|w\|/v^2\}$, which are finite and bounded on these
classes because $w$ has Gaussian tails. By Jensen's inequality and
$\E a=0$,
\[
 \E[L_u]\ge\exp\{-u^2m_0\},
\]
which is bounded away from
zero. The $O(u^3)$ term is therefore uniform.

\par\Needspace{3.5\baselineskip}\medskip
\noindent{\bfseries Step 7 (the benchmark histories).} The conditioning event of Step~1 is $Q\varepsilon_i=r$ with
\[
 r=hQ(e_2+e_3)=-hQe_1,
\]
since $Q\ind_3=0$. Then
\begin{gather*}
 Q^\top r=-h(I_3-\ind_3\ind_3^\top/3)e_1,\qquad (Q^\top r)_1=-2h/3.
\end{gather*}
Step~6 gives
\[
 T(h;u,v)=1-c_1u+\frac{u^2}{2}-\frac{2c_2u^2}{3v^2}h+O(u^3).
\]
The terms $1-c_1u+u^2/2$ are common to the three histories.
Only the linear dependence on $h$ survives in the second-order
part of either gap. The coefficients are therefore
$2c_2h_-/(3v^2)$ and $2c_2h_+/(3v^2)$, as asserted in
\eqref{eq:gap-expansion}. \qed

\Needspace{6\baselineskip}
\subsection{Proof of Theorem~\ref{thm:unified-panel}}
\label{app:proof:unified-panel}
\localproofanchor\label{proofstart:unified-panel}\nopagebreak[4]
\noindent{\bf Ideas of proof.} Standardize the contrasts of one unit so that they have mean zero
and identity covariance for every $s$. Their law is a Gaussian
vector perturbed by the standardized shortfall contrast,
$\sqrt{1-s^2}\,G+sA$ (Step~1). Expand the density ratio to the
Gaussian law in Hermite polynomials. The coefficient of a polynomial
of degree $k$ is $s^k$ times a moment of $A$ (Step~2). Degrees
one and two vanish because the mean and variance are fixed. With at
least three periods the first surviving term is cubic and proportional
to $\kappa_3$. With two periods the contrast is the difference of two
identically distributed errors and is symmetric, so the cubic term
vanishes and the first term is quartic, proportional to $\kappa_4$
(Step~3). Summing over units gives a quadratic expansion of the log
likelihood ratio with two independent Gaussian scores (Steps~4
and~5). The scale $r_N$ is the amplitude at which the total
information equals one. At every fixed $c>0$, a nearby amplitude
$c+\delta$ makes the two laws close in total variation while
separating their gap vectors by a positive multiple of $r_N^2$.
Step~6 bounds the second moments needed to pass to the Gaussian
comparison. Step~7 transfers coverage and bounds the diameter.

The assumptions enter as follows.
Assumption~\ref{ass:model} gives the representation in Step~1 and the
independence used in Steps~4 and~5. The moment condition of
Assumption~\ref{ass:law} gives the $L^2$ bound of Step~2 and the
uniform remainder in Step~6, and its cumulant condition makes the
leading terms of Step~3 nonzero. Assumptions~\ref{ass:space}
and~\ref{ass:local} keep both local paths inside the parameter space,
and the nonflat frontier separates the two gap pairs in Step~7.

The first nonzero Hermite coefficient for each history length
determines the local likelihood ratio.
The gap expansion then converts a comparison of two nearby invariant
laws into the diameter bound.

\noindent{\bfseries Step 1 (the standardized invariant error).} For unit $i$, the invariant error is
\[
 Q_i\varepsilon_i=Q_iv_i-uQ_iw_i.
\]
Because $Q_i\ind=0$, the mean of $w_i$
has no effect on the contrast, since
\begin{gather*}
 Q_iw_i=Q_i(w_i-\mu_F\ind),\qquad A_i=-Q_i(w_i-\mu_F\ind)/\sigma_F.
\end{gather*}
Independence across periods gives $\E A_i=0$ and
$\Cov(A_i)=Q_iQ_i^\top=I_{T_i-1}$. Write $G_i=Q_iv_i/v$.
Assumption~\ref{ass:model}(ii)--(iv) implies
$G_i\sim N(0,I_{T_i-1})$, independently of $A_i$.
Since $v/\omega_0=\sqrt{1-s^2}$ and $u\sigma_F/\omega_0=s$,
\[
 Z_{i,s}=Q_i\varepsilon_i/\omega_0=\sqrt{1-s^2}\,G_i+sA_i.
\]

The frontier, period effects, and
$\omega_0$ are known, so the experiment is generated by the
$Z_{i,s}$. Let $p_{T,s}$ be the density of $Z_{i,s}$ and
$\phi=p_{T,0}$ the standard normal density of dimension $d=T_i-1$.

\par\Needspace{3.5\baselineskip}\medskip
\noindent{\bfseries Step 2 (an $L^2$ bound and the Hermite coefficients).} Let
$A,A'$ be independent copies of $A_i$ and $D_s=1-s^4$. The
density is
\[
 p_{T,s}(z)=\E\phi_d\{z-sA;(1-s^2)I_d\}.
\]
Writing the
square as an expectation over $(A,A')$ and completing the square in
$z$ coordinate by coordinate,
\[
 \int\frac{p_{T,s}(z)^2}{\phi(z)}\,dz
 =D_s^{-d/2}\,\E\exp\!\left\{
 \frac{s^2A^\top A'-\tfrac12s^4(\|A\|^2+\|A'\|^2)}{D_s}\right\}.
\]
Since
\[
 A^\top A'\le\tfrac12(\|A\|^2+\|A'\|^2),
\]
the exponent is at
most $s^2(\|A\|^2+\|A'\|^2)/\{2(1+s^2)\}$.

Independence and the
Cauchy--Schwarz inequality then give
\begin{gather*}
 \int\frac{p_{T,s}^2}{\phi}\le D_s^{-d/2}\Bigl[\E\exp\Bigl\{\frac{s^2\|A\|^2}{2(1+s^2)}\Bigr\}
 \Bigr]^2 \le D_s^{-d/2}\,\E\exp\Bigl\{\frac{s^2\|A\|^2}{1+s^2}\Bigr\}.
\end{gather*}
Because $Q_i$ has orthonormal rows,
\[
 \|A\|^2\le\|w_i-\mu_F\ind\|^2/\sigma_F^2
 \le2(\|w_i\|^2+T_i\mu_F^2)/\sigma_F^2.
\]
The coordinates of $w_i$ are
independent with
\[
 \E\exp(aw^2)<\infty
\]
by Assumption~\ref{ass:law}, and $T_i\le\overline T$ by
Assumption~\ref{ass:model}(i). The
bound is therefore finite at some $s_*>0$, uniformly over the
observation lengths and the orthonormal contrast bases, and
$p_{T,s}/\phi\in L^2(\phi)$ for $0\le s\le s_*$.

Let $\mathcal H_\nu$ be the product probabilists' Hermite polynomial
with multi-index $\nu$. The generating function
\[
 \exp(t^\top z-\|t\|^2/2)=\sum_\nu t^\nu\mathcal H_\nu(z)/\nu!
\]
and
the representation of Step~1 give
\[
 \E\exp(t^\top Z_{i,s}-\|t\|^2/2)
 =\E\exp\{(st)^\top A_i-\|st\|^2/2\},
\]
because the Gaussian part contributes $\exp\{(1-s^2)\|t\|^2/2\}$.
Matching coefficients of $t^\nu$,
\[
 \E\mathcal H_\nu(Z_{i,s})=s^{|\nu|}\E\mathcal H_\nu(A_i).
\]

The
polynomials $\mathcal H_\nu/\sqrt{\nu!}$ form an orthonormal basis of
$L^2(\phi)$, and the coefficient of $p_{T,s}/\phi$ on
$\mathcal H_\nu$ is $\E\mathcal H_\nu(Z_{i,s})/\nu!$. Hence, for
$0\le s\le s_*$,
\begin{gather*}
 \frac{p_{T,s}}{\phi}
 =\sum_\nu s^{|\nu|}\frac{\E\mathcal H_\nu(A_i)}{\nu!}\mathcal H_\nu
 \quad\text{in }L^2(\phi),\\
 \chi^2(p_{T,s},\phi)=\sum_{|\nu|\ge1}s^{2|\nu|}
 \frac{\{\E\mathcal H_\nu(A_i)\}^2}{\nu!}.
\end{gather*}
The terms of degree one vanish because $\E A_i=0$, and those of
degree two because $\Var(A_i)=I$. At $T_i=2$ the scalar $A_i$ is
proportional to $w_{i1}-w_{i2}$ and is symmetric, so every odd
degree vanishes.

\par\Needspace{3.5\baselineskip}\medskip
\noindent{\bfseries Step 3 (leading terms and remainders).} Write $q_t=Q_ie_t$, so that
\[
 A_i=-\sum_tq_t(w_{it}-\mu_F)/\sigma_F
\]
is a sum of independent
centered vectors. Its third moment tensor is
\[
 \E A_i^{\otimes3}=-\kappa_3\sum_tq_t^{\otimes3}.
\]
For any vector $q$, the coefficient of $t^3/3!$ in
$\exp\{tq^\top z-t^2\|q\|^2/2\}$ is
$(q^\top z)^3-3\|q\|^2q^\top z$. Each summand of the third
moment tensor contributes this polynomial with $q=q_t$.
The coefficient of $s^3$ is therefore
\[
 -\frac{\kappa_3}{6}\Bigl\{\sum_t(q_t^\top z)^3
 -3\sum_t\|q_t\|^2q_t^\top z\Bigr\}.
\]

The rows of $Q_i$ form an orthonormal basis for
$\ind_{T_i}^\perp$, so
\[
 Q_i^\top Q_i=I_{T_i}-\ind_{T_i}\ind_{T_i}^\top/T_i.
\]
In particular,
$\|q_t\|^2=1-1/T_i$ for every $t$, and
\[
 \sum_tq_t=Q_i\ind_{T_i}=0.
\]
The linear term therefore vanishes and the
degree-three part is
\[
 P_{T}(z)=-(\kappa_3/6)\sum_t(q_t^\top z)^3.
\]
For a symmetric tensor $S$, contracting with the third Hermite
tensor gives squared $L^2(\phi)$ norm $3!\,\|S\|^2$.
If $S_\nu$ is the common tensor entry for the $3!/\nu!$
orderings of the index pattern $\nu$, the polynomial coefficient
on $\mathcal H_\nu$ is $(3!/\nu!)S_\nu$.
Multiplying the squared coefficients by $\nu!$ and summing
gives the norm identity. Substituting the cumulant tensor and the
inner products of the columns of $Q_i$ gives
\begin{gather*}
 S=-\kappa_3\sum_tq_t^{\otimes3},\qquad q_j^\top q_k=\ind\{j=k\}-1/T.
\end{gather*}
There are $T$ diagonal and $T(T-1)$ off-diagonal entries. Thus
\[
 \E_\phi P_T^2=\frac{\kappa_3^2}{6}\sum_{j,k}(q_j^\top q_k)^3
 =\frac{\kappa_3^2}{6}\frac{(T-1)^3-(T-1)}{T^2}
 =\frac{\kappa_3^2}{6}\frac{(T-1)(T-2)}{T}=\mathcal I_T .
\]

At $T_i=2$,
\[
 A_i=\pm(w_{i1}-w_{i2})/(\sqrt2\sigma_F).
\]
Its fourth
cumulant is
\[
 2\kappa_4(1/\sqrt2)^4=\kappa_4/2.
\]
For a centered scalar
with unit variance, $\E H_4(A_i)$ equals the fourth cumulant, where
$H_4(z)=z^4-6z^2+3$. By Step~2 the first nonzero term is
$s^4P_2$ with
\[
 P_2=(\kappa_4/48)H_4.
\]
Since $\E_\phi H_4^2=4!$,
\[
 \E_\phi P_2^2=\kappa_4^2/96=\mathcal I_2.
\]

By Step~2 and the two leading terms above, for $0\le s\le s_*$,
\begin{gather*}
 \frac{p_{T,s}}{\phi}=1+s^3P_T+R_{T,s}\ (T\ge3),\qquad \frac{p_{2,s}}{\phi}=1+s^4P_2+R_{2,s},
\end{gather*}
where $R_{T,s}$ collects the degrees at least four and $R_{2,s}$
the even degrees at least six. Each has mean zero under $\phi$ and is
orthogonal to the leading term. Bounding $s^{2j}$ by
$(s/s_*)^{2j_0}s_*^{2j}$ for $j\ge j_0$,
\begin{gather*}
 \E_\phi R_{T,s}^2\le(s/s_*)^{8}\chi^2(p_{T,s_*},\phi),\qquad \E_\phi R_{2,s}^2\le(s/s_*)^{12}\chi^2(p_{2,s_*},\phi).
\end{gather*}

To see how the bound enters the likelihood calculation, set
$m_T=3$ for $T\ge3$ and $m_2=4$. Orthogonality of distinct
Hermite degrees yields the identity
\begin{align*}
 \E_\phi\{(p_{T,s}/\phi-1)^2\}
 &=s^{2m_T}\mathcal I_T
   +2s^{m_T}\E_\phi[P_T R_{T,s}]+\E_\phi R_{T,s}^2\\
 &=s^{2m_T}\mathcal I_T+\E_\phi R_{T,s}^2.
\end{align*}
In particular, there is no cancellation between the leading
term and the remainder. The same comparison at $s_*$ gives
\begin{gather*}
 \chi^2(p_{T,s},\phi)\le(s/s_*)^6\chi^2(p_{T,s_*},\phi),\qquad \chi^2(p_{2,s},\phi)\le(s/s_*)^8\chi^2(p_{2,s_*},\phi).
\end{gather*}
By Step~2
these bounds are uniform over lengths and bases.

\par\Needspace{3.5\baselineskip}\medskip
\noindent{\bfseries Step 4 (expansion of the log likelihood ratio).} The values
$\mathcal I_T$,
\[
 2\le T\le\overline T,
\]
are bounded
above and below by positive constants, so $C_N\asymp n_+$ and
$K_N\asymp n_2$. If $r_N\ge\epsilon>0$ along a subsequence, then
$C_N\epsilon^6+K_N\epsilon^8\le1$ there, which contradicts
$C_N+K_N\to\infty$. Hence $r_N\to0$. The defining equation gives
$n_+r_N^6=O(1)$ and $n_2r_N^8=O(1)$.

Fix $c\ge0$ and put $s=cr_N$. Under $P_{0,N}$, write the density
ratio of unit $i$ as $1+\eta_{i,N}+R_{i,N}$, with
\[
 \eta_{i,N}=s^3P_{T_i}(z_i)
\]
or $s^4P_2(z_i)$. By the definitions of
$Z_{3,N}$ and $Z_{4,N}$,
\[
 \sum_i\eta_{i,N}=a_Nc^3Z_{3,N}+b_Nc^4Z_{4,N}.
\]
The squares satisfy
\[
 \sum_i\E \eta_{i,N}^2=a_N^2c^6+b_N^2c^8.
\]
The
polynomials $P_{T}$ have uniformly bounded fourth moments, so
\[
 \sum_i\E \eta_{i,N}^4=O(n_+r_N^{12}+n_2r_N^{16}).
\]

This is $o(1)$
because $n_+r_N^6$ and $n_2r_N^8$ are bounded and $r_N\to0$.
Chebyshev's inequality then gives
\begin{gather*}
 \sum_i\eta_{i,N}^2=a_N^2c^6+b_N^2c^8+o_p(1),\qquad \Pr(\max_i|\eta_{i,N}|>\epsilon)\le\epsilon^{-4}\sum_i\E \eta_{i,N}^4\to0.
\end{gather*}
For the remainders, Step~3 and the same bounds give
\[
 \sum_i\E R_{i,N}^2=O(n_+r_N^8+n_2r_N^{12})=o(1).
\]
They are
independent with mean zero, so
\begin{gather*}
 \sum_iR_{i,N}=o_p(1),\qquad \sum_iR_{i,N}^2=o_p(1),\qquad \max_i|R_{i,N}|=o_p(1).
\end{gather*}
By the
Cauchy--Schwarz inequality,
\begin{gather*}
 |\sum_i\eta_{i,N}R_{i,N}|\le(\sum_i\eta_{i,N}^2)^{1/2}
 (\sum_iR_{i,N}^2)^{1/2}=o_p(1),\qquad \ell_i=\eta_{i,N}+R_{i,N}.
\end{gather*}
With probability approaching one all $|\ell_i|\le1/2$.
On that event the absolute error in the quadratic approximation
to the joint log likelihood ratio is at most
\[
 \sum_i|\ell_i|^3
 \le\max_i|\ell_i|\sum_i\ell_i^2=o_p(1).
\]
The linear sum contains the two standardized scores. The quadratic
sum differs from $a_N^2c^6+b_N^2c^8$ by $o_p(1)$.
Consequently,
\begin{align*}
 \log\frac{dP_{c,N}}{dP_{0,N}}&=\sum_i\log(1+\ell_i)\\
 &=a_Nc^3Z_{3,N}+b_Nc^4Z_{4,N}
 -\tfrac12\{a_N^2c^6+b_N^2c^8\}+o_p(1).
\end{align*}

\par\Needspace{3.5\baselineskip}\medskip
\noindent{\bfseries Step 5 (limits of the scores).} The score $Z_{3,N}$ is a sum of
independent mean-zero variables with
total variance one and uniformly bounded fourth moments. If
$a_N\to a>0$, then $C_Nr_N^6\to a^2$ and $r_N\to0$ force
$n_+\to\infty$, and the Lyapunov ratio
\[
 C_N^{-2}\sum_{T_i\ge3}\E P_{T_i}^4=O(1/n_+)
\]
tends to zero. The
central limit theorem gives
\[
 Z_{3,N}\Rightarrow N(0,1).
\]

The same
argument applies to $Z_{4,N}$ when $b_N\to b>0$. The scores are independent
because they use disjoint sets of units.
A group whose weight tends to zero need not grow. Its weighted
score nevertheless converges to zero in mean square, since the
unweighted score has second moment at most one. Only groups with
positive limiting weights enter the Gaussian limit. By Step~4
the log likelihood ratio is asymptotically normal with mean equal to
minus half its variance, so $P_{c,N}$ and $P_{0,N}$ are mutually
contiguous by Le~Cam's first lemma. For the coordinates with positive limiting weights, the
covariances with the limiting log likelihood ratio are $ac^3$
and $bc^4$, respectively. Le~Cam's third lemma identifies these
covariances as the corresponding mean shifts under
$P_{c,N}$ \citep[Chapters 6--7]{vdV1998}. This proves the local
experiment statement.

\par\Needspace{3.5\baselineskip}\medskip
\noindent{\bfseries Step 6 (the gap expansion and a total-variation bound).} Repeat
Steps~5--7 of the proof of Proposition~\ref{prop:gap} with
$w_i$ in place of the half-normal vector. Given $Q\varepsilon_i=r$, the
conditional law of $w_i$ is its product law reweighted by
\begin{gather*}
 L_u(w_i)=\exp\!\left\{-\frac{u\,r^\top Qw_i}{v^2}
 -\frac{u^2\|Qw_i\|^2}{2v^2}\right\},\qquad \E[r^\top Qw_i]=\mu_Fr^\top Q\ind=0.
\end{gather*}
The second-order expansion
of $\E[e^{-uw_{i1}}L_u]/\E[L_u]$ is
\begin{gather*}
 1-\mu_Fu+\tfrac12\E[w^2]u^2
 +\frac{u^2}{v^2}\Cov(w_{i1},r^\top Qw_i)+O(u^3),\\
 \Cov(w_{i1},r^\top Qw_i)=\sigma_F^2(Q^\top r)_1 .
\end{gather*}

The exponential square moment of Assumption~\ref{ass:law} plays the role of the Gaussian tails in
bounding the third derivatives, so the remainder is uniform for bounded
$r$ and $v$ bounded away from zero. At $r=-hQe_1$,
\[
 (Q^\top r)_1=-2h/3.
\]
The common terms in the expansion drop out of both gaps. Since
\[
 u^2\sigma_F^2/v^2=s^2/(1-s^2)=s^2+O(s^4),
\]
the leading term of the gap vector is
\[
 d_F(\beta,u,v)=\tfrac23s^2(h_-,h_+)^\top+O(s^3).
\]

To distinguish a scale from a local amplitude, let
$\mathbb P_N(s)$ denote the joint law at relative scale $s$.
Thus
\[
 P_{c,N}=\mathbb P_N(cr_N).
\]
Independence across units
factorizes the second moment of the likelihood ratio under
$\mathbb P_N(0)$, so
\[
 1+\chi^2(\mathbb P_N(s),\mathbb P_N(0))=\prod_i\{1+\chi^2(p_{T_i,s},\phi)\}.
\]
Using the bounds in Step~3 and $1+x\le e^x$ gives a constant
$A$ depending on $F$ and $\overline T$ such that, for $0\le s\le s_*$,
\[
 \TV(\mathbb P_N(s),\mathbb P_N(0))\le\tfrac12
 \left[\exp\{A(n_+s^6+n_2s^8)\}-1\right]^{1/2}.
\]

\par\Needspace{3.5\baselineskip}\medskip
\noindent{\bfseries Step 7 (the diameter bound, the transition, and the examples).}
Fix $c>0$ and $\epsilon>0$. Let $c'=c+\delta$ with $\delta>0$
to be chosen. Both paths are eventually feasible. In this step
write $L_N(x)=dP_{x,N}/dP_{0,N}$. Before taking the square root
in Step~6, the same product calculation gives
\[
 \E_0L_N(x)^2\le
 \exp\{A(n_+r_N^6x^6+n_2r_N^8x^8)\},\qquad x\in\{c,c'\}.
\]
Step~4 bounds the exponent for each fixed $x$. The triangle
inequality in $L^2$ therefore gives uniform integrability of
$|L_N(c')-L_N(c)|$.

Take a subsequence along which $(a_N,b_N)\to(a,b)$. Step~5 uses
the same scores for both amplitudes. Its two remainders are jointly
negligible by the union bound. Under $P_{0,N}$ both likelihood
ratios therefore converge jointly to
\[
 L(x)=\exp\{\mu(x)^\top Z-\|\mu(x)\|^2/2\},\qquad
 \mu(x)=(ax^3,bx^4)^\top,\qquad Z\sim N(0,I_2).
\]
When one limiting weight is zero the corresponding coordinate
can be filled by an independent normal with zero coefficient.
Uniform integrability yields
\[
 \TV(P_{c',N},P_{c,N})=\tfrac12\E_0|L_N(c')-L_N(c)|
 \longrightarrow\tfrac12\E|L(c')-L(c)|.
\]
Put $d=\mu(c')-\mu(c)$. The two limiting densities cross on
$d^\top Z=d^\top\{\mu(c')+\mu(c)\}/2$. Integrate their difference
on the side favoring $c'$. Projecting on $d/\|d\|$ reduces the
two probabilities to $\Phi(\|d\|/2)$ and $\Phi(-\|d\|/2)$.
The resulting distance is $2\Phi(\|d\|/2)-1$. Since $a^2+b^2=1$,
\[
 \|d\|\le\max\{c'^3-c^3,c'^4-c^4\}.
\]
Choose $\delta>0$ small enough that this upper bound gives a
distance strictly less than $\epsilon$. The choice works for all
limiting pairs. Every subsequence of weights has a convergent
subsubsequence, so the distance is eventually at most $\epsilon$
on the original sequence. Independent randomization with the
same law preserves total variation. Integrating over the draws
gives one inequality and events ignoring them give the reverse.

Let $d_N(x)$ denote the corresponding gap vector. By coverage at
$c'$ and the distance bound,
\[
 P_{c,N}\{d_N(c')\in\mathcal C_N\}\ge1-\alpha-\epsilon-o(1).
\]
Coverage at $c$ and the union bound put both targets in the region
with probability at least $1-2\alpha-\epsilon-o(1)$. Step~6 gives
\[
 d_N(c')-d_N(c)=\tfrac23(c'^2-c^2)r_N^2(h_-,h_+)^\top+O(r_N^3).
\]
The frontier is nonflat by Assumption~\ref{ass:local}. The norm of
the remainder is eventually smaller than half the norm of the
leading term. On the joint inclusion event the diameter is at least
$k(c,\epsilon)r_N^2$ with
$k(c,\epsilon)=(c'^2-c^2)\|(h_-,h_+)\|/3>0$.

From $C_Nr_N^6\le1$ and $K_Nr_N^8\le1$,
\[
 r_N^2\le\min(C_N^{-1/3},K_N^{-1/4}).
\]
Since the two terms sum to
one, at least one of them is at least $1/2$, so
\[
 r_N^2\ge\min\{(2C_N)^{-1/3},(2K_N)^{-1/4}\}
 \ge2^{-1/3}\min(C_N^{-1/3},K_N^{-1/4}).
\]
The two terms have the same order exactly when
\[
 C_N\asymp K_N^{3/4}.
\]

If $w$ is uniform on $[0,1]$, its centered law is symmetric and the
standardized fourth cumulant is $-6/5$. With three periods the first
nonzero term has degree four and tensor
$\kappa_4\sum_tq_t^{\otimes4}$. The squared Gaussian norm of the corresponding Hermite polynomial, including its coefficient, is
\begin{gather*}
 (\kappa_4^2/4!)\sum_{j,k}(q_j^\top q_k)^4=(36/25)(1/24)\{3(2/3)^4+6(1/3)^4\} =1/25,
\end{gather*}
at order $s^8$. For the shifted Bernoulli example, write
$p=\Pr(B=1)$ and $v_B=p(1-p)=1/6$. The fourth and sixth
derivatives at zero of $\log(1-p+pe^t)$, divided by the appropriate
powers of $v_B$, give
\begin{gather*}
 \kappa_4=\frac{1-6v_B}{v_B}=0,\qquad \kappa_6=\frac{1-30v_B+120v_B^2}{v_B^2}=-24 .
\end{gather*}
The constant shift affects neither cumulant.

With two periods the sixth cumulant of $A_i$ is
$2(-24)/8=-6$, and the squared Gaussian norm of the sixth-order term is
$36/6!=1/20$, at order $s^{12}$. The total-variation and two-path arguments above, with these orders in
place of $s^6$ and $s^8$, give the separations $N^{-1/4}$ and
$N^{-1/6}$ stated in the text. \qed

\Needspace{6\baselineskip}
\subsection{Proof of Corollary~\ref{cor:levels}}
\label{app:proof:levels}
\localproofanchor\label{proofstart:levels}\nopagebreak[4]
\noindent{\bf Ideas of proof.} The levels add one coordinate per unit to the contrasts, the unit
mean, which equals $\alpha_i$ plus an average error. Draw the
intercepts independently and uniformly from a long interval. Under
this prior the unit means carry almost no information. Shifting them
by the average errors changes their joint law by a total variation
distance of order $N/M_N$, which vanishes when the interval half-length
$M_N$ grows faster than $N$ (Step~2). The mixture experiment is
then no more informative, asymptotically, than the contrasts, and the
two-path argument of Theorem~\ref{thm:unified-panel} applies to it
(Step~3). A procedure with uniform coverage over the intercepts also
covers under the mixture, and the mixture probability of a large
diameter is at most the supremum over intercepts.
Assumptions~\ref{ass:model} to~\ref{ass:local} enter through
Theorem~\ref{thm:unified-panel}.

The contrasts discard one coordinate per unit. We average the
incidental parameters over a growing interval to bound how much
the discarded coordinates can distinguish two local paths.

\par\Needspace{3.5\baselineskip}\medskip
\noindent\textbf{Step 1 (a change of coordinates).}
Fix the common mean vector $\mu_i$ on each observed history. The maps
\begin{gather*}
 y_i\longmapsto (z_i,m_i),\qquad z_i=Q_i(y_i-\mu_i)/\omega_0,\qquad m_i=T_i^{-1}\ind_{T_i}^\top(y_i-\mu_i)
\end{gather*}
are invertible, with inverse $\mu_i+\omega_0 Q_i^\top z_i+m_i\ind_{T_i}$.
The same maps apply on both paths. The vector $z=(z_i)_i$ has law
$P_{c,N}$ and
\[
 m_i=\alpha_i+\bar\varepsilon_i,
\]
where
$\bar\varepsilon_i$ is the mean error for unit $i$.
The two coordinates need not be independent.

\par\Needspace{3.5\baselineskip}\medskip
\noindent\textbf{Step 2 (averaging over intercepts).}
Let $U_N$ be uniform on $[-M_N,M_N]^N$, where $M_N/N\to\infty$.
Denote by $\bar P_{c,N}$ the mixture of the laws of $(z,m)$ over
\[
 \boldsymbol\alpha\sim U_N,
\]
independently of the errors. This is a device
for bounding the worst case over fixed intercepts. Conditional on the
full error array, the law of $m$ is a translate of $U_N$ by
\[
 \bar\varepsilon=(\bar\varepsilon_1,\ldots,\bar\varepsilon_N)^\top.
\]
The total variation distance between uniforms on two intervals of
length $2M_N$ displaced by $x$ is $\min\{1,|x|/(2M_N)\}$.
For clarity, let $U$ be uniform on one such interval and $U_x$
its translate. The two densities coincide on an overlap of length
$(2M_N-|x|)_+$. For the product measure the overlap is a product
of these lengths, so the exact distance for a vector $b$ is
\begin{gather*}
 \TV(U_N(\cdot-b),U_N)
 =1-\prod_{i=1}^N\left(1-\frac{|b_i|}{2M_N}\right)_+ \le\sum_{i=1}^N\min\{1,|b_i|/(2M_N)\}.
\end{gather*}
The inequality follows by expanding $1-\prod_i(1-a_i)$
successively and dropping factors bounded by one. Given the errors,
$z$ is fixed in both experiments. Use the last display with
$b=\bar\varepsilon$, take the supremum over events before
averaging over errors, and obtain
\begin{align*}
 \TV(\bar P_{c,N},P_{c,N}\otimes U_N)&\le \frac{1}{2M_N}\sum_{i=1}^N\E_{c,N}|\bar\varepsilon_i|
 \le \frac{N}{2M_N}(\omega_0+u_N(c)\mu_F)
 =o(1).
\end{align*}
Here $\E_{c,N}$ integrates the level errors on path $c$. The last
bound uses
\begin{gather*}
 \Var(\bar\varepsilon_i)=\omega_0^2/T_i,\qquad \E\bar\varepsilon_i=-u_N(c)\mu_F.
\end{gather*}
Conditioning on the full
array avoids imposing independence between means and contrasts.

\par\Needspace{3.5\baselineskip}\medskip
\noindent\textbf{Step 3 (transfer of coverage).}
Fix $c>0$ and choose $c'=c+\delta$ as in Step~7 of
Appendix~\ref{app:proof:unified-panel}. By Step~2,
\begin{gather*}
 \TV(\bar P_{c,N},\bar P_{c',N})\le \TV(P_{c,N},P_{c',N})+o(1) \le\epsilon+o(1).
\end{gather*}
Independent randomization can be appended to both laws without
changing this bound. Uniform coverage implies coverage of at least
$1-\alpha-o(1)$ under each mixture for its own target. Thus, under
$\bar P_{c,N}$ the region contains both targets with probability at
least $1-2\alpha-\epsilon-o(1)$. Their distance is at least
$k(c,\epsilon)r_N^2$ for large $N$ by the gap expansion.
The probability of this diameter event under the mixture is an
average over the intercept vectors. In fact, for the event
\[
 E_N=\{\operatorname{diam}(\mathcal D_N)\ge k(c,\epsilon)r_N^2\}
\]
one has
\begin{align*}
 \sup_{\boldsymbol\alpha}P^Y_{c,\boldsymbol\alpha,N}(E_N)
 \ge\int P^Y_{c,\boldsymbol\alpha,N}(E_N)\,U_N(d\boldsymbol\alpha)
 =\bar P_{c,N}(E_N)
 \ge 1-2\alpha-\epsilon-o(1).
\end{align*}
The equality uses the common invertible coordinate map of Step~1.
Taking the lower limit proves the result. \qed

\Needspace{14\baselineskip}
\subsection{Monte Carlo ranks and attainable local width}\label{app:rank-lemma}
The rank inequality allows ties. We prove it first, bound the
reference scores over a cell and then prove Theorem~\ref{thm:attain}.

\begin{lemma}[Monte Carlo rank inequality]\label{lem:mc-rank}
Let $S_0,S_1,\ldots,S_B$ be exchangeable real random variables, let
$1\le k\le B$, and let $S_{(k)}$ be the $k$th smallest of the
reference values $S_1,\ldots,S_B$. This includes scores obtained
by a measurable permutation-equivariant transformation of an exchangeable
array of panels, conditional on the design and any independent training
information. Then
\begin{gather*}
 \Pr\{S_0\le S_{(k)}\}\ge\frac{k}{B+1},\qquad \Pr\{S_0\ge S_{(B+1-k)}\}\ge\frac{k}{B+1}.
\end{gather*}
\end{lemma}
\nopagebreak[4]
\noindent{\em Proof.} If the observed score and the $B$
reference scores are exchangeable, the rank of the observed score
among all $B+1$ is uniform once ties are broken at random. Counting
ties in favor of acceptance can only raise the acceptance probability.

Random tie breaking gives the observed
score a uniform rank. Counting all ties in favor of acceptance
can only increase the probability of acceptance. We first check
that pooling preserves the symmetry needed for this argument.

For the pooled case write $S=H(X)$, where $X$ stacks
the panels. For each permutation $\pi$, $\pi H(X)=H(\pi X)$ has the
same conditional law as $H(X)$, by exchangeability of $X$.
In particular both pooled standardization and the columnwise tail
counts used in the application commute with row permutations. The
result follows for the score vector without requiring independence
of its coordinates. Introduce auxiliary uniforms to order tied scores, then
compare the resulting rank event with the original acceptance event.
\par\Needspace{3.5\baselineskip}\medskip
\noindent{\bfseries Step 1 (tie-breaking).} Let $b_0,\ldots,b_B$ be independent
uniform variables, independent of the scores. The pairs $(S_j,b_j)$
are exchangeable and, ordered lexicographically, are almost surely
distinct. The lexicographic rank $\rho$ of $(S_0,b_0)$ among the
$B+1$ pairs is therefore uniform on $\{1,\ldots,B+1\}$, so
\[
 \Pr(\rho\le k)=k/(B+1),
\]
as in \citet{Dufour2006}.

\par\Needspace{3.5\baselineskip}\medskip
\noindent{\bfseries Step 2 (the rank event implies acceptance).} If $\rho\le k$,
at most $k-1$ reference pairs precede $(S_0,b_0)$. Every reference
value strictly below $S_0$ precedes it, so at most $k-1$ reference
values are strictly below $S_0$. The $k$th smallest reference value
is then at least $S_0$. Hence
\[
 \{\rho\le k\}\subseteq\{S_0\le S_{(k)}\},
\]
so the acceptance probability is at least $k/(B+1)$. Without
ties the inclusion is an equality. Randomization enters only in the
proof. The test itself accepts a tie at the cutoff.

\par\Needspace{3.5\baselineskip}\medskip
\noindent{\bfseries Step 3 (the reversed inequality).} Apply the first inequality to
$-S_0,\ldots,-S_B$. The $k$th smallest of the negated reference
values is $-S_{(B+1-k)}$. Hence
\[
 \Pr\{S_0\ge S_{(B+1-k)}\}
 =\Pr\{-S_0\le -S_{(B+1-k)}\}\ge k/(B+1).
\]
This proves the second inequality, including the case of ties. \qed\par

\par\Needspace{8\baselineskip}\medskip
\localproofanchor\label{app:rank-bounds}
\noindent{\bfseries Bounds on the reference scores.}
Lemma~\ref{lem:mc-rank} compares a score with a reference order
statistic at a fixed candidate. A continuous search needs a bound
on that order statistic throughout each cell. Fix the design,
the training draws, and the reference innovations. Split the angle
range at the training-bin boundaries so that the weights on each
cell are fixed. At a shared endpoint, use the weights for the bin
to which the endpoint belongs.

\par\Needspace{4\baselineskip}\medskip
\noindent{\bfseries Residual moments.}
The regression projection is linear. For one reference draw, let
$C$ and $H_0$ be the residual vectors obtained by projecting
the Gaussian contrasts and the half-normal contrasts divided by
$\sqrt{c_2}$, respectively, as in Section~\ref{sec:inference}.
The standardized reference residual is
\[
 r(\psi)=C\cos\psi-H_0\sin\psi .
\]
Write $U=(C,H_0)$, $b_\psi=(\cos\psi,-\sin\psi)^\top$,
and let $\nu$ denote the residual degrees of freedom. Then
\[
 \widehat q_{\rm ref}(\psi)=\nu^{-1}b_\psi^\top U^\top U b_\psi .
\]
Since $\|b_\psi\|=1$, the smallest and largest eigenvalues of
$U^\top U$, divided by $\nu$, bound this variance for all
angles. If $\nu\ge2$, each projected innovation has a density
on the residual subspace. The projection maps the original
absolutely continuous distribution onto that subspace. Independence
then implies that the vectors are linearly independent almost
surely, so the lower eigenvalue is positive.

\par\Needspace{5\baselineskip}\medskip
\phantomsection\label{app:residual-zero}
\noindent{\bfseries One residual degree of freedom.}
When $\nu=1$, write $C=ce$ and $H_0=he$ for a unit vector $e$
in the residual space. Then
\[
 \widehat q_{\rm ref}(\psi)=(c\cos\psi-h\sin\psi)^2.
\]
At any fixed admissible angle, $\cos\psi>0$ and $c$ is a
nondegenerate normal variable independent of $h$. Conditional on
$h$, cancellation has probability zero. But $h\ne0$ almost surely,
and the conditional distribution of $c/h$ assigns positive
probability to every open interval. Thus, with positive probability,
$\tan\psi=c/h$ at some angle in a nondegenerate search interval.
A two-period regression with four units and three independent columns
has precisely this residual dimension.

Retain a candidate if any variance required to compute its observed
or reference scores is zero. This rule defines the decision even at
a random angle of cancellation. At a fixed generating parameter the
observed residual also has a density, so the exceptional event has
probability zero for the observed panel and any finite reference bank.
At a fixed training angle, a zero training variance likewise has
probability zero. In that event use the zero vector and the identity
matrix as the common training center and weight in that bin.
If positivity cannot be certified, retain the unresolved cell. For the three-period
design, $2N-4\ge2$ and the positive eigenvalue bound applies almost
surely.

Both the sum of the marginal cubes and the sum of the joint terms
$r_{i,2}^3-3r_{i,1}^2r_{i,2}$ have the form
\[
 P(\psi)=\sum_{j=0}^3 p_j(\cos\psi)^{3-j}(\sin\psi)^j .
\]
For an angular cell $I\subseteq[0,\pi/2]$, enclose each monomial
between $\ell_j$ and $u_j$ by multiplying its nonnegative
factor bounds. With $p_j^+=\max(p_j,0)$ and
$p_j^-=\min(p_j,0)$, we obtain
\[
 \sum_{j=0}^3(p_j^+\ell_j+p_j^-u_j)\le P(\psi)
 \le\sum_{j=0}^3(p_j^+u_j+p_j^-\ell_j).
\]
The same calculation with degree two bounds the residual variance
on $I$. Intersect this interval with the eigenvalue bounds.
If the lower endpoint is positive, interval division by
$N\widehat q_{\rm ref}^{3/2}$ bounds either standardized cubic,
including when its numerator changes sign. For the negative cubic
used in an upper-tail test, multiply by $-\sqrt N$ and reverse
the endpoints. The reference location coordinates are linear in
$\cos\psi,\sin\psi$. Bounding them and the log variance also
bounds the squared localizer and any fixed whitening of the pivots.
If positivity cannot be certified, subdivide the cell. For an
unresolved cell use $+\infty$ as an upper bound and, when needed,
$-\infty$ as a lower bound on the affected scores.

\par\Needspace{4\baselineskip}\medskip
\noindent{\bfseries From scores to critical values.}
For draw $b=1,\ldots,B$, let $L_b(I)\le S_b(\psi)\le U_b(I)$
hold throughout $I$. Sort the lower and upper bounds separately.
For every $\psi\in I$,
\[
 L_{(k)}(I)\le S_{(k)}(\psi)\le U_{(k)}(I).
\]
Indeed, at least $k$ upper bounds are at most $U_{(k)}(I)$,
and their scores are no larger. At least $B-k+1$ lower bounds
are at least $L_{(k)}(I)$, and their scores are no smaller.
These counts allow ties and changes in the ordering of the draws
within a cell. For an upper-tail test, a lower bound on the observed
score strictly above $U_{(k)}(I)$ rules out the entire cell.
Equality cannot certify rejection.

\par\Needspace{12\baselineskip}\medskip
\localproofanchor\label{app:proof:attain}
\noindent{\large\bfseries Proof of Theorem~\ref{thm:attain}}\par
\smallskip
\localproofanchor\label{proofstart:attain}\nopagebreak[4]
\noindent{\bf Ideas of proof.} Coverage is the rank lemma applied to the localizer and to the two
tails of the shape score (Step~1). For the diameter, the difficulty is
that all candidates are tested on the same reference draws, so
pointwise limits do not suffice. Write a reference panel at candidate
\(s\) as \(\sqrt{1-s^2}\,G+sA\), with the same \(G\) and \(A\) for every
\(s\). The unfitted shape score is then a polynomial in
\((s,\sqrt{1-s^2})\) whose mean is the drift \(D_N^*(s/r_N)\) and whose random part is bounded uniformly in
\(s\) (Step~2). Fitting the regression and estimating the scale change
the score by a uniformly bounded amount, because the fit has fixed
rank (Steps~3 and~4). For most reference draws at once, the simulated
score therefore stays within a constant of its drift at every
candidate. The observed score is bounded in probability, so every
candidate with a large drift is rejected, which leaves
\(s=O_p(r_N)\) (Step~5). The uniform gap expansion alone turns
\(s=O_p(r_N)\) into a diameter of order \(r_N^2\) (Step~6). Step~7 separately localizes the nuisance parameters.

The assumptions enter as follows.
Assumptions~\ref{ass:model} and~\ref{ass:space} and the rank and
degrees-of-freedom conditions of Assumption~\ref{ass:design}(i) give
Step~1. The bounded rows and fixed rank in
Assumption~\ref{ass:design}(i) give Steps~3 and~4. The rates in
Assumption~\ref{ass:design}(iii) are used in Steps~5 and~7, and the
eigenvalue bound of Assumption~\ref{ass:design}(ii) in Step~7.

We first establish coverage at the generating
parameter. For the diameter bound we must control all accepted
parameters on the same realization of the reference draws. A
pointwise limit for the score would leave this step open.

\par\Needspace{4\baselineskip}\medskip
\noindent{\bfseries Step 1 (coverage after refitting).}
Condition on the inputs and observation periods. At the generating
parameter the observed contrast array and the $B_N$ independent
reference arrays have the same distribution. Least squares fitting,
residual standardization and the two score calculations apply the
same maps to every array. Hence the resulting pairs $(L_N,S_N)$
are exchangeable. For a tail with allocation $\gamma$ the largest
rejecting rank is $\lfloor\gamma(B_N+1)\rfloor$. By
Lemma~\ref{lem:mc-rank}, including ties in the tail makes the
rejection probability at most $\gamma$, also when this integer
is zero. Retaining a candidate at a zero residual variance cannot
increase the error. The union bound gives
\[
 \Pr\{\text{the generating parameter is rejected}\}
 \le \eta_N+2(\alpha-\eta_N)/2=\alpha .
\]
The continuous projection of the survivors contains the generating
gap pair whenever the parameter survives. This proves finite-sample
coverage without requiring independence between the three decisions.

\par\Needspace{4\baselineskip}\medskip
\noindent{\bfseries Step 2 (the drift before fitting).}
Write $D_N=\sum_i(T_i-1)$ for the number of contrast rows and $P$
for the orthogonal projector onto the columns of the stacked
regression. Its rank $p$ is bounded and $\nu_N=D_N-p\asymp N$.
For one reference draw, use fixed independent arrays of standard
normal shocks and half-normal shortfalls to form
\[
 Z_i(s)=\sqrt{1-s^2}\,G_i+s A_i,\qquad
 A_i=-Q_iw_i/\sqrt{c_2},\qquad 0\le s\le1.
\]
Here $G_i$ is standard normal in the contrast space and the entries
of $w_i$ are independent standard half-normal variables. Both
contrast vectors have mean zero and identity covariance. The closed
interval is used only for bounding the simulation paths.
Let $\mathcal G_3=\{i:T_i\ge3\}$, $\mathcal G_4=\{i:T_i=2\}$,
$n_j^\circ=|\mathcal G_j|$, and define
\[
 F_j(z)=\sum_{i\in\mathcal G_j} P_{T_i}(z_i),\qquad
 I_{3,N}=C_N,\qquad I_{4,N}=K_N .
\]
The weighted score before fitting is
$S_N^\circ(s)=r_N^3F_3(Z(s))+r_N^4F_4(Z(s))$, including an
empty group by taking its sum to be zero.

For $T_i\ge3$ the third cumulant of $q_{it}^\top Z_i(s)$ is
$-\kappa_3s^3\sum_l(q_{it}^\top q_{il})^3$. Its mean is zero.
Summing over $t$ in the cubic score gives
$\E P_{T_i}(Z_i(s))=s^3\mathcal I_{T_i}$ by
\eqref{eq:general-information}. For a two-period unit, the fourth
cumulant of the standardized difference is $\kappa_4s^4/2$.
It equals the expectation of $H_4(Z_i(s))$ because the variance
is one. Multiplication by $\kappa_4/48$ gives
$\E P_2(Z_i(s))=s^4\mathcal I_2$. Thus for $c=s/r_N$,
\[
 \E F_j(Z(s))=I_{j,N}s^j,\qquad
 \E S_N^\circ(s)=a_N^2c^3+b_N^2c^4=:D_N^*(c).
\]
Each centered sum is a polynomial of bounded degree in
$(\sqrt{1-s^2},s)$. Its finitely many coefficients are sums of
independent centered unit terms with uniformly bounded second
moments. Bounding the monomials by one gives
\[
 \E\sup_s|F_j(Z(s))-I_{j,N}s^j|^2\le C n_j^\circ.
\]
Since $r_N^{2j}n_j^\circ=O(1)$ for $j=3,4$, the centered
weighted score is uniformly $O_p(1)$.

\par\Needspace{4\baselineskip}\medskip
\noindent{\bfseries Step 3 (removing the fitted directions).}
Write $\Delta(s)=PZ(s)$ and $e(s)=Z(s)-\Delta(s)$ in standardized
units. The bound $\E\sup_s\|\Delta(s)\|^2\le4p$ follows by
projecting $G$ and $A$ separately. Put $g_j(s)=\nabla F_j(Z(s))$.
For the cubic score the mean gradient is proportional within
each unit to $\sum_t\|q_{it}\|^2q_{it}=0$. For the quartic score
the derivative is odd and the two-period difference is symmetric.
Consequently, at each $s$, $g_j(s)$ has independent centered
blocks with bounded covariance operators. Hence
$\E\|Pg_j(s)\|^2\le Cp$. This bound remains valid up to a fixed
factor for the supremum inside the expectation. Indeed, on
writing $s=\sin\psi$, the gradient is a trigonometric polynomial
of bounded degree. Its coefficients are fixed linear combinations
of its values at finitely many interpolation angles. This also
holds after applying $P$. Therefore
\[
 \sup_s|g_j(s)^\top\Delta(s)|
 \le \sup_s\|Pg_j(s)\|\sup_s\|PZ(s)\|=O_p(1).
\]

For the higher terms write $\ell_i=\operatorname{tr}(P_{ii})$.
For any row $v^\top$ of $P$, independence and the fourth-moment
bound for the unit blocks give
$\E|v^\top A|^4\le C(\sum_i\|v_i\|^2)^2$ by expanding the
fourth power. The same inequality holds for $G$. The squared
row norm equals the corresponding diagonal element of $P$.
Since the block dimensions are bounded, it follows that
$\E\sup_s\|\Delta_i(s)\|^4\le C\ell_i^2$. The Taylor remainder
after the linear term is bounded in absolute value by the sum of
$C\|\Delta_i\|^2(1+\|Z_i\|^2+\|\Delta_i\|^2)$. Cauchy--Schwarz
bounds the expectation of its supremum by
$C'\sum_i(\ell_i+\ell_i^2)=O(1)$, since $\sum_i\ell_i=p$.
Thus $\sup_s|F_j(e(s))-F_j(Z(s))|=O_p(1)$. Multiplication by
$r_N^j$ makes this error $o_p(1)$ even for an unbalanced calendar.

\par\Needspace{4\baselineskip}\medskip
\noindent{\bfseries Step 4 (estimating the scale).}
Let $Q(s)=\|e(s)\|^2/\nu_N$ denote the residual variance divided
by the generating composed variance. Define
$U(s)=\|Z(s)\|^2-D_N$ and $W(s)=\|PZ(s)\|^2-p$.
The coefficient argument in Step~2 gives $\E\sup_s U(s)^2=O(N)$.
The row bound in Step~3 and Cauchy--Schwarz give
$\E\sup_s W(s)^2=O(1)$. Since $\nu_N\{Q(s)-1\}=U(s)-W(s)$,
\[
 \E\sup_s|Q(s)-1|^2
 \le \frac{2}{\nu_N^2}\left\{\E\sup_s U(s)^2+
 \E\sup_s W(s)^2\right\}=O(N^{-1}).
\]
Work first on the event $\inf_s Q(s)\ge1/2$, whose probability
tends to one. Rescaling the cubic sum multiplies it by $Q^{-3/2}$.
The derivative of the quartic polynomial $H_4(z/\sqrt Q)$ at
$Q=1$ is $-2z^4+6z^2$. For an unfitted two-period observation its
expectation is $-\kappa_4s^4$. The centered derivative sum is
uniformly $O_p(\sqrt{n_4^\circ})$ by Step~2. Fitting changes that
sum by $O_p(1)$ by Step~3, since the derivative polynomial also
has an odd gradient. The second derivative sum is uniformly
$O_p(n_4^\circ+1)$ on $Q\ge1/2$ by the fourth-moment bounds.
For either weighted sum the resulting scale error is bounded by
\[
 O_p(N^{-1/2})\,r_N^j
 \bigl(\sqrt{n_j^\circ}+1+n_j^\circ s^j\bigr)
 +O_p(N^{-1})\,r_N^j(n_j^\circ+1),
\]
where the random factors are common bounds for all $s$.
This is $O_p(1)$ globally since $n_j^\circ r_N^{2j}=O(1)$
and $n_j^\circ\le N$. For $s\le Mr_N$ with fixed $M$ it is
$o_p(1)$. In particular, at the observed local truth,
Theorem~\ref{thm:unified-panel} and the two fitting bounds yield
\[
 S_N=a_NZ_{3,N}+b_NZ_{4,N}+o_p(1)
 \ \Rightarrow\ N(a^2c_0^3+b^2c_0^4,1).
\]
Groups whose weights vanish have tight oracle scores and hence
make no limiting contribution.

\par\Needspace{4\baselineskip}\medskip
\noindent{\bfseries Step 5 (simultaneous control of the shape ranks).}
For one refitted simulation path let
$V_N=\sup_s|S_N^*(s)-D_N^*(s/r_N)|$, setting $V_N=\infty$
if a required variance vanishes. Steps~2--4 give $V_N=O_p(1)$.
For every sufficiently large $N$, all simulated residual
variances are positive almost surely. The two independent projected vectors $(I-P)G$
and $(I-P)A$ have densities in a space of dimension $\nu_N\ge2$,
so they are linearly independent almost surely. This holds for
every member of a finite bank, even if $B_N$ grows.

Put $\gamma_N=(\alpha-\eta_N)/2$. For any $\epsilon>0$ choose
$M$ so that $\Pr(V_N>M)<\epsilon\alpha/8$ for all large $N$.
The expected fraction of paths with $V_N>M$ is below
$\epsilon\alpha/8$. By Markov's inequality, with probability at
least $1-\epsilon$ this fraction is below $\alpha/8$. On this event, whenever the observed
score differs from $D_N^*(s/r_N)$ by more than $M$, one inclusive tail
probability is at most
$(1+B_N\alpha/8)/(B_N+1)<\gamma_N$ for all large $N$.
The use of the same shocks across candidates makes this a
simultaneous statement. Consequently every survivor satisfies
$D_N^*(c)\le |S_N|+M$. Since $a_N^2+b_N^2=1$ and $D_N^*(c)\ge
c^3$ for $c\ge1$, the supremum of accepted $s/r_N$ is tight,
with supremum zero for the empty set.

\par\Needspace{4\baselineskip}\medskip
\noindent{\bfseries Step 6 (projecting to the two gaps).}
Write $\mathcal A_N$ for the surviving parameters. Substituting
$u=\omega s/\sqrt{c_2}$ and $v=\omega\sqrt{1-s^2}$ into
Proposition~\ref{prop:gap} gives
\[
 d=\tfrac23s^2(h_-,h_+)^\top+O(s^3)
\]
uniformly. The simplex bounds the increments independently of $N$.
Thus for some $C$ and $s_0>0$, $\|d\|\le Cs^2$ for $0\le s\le s_0$.
Step~5 gives $\Pr(\sup_{\mathcal A_N}s\le s_0)\to1$ since $r_N\to0$.
On that event,
\[
 \operatorname{diam}d(\mathcal A_N)\le
 2\sup_{\mathcal A_N}\|d\|\le2C(\sup_{\mathcal A_N}s)^2.
\]
Empty sets contribute zero. This proves the rate without using
Assumption~\ref{ass:design}(ii). With fixed allocations and fixed
$B$ large enough to reject at the smallest shape rank, one can
instead bound the maximum of the finitely many $V_N$ in Step~5.
The maximum is tight by a union bound. When the distance from
the observed score to the drift exceeds that maximum, one tail
rank equals $1/(B+1)$.

\par\Needspace{4\baselineskip}\medskip
\noindent{\bfseries Step 7 (additional localization of nuisance parameters).}
The location component of a simulated $L_N^*$ is bounded by
$\|PZ(s)\|^2$ because the frontier columns are orthogonalized
against the period columns. On $\sup_s|Q(s)-1|\le1/2$ we have
$|\log Q(s)|\le2|Q(s)-1|$. If $L_N^*(s)>\sqrt N$, then
at least one of its two terms exceeds $\sqrt N/2$. Markov's
inequality and the fourth-moment bound in Step~4 give probability
$O(N^{-1})$ for the first event, uniformly over the path. For
the second event we need $\sup_s|Q(s)-1|>N^{-1/4}/\sqrt8$,
which by Step~4 has probability $O(N^{-1/2})$. This bound also
covers paths on which $\sup_s|Q(s)-1|>1/2$. Hence
\[
 \Pr\{\sup_s L_N^*(s)>\sqrt N\}=O(N^{-1/2})=o(\eta_N).
\]
The expected fraction of such paths is $o(\eta_N)$. With
probability tending to one that fraction is less than $\eta_N/2$.
Since $B_N\eta_N\to\infty$ by Assumption~\ref{ass:design}(iii), every
survivor then has $L_N\le\sqrt N$. The eigenvalue bound of
Assumption~\ref{ass:design}(ii) and the bounded composed
scale give $\|\widehat\beta-\beta\|=O(N^{-1/4})$ and
$|\log(\widehat q/\omega^2)|=O(N^{-1/4})$ uniformly over survivors.
Since $\widehat\beta\to_p\beta_0$ by least squares consistency
and $\widehat q\to_p\omega_0^2$ by Step~4, these bounds localize
all surviving pairs $(\beta,\omega)$ at $(\beta_0,\omega_0)$. \qed

\Needspace{6\baselineskip}
\subsection{Proof of Theorem~\ref{thm:rank}}
\label{app:proof:rank}
\localproofanchor\label{proofstart:rank}\nopagebreak[4]
\noindent{\bf Ideas of proof.} At the generating parameter, subtracting the regression fit removes
the unknown period effects and frontier, and dividing by the candidate
scale removes the scale. The resulting pivot depends on the
standardized errors alone, whose law is the simulation law (Steps~1
and~2). The observed panel and the reference panels are therefore
exchangeable, and so are their scores under any common scoring rule
(Step~3). Lemma~\ref{lem:mc-rank} then gives acceptance of the
generating parameter with probability at least $k/(B+1)$ (Step~4).
Whenever it is accepted, its gap pair lies in the projection
(Step~5). Assumption~\ref{ass:model} supplies the error law, and
Assumption~\ref{ass:space} places the generating parameter in the set
that is searched.

At the generating parameter, the regression removes the unknown
location and the normalization removes the scale. The remaining
score has the same distribution as each independent reference score.

\par\Needspace{3.5\baselineskip}\medskip
\noindent{\bfseries Step 1 (the pivot vector depends on the standardized errors
only).} Let
\[
 \theta_0=(\delta_0,\beta_0,u_0,v_0)
\]
generate the data, with
$\omega_0$ and $\psi_0$ its scale coordinates, and write
\[
 \xi_0=(\delta_0^\top,\beta_0^\top)^\top.
\]
The unit effects drop out
of the contrasts because $Q\ind_3=0$. Let $\varepsilon^c$
stack the invariant errors $Q\varepsilon_i$ over units. Stacking
\eqref{eq:contrast} gives
\[
 y^c=D\xi_0+\varepsilon^c,
\]
and the
factorization $D=AR$ with $A^\top A=I$ gives
\begin{gather*}
 \widehat z-R\xi_0=A^\top\varepsilon^c,\qquad e=(I-AA^\top)\varepsilon^c.
\end{gather*}

Conditional on the inefficiency draws, the residual is Gaussian
with covariance $v_0^2(I-AA^\top)$. Its support has dimension
$2N-4>0$, so it is nonzero almost surely and $\widehat q>0$.
To see the scale cancellation explicitly, put
$V=\varepsilon^c/\omega_0$ and $r=(I-AA^\top)V$.
Substitution gives
\[
 \frac{\widehat z-R\xi_0}{\omega_0}=A^\top V,\qquad
 \frac{\widehat q}{\omega_0^2}=\frac{\|r\|^2}{2N-4},\qquad
 \widehat s=\frac{N^{-1}\sum_i r_{i,2}^3}{(\|r\|^2/(2N-4))^{3/2}}.
\]
The last two coordinates of $R\xi_0$ equal $R_\beta\beta_0$
by upper triangularity. Thus either the primary or the full score
can be constructed from the same standardized error vector. The vector
$W(\theta_0)$ in \eqref{eq:auxiliary} is thus a fixed measurable
function of $\varepsilon^c/\omega_0$, whatever the values of the unit
effects, $\delta_0$, and $\beta_0$.

\par\Needspace{3.5\baselineskip}\medskip
\noindent{\bfseries Step 2 (the law of the standardized errors).} For each unit,
\[
 \varepsilon_i/\omega_0=(v_0/\omega_0)G_i-(u_0/\omega_0)|H_i|
\]
with independent standard normal vectors $G_i,H_i$. Since
\begin{gather*}
 v_0/\omega_0=\cos\psi_0,\qquad u_0/\omega_0=\sin\psi_0/\sqrt{c_2},
\end{gather*}
the block of
$\varepsilon^c/\omega_0$ for unit $i$ is
\[
 Q\{\cos\psi_0\,G_i-(\sin\psi_0/\sqrt{c_2})|H_i|\}.
\]
This is the law
from which the reference draws at the candidate angle $\psi_0$ are
simulated.

\par\Needspace{3.5\baselineskip}\medskip
\noindent{\bfseries Step 3 (exchangeability of the scores).} Each reference draw
applies the function of Step~1 to an independent
copy of $\varepsilon^c/\omega_0$. Conditional on the design, the
observed pivot vector $W(\theta_0)$ and the $B$ reference vectors
are therefore independent and identically distributed. This includes
the joint law of all coordinates, and so any dependence among the
regression and residual statistics.

Write $W$ for the array of $B+1$ pivot vectors and $H$ for
the scoring map. Conditional on training and design, the law of
$\pi W$ equals that of $W$ for each row permutation $\pi$.
Since $H(\pi W)=\pi H(W)$, the score array is exchangeable by
Lemma~\ref{lem:mc-rank}. Separate panel scoring yields independent
scores. Pooled ranks and pooled standardization share observations
across rows, but maintain exactly the permutation property used here.

For the quadratic scores, condition on the training sample in bin
$I$. Its sample covariance is positive semidefinite, since every
quadratic form in it is a sample variance. If it is singular, the
rule in Section~\ref{sec:inference} gives, for every $b\ne0$,
\[
 b^\top\Sigma_I b=b^\top\widehat\Sigma_I b+\lambda_{\rm r}\|b\|^2>0.
\]
Otherwise the original matrix is already positive definite. Its
inverse in either case depends only on the design and training
draws. Using this same inverse for every panel preserves the
conditional argument.

\par\Needspace{5\baselineskip}\smallskip
\phantomsection\label{app:covariance-example}
\noindent{\bfseries Why full rank alone is insufficient.}
Take $N=3$, $a_1=1$, $a_2=2$ and histories $(x,0,0)$ with
$x=0,1/2,1$. The contrast $(0,1,-1)/\sqrt2$ annihilates both
slope columns. For $(-2,1,1)/\sqrt6$ the period and slope columns
give the three rows
\[
 \big(1,-\sqrt{2/3}\log(1+x),-\sqrt{2/3}\log(1+2x)\big).
\]
Their determinant is
\[
 \tfrac23\{\log(3/2)\log3-(\log2)^2\}\simeq-0.023336 .
\]
For an exact sign check, write $y=\log(1+x)$. The other log
regressor is $\log(2e^y-1)$, with second derivative
$-2e^y/(2e^y-1)^2<0$. Its secant slope from zero is strictly
decreasing, so the determinant is negative.
The first period column supplies the fourth independent column,
leaving $6-4=2$ residual degrees of freedom. The three observations
on the second contrast are nevertheless fitted exactly in every
panel. Thus $\widehat s=0$ in every training draw. Both the primary
and full sample covariance matrices have a zero row and column,
regardless of training sample size.

\par\Needspace{3.5\baselineskip}\medskip
\noindent{\bfseries Step 4 (acceptance probability at the generating parameter).} By
Lemma~\ref{lem:mc-rank}, the event
\[
 S(\theta_0)\le c(\psi_0),
\]
with $c(\psi_0)$ the $k$th order statistic of the reference
scores, has probability at least $k/(B+1)$, conditional on the design
and training draws.

\par\Needspace{3.5\baselineskip}\medskip
\noindent{\bfseries Step 5 (projection).} The generating frontier and scales satisfy the feasibility
conditions. Let $\mathcal C$ be the accepted feasible set and
let $\mathcal D$ be a measurable enclosure of its gap image,
allowing the image itself. For a fixed pair $d_*$, membership in
the image means that some feasible $\theta$ satisfies both the
rank inequality and $d(\theta)=d_*$. The measurability condition
in Section~\ref{sec:inference} covers this existence event.
For the generating pair, $\theta_0$ itself witnesses membership
whenever it is accepted. Hence
\[
 \{\theta_0\in\mathcal C\}\subseteq\{d(\beta_0,u_0,v_0)\in\mathcal D\}.
\]
The probability bound at the generating parameter therefore
applies to joint coverage of the gap pair in any such enclosure.
The inclusion can be strict. Even if the test rejects the true
parameter, a different accepted parameter can imply exactly the
same gap pair. This is one source of conservative coverage after
projection. \qed

\Needspace{6\baselineskip}
\subsection{Proof of Proposition~\ref{prop:law-union}}
\label{app:proof:law-union}
\localproofanchor\label{proofstart:law-union}\nopagebreak[4]
\noindent{\bf Ideas of proof.} Only the region built under the generating law matters. It contains
the generating parameter with probability at least $1-\alpha$, and
on that event the union contains the generating gap pair.

Only the test associated with the generating law is needed
to bound the probability that the union misses the true gap.

\par\Needspace{3.5\baselineskip}\medskip
\noindent{\bfseries Step 1 (acceptance under the generating law).} Fix the generating
law $F_0\in\mathcal F$ and its parameter
$\theta_0\in\Theta_{F_0}$. The set $\mathcal F$ does not depend on
the data, so the procedure for $F_0$ is one of those carried out.
By assumption its test accepts $\theta_0$ with probability at
least $1-\alpha$, conditional on the design. For the rank
constructions here, exchangeability under $F_0$ and
Lemma~\ref{lem:mc-rank} give this bound conditional also on the
independent training information. Averaging over training gives the
required design-conditional bound.

\par\Needspace{3.5\baselineskip}\medskip
\noindent{\bfseries Step 2 (the union contains the generating gap).} On the
acceptance event, $\theta_0\in\mathcal C_{F_0}$, so
$d_{F_0}(\theta_0)$ belongs to the image of $\mathcal C_{F_0}$ and
hence to the union of the images over $F\in\mathcal F$.
Writing $\mathcal U=\bigcup_{F\in\mathcal F} d_F(\mathcal C_F)$
gives the event inclusion
\[
 \{d_{F_0}(\theta_0)\notin\mathcal U\}
 \subseteq \{\theta_0\notin\mathcal C_{F_0}\}.
\]
Failure of the union to cover implies rejection of the generating
candidate by its own law-specific test. Conditioning on the same
design throughout therefore gives
\[
 \Pr_{F_0,\theta_0}\{d_{F_0}(\theta_0)\notin\mathcal U\mid x\}
 \le\Pr_{F_0,\theta_0}\{\theta_0\notin\mathcal C_{F_0}\mid x\}
 \le\alpha .
\]
No bound on simultaneous rejection probabilities across laws is needed.
An unconditional premise alone would be insufficient. For two equally
likely designs with rejection probabilities $0$ and $2\alpha$, where
$0<\alpha<1/2$, average size is $\alpha$ but the second conditional
size exceeds $\alpha$.

\par\Needspace{3.5\baselineskip}\medskip
\noindent{\bfseries Step 3 (scope).} The argument holds for every generating law in the fixed set and every
parameter in its parameter space, including $u=0$. A set containing
the union contains the generating gap on the same event. \qed

\Needspace{6\baselineskip}
\subsection{Proof of Proposition~\ref{prop:two-laws}}
\label{app:proof:two-laws}
\localproofanchor\label{proofstart:two-laws}\nopagebreak[4]
\noindent{\bf Ideas of proof.} With two periods the only shape information is in the difference of
two shortfalls. For a Bernoulli shortfall this difference equals
\(1\) or \(-1\) with probability \(p(1-p)\) each and zero otherwise,
which is the same for \(p\) and \(1-p\). The two laws therefore give
identical two-period contrasts at every sample size. The three-period
benchmark is not symmetric in \(p\), and direct calculation shows that
the two gap vectors differ. A region valid under both laws must
contain both vectors with probability at least \(1-2\alpha\).

We fix the design, the common period effects and
all regression parameters throughout. Steps~1--6 concern panels observed twice. The benchmark in \eqref{eq:gaps} continues to use three
independent draws from the specified law.

\par\medskip\noindent\textbf{Step 1 (admissibility).}
Write $p'=1-p$ and let $W$ have law $F_p$. Its support is
$\{0,1\}$, its lower endpoint is zero and $\E\exp(aW^2)<\infty$
for every $a>0$. Its variance is $pp'=3/16$. Differentiating
$\log(p'+pe^t)$ at zero and standardizing gives
\[
 \kappa_3=(1-2p)/\sqrt{pp'},\qquad \kappa_4=(1-6pp')/(pp').
\]
Neither cumulant vanishes. The two laws have opposite third cumulants
and the same fourth cumulant. The composed variance is $19/16$
under both. The two coefficient restrictions hold strictly since the
coefficients are positive and sum to $0.75$.

\par\medskip\noindent\textbf{Step 2 (the observable law).}
The two periods use independent copies $W_1,W_2$. For $D=W_2-W_1$,
\[
 \Pr_p(D=-1)=\Pr_p(D=1)=pp',\qquad \Pr_p(D=0)=p^2+(p')^2.
\]
The adjusted output difference is the sum of $-D$ and an independent
$N(0,2)$ error. Interchanging $p$ and $p'$ leaves this mixture
unchanged. Adding the same mean difference and taking independent
products proves equality for the full array of differences at every
sample size. Every orthonormal two-period contrast is this difference
up to sign and a factor $1/\sqrt2$. The assertion concerns invariant
observations. It does not require equality of the laws of the levels
at fixed intercepts.

\par\medskip\noindent\textbf{Step 3 (conditioning on the benchmark).}
For $w=(w_1,w_2,w_3)^\top\in\{0,1\}^3$, write $k(w)=\sum_jw_j$.
Given $w$, the two error differences have mean
$(w_1-w_2,w_1-w_3)^\top$ and covariance
\[
 \Sigma=\begin{pmatrix}2&1\\1&2\end{pmatrix},
 \qquad \Sigma^{-1}=\tfrac13\begin{pmatrix}2&-1\\-1&2\end{pmatrix}.
\]
At the pair $(h,h)$, put $a=h+w_2-w_1$ and $b=h+w_3-w_1$.
The negative log density up to a common constant is
\[
 A(w,h)=\tfrac12(a,b)\Sigma^{-1}(a,b)^\top
       =\{a^2+b^2+(w_2-w_3)^2\}/6 .
\]
Bayes' formula for densities therefore assigns the unnormalized weight
\[
 L_p(w,h)=p^{k(w)}(1-p)^{3-k(w)}\exp\{-A(w,h)\}.
\]
The denominator is strictly positive. Since the period-one efficiency
equals $\exp(-w_1)$, the ratio
\[
 T_p(h)=\frac{\sum_{w\in\{0,1\}^3}e^{-w_1}L_p(w,h)}
                  {\sum_{w\in\{0,1\}^3}L_p(w,h)}
\]
defines a continuous conditional mean at each benchmark. The common
first period explains the off-diagonal covariance in $\Sigma$.

\par\medskip\noindent\textbf{Step 4 (separating the targets).}
Substitution in the frontier gives
$h_-=0.1936442856$ and $h_+=0.1418564170$ to ten decimal places.
For example, $w=(1,0,0)$ contributes
$p(1-p)^2\exp\{-(h-1)^2/3\}$ to the denominator and $e^{-1}$
times that amount to the numerator. Summing all eight contributions
at each of the three inputs gives the following values in levels.
The gaps use unrounded efficiencies.
\begin{center}
\setlength{\tabcolsep}{3pt}
\begin{tabular*}{\linewidth}{@{\extracolsep{\fill}}crrrrr@{}}
\toprule
$p$ & $T_p(-h_-)$ & $T_p(0)$ & $T_p(h_+)$ & $d_{p,1}$ & $d_{p,2}$\\
\midrule
$1/4$ & 0.87453864 & 0.86195528 & 0.85215295 & 0.01258336 & 0.00980234\\
$3/4$ & 0.51942814 & 0.50592416 & 0.49661616 & 0.01350399 & 0.00930800\\
\bottomrule
\end{tabular*}
\end{center}

The strict inequality can be checked using rational bounds.
For each log ratio $\log y$ in a positive increment, put $z=(y-1)/(y+1)$.
The first 15 terms of $2\sum_{j\ge0} z^{2j+1}/(2j+1)$
give a lower bound. The geometric tail is at most
$2z^{31}/\{31(1-z^2)\}$. Apply the resulting intervals to the
squares in $A$, using zero as the lower endpoint if the unsquared
interval contains zero. For $x=A$ or $A+w_1$, the Taylor polynomials
of $\exp(-x)$ of degrees 27 and 26 bound it below and above,
respectively, by the sign of the remainder for $x\ge0$. Evaluate
the lower polynomial at the upper endpoint and the upper polynomial
at the lower endpoint. Add the positive weighted bounds, divide by
the opposite denominator endpoints and subtract the opposite
efficiency endpoints. Outward rounding gives
\[
 0.01258335<d_{1/4,1}<0.01258337,\qquad
 0.01350398<d_{3/4,1}<0.01350400 .
\]
Thus the first coordinates differ by more than $0.0009$.
The accompanying program retains the rational endpoints before
decimal rounding.

\par\medskip\noindent\textbf{Step 5 (a coverage implication).}
Let $P$ be the common contrast law augmented by the independent
randomization. For $E_p=\{d_p\in\mathcal C_N\}$ the two coverage
requirements imply $P(E_p^c)\le\alpha$ for both values of $p$.
Consequently,
\[
 P\{\operatorname{diam}_{\infty}(\mathcal C_N)>0.0009\}
 \ge P(E_{1/4}\cap E_{3/4})\ge 1-2\alpha .
\]
A class containing the two laws therefore precludes uniformly
shrinking invariant regions at these fixed scales. This argument
leaves the fixed-law local expansion and the coverage guarantee for
a union over laws intact. 
\par\medskip\noindent\textbf{Step 6 (levels at fixed sample size).}
Keep $N$ fixed. Suppose $\mathcal D_N$ uses the levels and covers
the gap pair with probability at least $1-\alpha$ at every intercept
vector under each law. Mix the intercepts independently over the
uniform law $U_M$ on $[-M,M]^N$. By Appendix~\ref{app:proof:levels}
the resulting joint law of contrasts and means lies within
$(2M)^{-1}\sum_i\E_p|\bar\varepsilon_i|$ of $P\otimes U_M$ in
total variation. The coordinate change and product law are common
to the two experiments. As $M\to\infty$ both bounds tend to zero
because the first moments are finite. The triangle inequality
therefore places the mixtures within $o_M(1)$ of each other.

Uniform coverage implies mixture coverage. Under either mixture
the region contains both targets with probability at least
$1-2\alpha-o_M(1)$. The supremum over fixed intercepts is at least
this average. Sending $M$ to infinity proves for each $p$ that
\[
 \sup_{\boldsymbol\alpha}P^Y_{p,\boldsymbol\alpha,N}
 \{\operatorname{diam}_\infty(\mathcal D_N)>0.0009\}\ge1-2\alpha.
\]
This argument requires no equality of level laws at a fixed
intercept vector.

\par\medskip\noindent\textbf{Step 7 (the centered error law at three periods).}
Write $\varepsilon_j=V_j-U_j$. Subtract the identified deterministic
mean contrasts. Since the loadings sum to zero, the remaining
contrasts determine $D=-2\varepsilon_1+\varepsilon_2+\varepsilon_3$.
Independence and homogeneity of cumulants give
\[
 \operatorname{cum}_j(D)=\{(-2)^j+2\}\operatorname{cum}_j(\varepsilon_1).
\]
The multiplier vanishes at $j=1$ only. For even $j\ge2$ it exceeds
two and for odd $j\ge3$ it is negative. Thus all cumulants of
$E=\varepsilon_1-\E\varepsilon_1$ are known, including its zero
first cumulant. Since $|t|U\le\lambda U^2+t^2/(4\lambda)$, the
exponential square moment and Gaussianity give a finite moment
generating function for all real $t$. The cumulants determine its
logarithm near zero by analyticity, hence the centered law and its
log moment generating function $K$ on the entire real line.

\par\medskip\noindent\textbf{Step 8 (separating noise from the shortfall).}
Let $m_U=\E U$ and $\mathcal L_U(t)=\E e^{-tU}$. Independence gives
\[
 K(t)=v^2t^2/2+m_Ut+\log\mathcal L_U(t),\qquad t>0 .
\]
For every $\delta>0$ the endpoint assumption gives
$p_\delta=\Pr(U\le\delta)>0$. Nonnegativity implies
$p_\delta e^{-t\delta}\le\mathcal L_U(t)\le1$.
Take logs, divide by $t$, let $t\to\infty$ and then let
$\delta\downarrow0$. Thus $\log\mathcal L_U(t)=o(t)$ even
without an atom at zero. Successive limits identify
\[
 v^2=\lim_{t\to\infty}2K(t)/t^2,\qquad
 m_U=\lim_{t\to\infty}\{K(t)-v^2t^2/2\}/t .
\]
Removing both terms and exponentiating recovers the Laplace
transform of $U$. Uniqueness on $[0,\infty)$ identifies its law.
The conditional efficiency ratio uses only that law and the Gaussian
variance at the identified increments. Its denominator is positive,
so the gaps are identified. Separating $u$ from the distribution
of $w$ would require a scale normalization. \qed

\Needspace{6\baselineskip}
\subsection{Proof of Proposition~\ref{prop:quasi-calibration}}
\label{app:proof:quasi-calibration}
\localproofanchor\label{proofstart:quasi-calibration}\nopagebreak[4]
\noindent{\bf Ideas of proof.} The first part is the rank lemma applied to a posterior summary. The
same deterministic rule scores every panel, so exchangeability is
preserved (Steps~1 and~2). The second part is a change of variables.
In the coordinate $q=\sqrt{N\mathcal I}\,s^m$ the quasi-likelihood is
a Gaussian kernel centered at the score, and the prior $s^a$ becomes
$q^{b-1}$ with $b=(a+1)/m$ (Step~3). The score converges to
$N(q_0,1)$ by Theorem~\ref{thm:unified-panel} (Step~4). The limit
density is an exponential family in the score, so its quantiles
increase with the score. This gives part~(a), because the lower
endpoint stays positive as $q_0$ approaches zero (Step~5), and
part~(b), by comparison with the case $b=1$ (Step~6). The first part
uses Assumptions~\ref{ass:model} and~\ref{ass:space}. The second uses
Assumptions~\ref{ass:model} to~\ref{ass:local} through
Theorem~\ref{thm:unified-panel}.

The finite-sample argument ranks identically computed posterior
scores. The coverage calculation for the scalar quasi-posterior is
a separate change-of-variables argument.

\par\Needspace{3.5\baselineskip}\medskip
\noindent{\bfseries Step 1 (the two posteriors are proper).}
Proposition~\ref{prop:haar-posterior} covers the invariant posterior.
For the quasi-posterior \eqref{eq:qposterior}, the primary score is a
quadratic form in a positive definite matrix and is finite and
nonnegative whenever $\widehat q>0$. With a full-rank design,
positive residual degrees of freedom, and a positive Gaussian noise
variance, $\widehat q>0$ with probability one. On that event
\[
 0<\exp\{-S_y(\vartheta)/2\}\le1
\]
for every $\vartheta$, and
integration against the proper prior gives a normalizing constant in
$(0,1]$.

\par\Needspace{3.5\baselineskip}\medskip
\noindent{\bfseries Step 2 (exchangeability, acceptance, and projection).} Fix the
generating full candidate $\theta_0$ and condition on the
design and training weights. Each reference panel is simulated at
$\theta_0$, including its period contrasts, so it has the law of the
observed panel and is independent of it. For a fixed candidate, the first coordinate of
\eqref{eq:posterior-rank-score} measures the more extreme of the
two posterior tail positions. The second coordinate orders panels
that tie on the first. Both coordinates are deterministic functions
of the panel once the prior and numerical rule are fixed. The
positive definite training matrix established in Step~3 of
Appendix~\ref{app:proof:rank} makes the quadratic kernel well
defined. A prior atom at $u=0$ causes no problem for this rank
argument. It may produce ties, which the weak inequality retains.

Applying this function to the observed panel and
to the $B$ reference panels gives independent and identically
distributed pairs. The lexicographic order is a total order on
pairs, and the argument of Lemma~\ref{lem:mc-rank} uses only such an
order.

By Lemma~\ref{lem:mc-rank}, the observed pair is no larger than the
$k$th reference pair with probability at least $k/(B+1)$. On that
event $\theta_0$ is accepted, and $d(\vartheta_0)$ lies in the
projection of the accepted set and in any set containing it. If the
distribution functions are replaced by a fixed numerical rule, the
score is still one deterministic function applied to every panel, and
the exchangeability argument still applies. For a continuous
parameter space, a calculation on a grid needs bounds between
grid points to enclose the full accepted image.

\par\Needspace{3.5\baselineskip}\medskip
\noindent{\bfseries Step 3 (the exact oracle posterior of $q$).} For the oracle
limit, write
\[
 Q_N=\sqrt{N\mathcal I}\,s_{\max}^m
\]
and
$b=(a+1)/m>0$. Under
\begin{gather*}
 q=\sqrt{N\mathcal I}\,s^m,\qquad s=(q/\sqrt{N\mathcal I})^{1/m},\qquad s^a\propto q^{a/m},\qquad ds\propto q^{1/m-1}dq.
\end{gather*}
The prior density of $q$ is thus
proportional to $q^{b-1}$ on $(0,Q_N)$, and the quasi-posterior of
$q$ has density proportional to
\[
 q^{b-1}\exp\{-(Z_N-q)^2/2\}\ind\{0<q<Q_N\}.
\]

The function $q^{b-1}\exp\{-(z-q)^2/2\}$ is integrable on
$(0,\infty)$ for every $z$ because $b>0$. The total-variation
distance between the truncated and untruncated laws equals the
untruncated mass above $Q_N$. For $|z|\le M$, the integral over $0<q<1$ is at least
$e^{-(M+1)^2/2}/b$. Once $Q_N>2M$, the omitted integral is at
most $\int_{Q_N}^\infty q^{b-1}e^{-q^2/8}\,dq$. Its ratio to the
lower bound tends to zero uniformly on the score interval, including
when $b<1$ and the density is unbounded at the origin.

\par\Needspace{3.5\baselineskip}\medskip
\noindent{\bfseries Step 4 (the limit of the score and the random limit law).} In a
balanced panel with $T=3$, only the longer group is present, so
\begin{gather*}
 C_N=N\mathcal I_3,\qquad r_N=(N\mathcal I_3)^{-1/6},\qquad a_N=1,\qquad Z_N=Z_{3,N}.
\end{gather*}
The path
\[
 s_N=(q_0/\sqrt{N\mathcal I})^{1/3}
\]
is
$s=cr_N$ with $c^3=q_0$. Theorem~\ref{thm:unified-panel} gives
\[
 Z_N\Rightarrow N(q_0,1).
\]
The case $T=2$ is the same with
$c^4=q_0$.

The untruncated density $p_b(q\mid z)$ and its distribution function
$F_b(q\mid z)$ are continuous in $z$, and $F_b(\cdot\mid z)$ is
strictly increasing on $q>0$, so its quantiles are continuous in
$z$. Since $Z_N$ is tight, Step~3 applies with probability
arbitrarily close to one. The limit of $Z_N$ and the continuous mapping theorem
give convergence in distribution of the quasi-posterior of $q$, and
of its interior quantiles, to the law \eqref{eq:oracle-q-limit}.

\par\Needspace{3.5\baselineskip}\medskip
\noindent{\bfseries Step 5 (Part (a), monotonicity in the score).} The family
$p_b(\cdot\mid z)$ is an exponential family in $z$ with
sufficient statistic $q$. Differentiating under the integral,
\[
 \frac{\partial}{\partial z}F_b(q_0\mid z)
 =\Cov_{p_b(\cdot\mid z)}\bigl(\ind\{q\le q_0\},q\bigr)<0
 \qquad(q_0>0),
\]
since the indicator is nonincreasing and nonconstant in $q$. Thus
$z\mapsto F_b(q_0\mid z)$ is continuous and strictly decreasing, and
$F_b(q_0\mid Z)$ has a continuous distribution when
$Z\sim N(q_0,1)$. By Step~4, the limiting coverage of the
equal-tailed interval is
\begin{gather*}
 C_b(q_0)=\Pr\{\alpha/2\le F_b(q_0\mid q_0+G)\le1-\alpha/2\},\qquad G\sim N(0,1).
\end{gather*}

Fix $G$. The numerator of $F_b(q_0\mid q_0+G)$ is
\[
 \int_0^{q_0}t^{b-1}e^{-(q_0+G-t)^2/2}dt\le q_0^b/b,
\]
which tends to
zero as $q_0\downarrow0$. Its denominator converges to
\[
 \int_0^\infty t^{b-1}e^{-(G-t)^2/2}dt>0.
\]
Hence
$F_b(q_0\mid q_0+G)\to0$ for every $G$, and the indicator of the
coverage event converges to zero pointwise. Dominated convergence gives
$C_b(q_0)\to0$. The argument uses only that the lower endpoint
$q_{\alpha/2}(z)$ is strictly positive for every $z$. It therefore
holds for every $b>0$, and equally for the lower credible bound
$[q_\alpha(Z),\infty)$.

\par\Needspace{3.5\baselineskip}\medskip
\noindent{\bfseries Step 6 (Part (b)).} The upper bound $[0,q_{1-\alpha}(Z)]$ covers $q_0$ exactly when
$F_b(q_0\mid Z)\le1-\alpha$. At $b=1$ the limit posterior is
$N(z,1)$ truncated to the positive half-line, so
\begin{gather*}
 F_1(q_0\mid z)=\frac{\Phi(q_0-z)-\Phi(-z)}{1-\Phi(-z)} \le\Phi(q_0-z),
\end{gather*}
because $(x-y)/(1-y)\le x$ for $0\le y<1$ and $0\le x\le1$. The
event $\Phi(q_0-Z)\le1-\alpha$ therefore implies coverage. Its
probability is $1-\alpha$ because $q_0-Z\sim N(0,1)$.

The ratio $p_b(q\mid z)/p_1(q\mid z)$ is proportional to $q^{b-1}$
and nondecreasing in $q$ for $b\ge1$. The law $p_b(\cdot\mid z)$ is thus larger
than $p_1(\cdot\mid z)$ in likelihood-ratio order, so
\[
 F_b(q_0\mid z)\le F_1(q_0\mid z)
\]
for every $z$. The coverage event
above can only grow. By Step~5 the limiting coverage equals the
probability of this event under $Z\sim N(q_0,1)$.

\par\Needspace{3.5\baselineskip}\medskip
\noindent{\bfseries Step 7 (positivity and the scalar gap).} Each path has
\[
 u_N=\omega_0s_N/\sigma_F>0.
\]
For a strictly positive
frontier increment, the leading scalar gap
$\tfrac23s^2h$ is a strictly increasing function of $q$.
Transforming the endpoints of a credible interval by an increasing map
leaves the coverage event unchanged, so the conclusions of Parts~(a) and~(b) hold for the
leading gap approximation. \qed

\Needspace{6\baselineskip}
\subsection{Proof of Theorem~\ref{thm:exact-posterior-limit}}
\label{app:proof:exact-posterior-limit}
\localproofanchor\label{proofstart:exact-posterior-limit}\nopagebreak[4]
\noindent{\bf Ideas of proof.} The theorem shows that estimating the frontier, period effects, and
scale does not change the balanced-panel scalar limit of
Proposition~\ref{prop:quasi-calibration}. Three facts are needed.
First, the shape score is orthogonal to the scores for location and
scale. A root-$N$ change in the nuisance parameters does not move
it, and the log likelihood separates into a Gaussian quadratic form
in the nuisance direction and the scalar kernel in $q$ (Step~1).
Second, the posterior puts little mass far from the local region.
This uses a test built from the least squares estimator and the
fitted score, whose error probabilities decay polynomially in the
distance from the truth, together with a lower bound on the prior
mass of the local region (Step~2). Third, on each bounded local region the unnormalized kernels
agree up to a uniformly vanishing relative error after scaling
out constants and the weight $q^{b-1}$. Integrating against this
locally integrable weight and controlling the tails yields total
variation convergence and the coverage limit (Step~3). This
allows an unbounded density at zero for $b<1$.

The assumptions enter as follows.
Assumption~\ref{ass:model} with $T_i=T$ and the moment condition of
Assumption~\ref{ass:law} give the expansion and the moment bounds in
Steps~1 and~2. Assumption~\ref{ass:prior}(i) gives the least squares
limit and the central limit theorem in Step~1.
Assumption~\ref{ass:prior}(iii) bounds the prior mass and the tails in
Step~2 and gives the continuity used in Step~3.

Three issues arise when the nuisance parameters are estimated.
The first is whether a local change in the frontier or scale alters
the leading shape score. The second is whether the posterior assigns
appreciable mass outside the range where the local expansion applies.
The third is whether a posterior approximation for the signal carries
over to the economically relevant gaps. Steps~1--3 address these
issues in turn.

Write $d=T-1$, $r=\dim\vartheta$, and
\[
 G_N=N^{-1}\sum_iD_i^\top D_i.
\]
All probabilities are conditional on the design. Let $P_{s,\vartheta}^N$
be the joint invariant law,
\begin{gather*}
 P_0^N=P_{0,\vartheta_0}^N,\qquad z_i^0=(Q_Ty_i-D_i\xi_0)/\omega_0.
\end{gather*}
Under $P_0^N$ the variables
$z_i^0$ are independent standard normals in $\mathbb R^d$. Define
\begin{gather*}
 \Delta_{\vartheta,N}=\frac{1}{\sqrt N}\sum_i
 \begin{pmatrix}
  D_i^\top z_i^0/\omega_0\\
  \|z_i^0\|^2-d
 \end{pmatrix},\\
 Z_N^0=\frac{1}{\sqrt{N\mathcal I}}\sum_iP_T(z_i^0).
\end{gather*}

\par\Needspace{3.5\baselineskip}\medskip
\noindent{\bfseries Step 1 (local expansion with unknown location and scale).}

\par\Needspace{3.5\baselineskip}\smallskip
\noindent\textbf{(i) Gaussian location and scale.} For
\begin{gather*}
 \vartheta=\vartheta_0+h/\sqrt N,\qquad h=(h_\xi^\top,h_\omega)^\top,
\end{gather*}
the standardized residual at the
candidate is
\[
 z_i(h)=e^{-h_\omega/\sqrt N}
        \{z_i^0-D_i h_\xi/(\omega_0\sqrt N)\}.
\]
The Gaussian log likelihood ratio has the expansion
$h^\top\Delta_{\vartheta,N}-h^\top J_\vartheta h/2+o_p(1)$,
uniformly on bounded $h$. This follows by expanding
\[
 -dN h_\omega/\sqrt N-\tfrac12\sum_i(\|z_i(h)\|^2-\|z_i^0\|^2),
\]
using $G_N\to G$,
\[
 N^{-1}\sum_i\|z_i^0\|^2\to d,
\]
and the
bounded variance of $N^{-1/2}\sum_iD_i^\top z_i^0$.

\par\Needspace{3.5\baselineskip}\smallskip
\noindent\textbf{(ii) An integrable bound for the shape remainder.} To add the shape term, write
\[
 z=\sqrt{1-s^2}\,G_0+sA,
\]
with
$G_0\sim N(0,I_d)$ independent of the standardized inefficiency
contrast $A$, which satisfies
\[
 \E e^{c\|A\|^2}<\infty
\]
for some $c>0$.
For the standard Gaussian density $\phi_d$,
\[
 \frac{p_{T,s}(z)}{\phi_d(z)}
 =(1-s^2)^{-d/2}\E\exp\!\left\{
 \frac{-s^2\|z\|^2+2s z^\top A-s^2\|A\|^2}{2(1-s^2)}
 \right\}.
\]
The Taylor coefficients in $s$ through order $m$ follow
from the Gaussian Hermite expansion in the proof of
Theorem~\ref{thm:unified-panel}. In particular,
\[
 p_{T,s}/\phi_d=1+s^mP_T+R_s,
\]
where $P_T$ belongs to the
Hermite space of degree $m$ and
\[
 \E_{\phi_d}P_T^2=\mathcal I.
\]
For sufficiently small $s_\ast>0$ and $0\le s\le s_\ast$,
\begin{gather*}
 |R_s(z)|+\|\nabla_z R_s(z)\|\le s^{m+1}B(z),\qquad |\partial_s R_s(z)|\le s^m B(z),\\
 B(z)=C(1+\|z\|^j)e^{\zeta\|z\|^2}
\end{gather*}
for finite $C,j$.
The exponent $\zeta>0$ can be made arbitrarily small by
decreasing $s_\ast$.
Indeed, the derivatives of the displayed conditional kernel through
order $m+1$ in $s$ and order one in $z$ are polynomials times the
kernel with bounded coefficients on $|s|\le s_\ast<1$.
Young's inequality bounds the cross term in the exponent by
$c\|A\|^2/2+C_1s_\ast^2\|z\|^2$, and the remaining polynomial
in $A$ is integrable against $e^{c\|A\|^2/2}$. Taylor's theorem,
also applied to $\partial_s(p_{T,s}/\phi_d)$ and
$\nabla_z(p_{T,s}/\phi_d)$, gives the bounds. Choosing $\zeta$ sufficiently small leaves the
envelope square integrable under $\phi_d$, even along the
segments from $z_i^0$ to $z_i(h)$ for bounded $h$ and large
$N$. The density ratio integrates to one and $P_T$ has
Gaussian mean zero, so $\E_{\phi_d}R_s=0$. The envelope permits
differentiation of this identity to give
\[
 \E_{\phi_d}\partial_s R_s=0.
\]

\par\Needspace{3.5\baselineskip}\smallskip
\noindent\textbf{(iii) Uniform control of the remainder.} Fix $M<\infty$ and put
\[
 \overline s_N=(M/\sqrt{N\mathcal I})^{1/m}.
\]
Under $P_0^N$, independence and the derivative bounds give
\begin{align*}
 \E_0\sup_{0\le s\le\overline s_N}
  \left|\sum_i R_s(z_i^0)\right|
 &\le \int_0^{\overline s_N}
      \left\{\E_0\left|\sum_i\partial_\tau R_\tau(z_i^0)\right|^2\right\}^{1/2}\,d\tau
 \le C\sqrt N\,\overline s_N^{m+1}.
\end{align*}
The last bound uses independence and centering to sum variances,
so the integrand is bounded by $C\sqrt{N}\tau^m$.
For bounded $h$, the distance between $z_i(h)$ and $z_i^0$
is at most $C_M N^{-1/2}(1+\|z_i^0\|)$. The mean value bound
along this segment and integrability of the derivative envelope
imply
\begin{gather*}
 \sup_{\|h\|\le M,\,s\le\overline s_N}
 \left|\sum_i\{R_s(z_i(h))-R_s(z_i^0)\}\right|=O_p(\sqrt N\,\overline s_N^{m+1}) =o_p(1).
\end{gather*}
The sum of the squared remainder envelopes is
\[
 O_p(N\overline s_N^{2m+2})=o_p(1).
\]

\par\Needspace{3.5\baselineskip}\smallskip
\noindent\textbf{(iv) Orthogonality to the nuisance scores.} For the leading term,
\begin{gather*}
 \E_{\phi_d}\nabla P_T=0,\qquad \E_{\phi_d}\{z^\top\nabla P_T(z)\}=0.
\end{gather*}
Gaussian integration by parts gives
\begin{gather*}
 \E_{\phi_d}\partial_jP_T(z)=\E_{\phi_d}[z_jP_T(z)],\qquad \E_{\phi_d}[z^\top\nabla P_T(z)] =\E_{\phi_d}[(\|z\|^2-d)P_T(z)].
\end{gather*}
Both right sides vanish by orthogonality of $P_T$ to
polynomials of degrees one and two.
The expansion of $P_T(z_i(h))$ around $z_i^0$, the design
bound, and these two identities give
\[
 \sup_{\|h\|\le M}
 \left|\frac{1}{\sqrt N}\sum_i
 \{P_T(z_i(h))-P_T(z_i^0)\}\right|=o_p(1).
\]
More explicitly, the two first-order terms have coefficients
$-h_\xi^\top/\omega_0$ and $-h_\omega$, respectively, multiplying
\begin{gather*}
 N^{-1}\sum_iD_i^\top\nabla P_T(z_i^0),\qquad N^{-1}\sum_i(z_i^0)^\top\nabla P_T(z_i^0).
\end{gather*}
Both averages have mean zero, and independence across units
bounds each variance by a constant times $N^{-1}$. The second
derivatives of $P_T$ grow at most polynomially. On the stated
compact set the second-order remainder divided by $\sqrt N$
is bounded by $C_M N^{-3/2}\sum_i(1+\|z_i^0\|^m)$, which is
$O_p(N^{-1/2})$. This calculation explains why estimating the
location and scale makes no first-order contribution.

\par\Needspace{3.5\baselineskip}\smallskip
\noindent\textbf{(v) The joint likelihood expansion.} A polynomial envelope also gives
\begin{gather*}
 N^{-1}\sum_i\sup_{\|h\|\le M}|P_T(z_i(h))-P_T(z_i^0)|^2=O_p(N^{-1}),\\
 x_i=s^m P_T(z_i(h))+R_s(z_i(h)).
\end{gather*}
Uniformly on
\[
 \|h\|\le M,\ 0\le q=\sqrt{N\mathcal I}s^m\le M,
\]
the bounds imply
\begin{gather*}
 \sum_i x_i=q Z_N^0+o_p(1),\qquad \sum_i x_i^2=q^2+o_p(1),
\end{gather*}
using the law of large numbers for
$P_T(z_i^0)^2$. Also
\[
 \max_i|x_i|=o_p(1)
\]
by the squared
remainder bound and the Gaussian maximum bound for $P_T(z_i^0)$.
On the event that $\max_i|x_i|\le1/2$, the error from the
quadratic expansion of the sum of the logs is bounded by
\[
 C\max_i|x_i|\sum_i x_i^2=o_p(1).
\]
Adding the Gaussian part gives
\begin{equation}\label{eq:posterior-joint-lan}
 \log\frac{dP_{s,\vartheta}^N}{dP_0^N}
 =h^\top\Delta_{\vartheta,N}-\tfrac12 h^\top J_\vartheta h
     +q Z_N^0-\tfrac12q^2+o_p(1)
\end{equation}
uniformly on those sets.

\par\Needspace{3.5\baselineskip}\smallskip
\noindent\textbf{(vi) Distribution under a local alternative.} The joint central limit theorem gives
\[
 (\Delta_{\vartheta,N},Z_N^0)\Rightarrow N(0,\operatorname{diag}(J_\vartheta,1)).
\]
The zero cross covariance follows from the same Hermite
orthogonality. Lindeberg's condition follows from bounded design
rows (Assumption~\ref{ass:prior}(i)) and Gaussian polynomial moments. At a fixed local truth
$(h_0,q_0)$, the likelihood ratios in
\eqref{eq:posterior-joint-lan} give mutual contiguity and shift the two
limiting means to $J_\vartheta h_0$ and $q_0$ by Le~Cam's
first and third lemmas \citep[Chapters~6--7]{vdV1998}.

\par\Needspace{3.5\baselineskip}\smallskip
\noindent\textbf{(vii) Replacing the nuisance parameters by estimates.} Under $P_0^N$, least squares gives
\[
 \sqrt N(\widehat\xi-\xi_0) =\omega_0G_N^{-1}N^{-1/2}\sum_iD_i^\top z_i^0.
\]
The residual sum of squares differs from $\omega_0^2\sum_i\|z_i^0\|^2$
by $O_p(1)$, the squared norm of the projection of the errors
onto the design. Expanding the log of the residual scale therefore
gives
\[
 \sqrt N(\widehat\vartheta-\vartheta_0)= J_\vartheta^{-1}\Delta_{\vartheta,N}+o_p(1).
\]
The uniform polynomial expansion applies at
\[
 h=\sqrt N(\widehat\vartheta-\vartheta_0)
\]
because this random
argument is tight. Hence
\[
 \widehat Z_N=Z_N^0+o_p(1).
\]
These approximations transfer to every fixed local truth by contiguity.

\par\Needspace{3.5\baselineskip}\medskip
\noindent{\bfseries Step 2 (posterior concentration on the local scales).}

\par\Needspace{3.5\baselineskip}\smallskip
\noindent\textbf{(i) Uniform moments for the oracle score.} For a general candidate $(s,\vartheta)$ write
\[
 z_i=(Q_Ty_i-D_i\xi)/\omega.
\]
Conditioning on $A$ and then averaging the Gaussian
Hermite identity gives
\[
 \E_s\mathcal H_\nu(z_i)=s^{|\nu|}\E\mathcal H_\nu(A)
\]
for each multi-index $\nu$.
Because $P_T$ is the leading Hermite component,
\[
 \E_s P_T(z_i)=s^m\mathcal I
\]
exactly. The centered variables
$P_T(z_i)-s^m\mathcal I$ have moments of every order uniformly
in $s\le s_{\max}$. Thus for every integer $k\ge2$ the
$L^k$ norm of the difference between the standardized score at the true
nuisance parameters and $q$ is bounded by a constant independent of
the parameter and $N$, by the moment bound for sums of independent centered variables.
For completeness, take an even integer $2j\ge k$. In the expansion
of the $2j$th moment of a centered sum, every term with a singleton
index vanishes. At most $j$ different indices remain, giving
$O(N^j)$ terms with uniformly bounded expectations.
Division by $N^j$ and monotonicity of the $L^p$ norms give the
claimed bound. This argument also applies coordinatewise to the
bounded design weights below.

\par\Needspace{3.5\baselineskip}\smallskip
\noindent\textbf{(ii) Moment bounds for the fitted statistics.} The same inequality gives uniform $O(N^{-1/2})$ bounds in
$L^k$ for $\widehat\xi-\xi$ and $\widehat\omega-\omega$.
For $\widehat\xi-\xi$, apply it to
$N^{-1/2}\sum_i D_i^\top z_i$ and use the bounded inverse of
$G_N$. For the variance, apply it to
$N^{-1/2}\sum_i(\|z_i\|^2-d)$. The design projection subtracts
\[
 \omega^2N^{-1}\big(\sum_i D_i^\top z_i\big)^\top G_N^{-1}\big(\sum_i D_i^\top z_i\big)
\]
from $\omega^2\sum_i\|z_i\|^2$ before division by $Nd$.
This term has uniformly bounded moments by the bound for the
design score with order $2k$.
Thus the residual variance $V$ before clipping satisfies
$\|V-\omega^2\|_{L^k}=O(N^{-1/2})$ uniformly. Let
$\omega_{\min}>0$ be the lower bound on the true scale. Even when
$V$ is close to zero,
\[
 |\sqrt V-\omega|=\frac{|V-\omega^2|}{\sqrt V+\omega}
 \le\frac{|V-\omega^2|}{\omega_{\min}} .
\]
Projection onto the fixed clipping interval cannot increase the
distance to any $\omega$ in that interval. The logarithm is
Lipschitz there. Applying these two bounds gives
$\|\widehat\vartheta-\vartheta\|_{L^k}=O(N^{-1/2})$ uniformly.

The fitted score differs from the score at the true nuisance
by at most a constant times
\[
 \sqrt N\|\widehat\vartheta-\vartheta\|\,
 \frac1N\sum_i(1+\|z_i\|+\|\widehat\xi-\xi\|)^m.
\]
This uses the polynomial mean-value bound and the bounded
scale ratios supplied by clipping. Denote the empirical average
in this bound by $U_N$. Jensen's inequality gives
\[
 \E U_N^{2k}\le\frac1N\sum_i
 \E(1+\|z_i\|+\|\widehat\xi-\xi\|)^{2km}\le C_{k,m}.
\]
The last bound uses the moment argument in part~(i) through order
$2km$. By H\"older's inequality the $L^k$ norm of the product is at
most $\sqrt N\|\widehat\vartheta-\vartheta\|_{L^{2k}}
\|U_N\|_{L^{2k}}=O(1)$ uniformly. This calculation allows the two
factors to depend on the same observations.
Collect the fitted statistics in the vector
\[
 S_N=(\sqrt N(\widehat\vartheta-\vartheta_0),\widehat Z_N).
\]
Combining the preceding bounds proves
\begin{equation}\label{eq:posterior-uniform-moments}
 \sup_{s,\vartheta}\E_{s,\vartheta}\|S_N-(h,q)\|^k\le C_k
\end{equation}
for every integer $k\ge2$ and all sufficiently large $N$.
The bound is uniform in $\xi$, since the distribution of the
estimation error is independent of the true location.

\par\Needspace{3.5\baselineskip}\smallskip
\noindent\textbf{(iii) A lower bound on the denominator.} Let
\begin{gather*}
 L_N=dP_{s,\vartheta}^N/dP_0^N,\qquad c_N=N^{-r/2}(N\mathcal I)^{-b/2}/m.
\end{gather*}
To see where $c_N$ comes from, set
$s=(q/\sqrt{N\mathcal I})^{1/m}$ and
$\vartheta=\vartheta_0+h/\sqrt N$. Differentiating gives
\[
 s^a\,ds=m^{-1}(N\mathcal I)^{-(a+1)/(2m)}q^{(a+1)/m-1}\,dq,
 \qquad d\vartheta=N^{-r/2}\,dh.
\]
In local coordinates the prior times the volume element is
$c_N q^{b-1}\ell(s,\vartheta)\,dh\,dq$.
By \eqref{eq:posterior-joint-lan}, continuity of $\ell$ at the
truth, and tightness of the two scores, the likelihood integral
over
\[
 \|h\|\le1,\ 0<q\le1,
\]
divided by $c_N$, is bounded
away from zero in probability. Indeed, on an event of arbitrarily high probability the scores
are bounded by a fixed constant. The uniform likelihood expansion
then bounds the likelihood ratio below by a positive constant on
this rectangle. Continuity and the support condition in
Assumption~\ref{ass:prior}(iii) give
\[
 \ell(s,\vartheta)\ge\ell(0,\vartheta_0)/2
\]
there for all large
$N$. Finally
\[
 \int_0^1 q^{b-1}\,dq=1/b,
\]
so the lower bound
continues to hold for priors with a singular density at zero.

\par\Needspace{3.5\baselineskip}\smallskip
\noindent\textbf{(iv) Bounding the numerator outside a local ball.} For $M\ge1$, consider the test
\[
 \varphi_M=\mathbf 1\{\|S_N\|>M/2\}.
\]
By \eqref{eq:posterior-uniform-moments},
\begin{gather*}
 P_0^N(\varphi_M=1)\le C_k(2/M)^k,\qquad P_{s,\vartheta}^N(\varphi_M=0)\le 2^k C_k\|(h,q)\|^{-k}
\end{gather*}
when $\|(h,q)\|>M$.
Changing measure and integrating over those candidates gives
\begin{align*}
 \E_0\!\left[(1-\varphi_M)\int_{\|(h,q)\|>M} L_N\,d\Pi\right]
 &\le C_k' c_N
     \int_{\|(h,q)\|>M,\ q>0}\|(h,q)\|^{-k}q^{b-1}\,dh\,dq\\
 &\le C_k''c_N M^{r+b-k},\qquad k>r+b ,
\end{align*}
where $\Pi$ denotes the prior. For the last inequality, let
$V_b(R)$ be the $q^{b-1}$-weighted volume of the half ball
$\|(h,q)\|\le R$ with $q>0$. Substitution of
$(h,q)=(Rh',Rq')$ yields
\[
 V_b(R)=R^{r+b}V_b(1).
\]
The integral at radius one is finite since $b>0$.
On the shell between radii $2^jM$ and $2^{j+1}M$ the integrand
apart from the weight is at most $(2^jM)^{-k}$. Summing gives
\begin{align*}
 \int_{\|(h,q)\|>M,\ q>0}\|(h,q)\|^{-k}q^{b-1}\,dh\,dq
 &\le \sum_{j=0}^\infty (2^jM)^{-k} V_b(2^{j+1}M)\\
 &=\frac{2^{r+b}V_b(1)M^{r+b-k}}{1-2^{r+b-k}}.
\end{align*}
The series converges because $k>r+b$.

\par\Needspace{3.5\baselineskip}\smallskip
\noindent\textbf{(v) Concentration of the posterior.} For clarity, write
\[
 D_N=\int L_N\,d\Pi.
\]
On the event
$D_N\ge\delta c_N$ and $\varphi_M=0$, posterior tail mass
greater than $\epsilon$ requires unnormalized tail mass greater
than $\epsilon\delta c_N$. Thus
\[
 P_0^N\{\Pi_N(\|(h,q)\|>M)>\epsilon\}
 \le P_0^N(D_N<\delta c_N)+C_k(2/M)^k+
 \frac{C_k''M^{r+b-k}}{\epsilon\delta}.
\]
The first term can be made arbitrarily small by choosing $\delta$
small. For that fixed $\delta$, the other terms vanish as $M$
increases. Hence, for every $\epsilon>0$,
\[
 \lim_{M\to\infty}\limsup_{N\to\infty}
 P_0^N\{\Pi_N(\|(h,q)\|>M)>\epsilon\}=0,
\]
where $\Pi_N$ denotes the posterior. To transfer the bound, let
$M_N\to\infty$ be any deterministic sequence. For each fixed $M$,
the event with threshold $M_N$ is eventually contained in the
event with threshold $M$. The last display therefore gives a null
probability tending to zero for the moving threshold. Contiguity
gives the same conclusion under each fixed local truth. If the
iterated limit there were positive, one could choose increasing
thresholds and a subsequence of sample sizes along which these
probabilities stayed bounded away from zero, contradicting the
moving-threshold conclusion.

\par\Needspace{3.5\baselineskip}\medskip
\noindent{\bfseries Step 3 (total variation and coverage).}

\par\Needspace{3.5\baselineskip}\smallskip
\noindent\textbf{(i) Comparison on compact sets.} On a bounded set with $q>0$, compare the unnormalized posterior
density, divided by $c_N$, with the kernel
\[
 q^{b-1}\exp\{h^\top\Delta_{\vartheta,N}-h^\top J_\vartheta h/2
                       +q Z_N^0-q^2/2\}.
\]
The ratio converges uniformly in probability to
\[
 \ell(0,\vartheta_0)>0.
\]
This is a relative error bound, so the common factor
$q^{b-1}$ cancels before taking the supremum. In particular,
the argument does not require a bounded limiting density at zero.
Integration over a compact half ball gives the same relative
approximation to its normalizing constant. The normalized
restrictions thus converge in total variation. Explicitly, let
$f_N$ and $g_N$ denote the two positive kernels on the half
ball, with the constant $\ell(0,\vartheta_0)$ included in $g_N$.
If
\[
 \sup|f_N/g_N-1|\le\delta<1,
\]
their integrals $A_N,B_N$
over this set satisfy
\begin{align*}
 (1-\delta)B_N&\le A_N\le(1+\delta)B_N,\\
 \tfrac12\int |f_N/A_N-g_N/B_N|
 &\le \frac{\int|f_N-g_N|+|A_N-B_N|}{2A_N}\\
 &\le\delta/(1-\delta).
\end{align*}
The boundary $q=0$ has zero mass under the posterior and
the limiting law.

\par\Needspace{3.5\baselineskip}\smallskip
\noindent\textbf{(ii) Extension to the full parameter space.} The candidate product law is tight in probability
by tightness of the scores, and the posterior tails are controlled
by Step~2. Letting the set increase to the entire half space gives
the product limit, centered at $J_\vartheta^{-1}\Delta_{\vartheta,N}$
in $h$. Indeed, with
$\mu_N=J_\vartheta^{-1}\Delta_{\vartheta,N}$, completing
the square gives
\[
 h^\top\Delta_{\vartheta,N}-\tfrac12h^\top J_\vartheta h
 =-\tfrac12(h-\mu_N)^\top J_\vartheta(h-\mu_N)
   +\tfrac12\mu_N^\top J_\vartheta\mu_N.
\]
The last term is constant in $h$ and $q$. The other factor
is proportional to $q^{b-1}\exp\{-(q-Z_N^0)^2/2\}$, so
normalization separates the two coordinates. Translation by
$\sqrt N(\widehat\vartheta-\vartheta_0)$ and substitution of
$\widehat Z_N$ preserve convergence in total variation by
continuity of these densities in their centers. For the signal
factor, the continuity in total variation holds uniformly for score
centers in any compact set by the Gaussian tail envelope, and the
centers are tight in probability. The same likelihood calculation
with the nuisance coordinate fixed at its true value gives the
known-nuisance result.

\par\Needspace{3.5\baselineskip}\smallskip
\noindent\textbf{(iii) Coverage after transformation.} For fixed $q_0>0$ the posterior distribution function at the truth is
$F_b(q_0\mid\widehat Z_N)+o_p(1)$, where $F_b$ is the cdf of
\eqref{eq:oracle-q-limit}. This continuous and strictly decreasing
function of the score has a continuous sampling distribution in
the limit. Indeed, increasing the score tilts the density by a
strictly increasing exponential in $q$, with positive probability
on both sides of $q_0$. At $q_0=0$ the limiting cdf is identically
zero under the density assumption, so the strict comparison is
restricted to $q_0>0$. Thus each tail comparison at a positive
truth with a fixed credible
probability converges to the corresponding comparison in
\eqref{eq:oracle-q-limit}. For $u$, its increasing rescaling
\[
 \sqrt{N\mathcal I}(u\sigma_F/\omega_0)^m =q\exp(mh_\omega/\sqrt N)
\]
differs from $q$ by $o(1)$
on posterior and true local compact sets. For a scalar positive
benchmark gap $d_j$, its rescaling
$(N\mathcal I)^{1/m}d_j$ converges on the same compact sets
to $(2/3)h_j(\beta_0)q^{2/m}$, where $h_1=h_-$ and $h_2=h_+$, by
Step~6 of Appendix~\ref{app:proof:unified-panel}. That step does not
require both cumulants to be nonzero. For the gap sum, add the two expansions on the same compact set.
In the half-normal case this gives
\[
 d_1+d_2=\tfrac23 s^2\{h_-(\beta)+h_+(\beta)\}+O(s^3).
\]
Using $s=(q/\sqrt{N\mathcal I})^{1/m}$, we obtain, uniformly for bounded
$q$, $(N\mathcal I)^{1/m}s^3=O(N^{-1/(2m)})$. The increments
are continuous in $\beta$ and their nuisance perturbations vanish
uniformly on local compact sets. Thus the normalized sum tends to
$\tfrac23\{h_-(\beta_0)+h_+(\beta_0)\}q^{2/m}$, also for the
fixed law in Theorem~\ref{thm:exact-posterior-limit} by the same
componentwise argument. Each scalar transform with a positive
coefficient is strictly increasing for $q>0$.
For each such target, fix $0<\epsilon<q_0$ and consider a compact
set in $(h,q)$ with arbitrarily high posterior probability by
Step~2. Uniform convergence on that set and strict monotonicity
of the limiting transform sandwich the target's posterior cdf
at the truth between the posterior cdf of $q$ at
$q_0-\epsilon$ and at $q_0+\epsilon$, up to the posterior
mass outside the compact set. The product approximation replaces
those cdfs by
$F_b(q_0\pm\epsilon\mid\widehat Z_N)$ with an $o_p(1)$ error.
The score is tight and $F_b$ is jointly continuous for
$q>0$, so the bounds converge to
$F_b(q_0\mid\widehat Z_N)$ as $\epsilon\downarrow0$.
This proves the coverage assertions. \qed

\subsection{Proof of Proposition~\ref{prop:projected}}
\label{app:proof:projected}
\localproofanchor\label{proofstart:projected}\nopagebreak[4]
\noindent{\bf Ideas of proof.} This is the calculation of Theorem~\ref{thm:unified-panel} for
residuals instead of contrasts. Expand the likelihood ratio of the
full vector to third order in Hermite polynomials and then condition
on the residuals. Conditioning a cubic Hermite polynomial on a
projection gives the adjusted cubic $r_j^3-3H_{jj}r_j$. Its covariance
across coordinates is $6H_{jk}^3$, which gives the information. For
household and group-by-period demeaning the projector is a Kronecker
product and the cube sums multiply. In a pair, the two residuals are
opposite at every period, so their cubes cancel. The moment condition
of Assumption~\ref{ass:law} justifies the expansion.

The projection may be singular. We work with
likelihood ratios on its range, including the case of a point mass
when the rank is zero.

\medskip\noindent\textbf{Step 1 (standardization).}
Write $Z_s=\sqrt{1-s^2}G-sW$. Subtracting the mean of the level
inefficiency has no effect because $H\mathbf 1=0$. Each coordinate
of $Z_s$ has mean zero and variance one. The first three cumulants
therefore differ from their Gaussian values only in the third,
which equals $-s^3\kappa_3$. This observation suggests the coefficient
but does not by itself bound the density remainder.

\medskip\noindent\textbf{Step 2 (a scalar likelihood expansion).}
For $Z_s$ in one coordinate, condition on $W=w$. Dividing the
$N(-sw,1-s^2)$ density at $x$ by the standard Gaussian density gives
\[
 L_s(x,w)=(1-s^2)^{-1/2}
 \exp\left\{-\frac{2sxw+s^2(x^2+w^2)}{2(1-s^2)}\right\}.
\]
For $|s|\le\epsilon<1/2$, derivatives through order four are bounded
by a fixed polynomial in $1+|x|+|w|$ times
$\exp\{2\epsilon|xw|\}$. Squaring and using
$2|xw|\le x^2+w^2$ gives an integrable bound for sufficiently
small $\epsilon$, since $W$ has a finite exponential moment of its
square and $x$ is integrated under the standard Gaussian law.
Taylor's integral remainder is consequently $O(s^4)$ in joint
$L^2$. Averaging over $W$ cannot increase that norm.

Write $H_1(x)=x$, $H_2(x)=x^2-1$ and $H_3(x)=x^3-3x$ for the
probabilists' Hermite polynomials. Expanding $\log L_s$ gives
\[
 -sxw+\tfrac12s^2(1-x^2-w^2)-s^3xw+O_{x,w}(s^4).
\]
Exponentiating, the coefficients of $s$, $s^2$ and $s^3$ are
$-xw$, $H_2(x)H_2(w)/2$ and $-H_3(x)H_3(w)/6$.
The first two expectations in $W$ vanish and $\E H_3(W)=\kappa_3$.
For fixed $m$, multiplying the independent marginal ratios gives
\[
 L_s^{(m)}(G)=1-\frac{s^3\kappa_3}{6}\sum_{j=1}^m H_3(G_j)
                     +O_{L^2}(s^4).
\]
Indeed, norms of products on distinct coordinates factor. Every
cross term with two nonconstant factors has norm $O(s^6)$ or smaller.

\medskip\noindent\textbf{Step 3 (the induced experiment).}
For any bounded measurable $b$,
$\E_s b(r)=\E_0[b(HG)L_s^{(m)}(G)]$. The induced ratio is thus
$\E_0[L_s^{(m)}(G)\mid HG]$, and Jensen's inequality preserves the
remainder bound. Under the null, $G=r+d$ with $d=(I-H)G$ independent
of $r$ by joint normality and $H(I-H)=0$. Since
$\E d_j^2=1-H_{jj}$ and the odd moments vanish,
\[
 \E_0[H_3(G_j)\mid r]=r_j^3+3r_j(1-H_{jj})-3r_j
                       =r_j^3-3H_{jj}r_j .
\]
This proves the claimed expansion and also centers the score.

\medskip\noindent\textbf{Step 4 (variance).}
Write $D_j(t)=\exp\{tr_j-t^2H_{jj}/2\}$. The Gaussian moment
generating function gives $\E_0 D_j(t)D_k(u)=\exp(tuH_{jk})$.
Taking three derivatives in each argument at zero gives
\[
 \E_0[(r_j^3-3H_{jj}r_j)(r_k^3-3H_{kk}r_k)]
     =\frac{(3!)^2}{3!}H_{jk}^3=6H_{jk}^3 .
\]
Summing and multiplying by $\kappa_3^2/36$ yields $\mathcal I_H$,
including when some rows vanish. Negative entries can cancel positive
ones. The sum is nonnegative by its variance representation.

\medskip\noindent\textbf{Step 5 (two-way removal).}
Let $P_d=I_d-\mathbf1\mathbf1^\top/d$. Within a group, residualizing
an $n_g$ by $T$ array $Y$ gives $P_{n_g}YP_T$. Its row and column
means vanish and the removed array is additive in household and period.
With period varying fastest, the residual projector is therefore the
direct sum of $P_{n_g}\otimes P_T$. Its entrywise cube sum factors
within each block because each entry is a product. For either factor,
\[
 \sum_{j,k}(P_d)_{jk}^3=d(1-1/d)^3+d(d-1)(-1/d)^3
                        =(d-1)(d-2)/d .
\]
The product and sum give the stated formula.

\medskip\noindent\textbf{Step 6 (fitting further regressors).}
Denote this initial projector by $H_0$ and take orthonormal columns
$U$ spanning the range of $H_0X$. The final projector satisfies
$H=H_0-UU^\top=H_0H$. For the two observations $j,k$ at a common
period in a two-household group, $(e_j+e_k)^\top H_0=0$ for the
coordinate vectors $e_j,e_k$. Right multiplication by $H$ preserves
this relation. Thus $r_j=-r_k$ and $H_{jj}=H_{kk}$ by idempotence.
The score contributions cancel, as do the two rows of entrywise
cubes after summation. If every group is a pair, the entire cubic
term vanishes at any $T$. The next calculation identifies the surviving term. \qed

\subsection{Proof of Corollary~\ref{cor:quartic}}
\label{app:proof:quartic}
\localproofanchor\label{proofstart:quartic}\nopagebreak[4]
\noindent{\bf Ideas of proof.} Carry the expansion of Proposition~\ref{prop:projected} one order
further. Conditioning the fourth Hermite polynomial on the residuals
gives $r_j^4-6h_jr_j^2+3h_j^2$, with covariances $24H_{jk}^4$. A
nonzero projector has a positive diagonal entry, so the quartic
information is positive whenever $\kappa_4\ne0$.

All likelihood ratios below are defined on the
range of the indicated projector. The dimension $m$ is fixed. We
first work in all $m$ coordinates and then condition on the residuals.

\medskip\noindent\textbf{Step 1 (justify one more derivative).}
Use the conditional scalar density ratio $L_s(x,w)$ from Step~2 of
Appendix~\ref{app:proof:projected}. Here $w$ is a realization of the
centered, variance-one draw $W$. The assumption on the original
inefficiency implies $\E\exp(\eta W^2)<\infty$ for some $\eta>0$,
since centering and rescaling preserve this property for sufficiently
small $\eta$. On $|s|\le\epsilon<1/2$, differentiating five times
multiplies $L_s$ by a polynomial in $(x,w)$ whose coefficients are
bounded functions of $s$. Thus for finite $C,d$,
\[
 |\partial_s^5 L_s(x,w)|\le C(1+|x|+|w|)^d\exp(2\epsilon |xw|).
\]
After squaring, the exponential is bounded by
$\exp\{2\epsilon(x^2+w^2)\}$. Choose $2\epsilon<\min(1/2,\eta)$.
The strict inequalities absorb the polynomial under the product of
the standard normal law and the law of $W$. Taylor's integral
remainder after order four is bounded in this joint $L^2$ norm
by $C'|s|^5$. Conditional averaging over $W$ preserves the bound.

\medskip\noindent\textbf{Step 2 (identify the fourth coefficient).}
For clarity let $\mathsf H_k$ denote the probabilists' Hermite
polynomial of degree $k$. For fixed $w$, the conditional normal
moment generating function gives
\[
 \int e^{tx-t^2/2}L_s(x,w)\phi(x)\,dx
 =\exp(-swt-s^2t^2/2).
\]
The right side has coefficient $(-t)^k\mathsf H_k(w)/k!$ at $s^k$.
To identify the coefficient on the left, differentiate at zero.
Step~1 permits differentiation under the integral, since
$e^{tG-t^2/2}$ has finite second moment for every fixed $t$. The
coefficient in the ratio is a polynomial in $x$. The identity
\[
 \int e^{tx-t^2/2}\mathsf H_k(x)\phi(x)\,dx=t^k
\]
follows by multiplying the two Hermite generating functions and
taking the normal expectation. The powers of $t$ are linearly
independent, so the coefficient in $L_s$ must be
$(-1)^k\mathsf H_k(x)\mathsf H_k(w)/k!$ for $k\le4$.
In particular,
\[
 \E\mathsf H_4(W)=\E(W^4-6W^2+3)=\E W^4-3=\kappa_4 .
\]
The expectations at orders one and two vanish and the expectation
of $\mathsf H_3(W)$ is $\kappa_3$. The averaged scalar likelihood
ratio therefore has fourth term $s^4\kappa_4\mathsf H_4(x)/24$.

\medskip\noindent\textbf{Step 3 (pass to the joint density).}
Under the null the level coordinates are independent. Each
nonconstant marginal term has $L^2$ norm $O(s^3)$, and the norm of a
product on distinct coordinates factors. Terms involving two or more
such coordinates have norm $O(s^6)$. There are finitely many terms,
so the joint ratio is
\[
 1-\frac{s^3\kappa_3}{6}\sum_j\mathsf H_3(G_j)
   +\frac{s^4\kappa_4}{24}\sum_j\mathsf H_4(G_j)+O_{L^2}(s^5).
\]
The induced ratio is the conditional expectation of this expression
given $r=HG$. This follows by integrating against every bounded
measurable function of $r$. Jensen's inequality bounds its remainder
by the same $L^2$ norm.

\medskip\noindent\textbf{Step 4 (condition on the range of $H$).}
Decompose $G=r+d$ with $d=(I-H)G$ independent of $r$. Each
$d_j$ has variance $1-h_j$ and fourth moment $3(1-h_j)^2$. Hence
\[
 \E_0(G_j^2\mid r)=r_j^2+1-h_j ,
\]
\[
 \E_0(G_j^4\mid r)=r_j^4+6r_j^2(1-h_j)+3(1-h_j)^2 .
\]
Taking the second expression minus six times the first and adding
three yields $Q_j=r_j^4-6h_jr_j^2+3h_j^2$. The conditional cubic is
the one in Proposition~\ref{prop:projected}. This proves the expansion.
The expected value of $Q_j$ is zero by iterated expectation.

\medskip\noindent\textbf{Step 5 (compute the variance).}
Set $D_j(t)=\exp(tr_j-h_jt^2/2)$. Its fourth derivative at zero is
$Q_j$. The joint Gaussian generating function yields
\[
 \E_0[D_j(t)D_k(v)]=\exp(tvH_{jk}).
\]
Exponential moments of the Gaussian justify differentiation near the
origin. The coefficient of $t^4v^4$ is $H_{jk}^4/4!$, so
$\E_0(Q_jQ_k)=(4!)^2H_{jk}^4/4!=24H_{jk}^4$. Multiplication by
$\kappa_4^2/24^2$ and summation give the stated second moment.
The coefficient of $t^3v^4$ is zero, which also proves orthogonality
of the cubic and quartic terms.

\medskip\noindent\textbf{Step 6 (determine the leading order).}
If $\mathcal I_H=0$, then $S_H=0$ almost surely. If $H\ne0$ at least
one entry has strictly positive fourth power. Thus for
$\kappa_4\ne0$ the squared distance satisfies
\[
 \chi^2(P_s^H,P_0^H)=s^8\E_0U_H^2+O(s^9).
\]
Indeed the cross term of $s^4U_H$ and the remainder is $O(s^9)$ by
Cauchy--Schwarz, and the squared remainder is $O(s^{10})$.
Opposite rows cancel at order three but add at order four.
As a check, for a single two-period demeaning block the four entries
have absolute value $1/2$. Their fourth powers sum to $1/4$, giving
$\kappa_4^2/96$ as in \eqref{eq:general-information}. A zero
projector gives a point mass for every $s$. A zero fourth cumulant
requires analysis at higher orders. No remainder bound here is
uniform in $m$. \qed

\subsection{Which tests retain a cubic power term?}\label{app:parity}
\noindent In the fixed design of Corollary~\ref{cor:quartic}, let
$\varphi(r)\in[0,1]$ be a fixed test of $s=0$, averaged over any
independent null simulations. Its power satisfies
\[
 \E_s\varphi-\E_0\varphi
 =s^3\E_0(\varphi S_H)+s^4\E_0(\varphi U_H)+O(s^5).
\]
If $\varphi(-r)=\varphi(r)$ almost surely under $P_0^H$, the
cubic term vanishes. If $\mathcal I_H>0$, the magnitude of its
coefficient for any test is at most
$\{\mathcal I_H\,\operatorname{Var}_0(\varphi)\}^{1/2}$.

\medskip
\noindent The argument is as follows. Only the odd part of the rejection
probability contributes to the cubic change in power. To see
this, express power as the expectation of
$\varphi$ times the residual likelihood ratio under the boundary
law. The $L^2$ norm of $\varphi$ is at most one. Cauchy--Schwarz
therefore bounds the absolute integrated remainder in
Corollary~\ref{cor:quartic} by $O(s^5)$ and proves the expansion.

Next the boundary law is unchanged by $r\mapsto-r$. Under this
map $S_H$ changes sign, while $U_H$ does not. Hence
\[
 \E_0(\varphi S_H)=\tfrac12\E_0\{[\varphi(r)-\varphi(-r)]S_H(r)\}.
\]
The difference vanishes for an even rejection probability.
Finally, centering $\varphi$ leaves the left side unchanged because
$\E_0 S_H=0$. Cauchy--Schwarz and the variance identity in
Proposition~\ref{prop:projected} give the bound.

This argument includes the random interquartile range. For linear
interpolation between adjacent order statistics, negation interchanges
the lower and upper quartiles and reverses their signs. The range
is unchanged. Set the sine sum equal to zero if the range vanishes.
The absolute rule is even. Taking the maximum of its null ranks across
laws preserves evenness. For the upper-tail signed rule, reflection
does not force cancellation. Its coefficient can still vanish, for
example when every group is a pair. An even rule can also have
zero quartic coefficient.

\section{Computational bounds}\label{app:technical}

A grid search can miss an accepted parameter between adjacent
nodes. The bounds below prevent that error by comparing the smallest
possible observed score with the largest possible cutoff on each
cell.

\subsection{Bounds for the continuous projection}\label{sec:projectionproof}

Use the bounds on simulated scores and order statistics in
Appendix~\hyperref[app:rank-bounds]{\ref*{app:rank-lemma}} to obtain
an upper cutoff for each angular cell. We now map the candidates
that can pass this cutoff into bounds on the two efficiency gaps.

\medskip
\noindent{\bf Log scale and frontier.} Equation \eqref{eq:profile} is the block inverse identity. Its first
term is $A_0(w-w_0)^2+C_0$ for $A_0>0$, since the first coordinate
of $b$ is affine in $w$ with nonzero slope and the other is fixed.
Intersect the resulting log-scale interval with the envelope from
the rectangular scale bounds. At fixed $w$, the frontier coordinates
of the conditional ellipsoid have covariance factor equal to the
frontier block of $S_a$.

For the full score, minimizing over the
period coordinates gives this profile because they are freely movable
by $\delta$. The center of a linear functional of $\beta$ is its
value at $\widehat z_\beta$ mapped by $R_\beta^{-1}$ less a term
of the form $e^w(A_1+B_1w)$. Its extrema are at the endpoints or
at $w=-1-A_1/B_1$ if that stationary point exists in the interval.

The support radius is bounded using the largest $e^w$ and the
minimum of the first term of \eqref{eq:profile} on the cell.
Enclosing the two coefficients, their sum, and the two log increments
by these strips and intersecting with the simplex retains all
accepted frontier coefficients.

\medskip
\noindent{\bf Efficiency integrals.} Let
\[
 J(a,b,\xi)=\E[\Phi(a-\xi Z)\Phi(b-\xi Z)^2]
\]
with
$Z\sim N(0,1)$. Write
\[
 \lambda=\sqrt{u^2+v^2}
\]
and $k=u/(v\lambda)$. Set
$a=2hk/3$, $b=-hk/3$, $\xi=u/(v\sqrt3)$ and $m=u^2/\lambda^2$.
Completing the square in the three Gaussian density factors in
\eqref{eq:ratio} gives
\[
 T(h;u,v)=
 \exp\!\left\{u^2\left(\tfrac12-\tfrac m3\right)-\tfrac{2hm}3\right\}
 \frac{J\bigl(a-k(v^2+u^2/3),\,b-ku^2/3,\,\xi\bigr)}{J(a,b,\xi)}.
\]
To verify the numerator, let $a_0$ denote the nonnegative
inefficiency realization. For $u>0$ the identity
\[
 e^{-a_0}\phi(a_0/u)
   =e^{u^2/2}\phi\bigl((a_0+u^2)/u\bigr)
\]
shifts the center of the Gaussian kernel to $-u^2$. The integration
range remains $a_0\ge0$. In the product with
$\phi((e+a_0)/v)$, the conditional Gaussian mean of $a_0$ is
$-u^2(e+v^2)/\lambda^2$ and its standard deviation is $uv/\lambda$.
The probability of the positive half-line is therefore
$\Phi(-k(e+v^2))$, and the tilted density is
\[
 \ell(e)f_\varepsilon(e)
 =2e^{u^2/2}\phi((e-u^2)/\lambda)\Phi(-k(e+v^2))/\lambda .
\]
Continuity extends the expression to $u=0$.

In the denominator the three Gaussian factors have combined
center \(-2h/3\) and variance \(\lambda^2/3\). Replacing the first
factor by the tilted density shifts this center to
\((u^2-2h)/3\) and changes the prefactor by the displayed exponential.
In each integral, \(e\) equals the corresponding center plus
\(\lambda z/\sqrt3\), where \(z\) is standard normal. This
representation accounts for the different probit arguments. Positive quadrature weights
allow bounds on these arguments to be summed over the nodes.

For a uniform integration error, use composite $m_q$-node
Gauss--Legendre quadrature on $[-L,L]$ for
\begin{gather*}
 f(z)=\phi(z)\Phi(a-\xi z)\Phi(b-\xi z)^2,\qquad M_j=\E|Z|^j/\sqrt{2\pi}.
\end{gather*}
Fourier inversion bounds
\[
 |\phi^{(j)}|\leq M_j
\]
and the $j$th derivative of each probit factor
by $\xi^j M_{j-1}$ for $j\geq1$. The order-zero bound for each
probit is one. Multiplying the corresponding exponential generating
polynomials bounds $\sup|f^{(2m_q)}|$ by their order-$2m_q$
coefficient times $(2m_q)!$, evaluated at the maximal allowed $\xi$.

On a subinterval of length $\Delta$, the Gauss--Legendre error is
at most this derivative bound times
\[
 \frac{\Delta^{2m_q+1}(m_q!)^4}{(2m_q+1)[(2m_q)!]^3}.
\]
The constant is the integral of the squared monic Legendre polynomial on the
subinterval divided by $(2m_q)!$, as follows from the Hermite interpolation
remainder at the quadrature nodes. The two omitted tails contribute at most
$2\Phi(-L)$ since each probit factor lies in $[0,1]$. In the simulation, $L=8$,
$m_q=8$, and
there are 20 equal subintervals. For the simulation bounds
\(0\le u\le0.8\) and \(0.2\le v\le0.85\), the largest possible
\(\xi\) is \(4/\sqrt3\). Substitution gives an absolute error
below \(3.023\times10^{-9}\) for each \(J\). This bound applies to the
integrals before division. Enlarge both intervals by that error
and divide only when the denominator has a positive lower bound.
Otherwise retain the trivial efficiency interval \([0,1]\) or
refine the integration. Applying Proposition~\ref{prop:gap} then gives the gap
rectangles used in the enclosure.

\subsection{Why four moments alone are insufficient}\label{app:tail-case}
Consider the two-period experiment with known nuisance parameters
and $\Pr(W>x)=x^{-5}$ for $x\ge1$. This distribution has four
finite moments and nonzero third and fourth cumulants. For
$A=(W_2-W_1)/(\sqrt2\sigma_F)$, conditioning on $W_1$ gives
\[
 x^5\Pr(A>x)=\E[(\sqrt2\sigma_F+W_1/x)^{-5}]
 \longrightarrow(\sqrt2\sigma_F)^{-5}
\]
by domination. The opposite tail is identical. Put $Z_s=\sqrt{1-s^2}G+sA$
with independent standard Gaussian $G$. At $s=cN^{-1/8}$, truncate
$|G|$ at $(\log N)^{3/4}$. Its omitted probability decays faster
than any power of $N$. On the remaining event, sandwich the threshold
for $|sA|$ between $\log N\pm(\log N)^{3/4}$. Both give the same
leading term. The mean count among $N$ independent units satisfying
$|Z_s|>\log N$ is asymptotic to
\[
 2(\sqrt2\sigma_F)^{-5}c^5N^{3/8}/(\log N)^5 .
\]
The count variance is at most its mean. The two means at positive
$c$ and $2c$ diverge with ratio 32. Comparing the count with their
midpoint separates the paths with vanishing error by Chebyshev's
inequality. The square-exponential assumption in the information
theorem excludes this example. No necessity of that particular
sufficient condition is claimed.

\section{Refinement of the continuous projection}\label{app:refinements}

This appendix tightens the continuous enclosure of the rank-accepted
set in Section~\ref{sec:inference}. The refinement changes only the
enclosure and preserves the coverage guarantee of
Theorem~\ref{thm:rank} when the numerical bounds are valid.

\subsection{Tightening the continuous projection}\label{sec:refinement}
\label{app:additional-projection}

Both efficiency predictions in a gap depend on the same scales.
Separate bounds can pair the highest value of one prediction with
the lowest value of the other, even if the two extrema occur at
different scales. Bounding the difference directly avoids much of
this excess width. The rank test, training weights, and simulated
cutoffs remain fixed throughout the comparison.

\subsubsection{Centered and directional bounds}

Write $\zeta=(\psi,w)$ for the two scale coordinates and $h=(h_-,h_+)$ for the two
benchmark indices. Let $D(h,\zeta)$ denote the pair
in \eqref{eq:gaps}. On a scale cell $I$, let $\zeta_c$ be its midpoint, and
let $\mathcal P_I$ be the outer polygon for $h$ obtained by mapping the intersection
of the frontier strips and simplex in Section~\ref{sec:inference}.
The minimum and maximum of each coordinate of $h$ on $\mathcal P_I$ give two
endpoints at which to evaluate its gap, by Proposition~\ref{prop:gap}.
For a fixed endpoint, write $G(\zeta)$ for that gap. With $\Delta_k$ the
half-width of the cell in scale coordinate $k$, the enclosure for $G(\zeta)$ has endpoints
\begin{equation}
 G(\zeta_c)\ \pm\ \sum_{k=1}^2
        \Delta_k \sup_{\widetilde \zeta\in I}|\partial_kG(\widetilde \zeta)|.
 \label{eq:centered-rectangle}
\end{equation}
In \eqref{eq:centered-rectangle} the derivative is taken after
forming the difference. A common change in the two efficiencies
therefore cancels before the absolute value is taken. The interval for $G(\zeta_c)$ includes the
quadrature error. Applying \eqref{eq:centered-rectangle} at the small and
large endpoints gives a centered rectangle for both gaps.

For directional support, choose $h_c$ to be the midpoint of the coordinate
enclosure for $\mathcal P_I$. The two gap derivatives with respect to their own
increment are $-T_h(-h_-;u,v)$ and $-T_h(h_+;u,v)$. On the rectangle for
$h$ and the scale cell, enclose them by
$[m_j-r_j,m_j+r_j]$ for $j=1,2$. For any direction $a\in\R^2$,
\begin{align}
 a^\top D(h,\zeta)
 &\leq a^\top D(h_c,\zeta)
      +\sum_{j=1}^2 a_jm_j(h_j-h_{c,j})
      +\sum_{j=1}^2 |a_j|r_j|h_j-h_{c,j}|. \label{eq:direction-shape}
\end{align}
The last two terms are convex in $h$, so their maximum over $\mathcal P_I$ is
bounded by evaluation at its vertices. The anchor contribution
$a^\top D(h_c,\zeta)$ is bounded using \eqref{eq:centered-rectangle} with
\[
 G(\zeta)=a^\top D(h_c,\zeta).
\]
In that calculation, the coefficient on
$T(0;u,v)$ is $a_2-a_1$.

For each direction, the calculation takes the minimum of the
available bounds in each cell, then the maximum over all cells.
The refined polygon intersects the resulting halfspaces with the
original polygon. The calculation uses 32 evenly spaced directions.
The centered polygon intersects the original polygon with the bounds from the centered rectangles. The directional polygon also uses
\eqref{eq:direction-shape}.

\begin{proposition}\label{prop:tight-projection}
Suppose every cell bound encloses its target throughout the cell,
including quadrature and rounding errors, and unresolved cells are
retained. Use the positive definite weights in Section~\ref{sec:inference}.
Then the centered and directional polygons enclose the convex hull of the
exact rank projection. Both inherit the coverage bound in
Theorem~\ref{thm:rank}.
\end{proposition}
\nopagebreak[4]\localproofanchor\label{sec:refinement-proof}\label{app:proof:tight-projection}
\noindent{\em Proof.} Fix a direction \(a\). It suffices to bound \(a^\top D\)
on each retained cell, because a linear functional has the same
supremum on a set and its convex hull.

\par\Needspace{3.5\baselineskip}\medskip
\noindent{\bfseries Step 1 (support argument).} On a rectangular scale cell the path from its center to any point in
the cell lies in the cell. Apply the fundamental theorem of calculus
on this segment to obtain \eqref{eq:centered-rectangle}. For the
directional bound, first move from $h_c$ to $h$ at the candidate scale.
Both increments stay in their coordinate ranges.

In coordinate $j$ write the derivative as $m_j+\epsilon_j$,
with
\[
 |\epsilon_j|\le r_j
\]
throughout the segment. The integral of
the first term contributes $a_jm_j(h_j-h_{c,j})$. The absolute
contribution of the second is at most $|a_j|r_j|h_j-h_{c,j}|$.
Summation over the two coordinates proves \eqref{eq:direction-shape}.
The anchor contribution is then bounded on the scale segment, with
$h_c$ fixed. Maximization of the convex expression in \eqref{eq:direction-shape}
at the vertices of $\mathcal P_I$ retains every feasible $h$ in the scale cell.
Taking a minimum of bounds within a cell and a maximum across cells
keeps the true support in each direction.

The intersection with the
original polygon encloses the entire rank image. It is convex, so
it also encloses the convex hull of that image. Theorem~\ref{thm:rank}
then gives coverage of at least \(1-\alpha\) for both polygons.

\par\Needspace{3.5\baselineskip}\medskip
\noindent{\bfseries Step 2 (derivative integrals).} Use $J(a,b,\xi)$ from Appendix~\ref{sec:projectionproof}. For
$A=a-\xi Z$ and $B=b-\xi Z$, define
\begin{gather*}
 f_a=\phi(A)\Phi(B)^2,\qquad f_b=2\Phi(A)\Phi(B)\phi(B).
\end{gather*}
Differentiation under the integral gives
\begin{gather*}
 J_a=\E f_a,\qquad J_b=\E f_b,\qquad J_\xi=-\E[Z(f_a+f_b)].
\end{gather*}
The derivatives are dominated by a constant times $1+|Z|$. At every
quadrature node the monotonicity of $\Phi$ and the extrema of $\phi$
over an argument interval bound the integrands. The quadrature
weights are nonnegative, and the extra factor $-Z$ in $J_\xi$ is
evaluated with its sign.

\par\Needspace{3.5\baselineskip}\medskip
\noindent{\bfseries Step 3 (uniform quadrature error).} For a uniform error bound
apply the same Gauss--Legendre remainder
as in Appendix~\ref{sec:projectionproof}. Let
\[
 M_j=\E|Z|^j/\sqrt{2\pi}.
\]
In the exponential generating polynomials for the derivative bounds,
the factor for $\phi(a-\xi z)$ has $j$th coefficient
$\xi^j M_j/j!$ by Fourier inversion. For the factor $z\phi(z)$,
use
\[
 z\phi(z)=-\phi'(z)
\]
and coefficients $M_{j+1}/j!$.
The two probit factors use the previous coefficients.

The tail error
of $J_a$ is bounded by $2\Phi(-L)/\sqrt{2\pi}$, and the tail error
for $J_b$ is at most twice this quantity. The tail error for $J_\xi$
is at most $6\phi(L)/\sqrt{2\pi}$. All bounds use the largest allowed
$\xi$. These estimates apply to the derivative integrals uniformly over
the probit intercepts.

For clarity, the derivatives require separate error allowances.
With $\xi_* = 4/\sqrt3$ and the scale bounds of
Appendix~\ref{sec:projectionproof}, define the polynomials
\[
 A_r(x)=\sum_{j=0}^{16}M_{j+r}x^j/j!,\qquad r=0,1,
\]
\[
 B(x)=\sum_{j=0}^{16}\xi_*^jM_j x^j/j!,\qquad
 C(x)=1+\sum_{j=1}^{16}\xi_*^j M_{j-1}x^j/j!.
\]
Here $B(x)$ bounds a density factor and $C(x)$ bounds a probit
factor. In order for $J,J_a,J_b,J_\xi$, the products are
\[
 A_0 C^3,\qquad A_0BC^2,\qquad 2A_0BC^2,\qquad 3A_1BC^2.
\]
The final multiplier is $1+2$ because differentiation in $\xi$
acts on all three probit factors. If $P$ denotes the corresponding
product, the derivative of order 16 is bounded by $16![x^{16}]P$,
where $[x^{16}]$ extracts the coefficient. Substituting this
bound into the eight-node remainder and summing over the 20
intervals of length $\Delta=0.8$ gives
\[
 \frac{20\Delta^{17}(8!)^4}{17(16!)^2}[x^{16}]P .
\]
Add $2\Phi(-8)$ for the tails of $J$ and the respective tail
bounds above at $L=8$ for the three derivatives. Rounding up,
the absolute error allowances in the same order are
\[
 3.023\times10^{-9},\qquad 5.907\times10^{-9},\qquad
 1.182\times10^{-8},\qquad 2.355\times10^{-8}.
\]
These numbers bound truncation and quadrature error. Numerical
evaluation also requires a bound on rounding error. Outside the
specified scale range, recompute the bounds with a valid $\xi_*$.

\par\Needspace{3.5\baselineskip}\medskip
\noindent{\bfseries Step 4 (efficiencies and scales).} As in
Appendix~\ref{sec:projectionproof}, write $T=e^A J_N/J_D$
where
\[
 A=u^2(1/2-m/3)-2hm/3,
\]
$m=u^2/(u^2+v^2)$, and $J_N,J_D$
are the numerator and denominator probit integrals. For any coordinate
$x$ equal to $h$, $\psi$, or $w$,
\[
 T_x=T\left(A_x+\frac{(J_N)_x}{J_N}-\frac{(J_D)_x}{J_D}\right).
\]
Both integral derivatives depend on how the probit parameters vary with $x$. For example,
with
\begin{gather*}
 p=\sin\psi/\sqrt{c_2},\qquad q=\cos\psi,\qquad j=(p^2+q^2)^{1/2},
\end{gather*}
the probit parameters $k=p/(e^w q j)$ and $\xi=p/(q\sqrt{3})$ satisfy
\begin{gather*}
 k_w=-k,\qquad k_\psi=e^{-w}\left(\frac{1}{\sqrt{c_2}\,q^2j}
                    -\frac{p\,j_\psi}{qj^2}\right),\qquad \xi_\psi=\frac{1}{\sqrt{3c_2}\,q^2},\qquad \xi_w=0.
\end{gather*}

These formulas extend to $\psi=0$. For each of $J_N$ and $J_D$,
enlarge the integral and each partial derivative interval by its
own error bound. Form $J_x=J_a a_x+J_b b_x+J_\xi\xi_x$ by interval
arithmetic. For the log derivatives, both enlarged intervals for
$J_N$ and $J_D$ must have strictly positive lower endpoints. If
either check fails, subdivide or use the earlier valid enclosure
without the derivative refinement.

\par\Needspace{3.5\baselineskip}\medskip
\noindent{\bfseries Step 5 (inner polygon).} Use only feasible points whose rank inequality is certified at
their own angle. For instance, an upper bound on the observed score
no larger than the $k$th smallest reference lower bound suffices by
Appendix~\ref{app:rank-lemma}. An unresolved cell contributes to
the outer enclosure only. If there is no certified point, take
the inner set to be empty.

For a finite collection of certified points let $d_i,\widehat d_i$
denote their exact and computed gap pairs, respectively. Require
$\|\widehat d_i-d_i\|_2\le\varepsilon$ for every $i$, including
all numerical errors. Put $K_0=\operatorname{conv}\{d_i\}$ and
$\widehat K_0=\operatorname{conv}\{\widehat d_i\}$. For any unit
direction $a$, Cauchy--Schwarz gives
\[
 h_{\widehat K_0}(a)=\max_i a^\top\widehat d_i
 \le\max_i a^\top d_i+\varepsilon=h_{K_0}(a)+\varepsilon .
\]

For every $x$ in the erosion $\widehat K_0\ominus\varepsilon B_2$,
the disk of radius $\varepsilon$ centered at $x$ lies in $\widehat K_0$.
Writing $h_K$ for the support function of a compact convex set $K$,
every unit vector $a$ satisfies
\[
 a^\top x+\varepsilon\le h_{\widehat K_0}(a)
 \le h_{K_0}(a)+\varepsilon .
\]
The separating hyperplane theorem now implies $x\in K_0$.
This proves the inner bound for the convex hull of the exact
projection. Membership in that hull alone cannot establish the
existence of an accepted preimage when the projection has holes. \qed

The numerical implementation adds floating-point padding and checks
inclusion of accepted parameters. A rigorous enclosure requires
outward rounding or a bound covering all arithmetic errors. Padding
and pointwise checks alone are diagnostics.

\section{Joint regions and panel length}
\label{app:additional-results}

A two-sided test of the cubic score determines a joint region
for the two gaps. This appendix describes the procedure for three
periods, for other panel lengths and for mixed calendars.

\subsection{Joint regions from two-sided cubic ranks}\label{sec:two-sided-regions}

For inference in both directions, combine central ranks for a cubic
statistic with a location and variance localizer. With three periods,
let $e_{i,1},e_{i,2}$ be the fitted contrast residuals from
Section~\ref{sec:inference}. The two-contrast cubic is
\begin{equation}
 \widehat s_H
 =\frac{N^{-1}\sum_i(e_{i,2}^3-3e_{i,1}^2e_{i,2})}{\widehat q^{3/2}},
 \qquad S_H=\sqrt N\,\widehat s_H .
 \label{eq:harmonic-residual}
\end{equation}
In the basis $Q$ of Section~\ref{sec:haar-integration}, the leading score
of Theorem~\ref{thm:unified-panel} is
$P_3(z)=\kappa_3(z_2^3-3z_1^2z_2)/(6\sqrt6)$, so $\widehat s_H$ is
proportional to that score at the fitted residuals. Under the Gaussian
law the two terms of
\[
 z_2^3-3z_1^2z_2=(z_2^3-3z_2)-3(z_1^2-1)z_2
\]
are orthogonal with squared norms 6 and 18. The cubic in $z_2$ alone
therefore carries one quarter of the information $\mathcal I_3$.

For a candidate $(\beta,u,v)$ with $\omega^2=v^2+c_2u^2$, the statistic
used to restrict the nuisance parameters (the localizer) is the squared
norm of
\[
 \left(\frac{\widehat z_\beta-R_\beta\beta}{\omega},\
       \sqrt N\log(\widehat q/\omega^2)\right).
\]
The accepted parameter set combines two conditions at
each candidate angle $\psi$. The localizer must pass its level-$\eta$
rank at the candidate frontier and scale. The observed $S_H$ must be
between its pointwise reference order statistics at orders
\begin{gather*}
 k_- = B+1-k_+,\qquad k_+ = \left\lceil (B+1)\{1-(\alpha-\eta)/2\}\right\rceil .
\end{gather*}
The simulation size $B$ must resolve the specified tail probabilities.
The gap region $\mathcal D_{H,N}$ is the image of the accepted set
under $d(\beta,u,v)$ in \eqref{eq:gaps}. This inverts the test of
a specified gap pair that retains the pair if any feasible parameter
producing it passes both rank comparisons. 

\par\Needspace{5\baselineskip}\medskip
\phantomsection\label{app:common-bank}
\noindent{\bfseries Common reference draws.} At each sample size $N$,
conditional on the design, generate $B=B_N$ independent arrays
of innovations independently of the observed panel. Reuse each
array at every candidate angle, for all component scores and for
the location and variance localizer. Transform the innovations
at the candidate angle and repeat the regression fit. This couples
the reference distributions across angles and across methods,
while preserving independence across draws at a fixed angle.
Use the zero-variance convention
of Appendix~\hyperref[app:residual-zero]{\ref*{app:rank-lemma}} whenever a standardized score is
undefined because a required residual variance is zero. These
conventions apply throughout the panel-length comparisons below.

\medskip
\noindent{\bf Finite-sample coverage.} At the generating parameter the
location and variance score and the cubic statistic are each
exchangeable with their $B$ references. By Lemma~\ref{lem:mc-rank},
the localizer rejects with probability at most $\eta$ and each cubic
tail with probability at most $(B+1-k_+)/(B+1)\le(\alpha-\eta)/2$.
The union bound gives, as in Theorem~\ref{thm:rank}, coverage of at
least $1-\alpha$ for each region and for every outer enclosure of it,
conditional on the input paths and averaging over the data and the
reference draws. The bound holds throughout the maintained parameter
space, including the scale boundary $u=0$ and each frontier face.

\medskip
\noindent{\bf Continuous projection.} On each angular cell bound the localizer cutoff from above,
the lower cubic cutoff from below, and the upper cubic cutoff from
above. These bounds follow by taking order statistics of the
coordinatewise polynomial enclosures in
Appendix~\hyperref[app:rank-bounds]{\ref*{app:rank-lemma}}.
Retain an angular cell if its enlarged cubic band contains $S_H$.
Intersect the physical scale bounds with the log-scale interval
implied by the localizer cutoff, then subdivide it.
Over a log-scale subcell, the location component of the localizer
gives an upper bound on the radius in orthonormal coefficient
coordinates. The radius has a closed-form maximum in the subcell,
which bounds the two coefficients, their sum, and the two
benchmark increments. Intersect the resulting strips with
the shape simplex. Apply the directional gap support bounds in
Appendix~\ref{sec:refinement-proof} to all retained cells. This
produces a convex outer polygon covering the continuous image.

\subsection{Changing the number of observed periods}\label{sec:fixed-dates}

Let the model in \eqref{eq:dgp} have $T\ge2$ balanced periods, with $T$
fixed and independent errors drawn from the same law across periods.
Likelihoods based on transformations that remove unit effects are studied by
\citet{ChenSchmidtWang2014} and \citet{BelottiIlardi2018}. In the comparison across
observation lengths, the estimand remains the single
three-period benchmark pair $d(\beta,u,v)$ in \eqref{eq:gaps}.
With two observed periods, the third benchmark error is an
independent draw from the same maintained law.

Let $Q_T$ be an orthonormal contrast matrix with $T-1$ rows and
$Q_T\ind_T=0$. Its columns are $q_a$, so
\[
 q_a^\top q_b=\ind\{a=b\}-1/T,
\]
where $\ind\{a=b\}$ is the equality indicator.
The invariant regression has $T-1$ period coefficients and two
frontier coefficients. The contrast design is assumed to have full column rank and positive
residual degrees of freedom. Write
\[
 \kappa_3=c_3/c_2^{3/2}
\]
for the standardized third cumulant
of a half-normal and
\[
 \kappa_4=8(\pi-3)/(\pi^2 c_2^2)
\]
for
the standardized fourth cumulant. The variance of the invariant
error identifies
\[
 \omega^2=v^2+c_2u^2.
\]
For $T\ge3$ the third
cumulant tensor is $-c_3u^3\sum_a q_a^{\otimes3}$ and identifies
$u$. For $T=2$ the single contrast is a scaled difference of
two identically distributed errors. It is symmetric, and its
fourth cumulant is $c_2^2\kappa_4u^4/2$. Thus both $u$ and $v$
are identified at each length.

\subsubsection{Leading likelihood signal}

Set
\[
 s=\sqrt{c_2}u/\omega
\]
and let $m_T=4$ for $T=2$ and
$m_T=3$ for $T\ge3$. Define the leading scores at the Gaussian
boundary by
\[
 P_T(z)=
 \begin{cases}
   (\kappa_4/48)(z^4-6z^2+3), & T=2,\\
   -(\kappa_3/6)\sum_{a=1}^T(q_a^\top z)^3, & T\ge3,
 \end{cases}
\]
where $z$ is the standardized invariant error. The score for
$T\ge3$ depends on the within residual in the original period
coordinates, so an orthogonal change of contrast basis has no
effect. Its Gaussian information, with the two-period information
defined in the quartic coordinate, is
\begin{equation}\label{eq:info-by-date}
\begin{gathered}
 \mathcal I_2=\frac{\kappa_4^2}{96},\qquad \mathcal I_T=\frac{\kappa_3^2}{6}\frac{(T-1)(T-2)}{T},
 \quad T\ge3.
\end{gathered}
\end{equation}
At $T=3$, $P_T$ is proportional to the two-contrast cubic in \eqref{eq:harmonic-residual}.
The information ratios are
\begin{gather*}
 \mathcal I_4/\mathcal I_3=9/4,\qquad \mathcal I_6/\mathcal I_3=5.
\end{gather*}

\subsubsection{Feasible shape ranks and their image}

The location and log-variance localizer in
Appendix~\ref{sec:two-sided-regions} applies after adjustment of the
contrast regression to $T$. Let $r_i$ denote its residual contrast vector and let
\[
 \widehat q=\sum_i\|r_i\|^2/\{N(T-1)-(T+1)\}.
\]
For $T=2$ the shape statistic is the
studentized excess fourth moment $N^{-1}\sum_i r_i^4/\widehat q^2-3$.
For $T\ge3$ it is
\[
 -N^{-1}\sum_{i,a}(Q_T^\top r_i)_a^3/\widehat q^{3/2}.
\]
Write $Z_{T,N}^{\rm fit}$ for the resulting statistic multiplied
by $\sqrt N$ and divided by its Gaussian standard deviation,
$\sqrt{24}$ at $T=2$ and $\sqrt{6(T-1)(T-2)/T}$ otherwise.

The region $\mathcal D_{T,N}$ is the image under $d(\beta,u,v)$ of
all parameters jointly accepted by the pointwise equal-tailed ranks
of Section~\ref{sec:two-sided-regions}. With \(0<\eta<\alpha<1\) and enough reference draws to resolve
both tests, conditional coverage is at least \(1-\alpha\), averaging
over the observations and reference draws for a fixed design. The last two triangular regression coordinates retain the
same frontier block used in the continuous two-coefficient
projection. In the two-period reference bank the fourth-moment
numerator and $3\widehat q^2$ are combined as a single
homogeneous polynomial before the angular bounds are computed.
At larger $T$ the corresponding numerator is cubic.

Theorem~\ref{thm:unified-panel}, applied to a balanced panel, gives the
local orders $N^{-1/(2m_T)}$ for inefficiency and $N^{-1/m_T}$ for the
benchmark gaps, with information $\mathcal I_T$ per unit. For $T\ge3$
the local gap scale is proportional to $(N\mathcal I_T)^{-1/3}$. The
information constants therefore suggest width ratios
$(\mathcal I_T/\mathcal I_3)^{-1/3}$ relative to three periods at zero
inefficiency, namely $0.763$ for four periods and $0.585$ for six.
The two-period case differs more fundamentally because symmetry
changes the rate itself.

\subsection{Unbalanced observation patterns}\label{sec:mixed-dates}
\label{sec:unbalanced-and-retention}

Condition on each unit's input path and set of observed periods
\[
 \mathcal T_i\subseteq\{1,\ldots,\overline T\},
\]
with fixed
$\overline T$. The maintained conditional error law is the product
normal--half-normal law in \eqref{eq:dgp} at the observed periods,
independent across units with common $u,v$. Retain units with
\[
 T_i=|\mathcal T_i|\ge2.
\]
Let $N$ be their count. Apply an
orthonormal contrast separately on each $\mathcal T_i$, stack
the regressions, and fit the shared period effects and frontier.
The stacked design is assumed to have full rank after normalizing
one active period effect and to have residual degrees of freedom. The benchmark
gap pair in \eqref{eq:gaps} is held fixed.

\subsubsection{The transition between the two rates}

An observation pattern with both types of histories combines
leading likelihood terms of different orders. For background
on derivative orders and singular information in a single
parametric likelihood, see \citet{RotnitzkyEtAl2000}. Here the
design determines how the contributions of the two orders
accumulate. Use the information constants in \eqref{eq:info-by-date}
and set
$$
 n_2=\#\{i:T_i=2\},\quad
 n_+=\#\{i:T_i\ge3\},\quad
 C_N=\sum_{i:T_i\ge3}\mathcal I_{T_i},\quad
 K_N=n_2\mathcal I_2 .
$$
Let $r_N>0$ be the unique solution of
\begin{gather*}
 C_Nr_N^6+K_Nr_N^8=1,\qquad a_N=\sqrt{C_N}r_N^3,\qquad b_N=\sqrt{K_N}r_N^4.
\end{gather*}
Thus $a_N^2+b_N^2=1$.

The weak scale is
\[
 r_N\asymp\min(C_N^{-1/6},K_N^{-1/8}),
\]
with an infinite bound for an absent group. For a nonflat
frontier the corresponding gap scale is $r_N^2$.
When two-period units are present the ratio
\begin{equation}
 \rho_N=C_N/K_N^{3/4} \label{eq:mixed-transition}
\end{equation}
indexes the transition. If $\rho_N\to0$, the quartic term
determines the rate, and if $\rho_N\to\infty$, the cubic term
determines it. Both terms enter when $\rho_N$ has a finite
positive limit. Since $\overline T$ is fixed, this occurs
when $n_+$ is on the order of $n_2^{3/4}$.

\subsubsection{Combining the ranks}

For fitted contrast residuals $e_i$, let $\widehat q$ equal their
residual sum of squares divided by the residual degrees of freedom.
For each present group, define
\begin{gather*}
 \widehat Z_{3,N}=
  -\frac{\kappa_3}{6\sqrt{C_N}}
   \sum_{i:T_i\ge3}\sum_{t\in\mathcal T_i}
       \frac{(Q_i^\top e_i)_t^3}{\widehat q^{3/2}},\qquad \widehat Z_{4,N}=
  \frac{\kappa_4}{48\sqrt{K_N}}
   \sum_{i:T_i=2} H_4(e_i/\sqrt{\widehat q}) ,
\end{gather*}
where $Q_i$ is the within contrast for the observed periods and
$H_4(z)=z^4-6z^2+3$. The components use the same fitted scale.
For an absent group, set its score and weight to zero without
dividing by its information.
The combined statistic is
\[
 S_N=a_N\widehat Z_{3,N}+b_N\widehat Z_{4,N}.
\]
The weights depend on observation patterns only and follow the
likelihood-ratio direction at $s=r_N$. Other amplitudes have
different likelihood-ratio directions.

The procedure combines the equal-tailed shape ranks and the
location and log-variance localizer of Section~\ref{sec:two-sided-regions}.
Each simulation preserves the observation patterns. Reuse its
innovation array across all candidate angles, both component
scores and the localizer as in Appendix~\ref{sec:two-sided-regions}. At the generating parameter,
the fitted scores and localizer are exchangeable with their simulated
counterparts conditional on the design. The projection of the jointly
accepted parameter set onto the benchmark gaps therefore has
finite-sample coverage of at least $1-\alpha$ over the data and
reference draws. The component-only benchmarks use the same
location, variance, and calibration split.

Theorem~\ref{thm:unified-panel} gives the local likelihood expansion
and the diameter bound for these observation patterns.
Theorem~\ref{thm:attain} shows that the exact region has diameter
$O_p(r_N^2)$ under the stated design and simulation conditions.

For continuous projection the unstandardized cubic numerator
is a degree-three polynomial in sine and cosine. The quartic
version uses the single degree-four numerator
\[
 \sum_{T_i=2}e_i^4-6\widehat q\sum_{T_i=2}e_i^2 +3n_2\widehat q^2.
\]
Expressing this before taking interval
bounds keeps the cancellation between its terms. The simulated
variance is quadratic. Since both weights are nonnegative, weighting the two
upper bounds gives a valid upper bound for the combined statistic. The same
argument applies to the lower bounds.
The existing log-scale and frontier enclosure then gives the
outer polygon for the accepted benchmark pair.

\medskip
\noindent{\bf A finite-sample check at the crossover.} Table~\ref{tab:student-crossover} isolates the two-sided shape ranks
in Theorem~\ref{thm:attain}. We vary $s$ continuously over $[0,0.99]$
and report the diameter in $s^2/r_N^2$, the scalar multiplying
the leading gap vector. We do not apply the nuisance test or
calculate a gap polygon in this exercise. Thus the calculation
checks the shape stage separately from the full region.

Use $n_+$ equal to the nearest integer to $N^{3/4}/4$ and give
those units a third period. The other units have two periods. Generate
independent uniform inputs on $[0,1]$ once per design, and refit the
two common period contrasts and the two log regressors with slopes
$0.35$ and $3$ in every draw. The residuals remove the generating
regression coefficients. Generate normal noise and independent
half-normal shortfalls at unit composed variance. The cubic weights
$a_N^2$ are 0.569 and 0.568. Let $\eta_N=0.04N^{-1/4}$,
$B_N=16\sqrt N-1$ and $\alpha=0.05$. Each tail rejects at an inclusive
rank no greater than $\lfloor(\alpha-\eta_N)(B_N+1)/2\rfloor$.
Each row uses 12 independent banks with 128 test panels per bank.
Within each bank the two truths share shocks.

\begin{table}[!htbp]\centering\onehalfspacing
\caption{Continuous shape inversion near the mixed-calendar crossover.}
\label{tab:student-crossover}
\begin{tabular*}{0.8\linewidth}{@{\extracolsep{\fill}}rrrrrrrr@{}}
\toprule
$N$&$n_+$&$c_0$&$B_N$&Inclusion&Empty&Width&SE\\
\midrule
1024 & 45 & 0 & 511 & $95.77$ & $1.56$ & $1.531$ & $0.017$\\
1024 & 45 & 1 & 511 & $96.74$ & $0.26$ & $1.769$ & $0.009$\\
4096 & 128 & 0 & 1023 & $95.44$ & $2.08$ & $1.478$ & $0.010$\\
4096 & 128 & 1 & 1023 & $95.44$ & $0.13$ & $1.812$ & $0.008$\\
 
\bottomrule
\end{tabular*}
\par\smallskip\parbox{0.8\linewidth}{\footnotesize Note: Inclusion of $s=c_0r_N$ and
emptiness are percentages. Width is mean diameter in $s^2/r_N^2$
with empty sets assigned zero. SE is its standard error across banks.}
\end{table}

For computation put $t=s/\sqrt{1-s^2}$. The fitted residual path
is proportional to $A+tB$ with the same two fitted arrays at
all candidates. The common factor cancels on standardization.
With $q(t)$ the quadratic residual variance of $A+tB$, the score
is a cubic divided by $q(t)^{3/2}$ plus a quartic divided by $q(t)^2$.
For a polynomial $P$ on a cell with midpoint $x$ and half-width $h$,
bound its change by $\sum_{j\ge1}|P^{(j)}(x)|h^j/j!$. The sum
terminates. Bound each ratio using the sign of the numerator and
the positive variance bounds. Taking order statistics of the
resulting lower and upper bounds encloses both critical values.
Directly accepted midpoints and endpoints give inner bounds on
the diameter. Bisect cells that can extend the extreme accepted
points, keeping every unresolved cell until emptiness is decided
or the diameter bounds differ by less than 0.0005. This tolerance
is numerical. No cell remained undecided about emptiness.

At zero, empty sets occur in 1.56\% and 2.08\% of panels.
At $c_0=1$ they occur in 0.26\% and 0.13\%. The corresponding
Gaussian limits for the shape stage are 2.50\% and 0.154\%.

\medskip
\noindent{\bf Emptiness of the shape inversion.} Fix $M<\infty$ and write $D(c)=a^2c^3+b^2c^4$. For one simulation
path the common draws in Appendix~\ref{app:proof:attain} give
\[
 \sup_{0\le c\le M}|S_N^*(cr_N)-S_N^*(0)-D(c)|=o_p(1).
\]
Each centered polynomial coefficient after weighting is $O_p(1)$
by Step~2. Its monomial changes by at most $O_M(r_N)$ on this
range. The fit and scale corrections are uniformly negligible by
Steps~3 and~4. The drift $D_N^*$ converges uniformly on compact
sets. For every tolerance, the expected fraction of paths violating
this approximation tends to zero. Markov's inequality gives the
same conclusion in probability for the bank.

The empirical cdf of the scores at zero converges uniformly to
the normal cdf by independence of the bank, $B_N\to\infty$ and
continuity of the limiting cdf. Shifting the cdf by the tolerance
and adding or subtracting the exceptional fraction brackets the
empirical cdf of the scores after removing $D(c)$, uniformly on
the stated range. Strict increase of the normal cdf and
$\eta_N\to0$ imply uniform convergence of the two critical values
to $D(c)\pm z$ with $z=\Phi^{-1}(1-\alpha/2)$.

The drift increases continuously from zero to infinity. For
observed scores strictly between $-z$ and $z$, zero lies in the
acceptance set with arbitrarily high probability away from the
endpoints. Above $z$, choosing $c=D^{-1}(S_N)$ centers the limiting
acceptance interval at the observed score. The argument applies
on bounded score ranges separated from the endpoints, which
suffice by tightness and continuity of the limit. Below $-z$ by a
fixed margin, no bounded $c$ can survive on the event of uniform
approximation. Step~5 uses only the shape ranks and excludes remote
survivors with arbitrarily high probability as $M$ grows. Letting
the margin vanish gives
\[
 \Pr\{\text{empty shape set}\}\longrightarrow\Phi\{-z-D(c_0)\}.
\]
At unit amplitude $D(1)=1$. The calculation concerns the exact
shape inversion. It does not give the empty-set probability for
the joint projection with nuisance restrictions.

\subsection{Full inversion at the crossover}\label{app:complete-cross}
Table~\ref{tab:full-cross} uses the same two designs, shock arrays
and panel order as Table~\ref{tab:student-crossover}, adding a third
design with $N=16{,}384$. The counts $n_+$ are 45, 128 and 362.
In each case we retain the first $n_+$ third observations.
The two longer-window contrasts use the first difference and the
scaled difference between the average of the first two observations
and the third. We use their orthonormal versions. The period effects
are unrestricted. The frontier slopes are $(0.35,3)$, the coefficient
vector is $(0.40,0.35)^\top$ and the input triple is $(0.2,0.5,0.8)$.
For the search we impose
\[
 \beta\in\mathcal B,\qquad 0\le u\le 0.8,\qquad
 0.2\le v\le 0.85,\qquad 0.30\le\omega\le 0.60 .
\]
These fixed bounds include the true $\omega=0.45$ and both paths
$s=c_0r_N$ for $c_0=0,1$. They avoid extrapolation of the numerical
gap map. They also restrict the angle relative to the shape-only
experiment. A raw difference between the two empty-set frequencies
need not isolate the nuisance test.

\medskip
\noindent{\bf Step 1 (construct the common paths).} For each design we draw the inputs once, independently and uniformly
on $[0,1]$, with seed $948735+N$. We use the seed sequence
$(70100342,N,j)$ for bank $j=0,\ldots,11$. Each bank contains
$B_N$ references and 128 independent test arrays. The two truths
use the same test arrays. In the QR factorization, order the two
period columns before the two frontier columns. If $A$ contains the
orthonormal columns, the reference innovations before fitting can
be written as
\[
 Z(t)=(G+tH)/\sqrt{1+t^2},\qquad
 t=s/\sqrt{1-s^2},\qquad H_i=-Q_i|Z_i^{\,0}|/\sqrt{c_2}.
\]
Here $G$ contains independent Gaussian contrasts, and the entries
of $Z_i^{\,0}$ are independent standard normals independent of $G$.
Apply $I-AA^\top$ separately to $G,H$. Denote the resulting vectors
by $e_G,e_H$ and the last two entries of $A^\top G,A^\top H$ by
$g,h$. For $\nu=N+n_+-4$ the simulated residual variance and
localization score at unit scale are
\[
 Q(t)=\frac{\|e_G+te_H\|^2}{\nu(1+t^2)},\qquad
 L^*(t)=\frac{\|g+th\|^2}{1+t^2}+N\log^2 Q(t).
\]
Standardizing $e_G+te_H$ gives the shape path already described.
The same formulas evaluated on the test arrays at the generating
angle give $\widehat q=\omega_0^2 Q(t_0)$ and
$\widehat\beta=\beta_0+\omega_0 R_\beta^{-1}(g+t_0h)/\sqrt{1+t_0^2}$.
These operations reproduce a new least squares fit at every candidate.

\medskip
\noindent{\bf Step 2 (enclose the three ranks on a continuum).} Write $k=\lfloor(\alpha-\eta_N)(B_N+1)/2\rfloor$ and
$l=\lfloor\eta_N(B_N+1)\rfloor$. The shape test requires the
observation to lie between the $k$th smallest and $k$th largest
reference scores, inclusively. Write $L_*(t)$ for the $l$th
largest localization score. All three ranks are resolved in every
design. Use the preceding polynomial bounds for the shape cutoffs.
For either quadratic ratio $f(t)=P(t)/(1+t^2)$, subtract its value
at the cell center $x$. On $[x-d,x+d]\subset[0,4\sqrt{c_2}]$,
\[
 |f(t)-f(x)|\le
 \frac{d|P'(x)-2xf(x)|+d^2|P''(x)/2-f(x)|}{1+(x-d)^2}.
\]
This follows by expanding $P(t)-f(x)(1+t^2)$ exactly. Use the
larger squared log at the two positive variance bounds.
Taking the $l$th largest resulting upper bound gives
$\overline L\ge L_*(t)$ throughout the cell. Drop a cell only
if its shape bounds exclude the observation or no feasible scale
and coefficient can survive.

\medskip
\noindent{\bf Step 3 (project the location and scale inequality).} At fixed $t,\omega$ define
\[
 R^2(w,L)=w^2\{L-N\log^2(\widehat q/w^2)\}.
\]
A candidate must satisfy
$\|R_\beta(\beta-\widehat\beta)\|^2\le R^2(\omega,L_*(t))$.
For an outer bound substitute $\overline L$. With
$\ell=\max(0,x-d)$, intersect $[0.30,0.60]$ with the restrictions
\[
 0.2\sqrt{1+\ell^2}\le w\le 0.8\sqrt{c_2}\sqrt{1+\ell^2}/\ell,\qquad
 |\log(\widehat q/w^2)|\le\sqrt{\overline L/N}.
\]
The ceiling is infinite at $\ell=0$. Both restrictions use the
left endpoint because the floor increases and the ceiling decreases
in $t$. These inequalities use
$v=w/\sqrt{1+t^2}$ and $u=wt/(\sqrt{c_2}\sqrt{1+t^2})$.
The upper bound on $v$ is automatic. The derivative of $R^2$ with
respect to $\log w$ equals $2w^2\{L+N(2z-z^2)\}$ with
$z=\log(\widehat q/w^2)$. The maximum on the feasible interval
therefore uses $z=1-\sqrt{1+L/N}$, clipped to the interval.
The other root lies outside $|z|\le\sqrt{L/N}$.

For each row $j^\top$ of the increment matrix $J$, the unconstrained
ellipsoid extrema occur at
\[
 \widehat\beta\ \pm\
 R\,\frac{(R_\beta^\top R_\beta)^{-1}j}{\|R_\beta^{-\top}j\|}.
\]
Keep feasible tangencies. On each edge of the simplex the quadratic
inequality leaves a closed interval, possibly empty. Include both
ends, which also accounts for feasible vertices. A linear functional
on the intersection has an extremum at a tangency or on an edge.
Thus these operations give the two increment ranges for an outer
ellipsoid. Repeating the calculation with the actual cutoff at an
accepted angle and scale supplies feasible points for each extremum.

\medskip
\noindent{\bf Step 4 (map the surviving cells into gaps).} For fixed scales, Proposition~\ref{prop:gap} gives the order of each
gap in its own increment. We evaluate the formula in
Appendix~\ref{sec:projectionproof} by composite Gauss--Legendre
quadrature with 12 nodes on each of 20 intervals spanning $[-8,8]$.
For speed, the numerical maps in $(t,\omega,h)$ use piecewise
tensor polynomials of degree seven in each variable on
$24\times3\times4$ equal boxes in
$[0,2.42]\times[0.30,0.60]\times[0,0.46]$. Here $h$ is the nonnegative
increment, with the appropriate sign in each conditional mean.
The interpolation points are Chebyshev extrema including the ends.
Neighboring polynomials agree on their common face in exact arithmetic.

For a coordinate of box length $D$, a derivative bound on the
interpolant is $(2/D)\sum_{\boldsymbol j}|a_{\boldsymbol j}|j_i^2$
for Chebyshev coefficients $a_{\boldsymbol j}$, since
$\sup_{[-1,1]}|T_j'|\le j^2$ for the Chebyshev polynomial $T_j$.
Take the largest bound across all intersected slabs. Evaluate at
the scale and angle midpoint for each extreme increment, add the
two derivative bounds times the corresponding half-lengths and
allow $10^{-8}$ in levels for numerical error. Use the opposite
signs for lower bounds. Start with 32 angle intervals and bisect
the angle or scale interval according to the error contributions.
Visit any cell that can change an endpoint beyond tolerance or
affect joint membership. Accepting a midpoint never licenses
discarding the rest of its cell.

\medskip
\noindent{\bf Step 5 (check joint containment).} Direct acceptance of the generating parameter suffices. Otherwise
the origin requires $t=0$ or a feasible flat frontier. For a positive
pair, invert each strictly increasing gap as a function of its
increment by bisection. For an outer check at a cell midpoint,
widen each target by the numerical and scale variation bounds
from Step~4. Intersect the resulting increment ranges with those
from Step~3. Mapping the rectangle back by $J^{-1}$ and bounding
the linear forms in the simplex and localization inequalities can
rule out the whole cell. A positive finding requires a single
admissible parameter producing both coordinates. We check the
unwidened inverse at candidate points using 40 bisection steps
and recompute all three ranks. The code records separate lower
and upper membership indicators for an unresolved cell. They
agreed in every panel.

\medskip
\noindent{\bf Step 6. Measure the remaining numerical uncertainty.} For the maximum norm the diameter of any nonempty set equals
the larger of its two coordinate ranges. This identity also holds
for disconnected sets. The inner calculation uses attained points.
The outer calculation uses the widest remaining coordinate ranges.
The fine per-endpoint tolerance is
$0.0006r_N^2(1024/N)^{1/4}$. We also ran the identical panels with
four times that tolerance. The stopping rule shrinks relative to
$r_N^2$. A fixed interpolation allowance or machine precision
would eventually require further refinement.

\begin{table}[!htbp]\centering\normalsize\onehalfspacing
\caption{Numerical brackets for mean endpoints in nonempty regions, in percentage points.}
\label{tab:cross-extrema}
\setlength{\tabcolsep}{2pt}
\begin{tabular*}{0.9\linewidth}{@{\extracolsep{\fill}}rrrrrr@{}}
\toprule
$N$ & $c_0$ & $\inf d_1$ & $\sup d_1$ & $\inf d_2$ & $\sup d_2$\\
\midrule
1,024 & 0 & [0.0250, 0.0253] & [6.1227, 6.1319] & [0.0187, 0.0194] & [5.8634, 5.8920]\\
 &  & (0.0045) & (0.0392) & (0.0034) & (0.0473)\\
1,024 & 1 & [0.1829, 0.1844] & [6.6746, 6.6833] & [0.1400, 0.1437] & [6.5397, 6.5682]\\
 &  & (0.0202) & (0.0379) & (0.0154) & (0.0468)\\
4,096 & 0 & [0.0324, 0.0326] & [4.2630, 4.2677] & [0.0248, 0.0252] & [3.7720, 3.7863]\\
 &  & (0.0056) & (0.0317) & (0.0043) & (0.0323)\\
4,096 & 1 & [0.2094, 0.2103] & [5.0991, 5.1036] & [0.1604, 0.1625] & [4.6604, 4.6748]\\
 &  & (0.0154) & (0.0210) & (0.0120) & (0.0244)\\
16,384 & 0 & [0.0247, 0.0248] & [2.9708, 2.9733] & [0.0187, 0.0188] & [2.5253, 2.5325]\\
 &  & (0.0021) & (0.0245) & (0.0016) & (0.0222)\\
16,384 & 1 & [0.1630, 0.1634] & [3.5994, 3.6018] & [0.1243, 0.1253] & [3.1082, 3.1153]\\
 &  & (0.0140) & (0.0243) & (0.0107) & (0.0233)\\
 
\bottomrule
\end{tabular*}
\par\smallskip\parbox{0.9\linewidth}{\footnotesize Note: Each bracket compares the mean
attained endpoint with the mean outer bound. Parentheses give
bank standard errors for the outer quantities. For conditional means
we use the bank-level influence of the ratio of the pooled sum to
the nonempty count.}
\end{table}

\begin{table}[!htbp]\centering\normalsize\onehalfspacing
\caption{Rank resolution and refinement in the full crossover experiment.}
\label{tab:cross-refine}
\begin{tabular*}{0.85\linewidth}{@{\extracolsep{\fill}}rrrrrrrrr@{}}
\toprule
$N$&$c_0$&$B_N$&$l$&$k$&$r_N$&Coarse&Fine&Max. error\\
\midrule
1,024 & 0 & 511 & 3 & 10 & 0.6973 & 0.1246 & 0.1238 & 0.0292\\
1,024 & 1 & 511 & 3 & 10 & 0.6973 & 0.1353 & 0.1342 & 0.0292\\
4,096 & 0 & 1023 & 5 & 23 & 0.5856 & 0.1214 & 0.1210 & 0.0145\\
4,096 & 1 & 1023 & 5 & 23 & 0.5856 & 0.1437 & 0.1432 & 0.0145\\
16,384 & 0 & 2047 & 7 & 47 & 0.4921 & 0.1198 & 0.1195 & 0.0073\\
16,384 & 1 & 2047 & 7 & 47 & 0.4921 & 0.1422 & 0.1419 & 0.0073\\
 
\bottomrule
\end{tabular*}
\par\smallskip\parbox{0.85\linewidth}{\footnotesize Note: Coarse and fine are mean outer
diameters divided by $r_N^2$, assigning zero to empty regions.
The last column gives the largest distance between a fine outer
endpoint and the corresponding attained value in percentage points.}
\end{table}

Table~\ref{tab:cross-extrema} reports both ends of each coordinate.
Table~\ref{tab:cross-refine} shows that the largest remaining
endpoint discrepancy falls from 0.0292 to 0.0073 percentage points.
Across 9,216 panel evaluations we found 92 empty regions.
We rechecked all 36,496 endpoint parameters and 136 additional joint
witnesses against the reference ranks. With 18 quadrature nodes
per subinterval the largest gap discrepancy was below
$2.4\times10^{-12}$ in levels. On 16,000 independent interpolation
checks per gap it was below $6\times10^{-11}$. These comparisons
support the stated numerical accuracy. They supply no uniform
interpolation or floating-point error guarantee. The finite-sample
coverage theorem concerns the exact set.

\medskip
\noindent{\bf Accuracy of the local gap expansion.} At $s=r_N$, substitute $u=0.45r_N/\sqrt{c_2}$ and
$v=0.45\sqrt{1-r_N^2}$ in the conditional efficiency integral.
Independent adaptive quadrature gives first gaps of 3.458, 2.616
and 1.981 percentage points in increasing order of $N$, compared
with 6.277, 4.427 and 3.127 from $2h_-r_N^2/3$. For the second
gap the corresponding ratios are 0.631, 0.662 and 0.699. The
numerical inversion uses the nonlinear map throughout.

\FloatBarrier
\section{Additional simulation evidence}\label{app:simulation-detail}

A wide confidence region can arise from limited information in the
panel or from the numerical bounds used to compute the projection.
The first two experiments separate these sources of width by changing
the projection while keeping the observations, scores, and reference
draws fixed. The remaining experiments change the statistic or the
observation pattern. Each paired comparison holds the data or the underlying innovations fixed.

\subsection{Paired continuous-input simulation}\label{sec:simulation}

For each sample size, $N=240$ or $960$, the simulation draws one
three-period input design and holds it fixed across replications. Each input combines
$0.86$ times a period-specific $\mathrm{Beta}(0.9,0.9)$ draw, $0.12$ times a
unit-specific uniform draw, and a common period trend from zero to
$0.02$. The unit effect is $0.8$ times the centered uniform draw
and is associated with the inputs. The period effects are $(0.22,-0.12,0)$.
The frontier slopes are $(0.35,3)$ and the benchmark inputs are
$(0.2,0.5,0.8)$. The search uses $0\leq u\leq0.8$ and $0.2\leq v\leq0.85$.

The strictly concave, affine, and flat cases use
$\beta=(0.22,0.62)$, $(0,1)$, and $(0,0)$, respectively. Each
has $(u,v)=(0.55,0.28)$. The last two cases use the strictly
concave frontier and $v=0.33$. They have $u=2vN^{-1/6}$ and $u=0$,
respectively. The weak positive design has generating gap pairs
$(0.0251,0.0210)$ at $N=240$ and $(0.0183,0.0149)$ at $N=960$.

The four-coordinate frontier score omits the two period contrasts
from the six-coordinate score. Both use the same outcomes and
simulated reference errors.
For each of the ten design cells, the experiment scores 800
replications at the generating parameter. It computes both outer
projections in the first 160 replications and doubles the angular
and log-scale resolutions on the first 24. Each sample size has 1,600 independent training
and 3,999 reference draws. The rank order is 3,800. The primary
projection uses 512 angular intervals in 64 training bins and
four log-scale subintervals. The refined calculation uses the
same training weights and reference draws.

\begin{table}[!htbp]
\onehalfspacing
\centering
\setlength{\tabcolsep}{3pt}
\caption{Paired results from the three-period panel. Point acceptance
refers to the test at the generating parameter. Polygon coverage uses
the primary grid. Ratios are mean enclosing-polygon area for the
frontier score divided by mean area for the full score. The two means
in each ratio use the same draws.}
\label{tab:study}
\setlength{\tabcolsep}{4.5pt}
\begin{tabular}{@{}rlrrrrrr@{}}
\toprule
 & & \multicolumn{2}{c}{Acceptance (\%)} &
     \multicolumn{2}{c}{Coverage (\%)} &
     \multicolumn{2}{c}{Area ratio}\\
\cmidrule(lr){3-4}\cmidrule(lr){5-6}\cmidrule(lr){7-8}
$N$ & Design & Frontier & Full & Frontier & Full & Primary & Refined\\
\midrule
240 & Concave       & 95.38 & 95.12 & 100.00 & 100.00 & 0.846 & 0.800\\
    & Affine        & 94.62 & 95.12 &  99.38 & 100.00 & 0.859 & 0.804\\
    & Flat          & 94.50 & 94.12 &  99.38 & 100.00 & 0.724 & 0.733\\
    & Weak positive & 94.00 & 95.38 &  99.38 &  99.38 & 0.828 & 0.766\\
    & Zero          & 96.12 & 95.75 & 100.00 & 100.00 & 0.827 & 0.789\\
\addlinespace
960 & Concave       & 95.38 & 95.25 & 100.00 & 100.00 & 0.791 & 0.826\\
    & Affine        & 96.25 & 95.38 & 100.00 & 100.00 & 0.820 & 0.846\\
    & Flat          & 96.00 & 96.38 & 100.00 & 100.00 & 0.739 & 0.738\\
    & Weak positive & 95.75 & 96.62 & 100.00 & 100.00 & 0.760 & 0.780\\
    & Zero          & 94.25 & 95.50 & 100.00 & 100.00 & 0.747 & 0.767\\
\bottomrule
\end{tabular}
\end{table}

Table~\ref{tab:study} shows that the frontier score reduces mean
polygon area by $14.1\%$ to $27.6\%$ on the primary grid and by
$15.4\%$ to $26.7\%$ on the refined grid. The direction of the
comparison agrees in all ten design cells. In the projection sample, the frontier and full scores accept the
generating parameter in 1,528 and 1,532 panels, respectively. Every
such panel has a polygon containing the true gap pair. All failures
of coverage arise from empty polygons, three for the frontier score
and one for the full score. These frequencies condition on the realized input design and the shared simulation draws.

\begin{figure}[!htbp]
\onehalfspacing
\caption{Outer polygons for the first draws at $N=960$ in the two
specified concave-frontier designs. The crosses mark the generating
gap pairs. ChatGPT assisted with the panel layout.}
\centering
\includegraphics[height=.55\textheight,width=\linewidth,keepaspectratio]{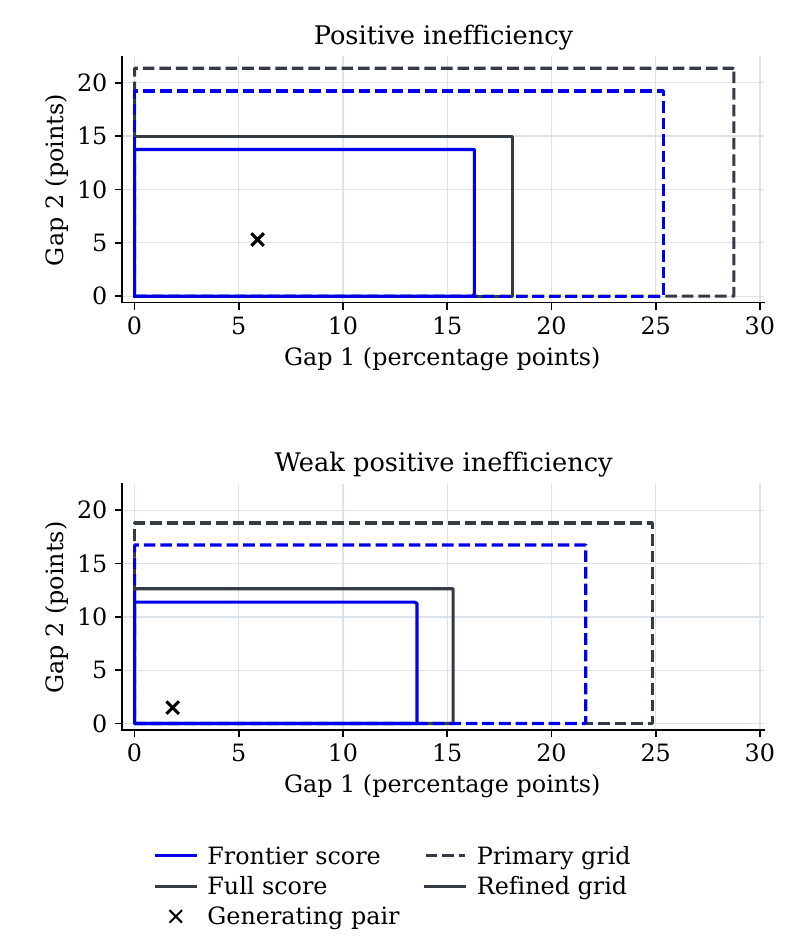}
\label{fig:polygons}
\end{figure}

In the 240 checked datasets, refining both grids reduces mean polygon
area by $50.5\%$ to $71.3\%$ across methods and design cells. The grids
agree on coverage in every paired check. Figure~\ref{fig:polygons}
illustrates the sensitivity in the first replicate from each of two
designs. The observed coverage near one and the size of the grid effect
show that the current polygons are conservative numerical enclosures.
The area ratios describe the computed polygons at the stated resolutions.
Extension beyond the particular finite-dimensional frontier family
requires accounting for shape-constrained approximation error.

\subsection{Paired comparison and inner check}

The next comparison holds the acceptance rule fixed and changes
only the bounds used to project the accepted set. It uses the
first 48 panels in each of the ten designs of
Appendix~\ref{sec:simulation} and doubles both grid resolutions
for the first 12 panels per design. The original areas and coverage
decisions agree with the archived values for every panel.

\begin{table}[!htbp]
\onehalfspacing
\centering
\setlength{\tabcolsep}{5pt}
\caption{Mean polygon area relative to the original polygon and coverage
counts. Each area ratio uses a matched set of panels and the same grid.
The centered (Cent.) and directional (Dir.) polygons have the same coverage
decisions in this experiment.}
\label{tab:refinement}
\setlength{\tabcolsep}{4.4pt}
\begin{tabular}{@{}rlrrrrrr@{}}
\toprule
&&\multicolumn{2}{c}{Primary area ratio}&
  \multicolumn{2}{c}{Refined area ratio}&
  \multicolumn{2}{c}{Coverage counts}\\
\cmidrule(lr){3-4}\cmidrule(lr){5-6}\cmidrule(lr){7-8}
$N$ & Design & Cent. & Dir. & Cent. & Dir. & Primary & Refined\\
\midrule
240 & Concave       & 0.0448 & 0.0448 & 0.0845 & 0.0845 & 48/48 & 12/12\\
    & Affine        & 0.0352 & 0.0352 & 0.0475 & 0.0475 & 47/48 & 11/12\\
    & Flat          & 0.0146 & 0.0146 & 0.0382 & 0.0382 & 48/48 & 12/12\\
    & Weak positive & 0.0379 & 0.0379 & 0.0711 & 0.0711 & 47/48 & 12/12\\
    & Zero          & 0.0352 & 0.0352 & 0.0597 & 0.0597 & 48/48 & 12/12\\
\addlinespace
960 & Concave       & 0.0539 & 0.0539 & 0.1037 & 0.1036 & 48/48 & 12/12\\
    & Affine        & 0.0402 & 0.0402 & 0.0665 & 0.0657 & 48/48 & 12/12\\
    & Flat          & 0.0138 & 0.0138 & 0.0435 & 0.0433 & 48/48 & 12/12\\
    & Weak positive & 0.0447 & 0.0447 & 0.0873 & 0.0873 & 47/48 & 12/12\\
    & Zero          & 0.0406 & 0.0406 & 0.0828 & 0.0828 & 48/48 & 12/12\\
\bottomrule
\end{tabular}
\end{table}

In Table~\ref{tab:refinement}, the centered step accounts for almost the
entire area reduction. The directional polygon reduces mean area relative
to the original by 94.6\% to 98.6\% on the primary grid and by 89.6\%
to 96.2\% on the refined grid. Additional shrinkage from the directional
inequalities is at most 1.2\% of the centered mean area. Across the 480
primary comparisons the original polygon covers in 479 and the two new
polygons in 477. Each polygon includes the generating gap pair whenever
the generating parameter is accepted, which occurs in 459 panels.
The two additional exclusions are in the weak positive designs.
The two grids agree on every coverage decision for each method.
In those panels, doubling both resolutions reduces the directional mean
area by 13.1\% to 33.3\% across designs. The corresponding reductions for
the original polygon are 52.5\% to 71.0\%.

An inner polygon helps distinguish genuine coverage of the
projected convex hull from coverage due to numerical enlargement. The
calculation evaluates the pointwise rank cutoff at 1,024 fine angle midpoints
and at $\psi=0$.
The scale profile gives an acceptable interval for $w$. The five trial values
lie at fractions $0.06$, $0.25$, $0.50$, $0.75$, and $0.94$ of the distance
between the interval endpoints.
At each angle and scale, the conditional frontier ellipsoid
provides candidate coefficients in 16 support directions and along
the edges of the simplex. The calculation retains candidates that satisfy the shape
restrictions and score inequality with numerical slack. The
convex hull of accepted gap pairs is an inner bound. The numerical check erodes the
hull of the computed gaps by a disk with radius equal to the largest
Euclidean quadrature error bound. It includes the origin if an
accepted candidate attains it. For a certified inner polygon,
Step~5 of the proof of Proposition~\ref{prop:tight-projection}
also requires verified feasibility, verified acceptance and a
radius covering all arithmetic errors. Unresolved cells cannot
supply points for this purpose.

For 119 of the 120 panels, the true pair lies inside the inner
polygon. In the remaining panel the outer polygon is empty. These
two cases exhaust the sample, so the inner and outer calculations
agree on every reported coverage decision. This is a numerical
check. Its interpretation as coverage of the exact projected
convex hull is conditional on the error and acceptance bounds
above. The mean inner area is 8.6\% to 39.0\% of the mean refined
outer area across designs, so the exact area remains only partially
resolved. The coverage comparison shows that substantial conservatism
can persist after removing the outer numerical enlargement. The
paired outcomes use shared simulation banks and describe these designs.

\subsection{Paired comparison on nested panels}\label{sec:fixed-date-results}

To isolate the effect of panel length, the simulation generates six periods for
each unit and retains the first $T$ for $T\in\{2,3,4,6\}$. The concave
frontier, composed standard deviation $\omega_0=0.45$, and benchmark gaps
remain fixed across lengths. The experiments compare $s=0$ with a common
positive $s=1.5N^{-1/6}$ at each $N$. The positive inefficiency
scales are $0.357$ and $0.283$ at $N=960$ and $3840$.
Their generating gap pairs are approximately $(0.0281,0.0229)$
and $(0.0194,0.0154)$.

At each $N$, the 1,999 reference panels share their innovations
across lengths and are independent of the 800 simulated data panels
in each regime. Both regimes use the same underlying innovations.
The projection uses the first 120 panels per regime and length.
The base grid has 160 angular cells with four log-scale subdivisions,
and the refinement doubles both counts for the first 16 panels.
The experiment sets $\alpha=0.05$ and $\eta=0.01$. Each comparison is paired
with the three-period projection of the same panel.

\begin{table}[!htbp]
\onehalfspacing
\centering
\caption{Joint coverage counts out of 120 and mean width relative to
three periods. Width is the range of $d_1+d_2$ in the outer polygon,
with zero assigned to an empty polygon.}
\label{tab:fixed-date-results}
\begin{tabular}{r r r r r r}
\toprule
 & & \multicolumn{2}{c}{Zero inefficiency} & \multicolumn{2}{c}{Positive inefficiency}\\
\cmidrule(lr){3-4}\cmidrule(lr){5-6}
$N$ & Periods & Coverage & Width ratio & Coverage & Width ratio\\
\midrule
960  & 2 & 119 & 2.167 & 117 & 1.744\\
     & 3 & 117 & 1.000 & 120 & 1.000\\
     & 4 & 115 & 0.767 & 119 & 0.829\\
     & 6 & 113 & 0.617 & 120 & 0.666\\
\addlinespace
3840 & 2 & 114 & 2.357 & 114 & 2.017\\
     & 3 & 114 & 1.000 & 119 & 1.000\\
     & 4 & 111 & 0.763 & 119 & 0.817\\
     & 6 & 112 & 0.618 & 120 & 0.666\\
\bottomrule
\end{tabular}
\end{table}

In period order $(2,3,4,6)$ the numbers of empty base polygons
out of 120 at zero are $(0,1,3,4)$ for $N=960$ and $(2,3,5,4)$
for $N=3840$. At the positive scale the counts are $(0,0,0,0)$
and $(3,0,0,0)$. Each ratio uses unconditional mean widths.

Table~\ref{tab:fixed-date-results} shows mean sum widths about
23--24\% smaller with four periods and 38\% smaller with six at zero
inefficiency. The corresponding positive-scale reductions are
17--18\% and 33\%. The four-period ratios at zero are close to
the local prediction of 0.763. The six-period ratios of 0.617
and 0.618 exceed the local prediction of 0.585. The two-period
width exceeds twice the three-period width in both boundary
experiments. Its Gaussian approximation uses a different local
rate. The mean paired change in the standardized two-period
shape score between the two regimes is 0.154 and 0.146,
compared with predicted drifts 0.143 and 0.114. The rank bank
uses the fitted residuals to account for their finite-sample
distribution.

\begin{figure}[!htbp]
\onehalfspacing
\caption{Mean widths relative to three periods, with paired 95\%
    Monte Carlo intervals conditional on the reference bank and design.
    The dashed curve gives the width scale at zero inefficiency
    suggested by the information constants in Appendix~\ref{sec:fixed-dates} for $T\ge3$. ChatGPT assisted with panel layout.}
  \label{fig:fixed-date-widths}
\centering
\includegraphics[height=.6\textheight,width=\linewidth,keepaspectratio]{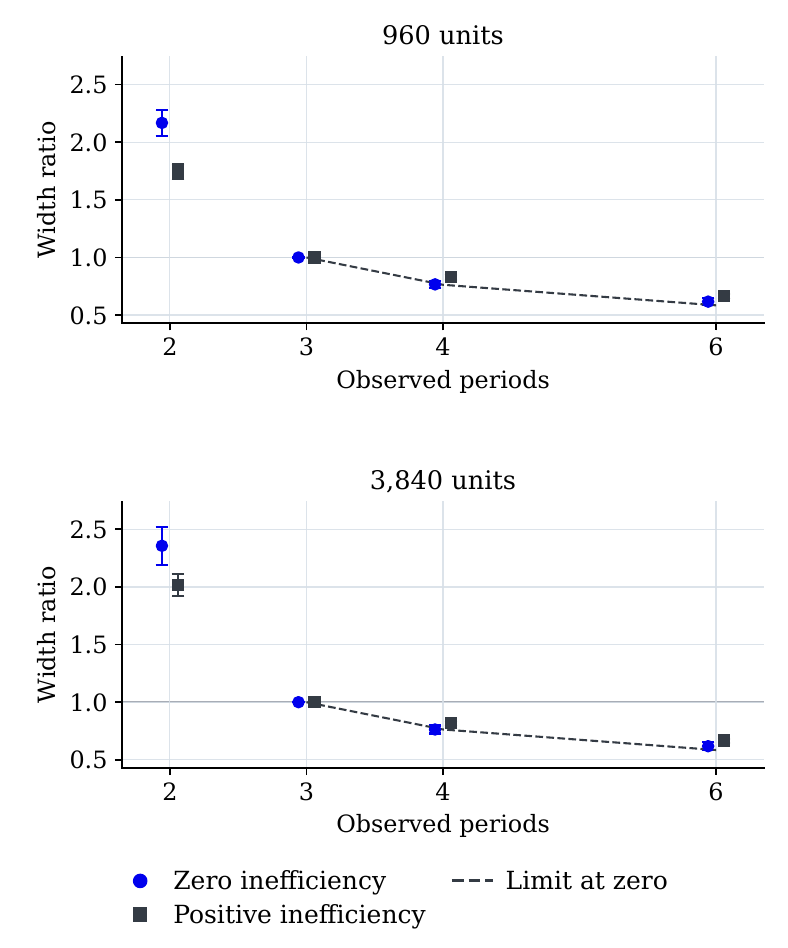}
\end{figure}

The displayed frequencies from 111 to 120 out of 120 condition
on each realized bank. The coverage theorem averages over
independent calibration draws as well as the data. All base
and refined polygons covered the benchmark pair whenever
the generating parameter passed both pointwise rank tests.
There were 25 empty base polygons in 1,920 panel-length pairs.
The finer grids gave identical coverage decisions for the
256 comparisons and preserved the width ordering relative to
three periods in each matched regime. Figure~\ref{fig:fixed-date-widths}
shows the paired width comparisons and their intervals.

\FloatBarrier
\section{Unbalanced-panel simulations}\label{app:unbalanced-simulations}

The experiment assigns a third observation to an
increasing number of units without reference to their outcomes.

\subsection{Nested unbalanced-panel experiment}\label{sec:mixed-date-results}

All units contribute two observations. The sets of units with a third
observation are nested, so each expansion of the sample retains all previously
observed histories. The same outcomes, inputs, and underlying
reference innovations are used across observation patterns.
The design selects integer counts of three-period units so that
$\rho_N$ is close to $0$, $0.2$, $1$, or $5$ at $N=960$
and $3840$. Only units with three observations identify the period effect
specific to the third period. The generating frontier and
composed standard deviation are those in
Appendix~\ref{sec:fixed-date-results}. Each sample size has
a zero-inefficiency design and a positive design with
\[
 s=0.85\{N\mathcal I_2\}^{-1/8}.
\]
This relative scale stays fixed across observation patterns at each sample size.
In the two crossover designs the weights on the cubic and
quartic scores are approximately $0.741$ and $0.672$.

Each design uses 1,999 independent reference draws and
800 data panels. The level split remains $\alpha=0.05$
and $\eta=0.01$. The calculation constructs regions for the first 120 panels
with 160 angular cells and four log-scale subdivisions.
The check doubles both grid counts for all 120 two-period-only
and crossover panels in each regime, and for the first 16
panels in each remaining design. At nonzero mixes the
cubic-only and quartic-only methods fit the same unbalanced
regression and use the same simulated localizer as the
combined method.

\begin{table}[!htbp]
\onehalfspacing
\centering
\caption{Coverage counts out of 120 and mean widths of the combined
score relative to the two-period-only design on the base grid.
Width is the range of $d_1+d_2$ and is zero for an empty region.}
\label{tab:mixed-date-results}
\begin{tabular}{r r r r r r r}
\toprule
 & & & \multicolumn{2}{c}{Zero inefficiency} & \multicolumn{2}{c}{Positive inefficiency}\\
\cmidrule(lr){4-5}\cmidrule(lr){6-7}
$N$ & $n_+$ & $\rho_N$ & Coverage & Width ratio & Coverage & Width ratio\\
\midrule
960  & 0   & 0    & 115 & 1.000 & 120 & 1.000\\
     & 8   & 0.19 & 116 & 1.003 & 120 & 1.001\\
     & 40  & 1.00 & 113 & 0.951 & 119 & 0.968\\
     & 178 & 5.01 & 112 & 0.769 & 120 & 0.922\\
\addlinespace
3840 & 0   & 0    & 119 & 1.000 & 120 & 1.000\\
     & 23  & 0.20 & 118 & 0.997 & 119 & 0.993\\
     & 114 & 1.00 & 118 & 0.903 & 120 & 0.935\\
     & 524 & 5.00 & 115 & 0.678 & 119 & 0.780\\
\bottomrule
\end{tabular}
\end{table}

In increasing order of the four mixes, the combined procedure
gives $(3,3,3,4)$ and $(0,1,1,3)$ empty base polygons out of 120
at zero for $N=960$ and $3840$. The positive-scale counts are
$(0,0,1,0)$ and $(0,0,0,0)$.

\begin{figure}[!htbp]
\onehalfspacing
\centering
\caption{Base-grid mean widths of the combined score relative to
    the paired two-period-only regions. The bars are paired 95\%
    Monte Carlo intervals conditional on the bank and design. ChatGPT assisted with panel layout.}
 \label{fig:mixed-date-widths}
 \includegraphics[height=.55\textheight,width=\linewidth,keepaspectratio]{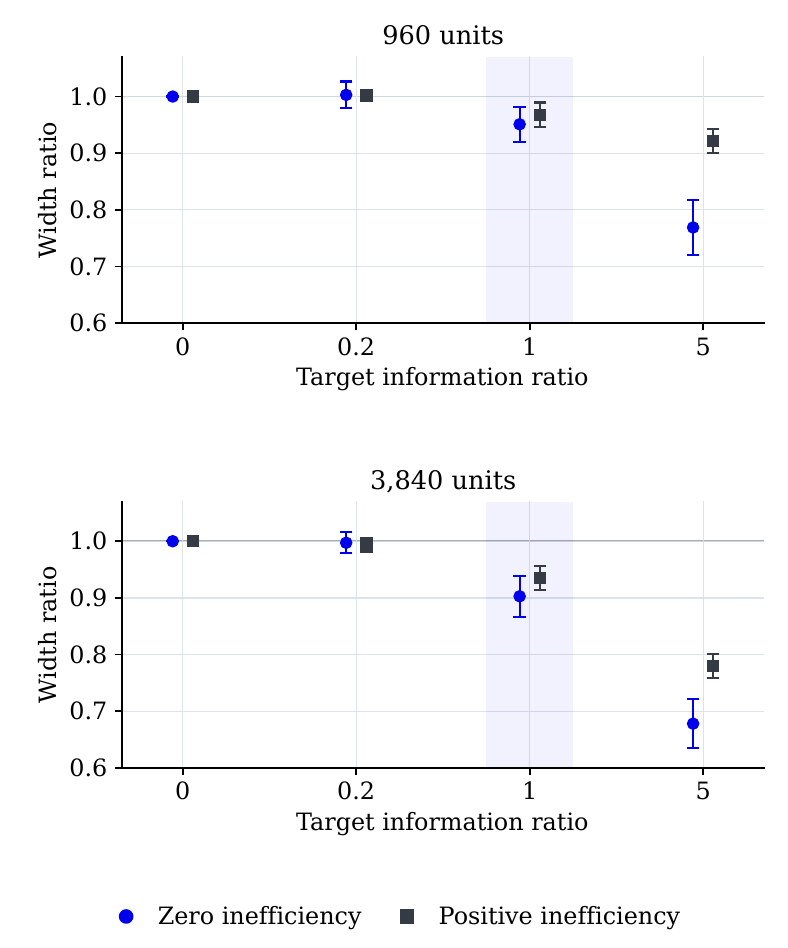}

\end{figure}

Table~\ref{tab:mixed-date-results} shows that mean widths on
the base grid change by less than 1\% at the smallest nonzero mix. At the crossover,
they fall by 3--10\% relative to the two-period-only fit.
Across the four crossover comparisons, the region based on the combined score is 3--11\% narrower on average than the narrower of the two regions based on a single component. At the largest mix the reduction
relative to two periods is 23--32\% at zero inefficiency and
8--22\% at the positive scale. Figure~\ref{fig:mixed-date-widths}
shows the variation across paired panels.

The advantage persists on the finer grid. Relative to the better single component in each design, the combined score reduces mean width by 5.5\% at zero and 3.0\% at positive inefficiency
for $N=960$, and by 11.5\% and 7.4\%, respectively, for
$N=3840$. Restricting each comparison to panels with all
three regions nonempty gives reductions of 2.3--10.0\%.
The combined score covers 113 and 118 of 120 panels,
respectively, at the two regimes for $N=960$, and 118 and
119 for $N=3840$. Doubling the grid counts changes 13 of
2,304 matched coverage indicators across designs and methods.
In each case the finer outer polygon excludes a generating
gap pair that passed the coarser polygon check.

Coverage for the combined score on the base grid varies from
112 to 120 out of 120. These frequencies condition on a
realized calibration bank. The design-conditional coverage
guarantee averages over independent banks and data. Across the 7,104 computed
regions, no outer polygon excludes the true pair when the generating parameter
passes both rank tests.

\FloatBarrier
\section{Posterior coverage and joint testing}\label{app:revision-numerics}

\subsection*{Reading Table~\ref{tab:exact-haar}}
In panel~A the sixteen rounded coverage estimates differ from their
limits by a median of 0.3 percentage points in absolute value and
at most 1.7 points. At $q_0=2$ and $4$, the uniform prior gives
upper-bound coverage of 88.7\% and 92.0\% and equal-tailed coverage
of 93.3\% and 93.7\%, respectively. Under the signal prior the upper
bound covers at least 95.2\% at every reported $q_0$, consistent with
Proposition~\ref{prop:quasi-calibration}(b). At $q_0=0.1$, however,
the lower endpoint exceeds the truth in 16.5\% of panels. Equal-tailed
coverage of 83.5\% already shows the boundary effect in part~(a).

With both scales unknown and $q_0=2$, upper bounds on the gap sum
cover in 90.0\% of panels under the uniform prior and 99.0\% under
the signal prior. In panels~B and~C the median absolute deviation
from the known-scale limit is about 0.4 points using rounded values.
The largest deviation is 2.8 points for the equal-tailed interval
for $u_0$ under the signal prior at $q_0=4$ (92.3\% versus 95.1\%).
Coverage under this prior is lowest at $q_0=0.1$, where equal-tailed
intervals cover the gap sum in 85.3\% of panels and the inefficiency
scale in 85.0\%.

Fitting the frontier and period effects produces a similar pattern in a
separate experiment under the maintained Gaussian and half-normal laws.
With $N=800$ and $T=3$, the contrast design includes two independently
drawn inputs and two period contrasts. At $q_0=0.1$ and $q_0=2$,
400 panels each use the same fixed design. For each panel the posterior
for $s$ is computed twice from the invariant likelihood, once at the
known nuisance values and once integrating the frontier, period effects,
and composed scale. The fitted calculation uses an independent prior
uniform in the regular coordinates on a bounded rectangle and either a
uniform prior on $s$ or a prior proportional to $s^2$.

At $q_0=2$, the nominal 95\% upper bound under the uniform prior
covers in 89.5\% of panels with known nuisance parameters and 88.5\%
with estimated nuisance parameters, close to the 88.2\% limit. The paired difference is one
percentage point with a Monte Carlo standard error of 0.6 points.
The signal prior gives 97.3\% in both fits. At $q_0=0.1$ the signal
prior gives 87.5\% equal-tailed coverage in the fitted model, compared
with 87.3\% with known nuisance parameters. Thus estimation of the regular
parameters accounts for little of the coverage distortion in this
design. Appendix~\ref{app:fitted-posterior-numerics} gives the full
comparison and a check of the numerical integration.

\subsection{Posterior coverage with an estimated frontier}
\label{app:fitted-posterior-numerics}

The simulation in Section~\ref{sec:exact-haar-coverage} compares
two posterior calculations on each panel. The first fixes the
nuisance parameters at their generating values. The second integrates
over them. Pairing the calculations in this way isolates the effect
of fitting the nuisance parameters. Both use an orthonormal three-period
contrast and a log-linear frontier with two
inputs drawn independently from $\operatorname{Unif}[-1,1]$.
The realized design is held fixed. The two period contrasts are
$0.15$ and $-0.12$, the input coefficients are $0.5$ and $0.3$,
and the composed scale is one. For both fits the relative scale
has support $0\le s\le0.95$, and its density is proportional to
$s^a$ with $a=0$ or $a=2$. The fitted posterior has a
uniform density in the four location coefficients on $[-3,3]^4$
and in $\log\omega$ on $[-\log 2,\log 2]$.

The invariant likelihood is evaluated using
\eqref{eq:haar-quadrature}. For each $s$, the likelihood relative
to the Gaussian contrast model is integrated against the
Gaussian reference posterior for the nuisance parameters.
The Gaussian reference calculation starts from a flat prior in the four
location coefficients and in $\log\omega$. Conditional on $\omega$,
completing
the square gives a Gaussian posterior for the location vector
centered at least squares, with covariance
$\omega^2(D^\top D)^{-1}$. Integrating it out leaves a scale
density proportional to
\[
 (\omega^2)^{-(2N-4)/2-1}\exp\{-\mathrm{RSS}/(2\omega^2)\}
\]
with respect to $d(\omega^2)$. Thus a draw from the reference distribution can be written as
\begin{gather*}
 V\sim\chi^2_{2N-4},\qquad \omega^2=\mathrm{RSS}/V.
\end{gather*}
Write $\zeta=(\xi,\log\omega)$. Let $L_s(\zeta)$ denote the
invariant likelihood and $\mathcal R$ the prior rectangle. Under the Gaussian reference
posterior
\[
 P_G(d\zeta)\propto L_0(\zeta)\,d\zeta,
\]
a change of measure gives
\[
 \int_{\mathcal R} L_s(\zeta)\,d\zeta
 =\left\{\int L_0(\zeta)\,d\zeta\right\}
   \E_{P_G}\!\left[
    \frac{L_s(\zeta)}{L_0(\zeta)}\ind\{\zeta\in\mathcal R\}\right].
\]
The factor outside the expectation is common to all $s$ and
cancels in the normalized posterior. The indicator is essential
because the Gaussian reference calculation allows nuisance values
outside the prior rectangle.

In the reported run, 32 scrambled
Sobol draws approximate the nuisance integral, a grid of 81
values approximates the integral over $s$, and a cubic spline
interpolates the log ratio evaluated with 32 Gaussian quadrature
nodes. Direct quadrature evaluates points near or beyond the
boundary of the spline domain.

\begin{table}[!htbp]
\onehalfspacing
\centering
\caption{Credible-set coverage with estimated nuisance parameters (percent).}
\label{tab:full-posterior-coverage}
\begin{tabular}{@{}r l rrr rrr@{}}
\toprule
& & \multicolumn{3}{c}{95\% equal-tailed interval}
  & \multicolumn{3}{c}{95\% upper bound}\\
\cmidrule(lr){3-5}\cmidrule(l){6-8}
$q_0$ & Prior & Known & Fitted & Limit & Known & Fitted & Limit\\
\midrule
0.1 & Uniform in $s$ & 99.75 & 99.75 & 99.57 & 100.00 & 100.00 & 100.00\\
0.1 & Uniform in $q$ & 87.25 & 87.50 & 85.25 & 100.00 & 100.00 & 100.00\\
2.0 & Uniform in $s$ & 91.00 & 91.25 & 92.64 & 89.50 & 88.50 & 88.23\\
2.0 & Uniform in $q$ & 96.00 & 96.25 & 96.61 & 97.25 & 97.25 & 97.38\\
\bottomrule
\end{tabular}
\par\smallskip
\parbox{0.88\linewidth}{\footnotesize Note: $T=3$, $N=800$, 400 common
panels per row. The target is $s_0$, equivalently $q_0$. The
generating $s_0$ is 0.220 or 0.597, respectively. The limit is
calculated from \eqref{eq:oracle-q-limit}. The Monte Carlo standard
error of a coverage rate near 90\% is 1.5 percentage points.}
\end{table}

Table~\ref{tab:full-posterior-coverage} gives the results. An
integration check on the first 24 panels at each signal uses
128 Sobol draws, 161 values of $s$, a denser spline table, and
48 Gaussian quadrature nodes. Across these panels and both
priors, the largest absolute change in the fitted posterior cdf
at the truth is 0.0043. None of the credible-set coverage
indicators changes in this check.

\FloatBarrier
\subsection{Size and power of the joint shape test}
\label{app:joint-shape-simulation}

This comparison uses the 805-household
five-period province-by-period design, half-normal inefficiency,
and known Gaussian or variance-normalized Student-$t_5$ noise.
For each law, 24 independent reference banks contain 399 panels
drawn at $s=0$. For each bank, 32 test panels at each of $s=0$
and $s=0.5$ use the same standardized draws across the two
scales. Every panel is fitted under the same province specification. Its two
single-family $p$-values use \eqref{eq:varhs-joint-ranks} on the
respective subsets. The unadjusted rule rejects if either
single-family $p$-value is at most 0.03. The joint rule uses
the $p$-value from all five shape statistics.

\begin{table}[!htbp]
\onehalfspacing
\centering
\caption{Rejection of $s=0$ on the five-period province design (percent).}
\label{tab:pooled-shape-power}
\begin{tabular}{@{}l c r r r r@{}}
\toprule
Noise & Generating $s$ & Quantiles & Moments & Smaller $p$ & Joint\\
\midrule
Gaussian & 0   & 2.47 & 3.26 & 5.60 & 1.82\\
Gaussian & 0.5 & 14.71 & 39.58 & 43.49 & 30.60\\
$t_5$  & 0   & 2.34 & 3.65 & 5.86 & 2.21\\
$t_5$  & 0.5 & 42.58 & 33.85 & 60.81 & 43.62\\
\bottomrule
\end{tabular}
\par\smallskip
\parbox{0.85\linewidth}{\footnotesize Note: All comparisons use a 3\%
threshold. The Monte Carlo standard errors for the joint test,
computed across banks, are 0.46 and 0.55 percentage points under
the Gaussian and $t_5$ nulls, and 2.61 and 2.40 under the respective
alternatives.}
\end{table}

The unadjusted minimum of the two $p$-values rejects the true
null in 5.60\% of the Gaussian panels and 5.86\% of the $t_5$
panels, well above the 3\% threshold. The corresponding frequencies
after joint ranking are 1.82\% and 2.21\%
(Table~\ref{tab:pooled-shape-power}). These comparisons isolate
selection among the shape statistics with the noise law known.
The confidence sets for the rice farms also allow for uncertainty
about the law, the scale, and the frontier coefficients.

\medskip
\noindent{\bf Holding the statistic family fixed.} Rescoring the identical 24 banks of the five-period province design
replicates all 96 bank-by-law-by-signal rows. At $s=0.5$ with $t_5$
noise, $Z$ and $R$ give 1.69\% and 33.85\% for moments, 42.19\%
and 42.58\% for quantiles, and 27.99\% and 43.62\% for all five.
The paired moment change is 32.16 points with standard error 1.99.
At zero the moment rates are both 3.65\%. Under Gaussian noise at
$s=0.5$ they are 39.97\% and 39.58\%. The large difference is specific
to this design and noise law. The commune results in
Table~\ref{tab:quantile-power} also use paired draws, comparing the rank rule with two sine scores.

\FloatBarrier
\section{Further Monte Carlo evidence}\label{app:further-monte-carlo}

The first experiment fits the invariant posterior to a simulated
panel. The second studies the scalar approximation of
Proposition~\ref{prop:quasi-calibration}. The third checks rank
acceptance when a leading cumulant vanishes.

\subsection{A fitted Haar-integrated posterior}
\label{sec:haar-posterior-example}

The fitted example calculates the invariant posterior \eqref{eq:haar-posterior} for one
simulated panel with \(N=120\) and three periods. Inputs are independent
uniform draws on \([0.1,0.9]\), with basis slopes \((0.35,3)\).
The generating parameters are \(\beta=(0.40,0.35)\),
\(\delta=(0.10,-0.08)\), \(u=0.25\), and \(v=0.35\). The gap calculations
use
\[
 (x_-,x_0,x_+)=(0.2,0.5,0.8).
\]
The invariant posterior
estimates the two period contrasts jointly with \(\beta_1,\beta_2,u,v\).

The prior is uniform on the frontier simplex, with independent
\(N(0,0.5^2)\) priors on the two period contrasts and independent
uniform priors for \(u\in(0,0.9)\) and \(v\in(0.15,0.8)\). The
one-dimensional integral in \eqref{eq:haar-quadrature} uses 64
Gauss--Hermite nodes. Four independent random-walk Metropolis chains
each use 10,000 warm-up iterations and 30,000 retained iterations.
All adaptation takes place during warm-up. Table~\ref{tab:haar-posterior}
reports posterior medians and equal-tailed 95\% intervals. The gap
summaries use 4,000 retained draws, evenly selected across the chains.

\begin{table}[!htbp]
\onehalfspacing
\centering
\caption{Fitted Haar-integrated posterior for one simulated panel.}
\label{tab:haar-posterior}
\begin{tabular}{@{}lrrrr@{}}
\toprule
Parameter & Generating value & Median & 2.5\% & 97.5\%\\
\midrule
\(\beta_1\) & 0.4000 & 0.3059 & 0.0151 & 0.6942\\
\(\beta_2\) & 0.3500 & 0.4335 & 0.2213 & 0.6239\\
\(\delta_1\) & 0.1000 & 0.1266 & 0.0594 & 0.1920\\
\(\delta_2\) & $-0.0800$ & $-0.0650$ & $-0.1337$ & 0.0014\\
\(u\) & 0.2500 & 0.2167 & 0.0121 & 0.5197\\
\(v\) & 0.3500 & 0.3445 & 0.2137 & 0.3952\\
\(d_1\) & 0.0143 & 0.0131 & 0.000053 & 0.0540\\
\(d_2\) & 0.0116 & 0.0104 & 0.000038 & 0.0503\\
\bottomrule
\end{tabular}
\par\smallskip
\parbox{0.8\linewidth}{\footnotesize Note: The entries are from a single
simulated dataset and an approximation to the invariant posterior.
The marginal credible intervals do not establish repeated-sampling
coverage or simultaneous coverage of the gap pair.}
\end{table}

The conventional split-\(\widehat R\) ranges from 1.001 to 1.005
across the eight reported coordinates. The smallest estimated
effective sample size is 414.
At 80 selected posterior draws, replacing 64 by 128 nodes changes the
panel log likelihood by at most \(1.2\times10^{-9}\). At 80 selected
gap draws, replacing 80 by 160 nodes changes a gap by at most
\(2.3\times10^{-11}\). These differences describe numerical
sensitivity at the selected draws.

A change in the prior on \(u\) nearly doubles the posterior medians
of both gaps. The comparison reweights the retained draws by \(u\),
which changes the uniform density on \((0,0.9)\) to a density
proportional to \(u\) on that interval. All other priors are unchanged. The posterior median of \(u\) rises
from 0.2167 to 0.3217. The medians of \(d_1\) and \(d_2\) rise from
0.0131 and 0.0104 to 0.0249 and 0.0207. The respective importance-weight
effective sample sizes are approximately 86,285 of 120,000 for \(u\)
and 2,859 of 4,000 for the gap draws. These counts measure the dispersion of the importance weights.
They do not adjust for serial dependence in the chains.

Under either prior, the flat frontier and \(u=0\) have probability
zero. The positive lower endpoints in this example therefore cannot
by themselves establish that the data rule out zero gaps. The next
experiment asks how often the reported intervals cover a known
positive value across repeated samples.

\subsection{A diagnostic for the oracle quasi-posterior}

The scalar experiment in Proposition~\ref{prop:quasi-calibration}
isolates the role of the prior. It uses \(N=800\) units, half-normal
inefficiency, and a known frontier, period effects, and composed variance.
The only unknown is the relative scale \(s\).
A prior uniform in \(s\in[0,0.99]\) induces
\(b=1/4\) for two periods and \(b=1/3\) for three periods. The experiment sets
\(q_0=0.1,1,2\), so all generating inefficiencies are strictly positive.
Each entry in Table~\ref{tab:oracle-q} uses 400 independent panels,
and each rank-calibrated entry uses 199 newly simulated reference
panels for every observed panel. The nominal coverage is 95\%.
The rank test uses both 2.5\% tails. The posterior cdf at a fixed
candidate is strictly decreasing in the score, so the two-tail
cdf-rank comparison is exactly the same as the score-rank comparison
in this one-dimensional experiment.

\begin{table}[!htbp]
\onehalfspacing
\centering
\caption{Oracle finite-panel coverage at positive inefficiency.}
\label{tab:oracle-q}
\begin{tabular}{@{}rrrrr@{}}
\toprule
Periods & \(q_0\) & \(s_0\) & Credible interval & Rank-calibrated\\
\midrule
2 & 0.1 & 0.447 & 399/400 & 380/400\\
2 & 1.0 & 0.795 & 385/400 & 376/400\\
2 & 2.0 & 0.945 & 318/400 & 386/400\\
\addlinespace
3 & 0.1 & 0.220 & 398/400 & 376/400\\
3 & 1.0 & 0.474 & 393/400 & 378/400\\
3 & 2.0 & 0.597 & 357/400 & 379/400\\
\bottomrule
\end{tabular}
\par\smallskip
\parbox{0.8\linewidth}{\footnotesize Note: The table gives the number of
panels covering the generating \(q_0\), out of 400. The finite prior
support is held fixed in \(s\). The two-period \(q_0=2\) case puts
\(s_0\) near the upper end of that support and probes finite-sample
behavior at a relatively large inefficiency scale.}
\end{table}

At \(q_0=2\) the two-period credible interval covers 79.5\% of panels
(exact 95\% Monte Carlo interval 75.2--83.4\%). The rank procedure
covers 96.5\% (94.2--98.1\%). The corresponding three-period frequencies
are 89.25\% and 94.75\%. Table~\ref{tab:oracle-q} shows how
coverage varies with the generating signal.
In the separate, untruncated Gaussian limit with the same prior
uniform in \(s\), the corresponding \(q_0=2\) coverage is 90.7\% for two
periods and 92.6\% for three periods, computed by integrating
\eqref{eq:oracle-q-limit}. The finite-panel frequencies are lower
at \(q_0=2\), where the signal is relatively large for a local
approximation. With the exact likelihood, three-period equal-tailed
coverage is 93.3\% (Section~\ref{sec:exact-haar-coverage}).
Section~\ref{sec:fitted-coverage} evaluates the complete rank
procedure with the frontier and scale estimated.

\subsection{Rank acceptance over a finite set of laws}

The rank argument requires a correct simulation law, but it does
not require a nonzero third or fourth cumulant. The next experiment
checks acceptance when a leading cumulant vanishes and the frontier,
period effects, and composed variance are estimated.
For each panel the score uses the regression-coordinate error,
the fitted residual variance, and a shape statistic. The latter
is the fourth moment with two periods and the joint cubic with three
periods. Reference scores reproduce the same estimation steps.
Each test is evaluated at the generating parameter for the
candidate law and scale.

The fixed input design has \(N=200\). Its inputs are drawn once
from \(\operatorname{Unif}(0.1,0.9)\), with basis slopes
\((0.35,3)\). There are two scales \(s=0.10,0.35\), 1,200
independent panels per scale, law, and
panel length, and 199 independent reference panels per candidate
law and replication. The candidate set contains half-normal,
uniform, and shifted Bernoulli laws. The uniform law has zero skewness and the shifted Bernoulli law
has zero excess kurtosis, as in Section~\ref{sec:panel-information}. The
regression calculation uses coefficient errors and residuals,
which have the same distribution at the generating parameter
for any fixed frontier and period coefficients.
Table~\ref{tab:law-calibration} reports how often the generating
standardized candidate survives under its own law and how often it
survives under at least one of the three laws. This comparison
concerns acceptance at a fixed relative scale \(s\). To obtain a
confidence region for the gaps, each accepted candidate must
first be mapped to the gaps under its own law, as in
Proposition~\ref{prop:law-union}.

\begin{table}[!htbp]
\onehalfspacing
\centering
\caption{Generating-parameter acceptance under candidate inefficiency laws.}
\label{tab:law-calibration}
\begin{tabular}{@{}clrrrr@{}}
\toprule
& & \multicolumn{2}{c}{Two periods} & \multicolumn{2}{c}{Three periods}\\
\cmidrule(lr){3-4}\cmidrule(l){5-6}
\(s\) & Generating law & Correct law & Law union & Correct law & Law union\\
\midrule
0.10 & Half-normal & 94.92 & 96.42 & 95.58 & 96.50\\
 & Uniform & 95.92 & 97.33 & 94.42 & 95.67\\
 & Shifted Bernoulli & 96.17 & 97.00 & 95.00 & 96.33\\
\addlinespace
0.35 & Half-normal & 94.33 & 95.92 & 95.83 & 96.75\\
 & Uniform & 95.75 & 97.08 & 94.75 & 95.92\\
 & Shifted Bernoulli & 94.75 & 97.08 & 95.00 & 96.08\\
\bottomrule
\end{tabular}
\par\smallskip
\parbox{0.8\linewidth}{\footnotesize Note: Acceptance percentages from 1,200
independent panels in each row and column. Reference simulations are
independent across replications and paired across generating laws.
The law union retains a candidate if at least one law-specific rank
passes at level 5\%.}
\end{table}

The correct-law acceptance frequencies range from 94.33\% to
96.17\%. The corresponding union frequencies range from 95.67\%
to 97.33\%. For the smallest correct-law frequency, the exact
95\% Monte Carlo interval is 92.87--95.57\%. The numerical
experiment illustrates rank calibration at the generating
parameter. The fixed candidate set is chosen before the data.

Product quadrature also checks the leading gap expansion for four
laws, including a three-point distribution with zero third and
fourth cumulants. At \(s=0.01\), the ratio of the numerically
evaluated gap to its leading quadratic term ranges from 0.963
to 0.983. 

An independent finite-mixture calculation checks the leading information
coefficients, including examples with vanishing cumulants. Exact finite
rank calculations also check the effect of ties. The proofs for general fixed laws are in Appendix~\ref{app:proofs}.

\FloatBarrier
\section{Sine tests on the simulation design}\label{app:sine-experiments}

\subsection{Power against positive inefficiency}
The panel designs, reference laws and scores are those of
Section~\ref{sec:quantile-power}. The choice of the frequency and
the direction of the signed test followed exploratory comparisons.
All results in this section use fresh random streams. We compare
each rule separately. No frequency or sign is chosen by maximizing
rejection on the new panels.

\medskip
\noindent{\bf Generating the panels.} Let $H$ be the fixed residual projector after removing household,
commune-by-period and input effects. Write $\sigma_+=\sqrt{1-2/\pi}$.
Draw independent arrays of standardized noise $V$ and standard
normals $Z$. A unit-scale residual array can be written
\[
 r(s)=\sqrt{1-s^2}\,HV-sH|Z|/\sigma_+ .
\]
The common mean of the second term vanishes under $H$. Multiplying
the whole array by a positive scale leaves the standardized scores
unchanged. Recombining the projected arrays therefore implements
refitting for each $s$. For each window and bank we generated
1,999 reference panels at zero under each law. Under each law we
also generated 64 independent test panels, using the same innovations
at $s=0,0.25,0.50,0.75,0.90$. Panels within a bank share the references.

\medskip
\noindent{\bf Adverse ranks.} For any of the three rules let $p_\ell$ denote its rank under law
$\ell$. In the five-statistic procedure rank each column of the
pooled sample in both directions, counting ties inclusively. For
each row take the minimum tail rank. Its $p$-value is the fraction
of rows with a minimum no larger than that row's minimum.
For the signed and absolute sine tests at zero count rows with at
least as large a value of $A$ and $|A|$, respectively. A comparison
under all seven laws uses $\max_\ell p_\ell$. Under a known law use
the same bank's $p$-value for that law. This coupling makes every
union rejection a known-law rejection for a given score. Across
scores there is no such nesting.

\begin{figure}[!htbp]
\centering
\caption{Rejection of $s=0$ under $t_3$ noise. Bars extend 1.96 bank
standard errors on either side. The upper panels use the generating
law. The lower panels require rejection under all seven laws.
Lines connect simulated values. Python plotted the simulated
results with code developed with ChatGPT assistance.}
\label{fig:sine-power}
\includegraphics[width=0.8\linewidth]{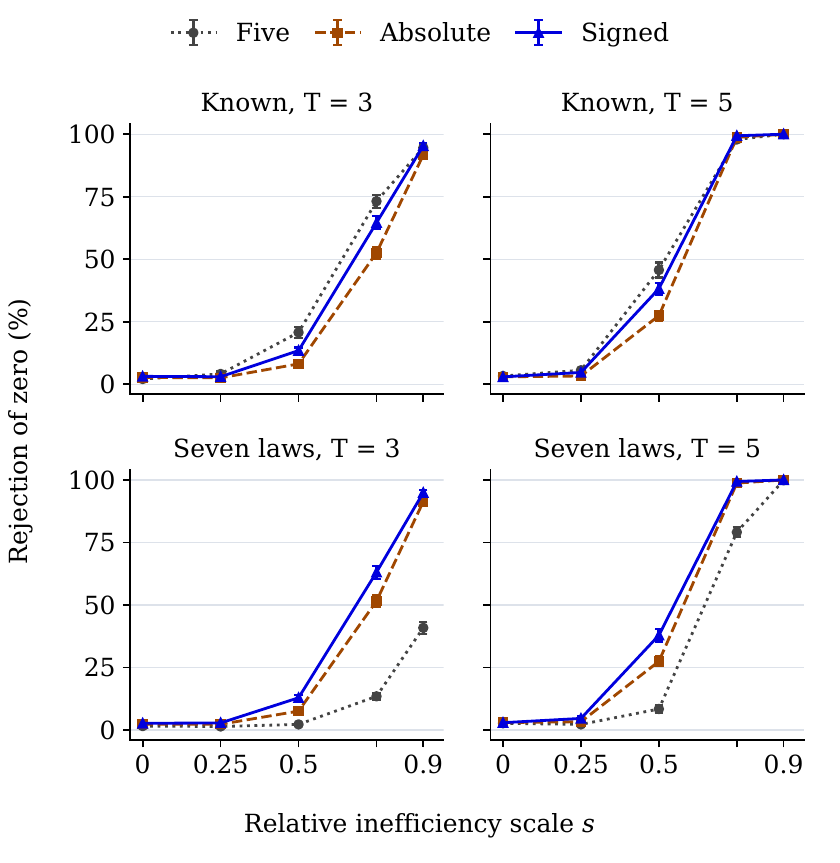}
\end{figure}

\medskip
\noindent{\bf Sampling uncertainty.} For a given design let $D_k$ be the difference in rejection
percentages in bank $k$ between a sine test and the five-statistic
rule. With $\bar D=K^{-1}\sum_kD_k$ and $K=32$ the reported standard
error is
\[
 \left\{\frac{1}{K(K-1)}\sum_{k=1}^K(D_k-\bar D)^2\right\}^{1/2}.
\]
The same calculation applied to $D_k(0.5)-D_k(0)$ allows for the
common simulations across scales. Under $t_3$ the absolute sine
gains relative to the null differences are 4.54 and 18.75 points
(standard errors 0.59 and 1.41). For the signed test they are
9.52 and 29.25 (standard errors 0.80 and 1.48). Subtracting a null
frequency does not fix the rejection rate by construction.
Figure~\ref{fig:sine-power} displays the full power comparison under
$t_3$. Table~\ref{tab:sine-alternatives} gives two further laws.
The score that leads for known $t_3$ noise need not lead for known
Gaussian noise. Each sine contribution is bounded, but the statistic
can miss departures with a small imaginary characteristic function
at the chosen frequency.

\begin{table}[!htbp]\centering\onehalfspacing
\caption{Rejection of zero for two other noise laws (\%).}
\label{tab:sine-alternatives}
\begin{tabular*}{0.8\linewidth}{@{\extracolsep{\fill}}cllrrrr@{}}
\toprule
&&&\multicolumn{2}{c}{$s=0$}&\multicolumn{2}{c}{$s=0.5$}\\
\cmidrule(lr){4-5}\cmidrule(lr){6-7}
$T$&Noise&Score&Known&Union&Known&Union\\
\midrule
3 & Normal & Five & 2.88 & 1.76 & 4.54 & 1.46\\
3 & Normal & Absolute & 2.59 & 1.95 & 5.22 & 4.44\\
3 & Normal & Signed & 3.03 & 2.20 & 9.18 & 7.57\\
3 & $t_{5}$ & Five & 3.27 & 1.17 & 8.01 & 1.12\\
3 & $t_{5}$ & Absolute & 3.27 & 2.69 & 6.79 & 5.76\\
3 & $t_{5}$ & Signed & 3.27 & 2.83 & 10.84 & 9.62\\
5 & Normal & Five & 3.27 & 1.66 & 11.52 & 4.05\\
5 & Normal & Absolute & 3.47 & 1.71 & 14.75 & 8.79\\
5 & Normal & Signed & 2.64 & 1.51 & 22.31 & 15.38\\
5 & $t_{5}$ & Five & 2.83 & 0.93 & 20.65 & 4.25\\
5 & $t_{5}$ & Absolute & 3.56 & 2.64 & 17.97 & 14.99\\
5 & $t_{5}$ & Signed & 3.56 & 2.88 & 26.61 & 23.44\\
 
\bottomrule
\end{tabular*}
\par\smallskip\parbox{0.8\linewidth}{\footnotesize Note: Each row uses 2,048 test panels at each
scale. The nominal rejection level is 3\%. Union allows all seven
reference laws. The archive gives all seven generating laws, paired
standard errors and a central signed rank as a sensitivity check.}
\end{table}

\FloatBarrier

\subsection{On-grid and off-grid checks}\label{app:sine-off}
Let $V$ be either $A$ or $|A|$ and $B$ the number of references.
The upper inclusive rank is $(1+\sum_b\mathbf1\{V_b\ge V_o\})/(B+1)$.
Reverse the inequality for the lower rank. Use the upper rank at
zero and twice the smaller rank, capped at one, at strictly positive
candidates. This change of tails is specified by the candidate, not
by the observed sign. At truth the panels remain exchangeable for
the chosen rule. Each one-sided tail at a positive candidate has
allocation 0.015. The interquartile range uses 0.005 per tail.
The standardized joint increment error has upper allocation 0.01.

For Table~\ref{tab:fitted-coverage} each law uses 199 references
recombined over 13 grid points. At truth, at most six shape ranks,
two scale ranks and two joint ranks out of 200 are rejected. For
each surviving shape the observed increments themselves have zero
joint error. Project the feasible scale range onto mean efficiency
$2e^{u^2/2}\Phi(-u)$ and take the hull across surviving candidates.
Empty sets count as noncoverage. None occurred. Full parameter
acceptance ranged from 93.75\% to 95.96\% across the Gaussian and
$t_5$ designs. These are estimates with bank sampling error. For
example, at three periods with $t_5$ noise and $s=0.56$ the signed
acceptance rate was 93.75\% with standard error 0.92 points.

For the independent off-grid exercise use $s=0.53$ and $\omega=0.2$
with the increments of Appendix~\ref{app:sim-design} as truth. In each of 12 banks,
32 test panels share either 399 or 1,999 references under the
generating law. In a separate 256-band inversion check the band
containing $\arcsin(0.53)$. The angular bounds in
Appendix~\ref{app:sine-rice} use eight adjacent bands per expansion.
If the band passes the shape bound and contains the generating
scale and increments, its outer image contains the true gap pair.
For a valid mathematical enclosure this event gives a lower bound
on coverage by the full outer projection. The calculation checks
survival of one band under one law. It does not evaluate the
numerical loss integrals on each panel. Appendix~\ref{app:contain}
tests those steps separately.

Table~\ref{tab:sine-off} records the exact candidate decision and
the containing-band event for each test. Every accepted true
candidate passed the corresponding band check. The events need not
coincide. At three periods under $t_3$ the gap sum is 9.21 percentage
points. The generating value lies between grid points, so the grid
experiment alone cannot check this case.

\begin{table}[!htbp]\centering\onehalfspacing
\caption{Positive gap pairs between grid points at $s=0.53$.}
\label{tab:sine-off}
\setlength{\tabcolsep}{3pt}
\begin{tabular*}{0.85\linewidth}{@{\extracolsep{\fill}}rcllrrrr@{}}
\toprule
$B$&$T$&Law&Score&Sum&Joint&SE&Band\\
\midrule
399 & 3 & $t_{3}$ & Absolute & 9.21 & 95.05 & 0.98 & 96.88\\
399 & 3 & $t_{3}$ & Signed & 9.21 & 94.79 & 1.04 & 95.57\\
399 & 3 & $t_{4}$ & Absolute & 7.84 & 95.05 & 0.81 & 96.35\\
399 & 3 & $t_{4}$ & Signed & 7.84 & 94.79 & 0.89 & 95.05\\
399 & 5 & $t_{3}$ & Absolute & 9.56 & 95.83 & 0.97 & 96.61\\
399 & 5 & $t_{3}$ & Signed & 9.56 & 96.35 & 1.08 & 96.61\\
399 & 5 & $t_{4}$ & Absolute & 8.14 & 94.79 & 1.11 & 97.14\\
399 & 5 & $t_{4}$ & Signed & 8.14 & 95.31 & 1.25 & 96.09\\
1999 & 3 & $t_{3}$ & Absolute & 9.21 & 93.23 & 1.32 & 95.31\\
1999 & 3 & $t_{3}$ & Signed & 9.21 & 92.97 & 1.10 & 94.01\\
1999 & 3 & $t_{4}$ & Absolute & 7.84 & 94.53 & 1.22 & 96.61\\
1999 & 3 & $t_{4}$ & Signed & 7.84 & 94.01 & 1.36 & 94.53\\
1999 & 5 & $t_{3}$ & Absolute & 9.56 & 96.09 & 0.78 & 96.61\\
1999 & 5 & $t_{3}$ & Signed & 9.56 & 94.27 & 1.14 & 94.53\\
1999 & 5 & $t_{4}$ & Absolute & 8.14 & 94.79 & 1.11 & 96.09\\
1999 & 5 & $t_{4}$ & Signed & 8.14 & 95.05 & 0.98 & 95.57\\
 
\bottomrule
\end{tabular*}
\par\smallskip\parbox{0.85\linewidth}{\footnotesize Note: Sum is in percentage points.
Joint gives the percentage of true parameters passing all tests
under the generating law, with standard error across banks. Band
gives the percentage included by the containing-band check.}
\end{table}
\FloatBarrier

\noindent The preceding calculations use frequency two.
Table~\ref{tab:frequency} compares five frequencies at $s=0.50$.
Table~\ref{tab:power-coeff} measures the cubic change in rejection
probability near the Gaussian boundary.

\subsection{Frequency choice and the cubic power term}\label{app:frequency}

\noindent{\bf Design.} An independent comparison holds the residual projector, scale
normalization and seven reference laws fixed. Each of 24 banks
has 1,999 references per law and 128 test panels per generating
law. The Gaussian, $t_3$ and $t_5$ designs use the same innovations
at $s=0,0.25,0.50$ within a law. The comparison fixes the five
frequencies before evaluating the new panels. It does not choose
a reporting frequency using the largest realized rejection rate.
Use the signed statistic $A_f=\sum_j\sin\{f r_j/I(r)\}$ and the
absolute statistic $|A_2|$. The fitted cubic uses
$\widehat\sigma^2=r^\top r/\operatorname{rank}H$ and the score
\[
 -\sum_j(r_j/\widehat\sigma)^3+
             3\sum_jH_{jj}r_j/\widehat\sigma .
\]
All scores are recomputed on each simulated panel. At a zero
denominator assign the corresponding score zero in every panel.
Such degeneracy did not occur in the runs.

\begin{table}[!htbp]\centering\onehalfspacing
\caption{Frequency sensitivity of rejection at $s=0.50$ (\%).}
\label{tab:frequency}
\begin{tabular*}{0.85\linewidth}{@{\extracolsep{\fill}}lrrrr@{}}
\toprule
&\multicolumn{2}{c}{$t_3$, seven laws}&\multicolumn{2}{c}{Gaussian, five periods}\\
\cmidrule(lr){2-3}\cmidrule(lr){4-5}
Statistic & Three periods & Five periods & Known law & Seven laws\\
\midrule
Fitted cubic & 2.02 & 1.89 & 29.79 & 0.00\\
Signed, 1 & 6.84 & 9.73 & 28.71 & 0.10\\
Signed, 1.5 & 11.85 & 26.99 & 27.15 & 8.27\\
Signed, 2 & 14.06 & 36.88 & 21.68 & 14.94\\
Signed, 2.5 & 11.13 & 33.46 & 15.01 & 12.73\\
Signed, 3 & 8.14 & 23.83 & 8.89 & 7.71\\
Absolute, 2 & 8.43 & 26.33 & 14.39 & 8.59\\
 
\bottomrule
\end{tabular*}
\par\smallskip\parbox{0.85\linewidth}{\footnotesize Note: The shape test uses a 0.03 allocation.
Each cell has 3,072 test panels. The frequency follows the score name.
Under seven laws all seven ranks must reject.}
\end{table}

With $t_3$ innovations the signed frequency-two rule gains 5.63
and 10.55 percentage points over its absolute counterpart. Paired
standard errors across banks are 0.42 and 0.65 points. The signed
null rejection frequencies are 2.73 and 3.65\% (standard errors 0.31
and 0.34 points). At $s=0.25$ they rise to 3.94 and 4.72\%. The gain
at $0.50$ is therefore a poor guide to discrimination very near
zero. With known Gaussian noise the adjusted cubic rejects more
often than the signed test at frequency two. When all seven laws
must reject, the fitted cubic produced no rejection in this
Gaussian cell. This is a realized count, without an implication
that population power vanishes.

\medskip
\noindent{\bf A local diagnostic using the actual rejection rule.} Appendix~\ref{app:parity} gives a way to assess the leading
response without Taylor expanding sine in its frequency. At
$\mathcal I_H>0$, set $Z=S_H/\sqrt{\mathcal I_H}$ for the
standardized half-normal innovation, whose third cumulant is
positive. Write $J_3(H)=\sum_{j,k}H_{jk}^3$. Under the Gaussian boundary law,
\[
 Z=-\frac{\sum_j(r_j^3-3H_{jj}r_j)}{\sqrt{6 J_3(H)}} .
\]
For each bank draw 1,024 additional Gaussian panels independently
of the references. Pair every $r$ with $-r$. With $D(r)$ the
rejection indicator conditional on the bank, average
\[
 \tfrac12\{D(r)-D(-r)\}Z(r).
\]
Reflection and independence show that its expectation over
data and banks equals $\E_0(\varphi S_H)/\sqrt{\mathcal I_H}$.
No nuisance parameter is estimated in $Z$ itself. The decisions
still use their fitted scales or interquartile ranges.

\begin{table}[!htbp]\centering\onehalfspacing
\caption{Cubic coefficient in boundary power per unit of score standard deviation.}
\label{tab:power-coeff}
\begin{tabular*}{0.85\linewidth}{@{\extracolsep{\fill}}clrrrr@{}}
\toprule
$T$ & Statistic & Known law & SE & Seven laws & SE\\
\midrule
3 & Fitted cubic & 0.0692 & 0.0023 & 0.0000 & 0.0000\\
3 & Signed & 0.0560 & 0.0016 & 0.0447 & 0.0015\\
3 & Absolute & 0.0000 & 0.0000 & 0.0000 & 0.0000\\
5 & Fitted cubic & 0.0690 & 0.0018 & 0.0000 & 0.0000\\
5 & Signed & 0.0554 & 0.0016 & 0.0323 & 0.0014\\
5 & Absolute & 0.0000 & 0.0000 & 0.0000 & 0.0000\\
 
\bottomrule
\end{tabular*}
\par\smallskip\parbox{0.85\linewidth}{\footnotesize Note: The generating law at the boundary is
Gaussian. The two sine tests use frequency two. Standard errors use
24 bank means. Entries are coefficients in probability units.}
\end{table}

The absolute row is exactly zero by symmetry. The signed row
estimates a positive cubic coefficient in both designs. For the
fitted cubic the seven-law entries are empirical zeros because
no paired decision differed. The correlations of $A_2$ with $Z$
are 0.801 and 0.828 in the Gaussian reference samples. Correlation
alone would not establish the sign of the rejection coefficient.
Neither diagnostic establishes an optimal frequency or a Student
power bound. The expansion holds for a fixed design as $s$ tends
to zero. Its remainder need not be uniform in the number of farms.

\subsection{Endpoint decisions and empty regions}\label{app:edge}
A candidate-dependent choice of tail affects the geometry of the
inversion. Fix a finite bank with continuous score paths, a positive
interquartile range and no tie with the observation at zero.
Let $k$ count the observation and reference statistics at least as
large as its statistic. With 1,999 references the upper rank is
$k/2000$. The inclusive lower rank is $(2001-k)/2000$.
The zero candidate rejects at $k\le60$. Continuity and finiteness
preserve this ordering for all sufficiently small positive scales.
The two-tail rule there rejects at
\[
                 k\le30\qquad\text{or}\qquad k\ge1971 .
\]
For instance, $k=45$ excludes zero but admits nearby positive scales.
A rank of 1,990 admits zero and excludes nearby positive scales.
With several laws use the maximum of their applicable probabilities
on each side. A switch under one law need not change that maximum's
decision. With ties one must compute both inclusive ranks directly.

\begin{table}[!htbp]\centering\onehalfspacing
\caption{Changes in the shape decision at the boundary under $t_3$ noise (\%).}
\label{tab:jump}
\begin{tabular*}{0.85\linewidth}{@{\extracolsep{\fill}}clrrrr@{}}
\toprule
$T$&Score&Reject zero only&Retain zero only&Either&SE\\
\midrule
3 & Signed & 1.27 & 0.94 & 2.21 & 0.25\\
3 & Absolute & 1.11 & 1.04 & 2.15 & 0.22\\
5 & Signed & 1.76 & 1.53 & 3.29 & 0.38\\
5 & Absolute & 1.92 & 1.60 & 3.52 & 0.34\\
 
\bottomrule
\end{tabular*}
\par\smallskip\parbox{0.85\linewidth}{\footnotesize Note: The two middle columns compare
$s=0$ with the limit from above for the same references. The last
column is the bank standard error for either change.}
\end{table}

Table~\ref{tab:jump} uses the independent panels from
Appendix~\ref{app:frequency}. These are shape decisions. They omit
the nuisance ranks and the gap map. The continuous
inversion keeps
the more conservative first-band bound in
Appendix~\ref{app:sine-rice}. An outer interval containing zero
alone does not establish acceptance at zero.

None of the 16 cells of the final grid experiment produced an
empty region in 768 panels per cell. Empty sets can nevertheless
occur. For the two-sided polynomial procedure with the shrinking
nuisance allocation of Theorem~\ref{thm:attain}, the Gaussian limit of
the score suggests a boundary probability of $\alpha/2$. The sine
experiment instead fixes all three allocations and uses a finite
grid. Its emptiness frequencies estimate a different probability.
\FloatBarrier

\subsection{Candidate acceptance and numerical containment}\label{app:contain}
In a separate exercise we fixed $s=0.53$ and $t_3$ innovations,
used 96 new independent banks per window and checked 256 new
panels against each bank of 1,999 references. Refit the projection
by singular value decomposition and whiten the two increment errors
by symmetric eigendecomposition. Both give the same norm as any
full whitening. For the centered shape and scale ranks retain a
panel if each inclusive rank exceeds 30 and 10, respectively.
The upper increment rank must exceed 20. The same law must pass
all checks. The four joint frequencies in Table~\ref{tab:student-candidate}
are within one simulation standard error of 95\%. This exercise
isolates acceptance of the generating parameter under the true law.
Other parameters or laws can lead to the same gap pair.

\begin{table}[!htbp]\centering\onehalfspacing
\caption{Acceptance of a positive $t_3$ candidate between grid points (\%).}
\label{tab:student-candidate}
\begin{tabular*}{0.85\linewidth}{@{\extracolsep{\fill}}clrrrrr@{}}
\toprule
$T$&Rule&Shape&Scale&Increments&Joint&SE\\
\midrule
3 & Signed & $96.93$ & $99.04$ & $98.98$ & $95.05$ & $0.15$\\
3 & Absolute & $97.00$ & $99.04$ & $98.98$ & $95.11$ & $0.15$\\
5 & Signed & $96.88$ & $98.92$ & $98.97$ & $94.89$ & $0.15$\\
5 & Absolute & $96.90$ & $98.92$ & $98.97$ & $94.90$ & $0.15$\\
 
\bottomrule
\end{tabular*}
\par\smallskip\parbox{0.85\linewidth}{\footnotesize Note: Each row uses 24,576 panels. SE is
the standard error of joint acceptance across bank means. The rules
share draws. No quadrature is needed to accept a candidate.}
\end{table}

\medskip
\noindent{\bf Following the true point through numerical integration.} The band check in Table~\ref{tab:sine-off} stops before evaluating
the loss integrals. To check those integrals we used additional
banks at $s=0.53$ and composed scale $0.2$ for $t_3$ and $t_4$.
For each law and window, screen 256 simulated panels against
1,999 references under that law. Select the first four panels
accepted by both rules, then the two remaining panels closest to
the signed shape cutoff from above and two further panels closest
to the absolute cutoff. The smallest selected shape probability
was 0.031. This selection tests numerical behavior near a cutoff.
It cannot estimate coverage.

For each selected panel use the same 512 bands as in the
application. Track all surviving children of the 16-band parent
containing the generating angle. Other parents cannot change the
acceptance of this point. Recompute scale and increment bounds and
apply the coarse, second and final passes of
Appendix~\ref{app:sine-rice}, including its rule for allocating
extra subdivisions. At each pass require \emph{one} returned box
at the true angle to contain both gaps and their sum. For each
such box calculate the least distance from the three true coordinates
to their respective endpoints and maximize this minimum over boxes
at that angle.

For the reference values we used 300 Gauss--Legendre nodes on
$[0,14]$ for the half-normal integral and an adaptive integral
on the real line with absolute and relative tolerances
$2\times10^{-13}$. Compared with 160 nodes on $[0,12]$ and
tolerances $2\times10^{-10}$, the largest change was below
$2\times10^{-13}$ in efficiency units. The 32 panels, two rules
and three passes gave 192 checks without a failure. The smallest
margins were 3.34, 1.46 and 1.06 percentage points by pass.
These are numerical checks at selected points. They do not
certify all rounding operations, the entire seven-law union or the
sharpness of the reported endpoints.

\FloatBarrier
\section{Simulation design and continuous inversion}\label{app:rice-method}

This appendix has two parts. The first describes the fixed input
design behind the simulations of Section~\ref{sec:quantile-power}
and Appendix~\ref{app:sine-experiments}. The second derives the
continuous inversion of the sine tests and its projection onto the
gaps. Appendix~\ref{app:indonesia-sine} applies that inversion to the
rice farms of the article.

\subsection{Input histories in the simulations}\label{app:sim-design}
The simulations need realistic input histories, and the outcomes are
generated by the model. We take the inputs from the 2008--2016 panel
of the Viet Nam Access to Resources Household Survey \citep{VARHS},
which has five periods, one every two years. Rice output, area,
family labor, seed, fertilizer and pesticide are positive in every
period for 805 households. Of these, 689 have at least one other such
household in their commune. They form 168 communes, of which 78 are
pairs. The two windows are the last three periods and all five.

The regressors are the logs of area, family labor days and spending
on seed, fertilizer and pesticide, and the log of one plus spending on
services, centered at their medians, with an indicator of zero
services. The quadratic has 28 terms: six linear terms, the indicator
and 21 products. With household and commune-by-period effects the
residual degrees of freedom are $(689-168)(T-1)-28$, or 1,014 and
2,056. The residual Gaussian cubic coefficient of
Proposition~\ref{prop:projected} retains 40.82\% and 42.56\% of its
variance relative to household demeaning alone. The benchmark
increments $(h_-,h_+)$ are set to $(0.1939,0.1909)$ and
$(0.2012,0.1992)$, the least-squares values for this design. Apart from
this choice and the selection of households, the observed outcomes do
not enter the simulations. The earlier
comparison in Appendix~\ref{app:joint-shape-simulation} uses all 805
households with province-by-period effects, the six linear terms and the indicator.

\subsection{Pooled ranks for several statistics}\label{app:pooled-ranks}
A statistic can be extreme in either tail. To compare the five statistics on a
common scale, the test first assigns each statistic its two tail ranks among
the observed and simulated panels. With \(M=B+1\), let \(S_{jk}\) be statistic
\(k\) for panel
\(j\in\{0,\ldots,B\}\), with \(j=0\) observed. Define
\begin{equation}\label{eq:varhs-joint-ranks}
 R_{jk}^{-}=\#\{\ell:S_{\ell k}\le S_{jk}\},\quad
 R_{jk}^{+}=\#\{\ell:S_{\ell k}\ge S_{jk}\},\quad
 m_j=\min_{1\le k\le 5}\{R_{jk}^{-},R_{jk}^{+}\},\quad
 p_j=\frac{\#\{\ell:m_\ell\le m_j\}}{M}.
\end{equation}
Both ranking steps commute with permutations of the panels,
so the \(p_j\)'s are exchangeable under the generating candidate.
For any realized \(m_0,\ldots,m_B\), at most \(\lfloor M\alpha\rfloor\)
panels satisfy \(p_j\le\alpha\). This follows from counting with weak
inequalities, which assigns tied values the largest rank in their
tie group. In particular,
\[
 \Pr(p_0\le\alpha)
 =\frac{1}{M}\E\!\left[\sum_{j=0}^{B}\ind\{p_j\le\alpha\}\right]
 \le \frac{\lfloor M\alpha\rfloor}{M}.
\]
Choosing the smallest tail rank therefore costs no additional size,
because the same selection takes place in every panel before the
second ranking. 
\subsection{Joint calibration of scale and increments}\label{app:flex-method}

\noindent{\bf Step 1 (fix the design and benchmark).} Arrange observations by unit and period. Let $M$ remove the unit and
group-by-period effects. Let $X$ contain $K$ centered coordinates, any
indicators and the $K(K+1)/2$ products in upper-triangular order,
without halving squares. For $b=(\beta^\top,\lambda^\top,\theta^\top)^\top$
define the two-row matrix
\[
 L=\begin{pmatrix}
 \delta\mathbf1_K^\top&0&-\delta^2\mathbf1_{K(K+1)/2}^\top\\
 \delta\mathbf1_K^\top&0& \delta^2\mathbf1_{K(K+1)/2}^\top
 \end{pmatrix}.
\]
Evaluating the fitted surface at $-\delta\mathbf1_K$, zero and
$\delta\mathbf1_K$ shows that the two consecutive differences are
$h=Lb$. The other periods and the hypothetical output contrasts are
held fixed.

\medskip
\noindent{\bf Step 2 (refit and calibrate jointly).} Write $A=(X^\top M X)^{-1}$ and $C=LAL^\top$. Full column rank of
$MX$ and row rank two of $L$ make $C$ positive definite. Let
$\xi$ be the stacked unit-scale innovations before removing effects.
At the true candidate,
\[
 (\widehat h-h)/\omega=LAX^\top M\xi,\qquad
 r/\omega=(M-MXAX^\top M)\xi .
\]
The first vector has covariance $C$ by independence and unit variance.
Use the Euclidean norm of $C^{-1/2}(\widehat h-h)/\omega$ as the
increment statistic. The norm is invariant to the choice of whitening
factor. The same innovation arrays generate the fitted residuals and
the two coefficient errors. In particular the tests may be dependent.
We simulate the norm under each candidate law, with no Gaussian
approximation to its distribution.

Let $I_0$ be the interquartile range of the observed residuals and
$I_j$ its simulated unit-scale counterpart. The two $p$-values are the upper rank of the norm and twice the
smaller one-sided rank of $I_0/\omega$, capped at one. Count the
observation in each rank, including ties. With 1,999 references, let
$R_{(1980)}$ be the 1,980th ordered reference norm. Then acceptance
at the two 1\% cutoffs requires
\[
 I_0/I_{(1990)}\le\omega\le I_0/I_{(10)},\qquad
 \|C^{-1/2}(\widehat h-h)\|\le\omega R_{(1980)} .
\]
For example, an observed norm larger than that cutoff leaves at most
19 references as large, so its rank is at most $20/2000$. The
two-sided scale test allows ten rejected ranks per tail. With 60
shape ranks the sum of rejection budgets is $100/2000$. At the true
law, conditional exchangeability and the union bound therefore cover
the true parameter and its projected image in a fixed experiment.

\medskip
\noindent{\bf Step 3 (bound the paths over an angle).} Use common innovation draws throughout $\psi\in[0,\pi/2)$, with
$s=\sin\psi$, and split its closure into equal bands. Every residual coordinate and whitened coefficient
error has the form $v(\psi)=a\cos\psi+b\sin\psi$. On $[l,r]$,
\[
 v(\psi)=\frac{\sin(r-\psi)}{\sin(r-l)}v(l)
        +\frac{\sin(\psi-l)}{\sin(r-l)}v(r).
\]
The weights are nonnegative and sum to a value between one and
$\sec((r-l)/2)$. Thus the two endpoint coordinates and this multiplier
bound every coordinate, including paths that turn within the band.
Order the resulting lower and upper vectors separately to bound the
empirical quantiles. Linear interpolation preserves these bounds.
The same multiplier times the larger endpoint norm bounds each
reference norm.

\medskip
\noindent{\bf Step 4 (project the surviving boxes).} Order the interquartile and norm bounds as in Step 2. For coordinate
$j\in\{-,+\}$ a norm cutoff bounded by $R$ implies
\[
 \widehat h_j/\omega-R\sqrt{C_{jj}}\le h_j/\omega
 \le\widehat h_j/\omega+R\sqrt{C_{jj}} .
\]
This follows from Cauchy--Schwarz on the corresponding row of
$C^{1/2}$. The coordinate rectangle contains the ellipse and includes
combinations that cannot pass jointly. For standardized Student noise
put $b_\nu=\omega\cos\psi\sqrt{(\nu-2)/\nu}$. Use both endpoints in
division, including when a shift changes sign. With
$k_-=h_-/b_\nu$ and $k_+=h_+/b_\nu$, the loss integral
\eqref{eq:varhs-t-loss} gives the three strips
\[
 d_1=L(0)-L(-k_-),\quad d_2=L(k_+)-L(0),\quad
 d_1+d_2=L(k_+)-L(-k_-).
\]
Here $L(\cdot)$ denotes loss, distinct from the increment matrix.
The formula follows by translating the integration variable to the
first-period error. The two remaining errors have the same shifted argument.
The two shifts enter different integrals, so their signs and
magnitudes are carried separately. The program returns the full three
$[-1,1]$ strips if the upper $s$ of a band is at least 0.92 or if its
scale box leaves $(0,5)$. This safeguard controls the gap image only.
For $u=0$ the conditional loss is identically zero under every law.

\subsection{Enclosing the conditional efficiency loss}
\label{app:rice-continuous}

\noindent{\bf Conditional efficiency under Student-\(t\) noise.} For each law, take \(c_2=1-2/\pi\). The scale of the Student
density and the inefficiency scale are, respectively,
\begin{gather*}
 b=\omega\cos\psi\sqrt{(\nu-2)/\nu},\qquad u=\omega\sin\psi/\sqrt{c_2}.
\end{gather*}
Let \(h\) be either increment. The ratios \(a=u/b\) and \(k=h/b\)
and the scale \(u\) have continuous interval bounds on each subcell.
Let \(w_1=|z_1|\), \(z_1\sim N(0,1)\), and
\begin{gather*}
 K_\nu(x)=(1+x^2/\nu)^{-\kappa},\qquad \kappa=(\nu+1)/2.
\end{gather*}
Define
\[
 F_a(x)=\E[K_\nu(x+aw_1)]
\]
and, for a constant
\(c_0\in[0,1]\) on the subcell,
\[
 J_{a,u}(x)=\E[(1-e^{-uw_1}-c_0)K_\nu(x+aw_1)].
\]
The constant \(c_0\) centers the loss before integration. In the
product of the three mixture densities, only the first factor
contains the efficiency loss. The other two factors correspond to
the common shifted error. Consequently the conditional efficiency
loss at shift \(bk\) is
\begin{equation}\label{eq:varhs-t-loss}
\begin{aligned}
 L(k)&=1-T_\nu(bk;u,b)\\
 &=c_0+\frac{\int_{\mathbb R}J_{a,u}(x)F_a(x+k)^2\,dx}
                  {\int_{\mathbb R}F_a(x)F_a(x+k)^2\,dx}.
\end{aligned}
\end{equation}
Here \(T_\nu\) denotes conditional efficiency as in \eqref{eq:gaps}
under the specified Student law. Its last argument \(b\) is the
density scale. The noise standard deviation is \(b\sqrt{\nu/(\nu-2)}\). The normalization of \(K_\nu\)
and the Jacobian from the change of variable \(x=e/b\) cancel
in the ratio. The integration centers the loss at its unconditional
mean for the midpoint of the \(u\) interval.

\medskip
\noindent{\bf Enclosing the integrals on a subcell.} First restrict the half-normal variable to \(0\le w_1\le z_*\)
and the outer integral to \(|x|\le x_*\). The implementation uses
\(z_*=8\) and
\[
 x_*\ge a_{\max}z_*+|k|_{\max}+9.
\]
An absolute bound on the omitted contribution to each
integral is
\begin{gather*}
 3C_\nu\Pr(w_1>z_*)+
 \frac{2\nu^{3\kappa}}{6\kappa-1}
        (x_*-a_{\max}z_*-|k|_{\max})^{1-6\kappa},\qquad C_\nu=2+\frac{2\nu^\kappa}{2\kappa-1}.
\end{gather*}
The first term uses a union bound for the three mixture draws
and
\[
 \int K_\nu\le C_\nu,
\]
with the other kernel factors
bounded by one. For the second term use
\[
 |x\pm k+aw_1|\ge |x|-|k|_{\max}-a_{\max}z_*
\]
and
integrate the resulting power bound for the product.

Both truncated integrals use positive Gauss--Legendre quadrature
on panels. At an inner node the range of \(x+aw_1\) gives
the minimum and maximum of \(K_\nu\) through its monotonicity
in \(|x+aw_1|\). The loss factor is monotone in \(u\). Signed
interval products bound the centered numerator. Positivity of the
quadrature weights preserves bounds when summing node values.
The quadrature error is added at both levels. In detail, if an
integrand is bounded by \(M\) on a complex circle of radius \(R\)
about a panel midpoint, its Taylor remainder after degree
\(2m-1\) is at most \(M\delta^{2m}/(1-\delta)\), where
\(\delta\) is the panel half-width divided by \(R\).
The \(m\)-node rule integrates that Taylor polynomial exactly.
The sum of the integrated and quadrature remainders is at most
twice the panel width times the uniform remainder bound.

For the outer integrand use \(R_x=\sqrt{\nu}/2\) and
\[
 M_x=(3/4)^{-3\kappa}.
\]
For the inner integrands take
\begin{gather*}
 R_z=\min\{1,\sqrt{\nu}/(2a_{\max})\},\\
 M_z=\sqrt{2/\pi}\,e^{R_z^2/2}
     (1-a_{\max}^2R_z^2/\nu)^{-\kappa}(1+e^{u_{\max}R_z}).
\end{gather*}
For complex \(y\) with \(|\operatorname{Im}y|\le\sqrt\nu/2\),
\begin{gather*}
 \operatorname{Re}(1+y^2/\nu)=1+\{(\operatorname{Re}y)^2-(\operatorname{Im}y)^2\}/\nu\qquad \ge 3/4 .
\end{gather*}
The kernel thus has an analytic branch throughout each integration
disk, including for a noninteger exponent. The product of three
kernels is bounded by \(M_x\) on the outer circle. On the inner
circle,
\[
 |\operatorname{Im}y|\le a_{\max}R_z,
\]
the Gaussian factor
is bounded by \(\sqrt{2/\pi}\,e^{R_z^2/2}\), and the centered loss
has absolute value at most \(1+e^{u_{\max}R_z}\). Their product
with the kernel bound gives \(M_z\).
The panels
have width at most their corresponding radius. The
calculation uses at least \(m=16\) nodes, adds roundoff allowances to the
integral bounds, and divides numerator and denominator
intervals to enclose \(L(-k),L(0),L(k)\). Division requires a
strictly positive lower bound on the denominator. If the bound
includes zero, one can subdivide the cell or use the trivial
loss interval \([0,1]\) until positivity is certified.

\subsection{Continuous inversion of the two sine tests}\label{app:sine-rice}
Use the fit and the two increments of Appendix~\ref{app:flex-method},
with 1,999 reference panels per law and window. Within a run both
sine rules share every innovation. The sign convention uses
residuals of observed minus fitted log output. A positive sine sum
corresponds locally in frequency to a negative sum of cubes.

\medskip
\noindent{\bf Step 1 (calibrate a full candidate).} The rank uses the same upper tail as the power experiment at zero
and both tails at a positive candidate, as specified in
Appendix~\ref{app:sine-off}. Using only the upper tail everywhere
would fail to penalize a hypothetical model that produces much
larger scores than observed. The change of rule depends on the
hypothesis under test. It does not depend on the observed score.
At a positive candidate each shape tail can reject at most 30 of
2,000 ranks. At zero the single tail can reject at most 60. Using
the same 20 ranks for scale and 20 for the increment norm as in
Appendix~\ref{app:flex-method} gives the same 5\% joint budget.
Setting the increments equal to their estimates and the scale to
the observed interquartile range divided by its simulated median
gives nuisance ranks above their cutoffs at $s=0$. The resulting
gaps are exactly zero for every law.

\medskip
\noindent{\bf Step 2 (bound the sine statistic over an angle).} For one reference panel let $a,b$ be its two projected innovation
vectors. On $[l,r]\subset[0,\pi/2]$ write the path as
$a\cos\psi+b\sin\psi$. The endpoint identity in
Appendix~\ref{app:flex-method} gives coordinate bounds and hence
lower and upper sample quartiles. For the interquartile range use
the lower third quartile minus the upper first quartile, and the
opposite endpoints. Write this interval as $[L,U]$. The
calculation requires a positive lower endpoint. Otherwise the safe
choice is to keep the band and bound the absolute sine sum by the
number of coordinates. In the positive case, abbreviate $I(\psi)$ to $I$. Then
\[
 x=2\cos\psi/I\in[2\cos r/U,2\cos l/L],\quad
 y=2\sin\psi/I\in[2\sin l/U,2\sin r/L].
\]
It suffices to bound $F(x,y)=\sum_j\sin(xa_j+yb_j)$ on this
rectangle. The following calculation avoids replacing the sum by
a sum of unrestricted coordinatewise extrema.

\medskip
\noindent{\bf Step 3 (preserve cancellation in the sum).} Choose a common expansion point $(x_0,y_0)$ for a short group of
bands. Put $d=x-x_0$, $e=y-y_0$, $z_j=x_0a_j+y_0b_j$ and
$v_j=da_j+eb_j$. The linear approximation is
\[
 F_0+d\sum_j a_j\cos z_j+e\sum_j b_j\cos z_j .
\]
Its extrema occur at corners of the displacement rectangle. Since
the absolute second derivative of sine is at most one, the error
is at most $\frac12\sum_j v_j^2$. This convex quadratic attains
a maximum at a corner, as follows by representing each point as
a convex combination of the four corners. A second bound uses the
maximum absolute displacements $D,E$ and the Hessian at the anchor.
It is
\[
 \tfrac12\{|F_{xx}|D^2+2|F_{xy}|DE+|F_{yy}|E^2\}
       +\tfrac16\sum_j(D|a_j|+E|b_j|)^3 .
\]
This follows by Taylor expansion through degree two and the unit
bound on the third derivative. Take the smaller of the two error
bounds. Expand the linear interval by that amount and a numerical
padding of $10^{-6}$. For the absolute rule map $[p,q]$ into
$[\max(0,p,-q),\max(|p|,|q|)]$.

\medskip
\noindent{\bf Step 4 (retain any band that can pass).} An upper bound on the upper tail counts simulated upper endpoints
at least as large as the observed score. An upper bound on the
lower tail counts lower endpoints no larger. Add one to each
count and divide by $B+1$. At a positive candidate cap twice the
smaller bound at one. On the first band also allow the one-sided
bound at zero. Reject a band only if the resulting bound is at most
0.03. The scale and joint increment cutoffs use the ordered quartile
and endpoint norm bounds already derived. In each run we used 512
angular bands, grouping 16 at a time for the expansion. The anchor
uses the central band's left angle and the midpoint of its
interquartile range bounds. At the 21 scales $0,0.05,\ldots,0.95,0.99$
we independently evaluated every simulated sine sum, quartile range
and the joint cutoff. All direct values passed the containment
checks, including on discarded bands.

\medskip
\noindent{\bf Step 5 (convert the retained parameters to gaps).} The same three-strip calculation as in
Appendix~\ref{app:flex-method} applies. A shared subdivision used
by both scores may include extra adjacent bands in a bound.
Only groups intersecting a rule's own surviving bands can
contribute to its outer image. The two runs are kept separate.

For Gaussian noise use the kernel $K(y)=\exp(-y^2/2)$ with density scale
$\omega\cos\psi$. For each positive quadrature node, bound $K$
by its values at the largest and smallest absolute argument in
the interval. In the complex strip $|\operatorname{Im} y|\le1$ its
modulus is at most $\exp(1/2)$. Thus in the quadrature argument
of Appendix~\ref{app:rice-continuous}, a safe inner radius is
$\min(1,1/a_{\max})$ for $a_{\max}>0$ and one otherwise.
The outer radius is one and the bound for the product of three
kernels is $\exp(3/2)$. If the outer truncation exceeds the
maximum absolute shift including $8a_{\max}$ by $d>0$, both outer
tails together are bounded by $2\exp(-3d^2/2)/(3d)$ by integration
of the Gaussian tail. For the half-normal truncation use the
Gaussian kernel integral $\sqrt{2\pi}$ in the union bound over
the three draws. This extends the calculation to Gaussian noise.

\medskip
\noindent{\bf Step 6 (quantify numerical slack).} The coarse pass groups 16 angular bands and divides scale and
each shift into two and three pieces, respectively. The next pass
groups eight bands below $\pi/4$ and four above, with three scale
and five shift subdivisions. Both use order 16. For the last pass,
refine any group whose upper sum exceeds 12 points, or 20.5 points
for the three-period absolute test. This choice only allocates
computing effort. Regroup its surviving bands in pairs, subdivide
scale four ways and shifts six ways, and use order 20. For each
scale piece first take the hull over all subdivisions of each shift.
Then form the differences, allowing the two shifts to be in distinct
pieces.

Higher-order quadrature and direct integration at selected midpoints
check the numerical implementation. They do not certify every
rounding operation.

\medskip
\noindent{\bf Step 7 (separate examples from upper bounds).} For each directly checked scale that passes, set the nuisance
scale to the observed interquartile range divided by its simulated
median and the increments to their estimates. Also check the
85th percentile in the denominator, moving the increments by 90\%
of the joint cutoff in the direction maximizing their sum on the
ellipse. Recompute all three ranks at each point. The search does
not maximize the efficiency gap sum over the full candidate space.
The largest accepted example is then rechecked at fixed parameters
on fresh reference banks. The count of acceptances measures
simulation sensitivity at that point and does not estimate coverage.
\FloatBarrier

\FloatBarrier
\section{Rice farms in West Java}\label{app:indonesia}

\subsection{Data, earlier use and a check of the file}
\label{app:indonesia-data}
The file is \texttt{RiceFarms} in the R package plm
\citep{CroissantMillo2008}, which cites the replication archive of
\citet{FengHorrace2012}. It has 1,026 records for 171 farms and
six periods, with 19, 22, 24, 33, 36 and 37 farms in the
six villages. The panel is balanced. Output, land, seed, urea and
labor are positive in every record. Phosphate is zero in 143
records and pesticide spending in 713. The periods are numbered in
the order of the file. \citet{HorraceSchmidt1996} describe the
collection of the data and name \citet{Erwidodo1990} and
\citet{LeeSchmidt1993} as earlier users. \citet{DruskaHorrace2004}
give the survey years.

We could not compare the plm copy with the archive file of
\citet{FengHorrace2012} directly. Instead we repeat the within
regression of \citet[Table~3]{HorraceSchmidt1996}: log output on
the logs of seed, urea, phosphate, labor and land and on
indicators of pesticide use, high-yielding varieties, mixed
varieties and the wet periods, with farm effects. The nine
coefficients agree with the published values to four decimals:
0.1208, 0.0918, 0.0892, 0.2431, 0.4521, 0.0338, 0.1788, 0.1754 and 0.0533.
The match requires the log of one plus phosphate and periods 1, 3
and 5 as the wet periods. The article uses the same transformation
of phosphate.

\subsection{What was fixed in advance}\label{app:indonesia-design}
A design note was written after reading the documentation and the
counts of farms, villages and zeros, and before any residual or
test statistic was computed. It fixed the following.
\begin{enumerate}[1)]
\item The sample: all 171 farms, with no exclusion and no trimming.
\item The frontier: the 24 terms of Section~\ref{sec:rice-application}.
\item The effects: farm effects and village-by-period effects.
\item The benchmark: all five continuous regressors moved by
 $-\delta$ or $\delta$ from the pooled medians, indicators fixed.
\item The reference: the seven laws, 1,999 panels per law and two
 independent runs, with the whole fit repeated in each panel.
\item The pass rule: composite lag and conditional-mean ranks above
 0.01 in both windows and both runs.
\item One supplementary statistic outside the rule: the
 equal-weight correlation of adjacent changes.
\end{enumerate}
The note also fixed two windows, the last three periods and all six.
The six-period window failed the lag check
(Table~\ref{tab:indonesia-composite}). An exploratory run with 999
panels per law then gave lag ranks of 0.034 and 0.026 and cubic ranks
of 0.154 and 0.061 for the last four and the last five periods. After
seeing these values we replaced six periods by five, the pair of
window lengths used in the simulations. Four periods are not used.
All other items are unchanged, and new seeds were drawn for the
runs reported in the article. The choice of the five-period window
is therefore not covered by the guarantee.

\subsection{Composite lag and conditional-mean tests}\label{app:lag-composite}

\noindent{\bf Maintained model.} Conditional on inclusion and the inputs, let the errors be
independent across farms and periods with half-normal shortfalls
and one of the seven standardized noise laws. Let $H$ remove the
farm effects, the village-by-period effects and the regressors. The
statistic in Section~\ref{sec:app-setup} is
$R(e)=e^\top L e/(e^\top e)$, where $L$ is block diagonal with
$T/[2(T-1)]$ on the adjacent off-diagonals of each block and zeros
elsewhere. Demeaning alone gives covariance $-\omega^2/T$ across
periods and variance $(T-1)\omega^2/T$, hence the reference ratio
$-1/(T-1)$. The simulated ranks use the full fitted design.

\medskip
\noindent{\bf Step 1 (construct a path for each reference draw).} Generate independent unit-variance noise $V$ and standard normals
$Z$. Set $a=HV$ and $b=-H|Z|/\sqrt{c_2}$. At scale $s$, the fitted
residual divided by the composed standard deviation is
$\sqrt{1-s^2}a+sb$. Both $R$ and the share explained by extra
regressors are homogeneous of degree zero. Put
$x=s/(\sqrt{1-s^2}+s)$. It therefore suffices to use
$e(x)=a+x(b-a)$ for $x\in[0,1]$.

\medskip
\noindent{\bf Step 2 (form the test).} Let $M=L-R_{\rm obs}I$ and $q_j(x)=e_j(x)^\top M e_j(x)$
for reference draw $j$. Its sign determines which statistic is
larger. For each law and $x$, use $B=4{,}999$ and form
\[
 p(x)=\min\left\{1,\frac{2}{B+1}
 \left[1+\min\left\{\sum_j\mathbf1\{q_j(x)\ge0\},
                         \sum_j\mathbf1\{q_j(x)\le0\}\right\}\right]\right\}.
\]
Take the supremum of this two-sided value over $x\in[0,1]$ and
the maximum over the seven laws. At the true law and scale, the
observation and references are exchangeable. Each inclusive tail
is valid by Lemma~\ref{lem:mc-rank}. The union bound controls the
two tails. The supremum dominates the true-candidate value.
For the cubic check, replace $L$ by the projector onto the 35
third-order terms after residualizing them against the original
design and use the upper tail alone.

\medskip
\noindent{\bf Step 3 (find the supremum).} Each $q_j$ is a quadratic in $x$. The two tail counts change only
at the roots of these quadratics in $[0,1]$. We evaluate $p$ at
every root, at the two endpoints and at the midpoint between each
pair of adjacent roots. The largest value is the supremum up to
floating-point error. Direct refits at five scales reproduce the
quadratic representation to within $10^{-14}$. The seed root is
28122150.

\begin{table}[!htbp]\centering\onehalfspacing
\caption{Composite ranks by noise law.}\label{tab:indonesia-composite}
\begin{tabular*}{0.8\linewidth}{@{\extracolsep{\fill}}clrr@{}}
\toprule
Periods & Law & Lag, two-sided & Cubic terms, upper\\
\midrule
3 & Gaussian & 0.0064 & 0.0934\\
3 & $t_{15}$ & 0.0064 & 0.1052\\
3 & $t_{8}$ & 0.0088 & 0.1020\\
3 & $t_{6}$ & 0.0116 & 0.1096\\
3 & $t_{5}$ & 0.0156 & 0.1064\\
3 & $t_{4}$ & 0.0288 & 0.1166\\
3 & $t_{3}$ & 0.0900 & 0.1426\\
5 & Gaussian & 0.0052 & 0.0268\\
5 & $t_{15}$ & 0.0048 & 0.0260\\
5 & $t_{8}$ & 0.0044 & 0.0308\\
5 & $t_{6}$ & 0.0036 & 0.0350\\
5 & $t_{5}$ & 0.0040 & 0.0390\\
5 & $t_{4}$ & 0.0052 & 0.0410\\
5 & $t_{3}$ & 0.0180 & 0.0572\\
6 & Gaussian & 0.0008 & 0.0094\\
6 & $t_{15}$ & 0.0008 & 0.0090\\
6 & $t_{8}$ & 0.0004 & 0.0088\\
6 & $t_{6}$ & 0.0008 & 0.0100\\
6 & $t_{5}$ & 0.0008 & 0.0124\\
6 & $t_{4}$ & 0.0012 & 0.0182\\
6 & $t_{3}$ & 0.0032 & 0.0368\\
 
\bottomrule
\end{tabular*}
\par\smallskip\parbox{0.8\linewidth}{\footnotesize Note: Each rank is the supremum over
the relative scale with 4,999 reference panels. The composite rank
of a window is the largest of its seven entries. The observed lag
statistics are $-0.3939$, $-0.1453$ and $-0.0777$ and the observed
shares are 14.94\%, 8.30\% and 7.30\%. The windows overlap.}
\end{table}

\medskip
\noindent{\bf Step 4 (interpret the results).} The composite lag ranks are 0.0900, 0.0180 and 0.0032 for three, five
and six periods. The composite cubic ranks are 0.1426, 0.0572 and
0.0368. Three and five periods pass both checks at 0.01, and six
periods fail the lag check. The lag ranks rise with the weight of
the tails of the noise law in every window. At five periods only
the $t_3$ law exceeds 0.01.

The designed runs use 1,999 panels per law on a grid of 25 relative
scales between zero and 0.90, with seeds 28122121 (run~A) and
28122122 (run~B). The largest lag ranks are 0.102 and 0.099 at three
periods and 0.018 and 0.026 at five. The largest cubic ranks are
0.138 and 0.132, then 0.064 and 0.071. A grid maximum cannot exceed
the supremum for the same panels. For six periods the first design
gave lag ranks of 0.003 and 0.004 and cubic ranks of 0.036 and 0.031.

\subsection{Sine inversions, gap intervals and rechecks}
\label{app:indonesia-sine}
The inversion follows Appendix~\ref{app:sine-rice} step by step
for the design of the article.
The root seeds are 28122131 for run~A and 28122132 for run~B. Each
run has its own 1,999 reference panels per law and window, and
both rules share the draws within a run. The continuous inversion
uses 512 angular bands. The shape allocation is 0.03, and the
interquartile range and the joint increment error receive 0.01 each.

\begin{table}[!htbp]\centering\normalsize\onehalfspacing
\caption{Rice frontier: two runs, outer intervals and rechecks.}
\label{tab:indonesia-scale}
\setlength{\tabcolsep}{2pt}
\begin{tabular*}{0.9\linewidth}{@{\extracolsep{\fill}}cclrrrrrr@{}}
\toprule
$T$&Run&Score&Max.\ $p(0)$&$s$&Mean eff.&$d_1+d_2$&Example&Passes\\
\midrule
3 & A & Signed & 0.8980 & $[0,0.665]$ & $[0.792,1]$ & $[-1.46,18.67]$ & 13.37 & 5/10\\
3 & A & Absolute & 0.2315 & $[0,1]$ & $[0.706,1]$ & --- & 21.54 & 10/10\\
5 & A & Signed & 0.2935 & $[0,0.770]$ & $[0.751,1]$ & $[-1.51,19.67]$ & 14.32 & 9/10\\
5 & A & Absolute & 0.5675 & $[0,0.770]$ & $[0.752,1]$ & $[-1.51,19.67]$ & 14.32 & 7/10\\
3 & B & Signed & 0.9105 & $[0,0.672]$ & $[0.787,1]$ & $[-1.51,19.95]$ & 13.39 & 5/10\\
3 & B & Absolute & 0.2215 & $[0,1]$ & $[0.707,1]$ & --- & 21.55 & 10/10\\
5 & B & Signed & 0.2780 & $[0,0.766]$ & $[0.754,1]$ & $[-1.50,19.17]$ & 14.31 & 9/10\\
5 & B & Absolute & 0.5580 & $[0,0.766]$ & $[0.754,1]$ & $[-1.50,19.01]$ & 14.31 & 7/10\\
 
\bottomrule
\end{tabular*}
\par\smallskip\parbox{0.9\linewidth}{\footnotesize Note: Intervals for $d_1+d_2$ and the
examples are in percentage points and use the refined enclosures.
A dash marks a rule that accepts every relative scale. Example is
the largest accepted gap sum found on the fixed mesh. Its noise law
is $t_3$ except for the absolute rule at three periods, where it is
$t_{15}$ in run~A and Gaussian in run~B at $s=0.99$. Passes counts
fresh banks of 1,999 panels, with seeds 28122140 to 28122149, on
which the example passes all three ranks.}
\end{table}

All 18 failures among the 80 rechecks come from the shape rank. The
smallest scale rank in a recheck is 0.256 and the smallest increment
rank is 0.014. Table~\ref{tab:indonesia-laws} gives the reporting
run by law. For the signed rule the upper bound on $s$ is smallest
under $t_3$ noise in both windows.

\begin{table}[!htbp]\centering\onehalfspacing
\caption{Rice frontier: reporting run by noise law.}
\label{tab:indonesia-laws}
\begin{tabular*}{0.8\linewidth}{@{\extracolsep{\fill}}clrrrr@{}}
\toprule
&&\multicolumn{2}{c}{Signed}&\multicolumn{2}{c}{Absolute}\\
\cmidrule(lr){3-4}\cmidrule(l){5-6}
$T$&Law&$p(0)$&Upper $s$&$p(0)$&Upper $s$\\
\midrule
3 & Gaussian & 0.8960 & 0.658 & 0.2110 & 1.000\\
3 & $t_{15}$ & 0.8970 & 0.656 & 0.2040 & 1.000\\
3 & $t_{8}$ & 0.8865 & 0.656 & 0.2270 & 1.000\\
3 & $t_{6}$ & 0.8885 & 0.665 & 0.2315 & 1.000\\
3 & $t_{5}$ & 0.8980 & 0.613 & 0.2045 & 1.000\\
3 & $t_{4}$ & 0.8945 & 0.647 & 0.2215 & 1.000\\
3 & $t_{3}$ & 0.8900 & 0.606 & 0.2205 & 1.000\\
5 & Gaussian & 0.2275 & 0.752 & 0.4710 & 0.752\\
5 & $t_{15}$ & 0.2625 & 0.770 & 0.4995 & 0.770\\
5 & $t_{8}$ & 0.2450 & 0.758 & 0.5115 & 0.756\\
5 & $t_{6}$ & 0.2680 & 0.758 & 0.5230 & 0.758\\
5 & $t_{5}$ & 0.2530 & 0.756 & 0.5145 & 0.756\\
5 & $t_{4}$ & 0.2690 & 0.735 & 0.5435 & 0.735\\
5 & $t_{3}$ & 0.2935 & 0.727 & 0.5675 & 0.725\\
 
\bottomrule
\end{tabular*}
\par\smallskip\parbox{0.8\linewidth}{\footnotesize Note: Upper $s$ is the right end of the
last angular band that the shape rank retains, rounded up.}
\end{table}

At three periods the absolute rule retains every angular band. The
gap enclosure of Appendix~\ref{app:sine-rice} uses the trivial loss
interval beyond $s=0.92$, so that rule has no bound on the gaps and
its bands are not refined. The other three rows use the refinement
unchanged. The largest change between quadrature orders in the
projection is 0.0004 at three periods and 0.0001 at five, in levels.

\subsection{Sign changes, a further statistic and six periods}
\label{app:indonesia-serial}

\noindent{\bf Sign changes.} Each of the 1,999 reference panels keeps every farm's fitted
residual vector and changes its sign, independently across farms,
and then repeats the fit (seed 28122123). The share explained by
the third-order terms is 0.1494 and 0.0830. Its reference means are
0.1350 and 0.0623, against 0.1144 and 0.0550 expected under equal
scales, and its upper ranks are 0.282 and 0.058. The sine sums have
reference standard deviations of 10.36 and 15.89, upper ranks of
0.902 and 0.270 and lower ranks of 0.099 and 0.731.

\medskip
\noindent{\bf Equal-weight correlation of adjacent changes.} Divide each farm's vector of changes by its length and correlate
adjacent changes across farms and periods. The observed values are
$-0.2205$ and $-0.2934$. Under the maintained model the reference
means are about $-0.278$ and $-0.384$. The largest two-sided ranks
over the grid and the seven laws are 0.333 and 0.329 at three periods
and 0.009 and 0.008 at five, in runs~A and~B.

\medskip
\noindent{\bf Six periods with serially dependent reference noise.} This calculation is exploratory and was made after the six-period
lag test. Replace the Gaussian reference noise by a stationary
first-order autoregression or a first-order moving average over
periods, with unit variance and lag-one correlation $\rho$, and
keep the half-normal shortfall. With 999 panels and $\rho$ of 0.15
and 0.20, the largest ranks over seven scales between zero and 0.60
are 0.50 to 0.98 for the lag statistic, 0.76 to 0.98 for its second-lag
analogue and 0.85 to 0.94 for the equal-weight correlation. The
largest cubic ranks are 0.012 to 0.016. The gaps of \eqref{eq:gaps}
assume independent periods, so no gaps are mapped.

\subsection{Replication}
The README gives the commands. The programs are
\texttt{indonesia\_flex.py} (data and design),
\texttt{indonesia\_rice.py} (fit, grid checks and sign changes),
\texttt{indonesia\_composite.py} (Table~\ref{tab:indonesia-composite}),
\texttt{indonesia\_sine.py} (inversions and rechecks) and
\texttt{indonesia\_exhibits.py} (table rows). The data file is
public, and the reader checks its SHA-256 digest.

\FloatBarrier
\section{Replication and data access}\label{app:access}
The README lists the input sources, checksums and commands.
For the application see Appendix~\ref{app:indonesia}. Its data file
is \texttt{RiceFarms} in the R package plm, which is public.
Run \texttt{python run\_replication.py crossover} with a fresh
\texttt{--output} directory to reproduce the rational bounds in
Proposition~\ref{prop:two-laws} and the full inversion in
Table~\ref{tab:full-cross}. The panel file gives each accepted
endpoint, numerical bounds and the common-parameter checks.
Use the \texttt{sine} option
for the main sine calculations and \texttt{projection} for
the nested projections, frequency comparisons and boundary
decisions. Use \texttt{theory} for the
posterior and panel experiments. Use \texttt{student} for the
mixed-calendar shape inversion, Student power coefficients, paired
tail comparisons, off-grid experiments, and numerical containment
checks. The
\texttt{verify} option checks the aggregate files, the published
table rows and the graphs without survey records. The README
identifies the programs and output files for each exhibit.
The separate file \texttt{results/Earlier\_Designs.pdf} preserves the
earlier log-linear estimates, screens and historical comparisons.
The companion archive contains the programs, random seeds, numerical
outputs, table rows, and instructions for reproducing the analysis.

The survey that supplies the input histories of the simulations is the 2008--2016
clean panel on the
\href{https://www.wider.unu.edu/database/viet-nam-data}{UNU-WIDER Viet Nam data page}.
Obtain the archive from its provider subject to its access terms.
The code reads the original archive locally and checks its digest.

For the exploratory bank exercise use the December Call Reports
from the \href{https://cdr.ffiec.gov/public/}{FFIEC Central Data Repository}
as specified in the input inventory. The replication instructions
distinguish the quadratic reruns, the archived log-linear
commune model and the earlier designs without geographic effects. Survey and bank microdata
are excluded from the code archive.

\end{document}